\documentclass[longauth]{aa}  

\usepackage{graphicx}
\usepackage{txfonts}
\usepackage{hyperref}
\usepackage{longtable}
\usepackage{xcolor}
\usepackage{rotating}
\usepackage{lscape}
\usepackage{ulem}

\def\\gaia{\textit{\gaia}\xspace}

\newcommand{\orcit}[1]{\protect\href{https://orcid.org/#1}{\protect\includegraphics[width=8pt]{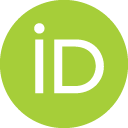}}}
\def\gaia{\textit{Gaia}\xspace}

\makeatletter
\renewcommand*\maketitle{
  \thispagestyle{firstpage}
\begingroup
    \if@wideboxfn
    \setlength\bibindent{1.4\parindent}
    \else
    \setlength\bibindent{\parindent}
    \fi
    \renewcommand*\thefootnote{\@fnsymbol\c@footnote}
    \renewcommand\@makefntext[1]{
    \ifaa@longfn\hsize\textwidth\fi
    \noindent
    \hb@xt@\bibindent{\hss\@makefnmark\enspace}##1}
  \ifaa@twocolumn
  \begingroup
    \begin{aa@strip}
          \aa@maketitle
    \end{aa@strip}
    \@thanks
  \endgroup
  \else
    \begingroup
      \let\thanks\footnote
      \aa@maketitle
    \endgroup
  \fi
\endgroup
  \setcounter{footnote}{0}
}
\makeatother

\begin{document} 

\title{\gaia Data Release 4: Time delays in lensed quasars}



\author{
{\it Gaia} Collaboration 
\and C.M.~Raiteri\orcit{0000-0003-1784-2784}\inst{\ref{inst:0001}}
\and M.I.~Carnerero\orcit{0000-0001-5843-5515}\inst{\ref{inst:0001}}
\and J.~Braine\orcit{0000-0003-1740-1284}\inst{\ref{inst:0003}}
\and L.~Delchambre\orcit{0000-0003-2559-408X}\inst{\ref{inst:0004}}
\and C.~Ducourant\orcit{0000-0003-4843-8979}\inst{\ref{inst:0003}}
\and L.~Eyer\orcit{0000-0002-0182-8040}\inst{\ref{inst:0006}}
\and L.~Galluccio\orcit{0000-0002-8541-0476}\inst{\ref{inst:0007},\ref{inst:0008}}
\and B.~Holl\orcit{0000-0001-6220-3266}\inst{\ref{inst:0006},\ref{inst:0010}}
\and A.~Krone-Martins\orcit{0000-0002-2308-6623}\inst{\ref{inst:0011},\ref{inst:0012}}
\and M.G.~Lattanzi\orcit{0000-0003-0429-7748}\inst{\ref{inst:0001},\ref{inst:0014}}
\and J.-F.~Le Campion\inst{\ref{inst:0003}}
\and L.~Rimoldini\orcit{0000-0002-0306-585X}\inst{\ref{inst:0010}}
\and I.~Oreshina-Slezak\inst{\ref{inst:0007}}
\and R.~Teixeira\orcit{0000-0002-6806-6626}\inst{\ref{inst:0018}}
\and D.~Teyssier\orcit{0000-0002-6261-5292}\inst{\ref{inst:0019},\ref{inst:0020}}
\and A.G.A.~Brown\orcit{0000-0002-7419-9679}\inst{\ref{inst:0021}}
\and A.~Vallenari\orcit{0000-0003-0014-519X}\inst{\ref{inst:0022}}
\and J.~Sahlmann\orcit{0000-0001-9525-3673}\inst{\ref{inst:0019}}
\and J.H.J.~de Bruijne\orcit{0000-0001-6459-8599}\inst{\ref{inst:0024}}
\and T.~Prusti\orcit{0000-0003-3120-7867}\inst{\ref{inst:0025},\ref{inst:0024}}
\and F.~Arenou\orcit{0000-0003-2837-3899}\inst{\ref{inst:0027},\ref{inst:0028}}
\and C.~Babusiaux\orcit{0000-0002-7631-348X}\inst{\ref{inst:0029}}
\and J.~Bakker\inst{\ref{inst:0019}}
\and A.~Barbier\orcit{0009-0004-0983-931X}\inst{\ref{inst:0031}}
\and M.~Biermann\orcit{0000-0002-5791-9056}\inst{\ref{inst:0032}}
\and O.L.~Creevey\orcit{0000-0003-1853-6631}\inst{\ref{inst:0007}}
\and D.W.~Evans\orcit{0000-0002-6685-5998}\inst{\ref{inst:0034}}
\and C.~Jordi\orcit{0000-0001-5495-9602}\inst{\ref{inst:0035},\ref{inst:0036},\ref{inst:0037}}
\and S.A.~Klioner\orcit{0000-0003-4682-7831}\inst{\ref{inst:0038}}
\and U.~Lammers\orcit{0000-0001-8309-3801}\inst{\ref{inst:0019}}
\and L.~Lindegren\orcit{0000-0002-5443-3026}\inst{\ref{inst:0040}}
\and X.~Luri\orcit{0000-0001-5428-9397}\inst{\ref{inst:0035},\ref{inst:0042},\ref{inst:0036}}
\and F.~Mignard\orcit{0000-0002-9525-6505}\inst{\ref{inst:0007}}
\and S.~Randich\orcit{0000-0003-2438-0899}\inst{\ref{inst:0045}}
\and P.~Sartoretti\orcit{0000-0002-6574-7565}\inst{\ref{inst:0027},\ref{inst:0028}}
\and R.~Smiljanic\orcit{0000-0003-0942-7855}\inst{\ref{inst:0048}}
\and P.~Tanga\orcit{0000-0002-2718-997X}\inst{\ref{inst:0007},\ref{inst:0045}}
\and N.A.~Walton\orcit{0000-0003-3983-8778}\inst{\ref{inst:0034}}
\and C.~Aerts\orcit{0000-0003-1822-7126}\inst{\ref{inst:0052},\ref{inst:0053},\ref{inst:0054}}
\and C.A.L.~Bailer-Jones\inst{\ref{inst:0054}}
\and U.~Bastian\orcit{0000-0002-8667-1715}\inst{\ref{inst:0032}}
\and M.~Cropper\orcit{0000-0003-4571-9468}\inst{\ref{inst:0057}}
\and R.~Drimmel\orcit{0000-0002-1777-5502}\inst{\ref{inst:0001}}
\and A.~Hutton\inst{\ref{inst:0019}}
\and F.~Jansen\inst{\ref{inst:0060}}
\and D.~Katz\orcit{0000-0001-7986-3164}\inst{\ref{inst:0028}}
\and C.~Nicolas\inst{\ref{inst:0031}}
\and C.~Soubiran\orcit{0000-0003-3304-8134}\inst{\ref{inst:0003}}
\and F.~Th\'{e}venin\orcit{0000-0002-5032-2476}\inst{\ref{inst:0007}}
\and F.~van Leeuwen\orcit{0000-0003-1781-4441}\inst{\ref{inst:0034}}
\and R.~Andrae\orcit{0000-0001-8006-6365}\inst{\ref{inst:0054},\ref{inst:0067}}
\and M.~Audard\orcit{0000-0003-4721-034X}\inst{\ref{inst:0006}}
\and R.~Blomme\orcit{0000-0002-2526-346X}\inst{\ref{inst:0069}}
\and J.~Casta\~{n}eda\orcit{0000-0001-7820-946X}\inst{\ref{inst:0070},\ref{inst:0035},\ref{inst:0036}}
\and F.~De Angeli\orcit{0000-0003-1879-0488}\inst{\ref{inst:0034}}
\and C.~Fabricius\orcit{0000-0003-2639-1372}\inst{\ref{inst:0036},\ref{inst:0035},\ref{inst:0042}}
\and M.~Fouesneau\orcit{0000-0001-9256-5516}\inst{\ref{inst:0054}}
\and Y.~Fr\'{e}mat\orcit{0000-0002-4645-6017}\inst{\ref{inst:0069}}
\and A.~Guerrier\orcit{0009-0009-8218-5670}\inst{\ref{inst:0031}}
\and U.~Heiter\orcit{0000-0001-6825-1066}\inst{\ref{inst:0080}}
\and E.~Masana\orcit{0000-0002-4819-329X}\inst{\ref{inst:0036},\ref{inst:0035},\ref{inst:0042}}
\and R.~Messineo\inst{\ref{inst:0084}}
\and K.~Nienartowicz\orcit{0000-0001-5415-0547}\inst{\ref{inst:0085},\ref{inst:0010}}
\and F.~Pailler\orcit{0000-0002-4834-481X}\inst{\ref{inst:0031}}
\and P.~Panuzzo\orcit{0000-0002-0016-8271}\inst{\ref{inst:0027},\ref{inst:0028}}
\and W.~Roux\orcit{0000-0002-7816-1950}\inst{\ref{inst:0031}}
\and G.M.~Seabroke\orcit{0000-0003-4072-9536}\inst{\ref{inst:0057}}
\and R.~Sordo\orcit{0000-0003-4979-0659}\inst{\ref{inst:0022}}
\and G.~Gracia-Abril\orcit{0009-0002-3537-2982}\inst{\ref{inst:0093},\ref{inst:0032}}
\and A.~Mora\inst{\ref{inst:0020}}
\and J.~Portell\orcit{0000-0002-8886-8925}\inst{\ref{inst:0070},\ref{inst:0035},\ref{inst:0036}}
\and M.~Altmann\orcit{0000-0002-0530-0913}\inst{\ref{inst:0032},\ref{inst:0100}}
\and K.~Benson\inst{\ref{inst:0057}}
\and J.~Berthier\orcit{0000-0003-1846-6485}\inst{\ref{inst:0100}}
\and P.W.~Burgess\orcit{0009-0002-6668-4559}\inst{\ref{inst:0034}}
\and D.~Busonero\orcit{0000-0002-3903-7076}\inst{\ref{inst:0001}}
\and G.~Busso\orcit{0000-0003-0937-9849}\inst{\ref{inst:0034}}
\and H.~C\'{a}novas\orcit{0000-0001-7668-8022}\inst{\ref{inst:0020}}
\and J.M.~Carrasco\orcit{0000-0002-3029-5853}\inst{\ref{inst:0042},\ref{inst:0035},\ref{inst:0036}}
\and B.~Carry\orcit{0000-0001-5242-3089}\inst{\ref{inst:0007}}
\and A.~Cellino\orcit{0000-0002-6645-334X}\inst{\ref{inst:0001}}
\and N.~Cheek\inst{\ref{inst:0112}}
\and G.~Clementini\orcit{0000-0001-9206-9723}\inst{\ref{inst:0113}}
\and Y.~Damerdji\orcit{0000-0002-3107-4024}\inst{\ref{inst:0114},\ref{inst:0004},\ref{inst:0116}}
\and M.~Davidson\orcit{0000-0001-9271-4411}\inst{\ref{inst:0117}}
\and P.~de Teodoro\inst{\ref{inst:0019}}
\and A.~Dell'Oro\orcit{0000-0003-1561-9685}\inst{\ref{inst:0045}}
\and E.~Fraile Garcia\orcit{0000-0001-7742-9663}\inst{\ref{inst:0120}}
\and D.~Garabato\orcit{0000-0002-7133-6623}\inst{\ref{inst:0121},\ref{inst:0122}}
\and P.~Garc\'{i}a-Lario\orcit{0000-0003-4039-8212}\inst{\ref{inst:0019}}
\and N.~Garralda Torres\inst{\ref{inst:0124}}
\and P.~Gavras\orcit{0000-0002-4383-4836}\inst{\ref{inst:0120}}
\and R.~Haigron\inst{\ref{inst:0027},\ref{inst:0028}}
\and N.C.~Hambly\orcit{0000-0002-9901-9064}\inst{\ref{inst:0117}}
\and D.L.~Harrison\orcit{0000-0001-8687-6588}\inst{\ref{inst:0034}}
\and D.~Hatzidimitriou\orcit{0000-0002-5415-0464}\inst{\ref{inst:0130}}
\and J.~Hern\'{a}ndez\orcit{0000-0002-0361-4994}\inst{\ref{inst:0019}}
\and S.T.~Hodgkin\orcit{0000-0002-5470-3962}\inst{\ref{inst:0034}}
\and S.~Jamal\orcit{0000-0002-3929-6668}\inst{\ref{inst:0054}}
\and G.~Jevardat de Fombelle\orcit{0000-0001-6166-8221}\inst{\ref{inst:0006}}
\and S.~Jordan\orcit{0000-0001-6316-6831}\inst{\ref{inst:0032}}
\and A.C.~Lanzafame\orcit{0000-0002-2697-3607}\inst{\ref{inst:0136},\ref{inst:0137}}
\and A.~Lobel\orcit{0000-0001-5030-019X}\inst{\ref{inst:0069}}
\and W.~L\"{o}ffler\orcit{0009-0003-1319-5601}\inst{\ref{inst:0032}}
\and A.~Lorca\orcit{0000-0002-7985-250X}\inst{\ref{inst:0140}}
\and O.~Marchal\orcit{0000-0001-7461-8928}\inst{\ref{inst:0141}}
\and P.M.~Marrese\orcit{0000-0002-8162-3810}\inst{\ref{inst:0008},\ref{inst:0143}}
\and A.~Moitinho\orcit{0000-0003-0822-5995}\inst{\ref{inst:0144},\ref{inst:0145}}
\and P.~Montegriffo\orcit{0000-0001-5013-5948}\inst{\ref{inst:0113}}
\and K.~Muinonen\orcit{0000-0001-8058-2642}\inst{\ref{inst:0147},\ref{inst:0148}}
\and M.~Nu\~{n}ez Campos\inst{\ref{inst:0140}}
\and P.~Osborne\orcit{0000-0003-4482-3538}\inst{\ref{inst:0034}}
\and E.~Pancino\orcit{0000-0003-0788-5879}\inst{\ref{inst:0045}}
\and T.~Pauwels\inst{\ref{inst:0069}}
\and A.~Recio-Blanco\orcit{0000-0002-6550-7377}\inst{\ref{inst:0007}}
\and M.~Riello\orcit{0000-0002-3134-0935}\inst{\ref{inst:0034}}
\and A.C.~Robin\orcit{0000-0001-8654-9499}\inst{\ref{inst:0155}}
\and T.~Roegiers\orcit{0000-0002-1231-4440}\inst{\ref{inst:0156}}
\and L.M.~Sarro\orcit{0000-0002-5622-5191}\inst{\ref{inst:0157}}
\and C.~Siopis\orcit{0000-0002-6267-2924}\inst{\ref{inst:0158},\ref{inst:0159}}
\and M.~Smith\inst{\ref{inst:0057}}
\and A.~Sozzetti\orcit{0000-0002-7504-365X}\inst{\ref{inst:0001}}
\and E.~Utrilla\inst{\ref{inst:0162}}
\and K.~Weingrill\orcit{0000-0002-8163-2493}\inst{\ref{inst:0163}}
\and H.~Zhao\orcit{0000-0003-2645-6869}\inst{\ref{inst:0164}}
\and U.~Abbas\orcit{0000-0002-5076-766X}\inst{\ref{inst:0001}}
\and P.~\'{A}brah\'{a}m\orcit{0000-0001-6015-646X}\inst{\ref{inst:0166},\ref{inst:0167}}
\and A.~Abreu Aramburu\orcit{0000-0003-3959-0856}\inst{\ref{inst:0168}}
\and S.~Ahmed\orcit{0000-0001-8304-5586}\inst{\ref{inst:0034}}
\and V.S.~Akhmetov\orcit{0000-0001-8824-9385}\inst{\ref{inst:0001},\ref{inst:0171},\ref{inst:0172}}
\and B.~Alessi\orcit{0000-0003-3900-0254}\inst{\ref{inst:0144}}
\and D.~Almeida\orcit{0009-0007-7230-1434}\inst{\ref{inst:0144},\ref{inst:0145},\ref{inst:0176}}
\and G.~Altavilla\orcit{0000-0002-9934-1352}\inst{\ref{inst:0008},\ref{inst:0143}}
\and M.A.~\'{A}lvarez\orcit{0000-0002-6786-2620}\inst{\ref{inst:0121},\ref{inst:0122}}
\and R.I.~Anderson\orcit{0000-0001-8089-4419}\inst{\ref{inst:0181}}
\and E.~Anglada Varela\orcit{0000-0001-7563-0689}\inst{\ref{inst:0140}}
\and T.~Antoja\orcit{0000-0003-2595-5148}\inst{\ref{inst:0035},\ref{inst:0042},\ref{inst:0036}}
\and S.~Baig\orcit{0009-0004-8992-680X}\inst{\ref{inst:0186}}
\and D.~Baines\orcit{0000-0002-6923-3756}\inst{\ref{inst:0019}}
\and S.G.~Baker\orcit{0000-0002-6436-1257}\inst{\ref{inst:0057}}
\and L.~Balaguer-N\'{u}\~{n}ez\orcit{0000-0001-9789-7069}\inst{\ref{inst:0036},\ref{inst:0035},\ref{inst:0042}}
\and Z.~Balog\orcit{0000-0003-1748-2926}\inst{\ref{inst:0032}}
\and C.~Barache\inst{\ref{inst:0100}}
\and A.~Barbieri\orcit{0009-0004-8303-0076}\inst{\ref{inst:0194},\ref{inst:0022},\ref{inst:0006}}
\and M.A.~Barstow\orcit{0000-0002-7116-3259}\inst{\ref{inst:0197}}
\and S.~Bartolom\'{e}\orcit{0000-0002-6290-6030}\inst{\ref{inst:0070},\ref{inst:0035},\ref{inst:0036}}
\and D.~Bashi\orcit{0000-0002-9035-2645}\inst{\ref{inst:0201},\ref{inst:0202},\ref{inst:0034}}
\and J.-L.~Bassilana\inst{\ref{inst:0204}}
\and N.~Baudeau\orcit{0009-0002-9116-3296}\inst{\ref{inst:0205}}
\and U.~Becciani\orcit{0000-0002-4389-8688}\inst{\ref{inst:0136}}
\and M.~Bellazzini\orcit{0000-0001-8200-810X}\inst{\ref{inst:0113}}
\and W.~Beordo\orcit{0000-0002-5094-1306}\inst{\ref{inst:0001},\ref{inst:0209}}
\and M.~Bernet\orcit{0000-0001-7503-1010}\inst{\ref{inst:0035},\ref{inst:0042},\ref{inst:0036}}
\and C.~Bertolotto\inst{\ref{inst:0084}}
\and S.~Bertone\orcit{0000-0001-9885-8440}\inst{\ref{inst:0001},\ref{inst:0215}}
\and L.~Bianchi\orcit{0000-0002-7999-4372}\inst{\ref{inst:0216}}
\and A.~Binnenfeld\orcit{0000-0002-9319-3838}\inst{\ref{inst:0217}}
\and J.~Bland-Hawthorn\orcit{0000-0001-7516-4016}\inst{\ref{inst:0218}}
\and T.~Boch\orcit{0000-0001-5818-2781}\inst{\ref{inst:0141}}
\and C.~Boeche\inst{\ref{inst:0022}}
\and F.~Boix Duran\orcit{0009-0000-6092-1256}\inst{\ref{inst:0036},\ref{inst:0035},\ref{inst:0042}}
\and A.~Bombrun\inst{\ref{inst:0224}}
\and D.~Bossini\orcit{0000-0002-9480-8400}\inst{\ref{inst:0194},\ref{inst:0022}}
\and S.~Bouquillon\inst{\ref{inst:0100}}
\and L.~Bramante\inst{\ref{inst:0084}}
\and E.~Breedt\orcit{0000-0001-6180-3438}\inst{\ref{inst:0034}}
\and N.~Brouillet\orcit{0000-0002-3274-7024}\inst{\ref{inst:0003}}
\and B.~Bucciarelli\orcit{0000-0002-5303-0268}\inst{\ref{inst:0001},\ref{inst:0209}}
\and A.G.~Butkevich\orcit{0000-0002-4098-3588}\inst{\ref{inst:0001}}
\and R.~Buzzi\orcit{0000-0001-9389-5701}\inst{\ref{inst:0001}}
\and I.~Caballero\orcit{0000-0001-7675-7956}\inst{\ref{inst:0235}}
\and D.~Cabezas\inst{\ref{inst:0112}}
\and E.~Caffau\orcit{0000-0001-6011-6134}\inst{\ref{inst:0028}}
\and R.~Cancelliere\orcit{0000-0002-9120-3799}\inst{\ref{inst:0238}}
\and T.~Cantat-Gaudin\orcit{0000-0001-8726-2588}\inst{\ref{inst:0054}}
\and D.~Capilla Guilarte\inst{\ref{inst:0034}}
\and R.~Carballo\orcit{0000-0001-7412-2498}\inst{\ref{inst:0241}}
\and L.~Casamiquela\orcit{0000-0001-5238-8674}\inst{\ref{inst:0028}}
\and A.R.~Casey\orcit{0000-0003-0174-0564}\inst{\ref{inst:0243},\ref{inst:0244}}
\and M.~Castellani\orcit{0000-0002-7650-7428}\inst{\ref{inst:0008}}
\and A.~Castro-Ginard\orcit{0000-0002-9419-3725}\inst{\ref{inst:0042},\ref{inst:0035},\ref{inst:0036}}
\and V.~Cesare\orcit{0000-0003-1119-4237}\inst{\ref{inst:0249}}
\and S.~Chamarthi\inst{\ref{inst:0034}}
\and P.~Charlot\orcit{0000-0002-9142-716X}\inst{\ref{inst:0003}}
\and C.~Chaudet\orcit{0000-0003-2535-0202}\inst{\ref{inst:0010}}
\and L.~Chemin\orcit{0000-0002-3834-7937}\inst{\ref{inst:0253},\ref{inst:0141}}
\and A.~Chiavassa\orcit{0000-0003-3891-7554}\inst{\ref{inst:0007}}
\and N.~Chornay\orcit{0000-0002-8767-3907}\inst{\ref{inst:0010}}
\and D.~Chosson\orcit{0009-0009-2092-5514}\inst{\ref{inst:0027},\ref{inst:0028}}
\and M.~Chritin\inst{\ref{inst:0006}}
\and W.J.~Cooper\orcit{0000-0003-3501-8967}\inst{\ref{inst:0186},\ref{inst:0001}}
\and T.~Cornez\inst{\ref{inst:0204}}
\and A.~Couanon\inst{\ref{inst:0204}}
\and S.~Cowell\inst{\ref{inst:0034}}
\and N.~Cristi-Cambiaso\orcit{0009-0005-2053-1671}\inst{\ref{inst:0007},\ref{inst:0266}}
\and M.~Crosta\orcit{0000-0003-4369-3786}\inst{\ref{inst:0001},\ref{inst:0268}}
\and C.~Crowley\orcit{0000-0002-9391-9360}\inst{\ref{inst:0269}}
\and M.~Cruz Reyes\orcit{0000-0003-2443-173X}\inst{\ref{inst:0270}}
\and C.~Dafonte\orcit{0000-0003-4693-7555}\inst{\ref{inst:0121},\ref{inst:0122}}
\and M.~Dal Ponte\orcit{0000-0003-1056-2747}\inst{\ref{inst:0022}}
\and P.~de Laverny\orcit{0000-0002-2817-4104}\inst{\ref{inst:0007}}
\and R.~De March\orcit{0000-0003-0567-842X}\inst{\ref{inst:0084}}
\and G.~De Somma\orcit{0000-0002-5819-3461}\inst{\ref{inst:0276},\ref{inst:0277}}
\and R.~de Souza\orcit{0009-0007-7669-0254}\inst{\ref{inst:0018}}
\and A.~de Torres\inst{\ref{inst:0269}}
\and E.F.~del Peloso\inst{\ref{inst:0032}}
\and M.~Delbo\orcit{0000-0002-8963-2404}\inst{\ref{inst:0007}}
\and A.~Delgado\inst{\ref{inst:0120}}
\and J.-B.~Delisle\orcit{0000-0001-5844-9888}\inst{\ref{inst:0006}}
\and L.~Denglos\inst{\ref{inst:0031}}
\and T.E.~Dharmawardena\orcit{0000-0002-9583-5216}\inst{\ref{inst:0054},\ref{inst:0244},\ref{inst:0243}}
\and F.~Di Giacomo\orcit{0000-0002-9180-1019}\inst{\ref{inst:0022}}
\and C.~Diener\inst{\ref{inst:0034},\ref{inst:0290}}
\and E.~Distefano\orcit{0000-0002-2448-2513}\inst{\ref{inst:0136}}
\and C.~Dolding\orcit{0009-0003-7199-6108}\inst{\ref{inst:0057}}
\and I.~Dolgakov\orcit{0009-0009-8144-3789}\inst{\ref{inst:0038}}
\and K.~Dsilva\orcit{0000-0002-1476-9772}\inst{\ref{inst:0158},\ref{inst:0159}}
\and K.~El-Badry\orcit{0000-0002-6871-1752}\inst{\ref{inst:0296},\ref{inst:0054}}
\and H.~Enke\orcit{0000-0002-2366-8316}\inst{\ref{inst:0163}}
\and J.J.~Escribano\inst{\ref{inst:0020}}
\and P.~Esquej\inst{\ref{inst:0120}}
\and M.~Fabrizio\orcit{0000-0001-5829-111X}\inst{\ref{inst:0008},\ref{inst:0143}}
\and S.~Faes\orcit{0009-0005-3013-7774}\inst{\ref{inst:0027}}
\and S.~Faigler\orcit{0000-0002-8368-5724}\inst{\ref{inst:0304}}
\and M.~Fatovi\'{c}\orcit{0000-0003-1911-4326}\inst{\ref{inst:0305},\ref{inst:0306},\ref{inst:0276}}
\and G.~Fedorets\orcit{0000-0002-8418-4809}\inst{\ref{inst:0308}}
\and A.~Fernandez Centeno\inst{\ref{inst:0112}}
\and J.~Fern\'{a}ndez-Hern\'{a}ndez\inst{\ref{inst:0120}}
\and P.~Fernique\orcit{0000-0002-3304-2923}\inst{\ref{inst:0141}}
\and A.~Fienga\orcit{0000-0002-4755-7637}\inst{\ref{inst:0312},\ref{inst:0313}}
\and F.~Figueras\orcit{0000-0002-3393-0007}\inst{\ref{inst:0035},\ref{inst:0042},\ref{inst:0036}}
\and L.~Filipello\orcit{0009-0004-1059-5316}\inst{\ref{inst:0001},\ref{inst:0209}}
\and C.~Fouron\inst{\ref{inst:0205}}
\and M.~Gai\orcit{0000-0001-9008-134X}\inst{\ref{inst:0001}}
\and N.~Gaillard\orcit{0009-0007-9914-4109}\inst{\ref{inst:0019},\ref{inst:0322}}
\and M.~Galinier\orcit{0000-0001-7920-0133}\inst{\ref{inst:0323}}
\and A.~Garcia-Serrano\orcit{0009-0001-7124-2766}\inst{\ref{inst:0036},\ref{inst:0035},\ref{inst:0042}}
\and A.~Garofalo\orcit{0000-0002-5907-0375}\inst{\ref{inst:0113}}
\and E.~Gerlach\orcit{0000-0002-9533-2168}\inst{\ref{inst:0038}}
\and R.~Geyer\orcit{0000-0001-6967-8707}\inst{\ref{inst:0038}}
\and P.~Giacobbe\orcit{0000-0001-7034-7024}\inst{\ref{inst:0001}}
\and G.~Gilmore\orcit{0000-0003-4632-0213}\inst{\ref{inst:0034},\ref{inst:0332}}
\and S.~Girona\orcit{0000-0002-1975-1918}\inst{\ref{inst:0333}}
\and G.~Giuffrida\orcit{0000-0002-8979-4614}\inst{\ref{inst:0008}}
\and A.~Gomboc\orcit{0000-0002-0908-914X}\inst{\ref{inst:0335}}
\and A.~Gomez\orcit{0000-0002-3796-3690}\inst{\ref{inst:0121}}
\and J.~Gonz\'{a}lez-N\'{u}\~{n}ez\orcit{0000-0001-5311-5555}\inst{\ref{inst:0112},\ref{inst:0338}}
\and E.~Gosset\inst{\ref{inst:0004}}
\and M.~Granvik\orcit{0000-0002-5624-1888}\inst{\ref{inst:0147},\ref{inst:0341}}
\and V.~Gregori Barrera\inst{\ref{inst:0036},\ref{inst:0035},\ref{inst:0042}}
\and B.~Grieger\orcit{0000-0002-9420-4295}\inst{\ref{inst:0140}}
\and R.~Guerra\orcit{0000-0002-9850-8982}\inst{\ref{inst:0019}}
\and R.~Guti\'{e}rrez-S\'{a}nchez\orcit{0009-0003-1500-4733}\inst{\ref{inst:0347}}
\and S.~Harnqvist\orcit{0000-0002-6315-5531}\inst{\ref{inst:0117}}
\and M.~Haywood\orcit{0000-0003-0434-0400}\inst{\ref{inst:0028}}
\and A.~Helmi\orcit{0000-0003-3937-7641}\inst{\ref{inst:0350}}
\and S.L.~Hidalgo\orcit{0000-0002-0002-9298}\inst{\ref{inst:0351},\ref{inst:0352}}
\and T.~Hilger\orcit{0000-0003-1646-0063}\inst{\ref{inst:0038}}
\and D.~Hobbs\orcit{0000-0002-2696-1366}\inst{\ref{inst:0040}}
\and C.~Hottier\orcit{0000-0002-3498-3944}\inst{\ref{inst:0027}}
\and H.E.~Huckle\inst{\ref{inst:0057}}
\and P.~Huijse\orcit{0000-0003-3541-1697}\inst{\ref{inst:0052},\ref{inst:0358}}
\and J.~Hurtado Moreno\inst{\ref{inst:0070},\ref{inst:0035},\ref{inst:0036}}
\and M.~Illingworth\inst{\ref{inst:0117}}
\and \'{O}.~Jim\'{e}nez-Arranz\orcit{0000-0001-7434-5165}\inst{\ref{inst:0040}}
\and A.~Jorissen\orcit{0000-0002-1883-4578}\inst{\ref{inst:0158},\ref{inst:0159}}
\and J.~Juaristi Campillo\inst{\ref{inst:0032}}
\and T.~Juhasz\inst{\ref{inst:0166}}
\and Z.~Kaczmarek\orcit{0009-0007-4089-5012}\inst{\ref{inst:0032}}
\and I.N.~Kallimanis\orcit{0009-0003-9842-7087}\inst{\ref{inst:0022},\ref{inst:0194}}
\and P.~Kervella\orcit{0000-0003-0626-1749}\inst{\ref{inst:0028},\ref{inst:0372}}
\and S.~Khanna\orcit{0000-0002-2604-4277}\inst{\ref{inst:0001}}
\and G.~Kordopatis\orcit{0000-0002-9035-3920}\inst{\ref{inst:0007}}
\and A.J.~Korn\orcit{0000-0002-3881-6756}\inst{\ref{inst:0080}}
\and \'{A}.~K\'{o}sp\'{a}l\orcit{0000-0001-7157-6275}\inst{\ref{inst:0166}}
\and Z.~Kostrzewa-Rutkowska\inst{\ref{inst:0021},\ref{inst:0124}}
\and K.~Kruszy\'{n}ska\orcit{0000-0002-2729-5369}\inst{\ref{inst:0379},\ref{inst:0380}}
\and V.~Lainey\orcit{0000-0003-1618-4281}\inst{\ref{inst:0100}}
\and S.~Lambert\orcit{0000-0001-6759-5502}\inst{\ref{inst:0382}}
\and A.F.~Lanza\orcit{0000-0001-5928-7251}\inst{\ref{inst:0136}}
\and C. F. P.~Laporte\inst{\ref{inst:0028},\ref{inst:0385}}
\and A.~Latorre\inst{\ref{inst:0035}}
\and Y.~Lebreton\orcit{0000-0002-4834-2144}\inst{\ref{inst:0028},\ref{inst:0388}}
\and T.~Lebzelter\orcit{0000-0002-0702-7551}\inst{\ref{inst:0167}}
\and S.~Leccia\orcit{0000-0001-5685-6930}\inst{\ref{inst:0276}}
\and N.~Leclerc\orcit{0009-0001-5569-6098}\inst{\ref{inst:0027},\ref{inst:0028}}
\and I.~Lecoeur-Taibi\orcit{0000-0003-0029-8575}\inst{\ref{inst:0010}}
\and G.~Lecoutre\inst{\ref{inst:0155}}
\and S.~Liao\orcit{0000-0002-9346-0211}\inst{\ref{inst:0014},\ref{inst:0001},\ref{inst:0397}}
\and L.~Liberato\orcit{0000-0003-3433-6269}\inst{\ref{inst:0007}}
\and E.~Licata\orcit{0000-0002-5203-0135}\inst{\ref{inst:0001}}
\and T.A.~Lister\orcit{0000-0002-3818-7769}\inst{\ref{inst:0379}}
\and Z.~Liu\orcit{0009-0004-6815-5794}\inst{\ref{inst:0100}}
\and J.~L\'{o}pez-Miralles\orcit{0000-0002-6187-2713}\inst{\ref{inst:0235}}
\and C.~Loup\inst{\ref{inst:0141}}
\and M.~Madar\'{a}sz\orcit{0009-0005-4037-5506}\inst{\ref{inst:0166},\ref{inst:0405}}
\and L.~Mahy\orcit{0000-0003-0688-7987}\inst{\ref{inst:0069}}
\and K.~Makan\orcit{0000-0003-3157-1191}\inst{\ref{inst:0163}}
\and H.~Manche\inst{\ref{inst:0100}}
\and R.~Manick\orcit{0000-0001-7633-7038}\inst{\ref{inst:0027}}
\and R.G.~Mann\orcit{0000-0002-0194-325X}\inst{\ref{inst:0117}}
\and M.~Manteiga\orcit{0000-0002-7711-5581}\inst{\ref{inst:0121},\ref{inst:0122}}
\and C.P.~Marcellino\orcit{0009-0004-1508-1218}\inst{\ref{inst:0136}}
\and J.M.~Marchant\orcit{0000-0002-3678-3145}\inst{\ref{inst:0414}}
\and M.~Marconi\orcit{0000-0002-1330-2927}\inst{\ref{inst:0276}}
\and D.~Mar\'{i}n Pina\orcit{0000-0001-6482-1842}\inst{\ref{inst:0035},\ref{inst:0036},\ref{inst:0418}}
\and S.~Marinoni\orcit{0000-0001-7990-6849}\inst{\ref{inst:0008},\ref{inst:0143}}
\and D.J.~Marshall\orcit{0000-0003-3956-3524}\inst{\ref{inst:0421}}
\and J.~Mart\'{i}n Lozano\orcit{0009-0001-2435-6680}\inst{\ref{inst:0112}}
\and L.~Martin Polo\inst{\ref{inst:0112}}
\and J.M.~Mart\'{i}n-Fleitas\orcit{0000-0002-8594-569X}\inst{\ref{inst:0140}}
\and G.~Marton\orcit{0000-0002-1326-1686}\inst{\ref{inst:0166}}
\and C.~Mas\inst{\ref{inst:0006}}
\and D.~Mascarenhas\orcit{0000-0003-1574-4304}\inst{\ref{inst:0204}}
\and A.~Masip\orcit{0000-0003-1419-0020}\inst{\ref{inst:0070},\ref{inst:0035},\ref{inst:0036}}
\and S.~Massalkhi\orcit{0000-0002-7387-9787}\inst{\ref{inst:0431}}
\and T.~Mazeh\orcit{0000-0002-3569-3391}\inst{\ref{inst:0304}}
\and P.J.~McMillan\orcit{0000-0002-8861-2620}\inst{\ref{inst:0197}}
\and J.~Meichsner\orcit{0000-0002-9900-7864}\inst{\ref{inst:0038}}
\and J.~Merc\orcit{0000-0001-6355-2468}\inst{\ref{inst:0435},\ref{inst:0351}}
\and S.~Messina\orcit{0000-0002-2851-2468}\inst{\ref{inst:0136}}
\and Sz.~M\'{e}sz\'{a}ros\orcit{0000-0001-8237-5209}\inst{\ref{inst:0166},\ref{inst:0439}}
\and N.R.~Millar\inst{\ref{inst:0034}}
\and A.~Mints\orcit{0000-0002-8440-1455}\inst{\ref{inst:0163}}
\and D.~Mohamed\inst{\ref{inst:0442}}
\and A.~Mohandasan\orcit{0000-0001-5182-0330}\inst{\ref{inst:0155}}
\and D.~Molina\orcit{0000-0003-4814-0275}\inst{\ref{inst:0042},\ref{inst:0035},\ref{inst:0036}}
\and R.~Molinaro\orcit{0000-0003-3055-6002}\inst{\ref{inst:0276}}
\and L.~Moln\'{a}r\orcit{0000-0002-8159-1599}\inst{\ref{inst:0166},\ref{inst:0449}}
\and G.~Monari\orcit{0000-0002-6863-0661}\inst{\ref{inst:0141}}
\and M.~Mongui\'{o}\orcit{0000-0002-4519-6700}\inst{\ref{inst:0035},\ref{inst:0452}}
\and A.~Montero\inst{\ref{inst:0112}}
\and L.~Monti\orcit{0000-0002-2087-0535}\inst{\ref{inst:0113}}
\and S.~Moreira\orcit{0009-0008-5421-9979}\inst{\ref{inst:0144},\ref{inst:0145}}
\and D.~Morris\orcit{0000-0002-1952-6251}\inst{\ref{inst:0117}}
\and N.~Mowlavi\orcit{0000-0003-1578-6993}\inst{\ref{inst:0006}}
\and R.~Mudimadugula\inst{\ref{inst:0163}}
\and T.~Muraveva\orcit{0000-0002-0969-1915}\inst{\ref{inst:0113}}
\and C.~Murphy\inst{\ref{inst:0019}}
\and I.~Musella\orcit{0000-0001-5909-6615}\inst{\ref{inst:0276}}
\and Z.~Nagy\orcit{0000-0002-3632-1194}\inst{\ref{inst:0166}}
\and N.~Nardetto\orcit{0000-0002-7399-0231}\inst{\ref{inst:0007}}
\and C.~Navarrete\orcit{0000-0002-4777-9934}\inst{\ref{inst:0007},\ref{inst:0466}}
\and B.~O'Brien\orcit{0009-0004-2026-9952}\inst{\ref{inst:0117}}
\and A.~Ogden\inst{\ref{inst:0034}}
\and J.~Oliveira\inst{\ref{inst:0235}}
\and C.~Ordenovic\inst{\ref{inst:0007}}
\and O.~Orenstein\orcit{0009-0008-5052-6226}\inst{\ref{inst:0304},\ref{inst:0472}}
\and I.~Ortiz de Landaluce\orcit{0000-0003-4899-1184}\inst{\ref{inst:0020}}
\and C.~Pagani\orcit{0000-0001-5477-4720}\inst{\ref{inst:0197}}
\and I.~Pagano\orcit{0000-0001-9573-4928}\inst{\ref{inst:0136}}
\and J.~Palacios Calatayud\inst{\ref{inst:0112}}
\and L.~Palaversa\orcit{0000-0003-3710-0331}\inst{\ref{inst:0306}}
\and P.A.~Palicio\orcit{0000-0002-7432-8709}\inst{\ref{inst:0007},\ref{inst:0351},\ref{inst:0352}}
\and L.~Pallas-Quintela\orcit{0000-0001-9296-3100}\inst{\ref{inst:0121},\ref{inst:0122}}
\and M.~Pawlak\orcit{0000-0002-5632-9433}\inst{\ref{inst:0040}}
\and S.~Payne-Wardenaar\inst{\ref{inst:0032}}
\and S.~Pearson\inst{\ref{inst:0021}}
\and A.~Penttil\"{a}\orcit{0000-0001-7403-1721}\inst{\ref{inst:0147}}
\and X.~P\'{e}rez-Couto\orcit{0000-0001-5797-252X}\inst{\ref{inst:0121},\ref{inst:0122}}
\and S.~Perina\orcit{0000-0001-6189-3883}\inst{\ref{inst:0001}}
\and J.~Phillips\inst{\ref{inst:0034}}
\and M.~Pinamonti\orcit{0000-0002-4445-1845}\inst{\ref{inst:0001}}
\and F.-X.~Pineau\orcit{0000-0002-2335-4499}\inst{\ref{inst:0141}}
\and E.~Plachy\orcit{0000-0002-5481-3352}\inst{\ref{inst:0166}}
\and G.~Plum\inst{\ref{inst:0494}}
\and E.~Poggio\orcit{0000-0003-3793-8505}\inst{\ref{inst:0001}}
\and A.~Polidoro\inst{\ref{inst:0204}}
\and D.~Pourbaix$^\dagger$\orcit{0000-0002-3020-1837}\inst{\ref{inst:0158},\ref{inst:0498}}
\and A.~Pr\v{s}a\orcit{0000-0002-1913-0281}\inst{\ref{inst:0499}}
\and L.~Pulone\orcit{0000-0002-5285-998X}\inst{\ref{inst:0008}}
\and M.~Rainer\orcit{0000-0002-8786-2572}\inst{\ref{inst:0501}}
\and P.~Ramos\orcit{0000-0002-5080-7027}\inst{\ref{inst:0502},\ref{inst:0035},\ref{inst:0036}}
\and M.~Ramos-Lerate\orcit{0009-0005-4677-8031}\inst{\ref{inst:0020}}
\and M.~Ratajczak\orcit{0000-0002-3218-2684}\inst{\ref{inst:0380}}
\and P.~Re Fiorentin\orcit{0000-0002-4995-0475}\inst{\ref{inst:0001}}
\and C.~Reyl\'{e}\orcit{0000-0003-2258-2403}\inst{\ref{inst:0155}}
\and C.~Rios Diaz\inst{\ref{inst:0120}}
\and V.~Ripepi\orcit{0000-0003-1801-426X}\inst{\ref{inst:0276}}
\and A.~Riva\orcit{0000-0002-6928-8589}\inst{\ref{inst:0001}}
\and H.-W.~Rix\orcit{0000-0003-4996-9069}\inst{\ref{inst:0054}}
\and G.~Rixon\orcit{0000-0003-4399-6568}\inst{\ref{inst:0034}}
\and N.~Robichon\orcit{0000-0003-4545-7517}\inst{\ref{inst:0028}}
\and C.~Robin\inst{\ref{inst:0204}}
\and M.~Romero-G\'{o}mez\orcit{0000-0003-3936-1025}\inst{\ref{inst:0035},\ref{inst:0042},\ref{inst:0036}}
\and N.~Rowell\orcit{0000-0003-3809-1895}\inst{\ref{inst:0117}}
\and D.~Ruz Mieres\orcit{0000-0002-9455-157X}\inst{\ref{inst:0034}}
\and K.A.~Rybicki\orcit{0000-0002-9326-9329}\inst{\ref{inst:0380}}
\and G.~Sadowski\orcit{0000-0002-3411-1003}\inst{\ref{inst:0158},\ref{inst:0159}}
\and A.~S\'{a}ez N\'{u}\~{n}ez\orcit{0009-0001-6078-0868}\inst{\ref{inst:0036},\ref{inst:0035},\ref{inst:0042}}
\and A.~Sagrist\`{a} Sell\'{e}s\orcit{0000-0001-6191-2028}\inst{\ref{inst:0032}}
\and L.~Sairam\orcit{0000-0001-8102-3033}\inst{\ref{inst:0034}}
\and J.~Saiz Santos\inst{\ref{inst:0120}}
\and V.~Sanchez Gimenez\orcit{0000-0003-1797-3557}\inst{\ref{inst:0036},\ref{inst:0035},\ref{inst:0042}}
\and N.~Sanna\orcit{0000-0001-9275-9492}\inst{\ref{inst:0045}}
\and T.~Santana-Ros\orcit{0000-0002-0143-9440}\inst{\ref{inst:0534},\ref{inst:0035}}
\and M.~Sarasso\orcit{0000-0001-5121-0727}\inst{\ref{inst:0001}}
\and M.~Sch\"{o}lch\orcit{0009-0001-3227-2145}\inst{\ref{inst:0035},\ref{inst:0042},\ref{inst:0036}}
\and M.~Schultheis\orcit{0000-0002-6590-1657}\inst{\ref{inst:0007}}
\and E.~Sciacca\orcit{0000-0002-5574-2787}\inst{\ref{inst:0136}}
\and D.~S\'{e}gransan\orcit{0000-0003-2355-8034}\inst{\ref{inst:0006}}
\and M.~Semczuk\orcit{0000-0002-8191-8918}\inst{\ref{inst:0035},\ref{inst:0042},\ref{inst:0036}}
\and E.~Serpell\orcit{0009-0005-2537-1793}\inst{\ref{inst:0546}}
\and S.~Shahaf\orcit{0000-0001-9298-8068}\inst{\ref{inst:0547}}
\and A.~Siebert\orcit{0000-0001-8059-2840}\inst{\ref{inst:0141},\ref{inst:0549}}
\and L.~Siltala\orcit{0000-0002-6938-794X}\inst{\ref{inst:0147},\ref{inst:0551}}
\and E.~Slezak\inst{\ref{inst:0007}}
\and R.L.~Smart\orcit{0000-0002-4424-4766}\inst{\ref{inst:0001},\ref{inst:0186}}
\and O.N.~Snaith\orcit{0000-0003-1414-1296}\inst{\ref{inst:0494},\ref{inst:0556},\ref{inst:0557}}
\and E.~Solano\orcit{0000-0003-1885-5130}\inst{\ref{inst:0347}}
\and T.~Soler-Terricabras\orcit{0009-0004-1989-9754}\inst{\ref{inst:0035},\ref{inst:0042},\ref{inst:0036}}
\and F.~Solitro\inst{\ref{inst:0084}}
\and D.~Souami\orcit{0000-0003-4058-0815}\inst{\ref{inst:0028},\ref{inst:0564}}
\and F.~Spoto\orcit{0000-0001-7319-5847}\inst{\ref{inst:0565}}
\and L.A.~Squillante\orcit{0009-0007-6460-9279}\inst{\ref{inst:0084}}
\and I.A.~Steele\orcit{0000-0001-8397-5759}\inst{\ref{inst:0414}}
\and H.~Steidelm\"{u}ller\inst{\ref{inst:0038}}
\and M.~Stuhlinger\inst{\ref{inst:0112}}
\and L.~Szabados\orcit{0000-0002-2046-4131}\inst{\ref{inst:0166}}
\and M.~Szil\'{a}gyi\orcit{0000-0002-3648-433X}\inst{\ref{inst:0166}}
\and F.~Taris\inst{\ref{inst:0100}}
\and M.B.~Taylor\orcit{0000-0002-4209-1479}\inst{\ref{inst:0573}}
\and T.~Tepper-Garcia\orcit{0000-0002-1081-883X}\inst{\ref{inst:0218}}
\and W.~Thuillot\orcit{0000-0002-5203-6932}\inst{\ref{inst:0100}}
\and L.~Tolomei\orcit{0000-0002-3541-3230}\inst{\ref{inst:0084}}
\and N.~Tonello\orcit{0000-0003-0550-1667}\inst{\ref{inst:0333}}
\and F.~Torra\orcit{0000-0002-8429-299X}\inst{\ref{inst:0120},\ref{inst:0035},\ref{inst:0036}}
\and G.~Torralba Elipe\orcit{0000-0001-8738-194X}\inst{\ref{inst:0121},\ref{inst:0582},\ref{inst:0122}}
\and M.~Trabucchi\orcit{0000-0002-1429-2388}\inst{\ref{inst:0194},\ref{inst:0022},\ref{inst:0006}}
\and E.~Trentin\orcit{0000-0002-3899-566X}\inst{\ref{inst:0276}}
\and M.~Tsantaki\orcit{0000-0002-0552-2313}\inst{\ref{inst:0045}}
\and C.~Turon\orcit{0000-0003-1236-5157}\inst{\ref{inst:0028}}
\and A.~Ulla\orcit{0000-0001-6424-5005}\inst{\ref{inst:0590},\ref{inst:0591}}
\and N.~Unger\orcit{0000-0003-3993-7127}\inst{\ref{inst:0006}}
\and M.~van Leeuwen\orcit{0000-0001-9698-2392}\inst{\ref{inst:0034}}
\and O.~Vanel\orcit{0000-0002-7898-0454}\inst{\ref{inst:0027},\ref{inst:0028}}
\and A.~Vecchiato\orcit{0000-0003-1399-5556}\inst{\ref{inst:0001}}
\and M.~Dirk\orcit{0009-0000-5181-7924}\inst{\ref{inst:0597},\ref{inst:0001}}
\and D.~Vicente\orcit{0000-0002-1584-1182}\inst{\ref{inst:0333}}
\and E.~Villar\orcit{0009-0004-9526-4224}\inst{\ref{inst:0124},\ref{inst:0035},\ref{inst:0036}}
\and S.~Voutsinas\inst{\ref{inst:0117}}
\and M.~Weiler\inst{\ref{inst:0036},\ref{inst:0035},\ref{inst:0042}}
\and M.~Wicker\orcit{0009-0006-7642-0943}\inst{\ref{inst:0380}}
\and \L{}.~Wyrzykowski\orcit{0000-0002-9658-6151}\inst{\ref{inst:0380},\ref{inst:0609}}
\and A.~Yoldas\inst{\ref{inst:0034}}
\and J.~Zorec\orcit{0000-0003-1257-6915}\inst{\ref{inst:0611}}
\and S.~Zucker\orcit{0000-0003-3173-3138}\inst{\ref{inst:0612},\ref{inst:0304}}
\and A.~\v{Z}upi\'{c}\orcit{0009-0002-0811-2931}\inst{\ref{inst:0121},\ref{inst:0122}}
}
\institute{INAF - Osservatorio Astrofisico di Torino, via Osservatorio 20, 10025 Pino Torinese (TO), Italy\label{inst:0001}
\and Laboratoire d'astrophysique de Bordeaux, Univ. Bordeaux, CNRS, B18N, all{\'e}e Geoffroy Saint-Hilaire, 33615 Pessac, France\label{inst:0003}
\and Institut d'Astrophysique et de G\'{e}ophysique, Universit\'{e} de Li\`{e}ge, 19c, All\'{e}e du 6 Ao\^{u}t, B-4000 Li\`{e}ge, Belgium\label{inst:0004}
\and Department of Astronomy, University of Geneva, Chemin Pegasi 51, 1290 Versoix, Switzerland\label{inst:0006}
\and Universit\'{e} C\^{o}te d'Azur, Observatoire de la C\^{o}te d'Azur, CNRS, Laboratoire Lagrange, Bd de l'Observatoire, CS 34229, 06304 Nice Cedex 4, France\label{inst:0007}
\and INAF - Osservatorio Astronomico di Roma, Via Frascati 33, 00078 Monte Porzio Catone (Roma), Italy\label{inst:0008}
\and Department of Astronomy, University of Geneva, Chemin d'Ecogia 16, 1290 Versoix, Switzerland\label{inst:0010}
\and Donald Bren School of Information and Computer Sciences, University of California, Irvine, CA 92697, USA\label{inst:0011}
\and Instituto de Astrof\'{i}sica e Ci\^{e}ncias do Espa\c{c}o, Faculdade de Ci\^{e}ncias, Universidade de Lisboa, Campo Grande, 1749-016 Lisboa, Portugal\label{inst:0012}
\and Shanghai Astronomical Observatory, Chinese Academy of Sciences, 80 Nandan Road, Shanghai 200030, People's Republic of China\label{inst:0014}
\and Instituto de Astronomia, Geof\`{i}sica e Ci\^{e}ncias Atmosf\'{e}ricas, Universidade de S\~{a}o Paulo, Rua do Mat\~{a}o, 1226, Cidade Universitaria, 05508-900 S\~{a}o Paulo, SP, Brazil\label{inst:0018}
\and European Space Agency (ESA), European Space Astronomy Centre (ESAC), Camino bajo del Castillo, s/n, 28692 Villanueva de la Ca\~{n}ada, 28692 Madrid, Spain\label{inst:0019}
\and Telespazio UK S.L. for European Space Agency (ESA), European Space Astronomy Centre (ESAC), Camino bajo del Castillo, s/n, 28692 Villanueva de la Ca\~{n}ada, 28692 Madrid, Spain\label{inst:0020}
\and Leiden Observatory, Leiden University, Einsteinweg 55, 2333 CC Leiden, The Netherlands\label{inst:0021}
\and INAF - Osservatorio astronomico di Padova, Vicolo Osservatorio 5, 35122 Padova, Italy\label{inst:0022}
\and European Space Agency (ESA), European Space Research and Technology Centre (ESTEC), Keplerlaan 1, 2201AZ Noordwijk, The Netherlands\label{inst:0024}
\and Department of Theoretical Physics and Astrophysics, Faculty of Science, Masaryk University, Kotl\'{a}\v{r}sk\'{a} 2, 611 37 Brno, Czechia\label{inst:0025}
\and UNIDIA, Observatoire de Paris, Universit\'{e} PSL, CNRS, 5 Place Jules Janssen, 92190 Meudon, France\label{inst:0027}
\and LIRA, Observatoire de Paris, Universit\'{e} PSL, Sorbonne Universit\'{e}, Universit\'{e} Paris Cit\'{e}, CY Cergy Paris Universit\'{e}, CNRS, 5 Place Jules Janssen, 92190 Meudon, France\label{inst:0028}
\and Univ. Grenoble Alpes, CNRS, IPAG, 38000 Grenoble, France\label{inst:0029}
\and CNES Centre Spatial de Toulouse, 18 avenue Edouard Belin, 31401 Toulouse Cedex 9, France\label{inst:0031}
\and Astronomisches Rechen-Institut, Zentrum f\"{u}r Astronomie der Universit\"{a}t Heidelberg, M\"{o}nchhofstr. 12-14, 69120 Heidelberg, Germany\label{inst:0032}
\and Institute of Astronomy, University of Cambridge, Madingley Road, Cambridge CB3 0HA, United Kingdom\label{inst:0034}
\and Institut de Ci\`{e}ncies del Cosmos (ICCUB), Universitat  de  Barcelona  (UB), Mart\'{i} i  Franqu\`{e}s  1, 08028 Barcelona, Spain\label{inst:0035}
\and Institut d'Estudis Espacials de Catalunya (IEEC), c. Esteve Terradas 1, 08860 Castelldefels (Barcelona), Spain\label{inst:0036}
\and Institut d'Estudis Catalans (IEC), c. del Carme 47, 08001 Barcelona, Spain\label{inst:0037}
\and Lohrmann Observatory, Technische Universit\"{a}t Dresden, Mommsenstra{\ss}e 13, 01062 Dresden, Germany\label{inst:0038}
\and Lund Observatory, Division of Astrophysics, Department of Physics, Lund University, Box 118, 22100 Lund, Sweden\label{inst:0040}
\and Departament de F\'{i}sica Qu\`{a}ntica i Astrof\'{i}sica (FQA), Universitat de Barcelona (UB), c. Mart\'{i} i Franqu\`{e}s 1, 08028 Barcelona, Spain\label{inst:0042}
\and INAF - Osservatorio Astrofisico di Arcetri, Largo Enrico Fermi 5, 50125 Firenze, Italy\label{inst:0045}
\and Nicolaus Copernicus Astronomical Center, Polish Academy of Sciences, ul. Bartycka 18, 00-716 Warsaw, Poland\label{inst:0048}
\and Institute of Astronomy, KU Leuven, Celestijnenlaan 200D, 3001 Leuven, Belgium\label{inst:0052}
\and Department of Astrophysics/IMAPP, Radboud University, P.O.Box 9010, 6500 GL Nijmegen, The Netherlands\label{inst:0053}
\and Max Planck Institute for Astronomy, K\"{o}nigstuhl 17, 69117 Heidelberg, Germany\label{inst:0054}
\and Mullard Space Science Laboratory, University College London, Holmbury St Mary, Dorking, Surrey RH5 6NT, United Kingdom\label{inst:0057}
\and European Space Agency (ESA, retired), European Space Research and Technology Centre (ESTEC), Keplerlaan 1, 2201AZ Noordwijk, The Netherlands\label{inst:0060}
\and Deutsches Zentrum f\"{u}r Astrophysik, Postplatz 1, 02826 G\"{o}rlitz, Germany\label{inst:0067}
\and Royal Observatory of Belgium, Ringlaan 3, 1180 Brussels, Belgium\label{inst:0069}
\and DAPCOM Data Services, Vilabella, 5-7, 08500 Vic, Barcelona, Spain\label{inst:0070}
\and Observational Astrophysics, Division of Astronomy and Space Physics, Department of Physics and Astronomy, Uppsala University, Box 524, 751 20 Uppsala, Sweden\label{inst:0080}
\and ALTEC S.p.a, Corso Marche, 79,10146 Torino, Italy\label{inst:0084}
\and Sednai S\`{a}rl, Geneva, Switzerland\label{inst:0085}
\and Gaia DPAC Project Office, ESAC, Camino bajo del Castillo, s/n, Urbanizaci\'{o}n Villafranca del Castillo, Villanueva de la Ca\~{n}ada, 28692 Madrid, Spain\label{inst:0093}
\and LTE, Observatoire de Paris, Universit\'{e} PSL, Sorbonne Universit\'{e}, Universit\'{e} de Lille, LNE, CNRS, 61 avenue de l'Observatoire, Paris, 75014, France\label{inst:0100}
\and Serco Gesti\'{o}n de Negocios for European Space Agency (ESA), European Space Astronomy Centre (ESAC), Camino bajo del Castillo, s/n, 28692 Villanueva de la Ca\~{n}ada, 28692 Madrid, Spain\label{inst:0112}
\and INAF - Osservatorio di Astrofisica e Scienza dello Spazio di Bologna, via Piero Gobetti 93/3, 40129 Bologna, Italy\label{inst:0113}
\and CRAAG - Centre de Recherche en Astronomie, Astrophysique et G\'{e}ophysique, Route de l'Observatoire Bp 63 Bouzareah 16340 Algiers, Algeria\label{inst:0114}
\and Research Center in Applied Mathematics, CRMA. Sidi Abdellah Scientific and Technological Hub, Algeria\label{inst:0116}
\and Institute for Astronomy, University of Edinburgh, Royal Observatory, Blackford Hill, Edinburgh EH9 3HJ, United Kingdom\label{inst:0117}
\and Starion for European Space Agency (ESA), European Space Astronomy Centre (ESAC), Camino bajo del Castillo, s/n, 28692 Villanueva de la Ca\~{n}ada, 28692 Madrid, Spain\label{inst:0120}
\and Universidade da Coru\~{n}a (UDC), Department of Computer Science and Information Technologies, Campus de Elvi\~{n}a s/n, 15071, A Coru\~{n}a, Galicia, Spain\label{inst:0121}
\and CIGUS CITIC, Centre for Information and Communications Technologies Research, Universidade da Coru\~{n}a, Campus de Elvi\~{n}a s/n, 15071 A Coru\~{n}a, Galicia, Spain\label{inst:0122}
\and ATG Europe for European Space Agency (ESA), European Space Astronomy Centre (ESAC), Camino bajo del Castillo, s/n, 28692 Villanueva de la Ca\~{n}ada, 28692 Madrid, Spain\label{inst:0124}
\and Department of Physics, Section of Astrophysics, Astronomy and Mechanics, National and Kapodistrian University of Athens, University Campus Zografos, GR 15784, Athens, Greece\label{inst:0130}
\and INAF - Osservatorio Astrofisico di Catania, via S. Sofia 78, 95123 Catania, Italy\label{inst:0136}
\and Dipartimento di Fisica e Astronomia "Ettore Majorana", Universit\`{a} di Catania, Via S. Sofia 64, 95123 Catania, Italy\label{inst:0137}
\and Aurora Technology for European Space Agency (ESA), European Space Astronomy Centre (ESAC), Camino bajo del Castillo, s/n, 28692 Villanueva de la Ca\~{n}ada, 28692 Madrid, Spain\label{inst:0140}
\and Universit\'{e} de Strasbourg, CNRS, Observatoire astronomique de Strasbourg, UMR 7550,  11 rue de l'Universit\'{e}, 67000 Strasbourg, France\label{inst:0141}
\and Space Science Data Center - ASI, Via del Politecnico SNC, 00133 Roma, Italy\label{inst:0143}
\and Universidade de Lisboa - Faculdade de Ci\^{e}ncias, Campo Grande, 1749-016 Lisboa, Portugal\label{inst:0144}
\and LIP, Laboratory for Instrumentation and Experimental Particle Physics, Av. Prof. Gama Pinto 2, Lisbon 1649-003, Portugal\label{inst:0145}
\and Department of Physics, University of Helsinki, P.O. Box 64, 00014 Helsinki, Finland\label{inst:0147}
\and Finnish Geospatial Research Institute FGI, Vuorimiehentie 5, 02150 Espoo, Finland\label{inst:0148}
\and Universit\'{e} Marie et Louis Pasteur, CNRS, Observatoire des Sciences de l’Univers THETA Franche-Comt\'{e} Bourgogne, Institut UTINAM, Observatoire de Besan\c{c}on, BP~1615, 25010 Besan\c{c}on Cedex, France\label{inst:0155}
\and HE Space Operations BV for European Space Agency (ESA), European Space Research and Technology Centre (ESTEC), Keplerlaan 1, 2201AZ Noordwijk, The Netherlands\label{inst:0156}
\and Dpto. de Inteligencia Artificial, UNED, c/ Juan del Rosal 16, 28040 Madrid, Spain\label{inst:0157}
\and Institut d'Astronomie et d'Astrophysique, Universit\'{e} Libre de Bruxelles CP 226, Avenue Franklin Roosevelt 50, 1050 Brussels, Belgium\label{inst:0158}
\and Brussels Laboratory of the Universe (BLU-ULB), Universit\'{e} libre de Bruxelles, Brussels, Belgium\label{inst:0159}
\and Aurora Technology for European Space Agency (ESA), European Space Astronomy Centre (ESAC), Camino bajo del Castillo, s/n, 28692 Villanueva de la Ca\~{n}ada, 28692 Madrid, Spain\label{inst:0162}
\and Leibniz Institute for Astrophysics Potsdam (AIP), An der Sternwarte 16, 14482 Potsdam, Germany\label{inst:0163}
\and Institute of Astronomy and Physics, Inner Mongolia University, Hohhot 010021, People's Republic of China\label{inst:0164}
\and Konkoly Observatory, HUN-REN Research Centre for Astronomy and Earth Sciences, MTA Centre of Excellence, H-1121, Konkoly Thege Mikl\'os \'ut 15-17, Budapest, Hungary\label{inst:0166}
\and University of Vienna, Department of Astrophysics, T\"{u}rkenschanzstra{\ss}e 17, A1180 Vienna, Austria\label{inst:0167}
\and Universidad Complutense de Madrid, Av. Complutense, s/n, Moncloa - Aravaca, 28040 Madrid, Spain\label{inst:0168}
\and Main Astronomical Observatory, National  Academy of Sciences of Ukraine, 27 Akademika Zabolotnoho St, 03143 Kyiv, Ukraine\label{inst:0171}
\and Institute of Astronomy, V.N.Karazin Kharkiv National University, Svobody sq. 4, 61022, Kharkiv, Ukraine\label{inst:0172}
\and CENTRA - Centro de Astrof\'{i}sica e Gravita\c{c}\~{a}o, IST, Universidade de Lisboa, 1049-001 Lisboa, Portugal\label{inst:0176}
\and Institut f\"ur Astrophysik und Geophysik, Georg-August-Universit\"at G\"ottingen, Friedrich-Hund-Platz 1, 37077 G\"ottingen, Germany\label{inst:0181}
\and Centre for Astrophysics Research, University of Hertfordshire, College Lane, AL10 9AB, Hatfield, United Kingdom\label{inst:0186}
\and Department of Physics and Astronomy G. Galilei, University of Padova, Vicolo dell'Osservatorio 3, 35122, Padova, Italy\label{inst:0194}
\and School of Physics and Astronomy, University of Leicester, University Road, Leicester LE1 7RH, United Kingdom\label{inst:0197}
\and Astrophysics Group, Cavendish Laboratory, University of Cambridge, JJ Thomson Avenue, Cambridge CB3 0HE, United Kingdom\label{inst:0201}
\and Department of Physics, Bar-Ilan University, Ramat Gan 5290002, Israel\label{inst:0202}
\and Thales Services for CNES Centre Spatial de Toulouse, 18 avenue Edouard Belin, 31401 Toulouse Cedex 9, France\label{inst:0204}
\and Telespazio for CNES Centre Spatial de Toulouse, 18 avenue Edouard Belin, 31401 Toulouse Cedex 9, France\label{inst:0205}
\and University of Turin, Department of Physics, Via Pietro Giuria 1, 10125 Torino, Italy\label{inst:0209}
\and University of Maryland, College Park, MD, USA\label{inst:0215}
\and EURIX S.r.l., Corso Vittorio Emanuele II 61, 10128, Torino, Italy\label{inst:0216}
\and Institute of Physics, Ecole Polytechnique F\'ed\'erale de Lausanne (EPFL), Observatoire de Sauverny, 1290 Versoix, Switzerland\label{inst:0217}
\and Sydney Institute for Astronomy, School of Physics, University of Sydney, NSW 2006, Australia\label{inst:0218}
\and bombrunbecker GmbH, Bergstr. 6, 69120 Heidelberg, Germany\label{inst:0224}
\and SSC Space for European Space Agency (ESA), European Space Astronomy Centre (ESAC), Camino bajo del Castillo, s/n, 28692 Villanueva de la Ca\~{n}ada, 28692 Madrid, Spain\label{inst:0235}
\and University of Turin, Department of Computer Sciences, Corso Svizzera 185, 10149 Torino, Italy\label{inst:0238}
\and Dpto. de Matem\'{a}tica Aplicada y Ciencias de la Computaci\'{o}n, Univ. de Cantabria, ETS Ingenieros de Caminos, Canales y Puertos, Avda. de los Castros s/n, 39005 Santander, Spain\label{inst:0241}
\and Monash University, 10 College Walk, Monash University, Clayton, VIC 3800, Australia\label{inst:0243}
\and Center for Computational Astrophysics, Flatiron Institute, 162 Fifth Ave, New York, NY 10010, USA\label{inst:0244}
\and IRA, Medicina Radio Astronomical Station, INAF, Via Fiorentina 3513, 40059, Medicina (BO), Italy\label{inst:0249}
\and Universidad Andres Bello, Facultad de Ciencias Exactas, Departamento de Ciencias F\'{\i}sicas - Instituto de Astrof\'{\i}sica, Fernandez Concha 700, Las Condes, Santiago, Chile\label{inst:0253}
\and Centre d’Etudes et de Recherche de Grasse (CERGA), ACRI-ST, Avenue Nicolas Copernic, Grasse, 06130, Provence-Alpes-C\^{o}te-d’Azur, France\label{inst:0266}
\and University of Turin, Mathematical Department "G.Peano", Via Carlo Alberto 10, 10123 Torino, Italy\label{inst:0268}
\and HE Space Operations BV for European Space Agency (ESA), European Space Astronomy Centre (ESAC), Camino bajo del Castillo, s/n, 28692 Villanueva de la Ca\~{n}ada, 28692 Madrid, Spain\label{inst:0269}
\and Department of Physics and Astronomy, Johns Hopkins University, Baltimore, MD 21218, USA\label{inst:0270}
\and INAF - Osservatorio Astronomico di Capodimonte, Via Moiariello 16, 80131, Napoli, Italy\label{inst:0276}
\and Istituto Nazionale di Fisica Nucleare (INFN) -- Sezione di Napoli, Complesso Universitario di Monte Sant'Angelo, Edificio G, Via Cinthia, 80126 Napoli, Italy\label{inst:0277}
\and State Secretariat for Education, Research and Innovation (SERI), Switzerland\label{inst:0290}
\and Department of Astronomy, California Institute of Technology, 1200 E. California Blvd., Pasadena, CA 91125, USA\label{inst:0296}
\and School of Physics and Astronomy, Tel Aviv University, Tel Aviv 6997801, Israel\label{inst:0304}
\and Dipartimento di Fisica "Ettore Pancini'', Universit\`{a} di Napoli Federico II, Via Cintia 80126, Naples, Italy\label{inst:0305}
\and Ru{\dj}er Bo\v{s}kovi\'{c} Institute, Bijeni\v{c}ka cesta 54, 10000 Zagreb, Croatia\label{inst:0306}
\and Finnish Centre for Astronomy with ESO, University of Turku, FI-20014 Turku, Finland\label{inst:0308}
\and Universit\'{e} C\^{o}te d'Azur, Observatoire de la C\^{o}te d'Azur, CNRS, Laboratoire G\'{e}oazur, Bd de l'Observatoire, CS 34229, 06304 Nice Cedex 4, France\label{inst:0312}
\and IMCCE, Observatoire de Paris, Universit\'{e} PSL, CNRS, Sorbonne Universit{\'e}, Univ. Lille, 77 av. Denfert-Rochereau, 75014 Paris, France\label{inst:0313}
\and Forest, Nature and Landscape Unit, KU Leuven, Celestijnenlaan 200E, 3001 Leuven-Heverlee, Belgium\label{inst:0322}
\and Istituto di Astrofisica e Planetologia Spaziali, Istituto Nazionale di Astrofisica, via del Fosso del Cavaliere, 100, Rome, Italy\label{inst:0323}
\and Institute of Astrophysics, FORTH, Crete, Greece\label{inst:0332}
\and Barcelona Supercomputing Center (BSC), Pla\c{c}a Eusebi G\"{u}ell 1-3, 08034-Barcelona, Spain\label{inst:0333}
\and Center for Astrophysics and Cosmology, University of Nova Gorica, Vipavska 13, 5000 Nova Gorica, Slovenia\label{inst:0335}
\and Escola de Enxe\~{n}ar\'{i}a de Telecomunicaci\'{o}n, Universidade de Vigo, Campus Lagoas-Marcosende, 36310 Vigo, Galicia, Spain\label{inst:0338}
\and Asteroid Engineering Laboratory, Lule\aa{} University of Technology, Box 848, 981 28 Kiruna, Sweden\label{inst:0341}
\and Departamento de Astrof\'{i}sica, Centro de Astrobiolog\'{i}a (CSIC-INTA), ESA-ESAC. Camino Bajo del Castillo s/n. 28692 Villanueva de la Ca\~{n}ada, Madrid, Spain\label{inst:0347}
\and Kapteyn Astronomical Institute, University of Groningen, Landleven 12, 9747 AD Groningen, The Netherlands\label{inst:0350}
\and IAC - Instituto de Astrofisica de Canarias, Via L\'{a}ctea s/n, 38200 La Laguna S.C., Tenerife, Spain\label{inst:0351}
\and Department of Astrophysics, University of La Laguna, Via L\'{a}ctea s/n, 38200 La Laguna S.C., Tenerife, Spain\label{inst:0352}
\and Millennium Institute of Astrophysics, Nuncio Monse\~{n}or Sotero Sanz 100, Of. 104, Providencia, Santiago, Chile\label{inst:0358}
\and French-Chilean Laboratory for Astronomy, IRL 3386, CNRS and U. de Chile, Casilla 36-D, Santiago, Chile\label{inst:0372}
\and Las Cumbres Observatory, 6740 Cortona Drive Suite 102, Goleta, CA 93117, USA\label{inst:0379}
\and Astronomical Observatory, University of Warsaw, Al. Ujazdowskie 4, 00-478 Warszawa, Poland\label{inst:0380}
\and SYRTE, Observatoire de Paris, Universit\'{e} PSL, CNRS, Sorbonne Universit\'{e}, LNE, 61 avenue de l'Observatoire 75014 Paris, France\label{inst:0382}
\and Kavli IPMU (WPI), UTIAS, The University of Tokyo, Kashiwa, Chiba 277-8583, Japan\label{inst:0385}
\and Universit\'{e} Rennes, CNRS, IPR (Institut de Physique de Rennes) - UMR 6251, 35000 Rennes, France\label{inst:0388}
\and University of Chinese Academy of Sciences, No.19(A) Yuquan Road, Shijingshan District, Beijing 100049, People's Republic of China\label{inst:0397}
\and Department of Experimental Physics, Institute of Physics, University of Szeged, D\'{o}m t\'{e}r 9, 6720 Szeged, Hungary\label{inst:0405}
\and Astrophysics Research Institute, Liverpool John Moores University, 146 Brownlow Hill, Liverpool L3 5RF, United Kingdom\label{inst:0414}
\and Institut f\"{u}r Theoretische Astrophysik, Zentrum f\"{u}r Astronomie der Universit\"{a}t Heidelberg, M\"{o}nchhofstr. 12-14, 69120 Heidelberg, Germany\label{inst:0418}
\and Institut de Recherche en Astrophysique et Plan\'{e}tologie (IRAP), CNRS, CNES, Universit\'{e} de Toulouse, France\label{inst:0421}
\and Quasar Science Resources, S.L. for European Space Agency (ESA), European Space Astronomy Centre (ESAC), Camino bajo del Castillo, s/n, 28692 Villanueva de la Ca\~{n}ada, 28692 Madrid, Spain\label{inst:0431}
\and Astronomical Institute, Faculty of Mathematics and Physics, Charles University, V Hole\v{s}ovi\v{c}k{\'a}ch 2, 180 00 Prague, Czech Republic\label{inst:0435}
\and ELTE E\"{o}tv\"{o}s Lor\'and University, Gothard Astrophysical Observatory, 9700, Szombathely, Szent Imre H. st. 112, Hungary\label{inst:0439}
\and SII for CNES Centre Spatial de Toulouse, 18 avenue Edouard Belin, 31401 Toulouse Cedex 9, France\label{inst:0442}
\and Institute of Physics and Astronomy, ELTE E\"{o}tv\"{o}s Lor\'and University, H-1117, P\'azm\'any P\'eter s\'et\'any 1A, Budapest, Hungary\label{inst:0449}
\and Dribia Data Research S.L., Pg. de Gr\`acia, 55, 3r 4a, 08007 Barcelona\label{inst:0452}
\and Departamento de F\'{i}sica, Universidad T\'{e}cnica Federico Santa Mar\'{i}a, Vicu\~{n}a Mackenna 3939, San Joaqu\'{i}n, Santiago de Chile, Chile\label{inst:0466}
\and Department of Computer Science and Applied Mathematics, Weizmann Institute of Science, Rehovot 7610001, Israel\label{inst:0472}
\and GEPI, Observatoire de Paris, Universit\'{e} PSL, CNRS, 5 Place Jules Janssen, 92190 Meudon, France\label{inst:0494}
\and F.R.S.-FNRS, Rue d'Egmont 5, 1000 Brussels, Belgium\label{inst:0498}
\and Villanova University, Department of Astrophysics and Planetary Science, 800 E Lancaster Avenue, Villanova PA 19085, USA\label{inst:0499}
\and INAF - Osservatorio Astronomico di Brera, via E. Bianchi, 46, 23807 Merate (LC), Italy\label{inst:0501}
\and National Astronomical Observatory of Japan, 2-21-1 Osawa, Mitaka, Tokyo 181-8588, Japan\label{inst:0502}
\and Departamento de F\'{\i}sica, Ingenier\'{\i}a de Sistemas y Teor\'{\i}a de la Se\~{n}al, Universidad de Alicante, Carr. San Vicente del Raspeig, s/n, 03690 San Vicente del Raspeig, Alicante, Spain\label{inst:0534}
\and Telespazio Germany for European Space Agency (ESA), European Space Operations Centre (ESOC), Robert-Bosch Strasse 5, 64293 Darmstadt, Germany\label{inst:0546}
\and Department of Particle Physics and Astrophysics, Weizmann Institute of Science, Rehovot 7610001, Israel\label{inst:0547}
\and Centre de Donn\'{e}es Astronomique de Strasbourg, Strasbourg, France\label{inst:0549}
\and Department of Systems Innovation, University of Tokyo, Tokyo, 113-8656, Japan\label{inst:0551}
\and Research Software Engineering, Newcastle University, Newcastle upon Tyne,  NE4 5TG, England, United Kingdom\label{inst:0556}
\and Astrophysics Group, Department of Physics and Astronomy, University of Exeter, Exeter EX4 4QL, United Kingdom\label{inst:0557}
\and naXys, Department of Mathematics, University of Namur, Rue de Bruxelles 61, 5000 Namur, Belgium\label{inst:0564}
\and Harvard-Smithsonian Center for Astrophysics, 60 Garden St., MS 15, Cambridge, MA 02138, USA\label{inst:0565}
\and H H Wills Physics Laboratory, University of Bristol, Tyndall Avenue, Bristol BS8 1TL, United Kingdom\label{inst:0573}
\and Escuela Superior de Ingenier\'{i}a y Tecnolog\'{i}a - Universidad Internacional de la Rioja, Spain\label{inst:0582}
\and Applied Physics Department, Universidade de Vigo, 36310 Vigo, Spain\label{inst:0590}
\and Centro de Investigaci\~{o}n Mari\~{n}a, Universidade de Vigo, CIM/GEOMA, 36310 Vigo, Galicia, Spain\label{inst:0591}
\and University of Hertfordshire, Hertfordshire, United Kingdom\label{inst:0597}
\and Astrophysics Division, National Centre for Nuclear Research, Pasteura 7, 02-093, Warsaw, Poland\label{inst:0609}
\and Sorbonne Universit\'{e}, CNRS, UMR7095, Institut d'Astrophysique de Paris, 98bis bd. Arago, 75014 Paris, France\label{inst:0611}
\and Department of Earth and Planetary Sciences, Tel Aviv University, Tel Aviv 6997801, Israel\label{inst:0612}
}
\vfill

   \date{Received 29 September 2026}

 
  \abstract
   {}
   {\gaia Data Relase 4 (DR4) provides light curves of hundreds of images of lensed quasars that span 66 months. We investigated whether they can be used to obtain precise estimates of the time delays between the brightness variations in the images of the same quasar.}
   {We cross-matched the images of known lensed quasars with \gaia-DR4 and selected those pairs of lensed images of the same quasar with the best sampling and photometry, as well as showing clear variability features. 
   We developed two methods to estimate the time delays. 
   The first method is based on shifting the light curves of each pair in magnitude and time to find the best-fit match by minimising the $\chi^2$ value. 
   The second method uses the discrete correlation function on the predictions of a Gaussian Process Regression for the light curves of the pair. 
   Both methods include the possibility to correct the light curves for microlensing effects due to objects in the lensing galaxy system. 
   This is done by applying a polynomial detrending to the light curves when the difference between the matched images is seen to vary in time. 
   The results of these two methods are then combined and a conservative estimate of the time delay uncertainty is given.}
   {We found 45 pairs of images of known lensed quasars for which we could estimate time delays with an uncertainty of less than 20\%.
   Twenty-two of these estimates are obtained here for the first time.
   The uncertainty in 17 time delays is $\leq 5\%$, and these are cases of interest for cosmological applications.
   Six of them are new estimates and concern the lensed quasars WGD0259$-$2338,  DESJ0340$-$2545,  J0826+7002,  J1247$-$3253, J1344+6200, and SDSSJ1349+1227. 
   A comparison with the results produced by an automated analysis run on normalised fluxes is also discussed.}
   {Our results demonstrate the suitability of \gaia-DR4 light curves to obtain robust estimates of time delays in lensed quasars and show the value of these data for other applications, such as the confirmation of lensed quasar candidates through the identification of the same variability behaviour in the light curves of their presumed lensed images, the study of active galactic nuclei variability, and that of microlensing events.}


   \maketitle
%
\section{Introduction}
Strong gravitational lensing by an intervening galaxy, or cluster of galaxies, can produce multiple images of a background quasar. 
The light of these images undergoes different magnification, follows paths of different lengths, and crosses regions with different gravitational potential.
As a consequence, the same quasar variability pattern is observed in the light curves of all images, but shifted in both magnitude and time relative to each other, with time delays from hours to years. 
The time lag $\tau$ depends on the size of the Universe, and thus on the present-day value of the Hubble constant $H_0$, with $\tau \propto 1/H_0$. 
The possibility of estimating $H_0$ through the measurement of time delays in strongly lensed sources was already discussed $\sim 60 \, \rm yr$ ago by \citet{refsdal1964}.
The other ingredients of the recipe that can lead to the value of the expansion rate of the Universe are the redshifts of the source and the lens and the mass distribution of the lens.

Despite many efforts to constrain $H_0$, its value remains under debate.
The prediction of the standard flat $\Lambda$CDM cosmological model applied to Planck observations of the Cosmic Microwave Background (CMB) yielded $H_0=(67.4 \pm 0.5) \, \rm km \, s^{-1} \, Mpc^{-1}$ \citep[][]{planck2020}
In contrast, local distance ladder measurements using Cepheids and type Ia supernovae (SN Ia) by the SHOES team resulted in $H_0=(73.04 \pm 1.04) \, \rm km \, s^{-1} \, Mpc^{-1}$ \citep{riess2022}.
Many other estimates based on different methods are available in the literature, with late-Universe measurements giving larger values than early-Universe ones.
The challenge is to assess whether the so-called ``Hubble tension" comes from unknown systematic uncertainties or if the standard cosmological model must be revised.
Recently, scientists with experience in the various methods to measure the local value of the Hubble constant joined forces in the H0DN Collaboration, whose critical analysis led to $H_0=(73.50 \pm 0.81) \, \rm km \, s^{-1} \, Mpc^{-1}$ \citep{casertano2026}. This result is $7.1 \sigma$ from the early Universe plus $\Lambda$CDM value.

Measurement of $H_0$ by means of time-delay cosmography based on strong gravitational lensing provides a complementary means to check the discrepancy between local and cosmological estimates \citep{treu2022}.
The HOLICOW Project combined the results obtained from six strongly lensed quasars to derive a value with 2.4\% precision, $H_0=73.3^{+1.7}_{-1.8} \, \rm km \, s^{-1} \, Mpc^{-1}$ \citep{wong2020},
in excellent agreement with local estimates. 
More recently, the TDCOSMO Collaboration obtained $H_0 = 71.6^{+3.9}_{-3.3} \, \rm km \, s^{-1} \, Mpc^{-1}$ with improved data and analysis of eight strongly lensed quasars \citep{birrer2025}, still in some tension with the CMB value, while they obtained $H_0 = 73.5^{+2.7}_{-2.8} \, \rm km \, s^{-1} \, Mpc^{-1}$ based on three lensed quasars \citep{williams2026}.
Other measurements of the Hubble constant have been obtained on single lensed quasar systems.
The STRIDES Collaboration published a 3.9\% value $H_0=74.2^{+2.7}_{-3.0} \, \rm km s^{-1} Mpc^{-1}$ from the analysis of the lensed quasar J0408$-$5354 \citep{shajib2020}, while the TDCOSMO Collaboration derived a 6.5\% estimate $H_0=73.2^{+4.8}_{-4.7} \, \rm km \, s^{-1} \, Mpc^{-1}$ from SDSSJ1433+6007 \citep{sheu2026a}.

The requirements for precise time delay measurements are: i) well-defined quasar variability signatures; ii) dense light curve sampling; iii) good photometry.
The difficulties come from the fact that quasars are mostly faint sources, and their variability is generally smooth and with small amplitude, typically involving a few tenths of magnitude on about month time scales \citep[see e.g.][for a recent review on AGN variability]{paolillo2025}. 

Moreover, gravitational microlensing from objects within the lensing galaxy system can affect light differently along the image separate paths. This produces an independent extrinsic variability in each quasar image due to the relative motion between the observer, the lens, and the source, which overlaps with the intrinsic quasar brightness changes, 
and may even overwhelm it. 
In more details, microlensing oscillations are produced when the source, i.e.~the accretion disc of the lensed quasar, crosses the Einstein radius $R_E$ of a microlens of mass $M$:
\begin{equation}
R_E=D_{OS} \left[{{4 G M} \over {c^2}} {{D_{LS}} \over {D_{OL} D_{OS}}} \right]^{1/2},
\end{equation} 
where $G$ is the gravitational constant, $c$ is the speed of light, and $D_{OL}$, $D_{OS}$ and $D_{LS}$ are the angular diameter distances between the observer $O$, the lens $L$, and the source $S$.
The corresponding characteristic time scale is $t_E=R_E/v$, where $v$ is the effective transverse velocity of the source.
Another, shorter, characteristic time scale on which magnification changes can be expected is given by the time $t_S=R_S/v$ that the source takes to cross its own size $R_S$. 
\citet{avila2026} analysed a sample of 204 lensed quasars and calculated a median Einstein radius crossing time $t_E = (11.29 \pm  0.05) \, \rm yr$  and a source size crossing time $t_S = (2.59 \pm  0.07) \, \rm yr$. These values differ considerably from those estimated by \cite{mosquera2011}, i.e.~median values of 20.6 yr and 0.61 yr, respectively.
According to \citet{avila2026}, microlensing generally has a modest effect, and the mean probability that an image of a lensed quasar will be magnified by more than 0.32 mag is $\sim 9\%$.
Therefore, microlensing is expected to produce mostly low-amplitude and long-term brightness oscillations.

The first multiply imaged quasar was discovered by \citet{walsh1979}.
Nowadays, about 364 multiply imaged quasars are known, 
of which 87 quadruply or triply imaged quasars and 277 doublets \citep{Ducourant2026}. 
In operation from 2013 to 2025, the \gaia space mission has been a formidable instrument to detect lensed quasars, as demonstrated by the \gaia Gravitational Lenses (GraL) working group \citep{krone-martins2018,ducourant2018,delchambre2019}. 
In particular, \citet{krone-martins2024} analysed 3~760~032 quasar candidates and selected 381 possible lensed quasars.

Measurements of time delays are now available for 71 lensed quasars. 
Most of them have been obtained from ground-based monitoring projects run by the COSMOGRAIL \citep[e.g.][]{millon2020a}, H0LiCOW \citep[e.g.][]{wong2020}, STRIDES \citep[e.g.][]{shajib2020}, and TDCOSMO \citep[e.g.][]{millon2020b} collaborations.
Because of the increasing number of detected lensed quasars, the observing strategy has changed over time. Sparse observations with 1-m class telescopes to detect the largest variations, which require long time spans, have been replaced by more frequent observations on 2-m class telescopes, which allow us to recognise faster variability episodes with smaller amplitude \citep{millon2020b}.

\gaia continuous scanning of the sky, together with the high space resolution of the satellite, has provided light curves of the lensed images of many quasars. 
Compared to ground-based monitoring, \gaia observations benefit from the absence of atmospheric seeing and seasonal gaps due to solar conjunction, although the temporal sampling is irregular and determined by \gaia scanning law.
We previously explored the possibility of obtaining robust estimates of time delays in lensed quasars with \gaia light curves from Data Release 3 (DR3), spanning 34 months.
With ``robust" we mean that the inferred result is not strongly dependent on reasonable choices made in the analysis.
The best case was published in \citet{carnerero2023}, consisting of a time lag of 119--121 d
between the brightness variations of the two images of the lensed quasar DESJ0501$-$4118, for which there were no previous estimates in the literature. 

The aim of this paper is to present the best estimates of time delays in confirmed lensed quasars that we could obtain by analysing their image light curves from \gaia Data Release 4\footnote{\url{https://www.cosmos.esa.int/web/gaia/dr4}} (DR4), which covers 66 months of the satellite observations.
In Section 2 we introduce the lensed quasar sample identified in \gaia-DR4 and the corresponding light curve properties.
The methods developed to derive the time delays are presented in Section 3 and their results are given in Section 4. Section 5 contains notes on individual sources. In Section 6 we discuss an automated analysis to validate the results. 
Conclusions are drawn in Section 7.

\section{\gaia lensed quasar light curves}

\gaia-DR4 covers 66 months of the satellite observations, from 25 July 2014 (10:30 UTC) to 20 January 2020 (22:00 UTC).
Light curves are available in three bands: $G$, $G_{BP}$, and $G_{RP}$\footnote{We mention that the light curves analysed in this paper are based on the C5PPV-190 photometric zeropoints, not the final C5PPV-221 values. This implies just a small offset in the magnitudes that does not affect our time delays estimates.}.
The light curve sampling depends on the position of the source in the sky. 

\begin{figure*}
   \centering
   \includegraphics[width=6cm]{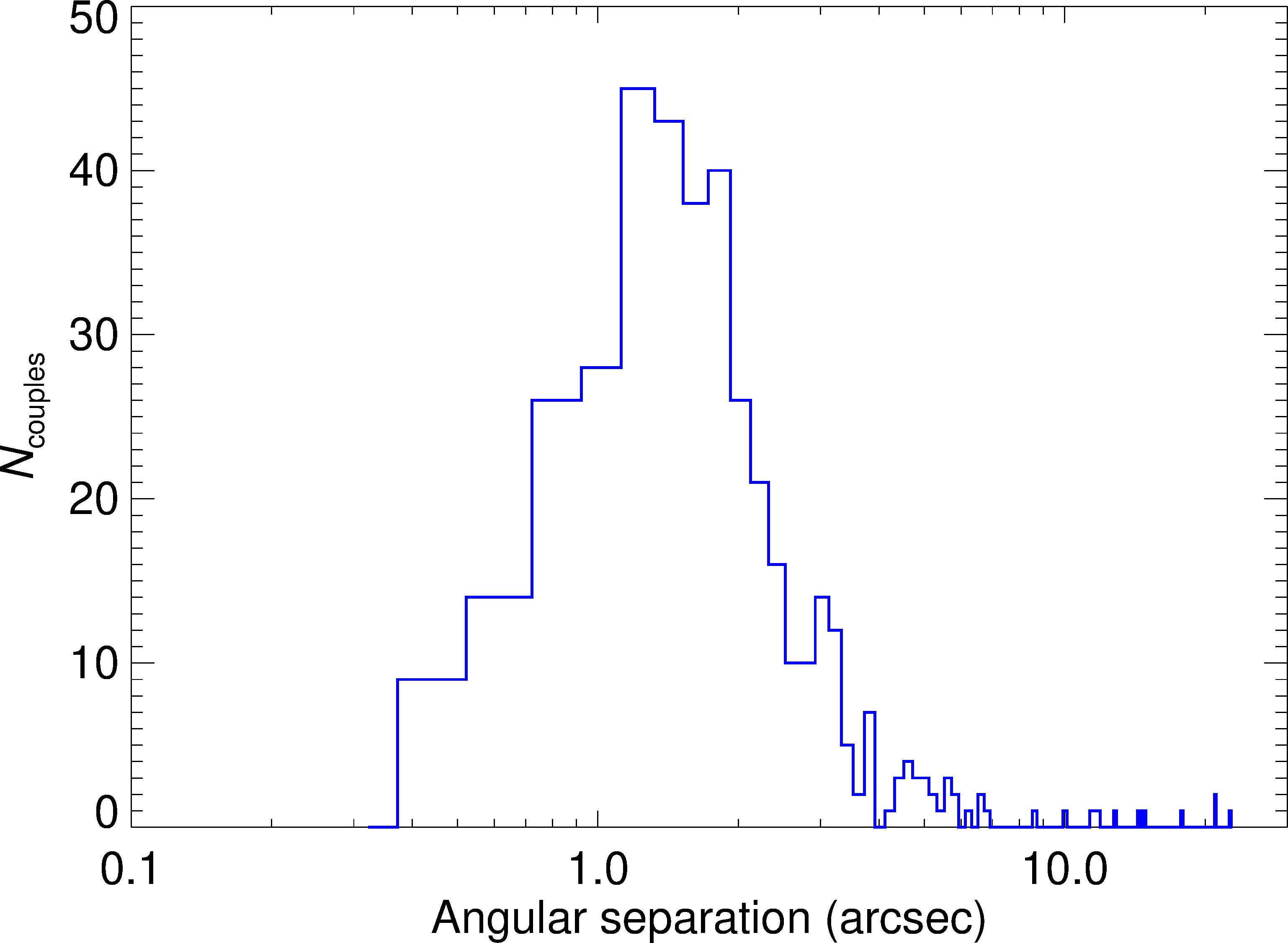}
   \includegraphics[width=6cm]{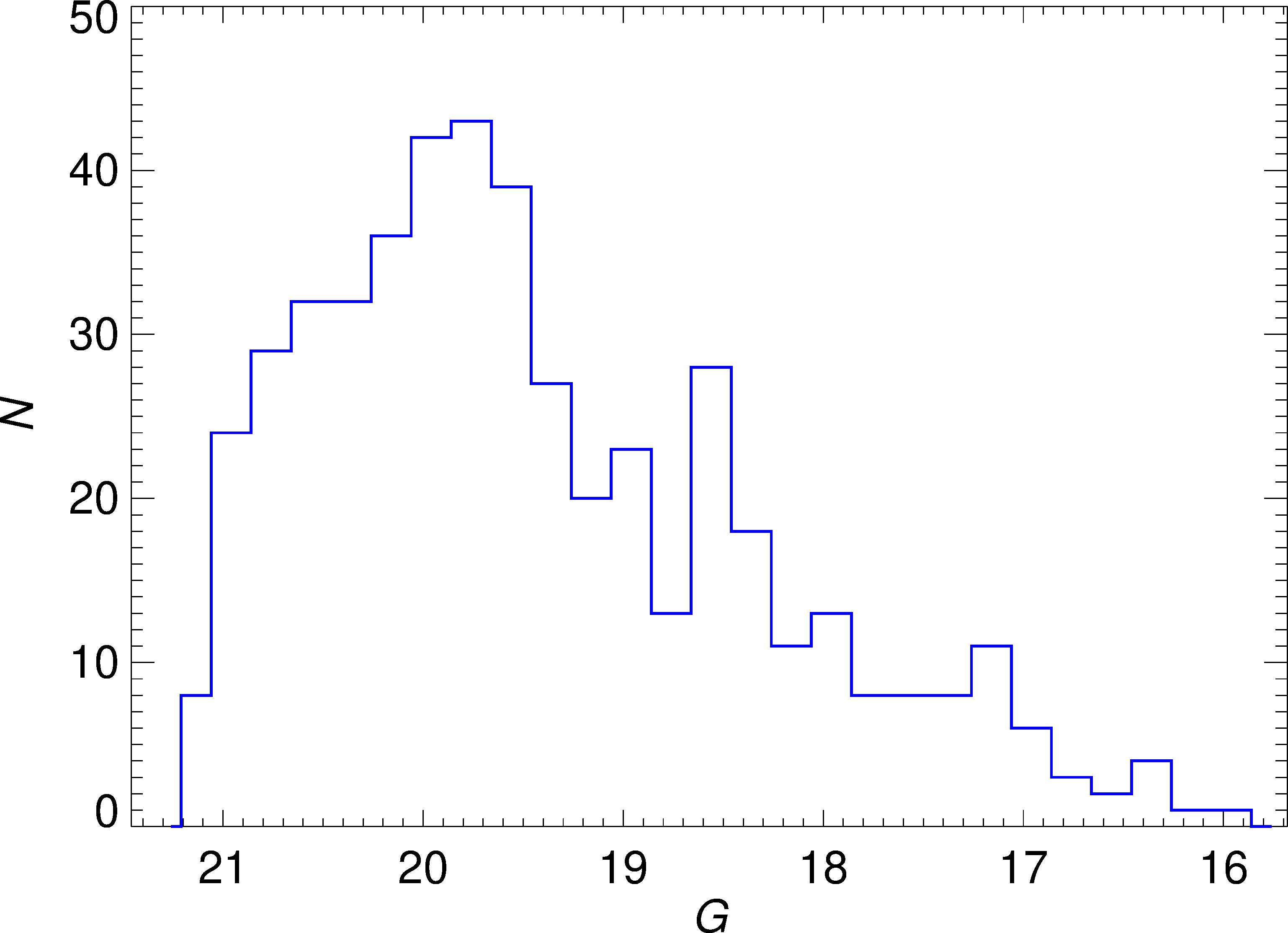}
    \includegraphics[width=6cm]{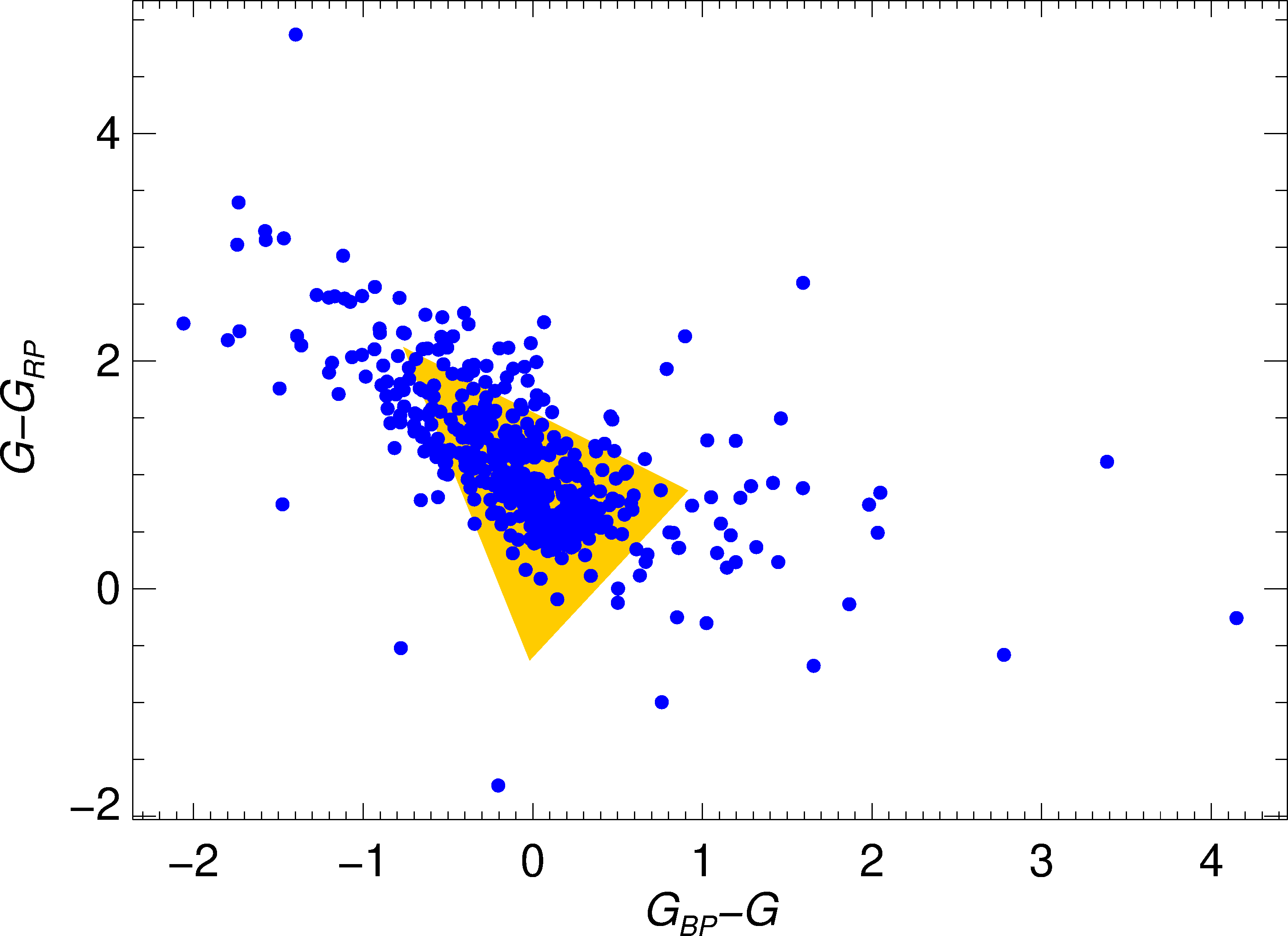}
  \caption{Right: Angular separation (in bins of 0.2 arcsec) between the 404 pairs of the confirmed lensed quasars considered in this work. Middle: Distribution of $G$-band mean magnitudes (in bins of 0.2 mag) of the lensed quasars images. Left: Their colour-colour diagram. The yellow area highlights the region adopted by \citet{carnerero2023} for the selection of variable AGNs.}
   \label{fig:properties}
\end{figure*}

We cross-matched the known, confirmed lensed quasars with the \gaia-DR4 sources \citep{Ducourant2026}. We found 576 images of 256 lensed quasars. Most of them have two images, but 22 sources have three images, 19 have four images, and 1 has 5 images, for a total of 404 pairs. 
Their angular separation calculated from the \gaia-DR4 coordinates ranges from 0.322 arcsec to 22.5 arcsec and is shown in Fig.~\ref{fig:properties}.
The figure also displays the distribution of the mean $G$-band magnitudes of the images, confirming that most sources are faint objects, as well as their colour-colour diagram. 
This shows a greater dispersion than that of the quasars in the \gaia-CRF3 sample, which was used by \citet{carnerero2023} to select variable AGNs with \gaia-DR3 data, calling for caution in adopting AGN selection filters based on colours \citep[see also][]{DR4-DPACP-267}.

For our analysis of time delays, we only used $G$-band light curves, as they have better sampling and higher photometric quality. They had previously been processed as explained in \citet{DR4-DPACP-255}.
We selected the best-sampled lensed quasar images, considering the $\sim 400$ images that have at least 50 data points in their $G$-band light curves or more than 25 observing epochs, where an epoch is defined as a single Julian Day.
The light curves of the corresponding pairs were subjected to a preliminary visual inspection to find candidates for which a measurement of time delay is expected to produce good results. We aim to determine time delays with uncertainties no larger than 20\%. 
Actually, since the percentage uncertainty in the time delay measurement directly translates into a similar uncertainty in the $H_0$ estimate, the time lags that are interesting from the cosmological point of view are those with uncertainty below 5\%.
Therefore, the best candidates are mostly those lensed quasars 
whose images are characterised by long time delays. 
In contrast, if time delays are too short, much shorter than the average light curve sampling, the percentage uncertainty is inevitably large.

The list of lensed quasars for which the time-delay analysis led to the results that are presented in this paper is given in Table~\ref{table:lc}, which includes some metrics that characterise the light curves of their images.

\section{Methods}
\label{sec:methods}
Many statistical techniques have been elaborated to calculate time delays in lensed quasars.
The COSMOGRAIL Collaboration developed PyCS3\footnote{\url{https://cosmograil.gitlab.io/PyCS3/}} \citep{tewes2013,millon2020b,millon2020a}, a software toolbox that includes different analysis methods and that is commonly used to estimate time delays from ground-based monitoring campaigns.
It is important to note that sometimes the application of different methods on the same dataset leads to different results. Moreover, the same technique can produce distinct results on a particular lensed system when data change. This occurs e.g.~when different periods of time are considered and particularly when light curves are affected by microlensing by stars in the lensing galaxy system, which is difficult to model.

What matters for a precise estimate of time delays is the data quality and the sampling temporal density, in addition to the source behaviour: the more numerous and pronounced the variability features, the more precise the time delay measurement.

The \gaia-DR4 light curves that we used in this paper had already been processed by various algorithms for the removal of outliers \citep{DR4-DPACP-255,DR4-DPACP-258}. However, this is a delicate step that must be fine-tuned according to the scientific case that is considered. Therefore, the outlier operator parameters were set loosely to prevent the elimination of genuine data points.
The first step in our analysis was then a careful visual inspection of the light curves to see whether further cleaning was required.
To reduce the data noise, we set an upper limit to the photometric error, which depends on the quality of photometry and hence mostly on the source brightness, and was typically 0.1 mag.
This eliminated most of the outlier points that survived the previous filtering. 

Next, a daily binning was performed, to make the sampling more uniform and avoid multiple observations in the same epoch (i.e.~the same Julian Day) weighting too much.
We thus calculated the weighted mean of the single-epoch data points, where the weights are set as the squared inverse of the errors.

Two distinct methods were subsequently applied to the cleaned daily-binned light curves. They are described below. 

\subsection{Method 1: light curve shifting and match}
\label{sec:method1}
Strong lensing has a multiplicative effect on the fluxes, where the flux of each image is altered by a different factor. This translates into a difference in magnitude that can be accounted for by shifting the light curves in magnitude (besides shifting in time) until a match is found. This is the idea that characterises most time delay techniques in the literature and on which our first method of analysis is based.

The light curve matching is performed on both data points and interpolations through them. 
We explored different kinds of light curve interpolations, and chose cubic splines, as they seem to perform better on the \gaia nearly regularly-sampled light curves. The smoothness of the interpolation is adjusted by varying the distance between the interpolation nodes. These are obtained by binning the light curves over time intervals that typically range from one to three months, depending on the source. In general, the distance between nodes (and thus the smoothness of the interpolation curve) increases with data noise or time gaps to avoid unjustified oscillations.

Then the light curve of the first image of the pair is shifted in time and magnitude to match the light curve of the second image.
The shifts in time have a resolution of 12 hours, while those in brightness of 0.01 mag.
The best match is obtained by minimising $\chi^2/(d.o.f.)$, where the degrees of freedom: $d.o.f.=N_{\rm match}-2$, being $N_{\rm match}$ the number of matches between the two light curves that contribute to the calculation of $\chi^2$, and minus 2 comes from the fact that there are two parameters to determine: the shift in time and that in magnitude. 

Four cases are considered: i) match the data of image 1 with the data of image 2; ii) match a cubic spline interpolation through the data of image 1 to the data of image 2; iii) match the data of image 1 to a cubic spline interpolation through the data of image 2; iv) match the cubic spline interpolations through the data of the two images.
The procedure is then repeated by shifting  the light curve of image 2 in time and magnitude to match the light curve of image 1.
Again, the four cases mentioned above are considered.
The time delay reported in Table~\ref{table:results} for Method 1 is the mean of the eight cases, and their standard deviation is given as a reasonable estimate of uncertainty (see also Sect.~\ref{sec:check}).

Matching between light curves is ruled by a time tolerance parameter, which specifies the maximum distance in time between the points of the two light curves that contribute to the calculation of the $\chi^2$ value.
This time tolerance is typically about 30 days for data-data, about 20 days for spline-data, two days for data-spline, and one day for spline-spline matching, taking into account that splines have a one-day sampling. This allows us to have, in general, $N_{\rm match} \gtrsim 40$ for the data-data, $\gtrsim 50$ for the spline-data, $\gtrsim 100$ for the data-spline and $\gtrsim 1900$ for the spline-spline cases.

We note that the results obtained by shifting image 1 towards image 2 and those attained by shifting image 2 towards image 1 are generally not the same because the matching points do not necessarily coincide. The difference is limited to 0.5 d, i.e.~the time resolution, for the spline-spline case, but it can reach several days in the other cases. 
As an example, we can consider the two image pairs with minimum and maximum percentage uncertainties in Method 1.
For DESJ0340$-$2545 Table~\ref{table:results} reports a time delay of $(639.8 \pm 4.7) \, \rm d$ from Method 1, with a percentage uncertainty of 0.7\% only. 
This value was obtained as an average between the following results:  
634.75, 645.5, 638.0, 645.0, 
634.75, 637.0, 638.0, and 645.5 d, 
where the first four values come from shifting image 1 towards image 2 (data-data, spline-data, data-spline, and spline-spline, respectively), and the next four values are found when image 2 is shifted towards image 1.
The result with the highest percentage uncertainty in Method 1 is that for the $B-C$ pair of J2145+6345. The time delay from Method 1 in Table~\ref{table:results} is $(-18.7 \pm 4.8) \, \rm d$ (26\% uncertainty), which was obtained as the mean of the values: 
$-10.5, -18.5, -17.5, -18.5, 
-28.0, -17.5, -21.0, -18.0 \, \rm d$.
The largest difference is found when data-data matches are considered and this depends on the light curve sampling. 
In conclusion, we assume that the results of the eight shifts cover the range of possible values of the time delay and that their dispersion can be a reasonable indicator of the uncertainty.

To investigate the stability of the results, for each lensed quasar pair, we explored the parameter space by considering splines of different smoothness, i.e.~with different time distances between the nodes, while carefully checking that the spline behaviour does not introduce spurious oscillations or, on the other side, flattens the source variability too much. 
We also try different choices of time tolerance for data-data and spline-data matching, which are the most critical because they involve a much smaller number of points to calculate the $\chi^2$ value than data-spline and spline-spline matching.
We typically investigated 8--10 different values for the time distances between the nodes of the splines and, for each of them, 2--3 values for the time tolerance for data-data and spline-data matching.
Among all the tests conducted by changing the spline smoothness and the time tolerance, we adopted as the final time delay of Method 1 (reported in Table \ref{table:results}) the result that minimises the dispersion of the time delay values from the eight shifts while being close (within $1 \sigma)$ to the mean of the values obtained by changing the parameters.
This corresponds to the best agreement among the results attained by taking into account both data and interpolations, and considering interpolations of different smoothness.
We stress that in most cases the time delay estimate does not depend much on the fine-tuning of the parameters, only its dispersion does, and the final value adopted for the uncertainty largely includes the time delay values resulting from other choices of the parameters. 
A check with Monte Carlo simulations supported our uncertainty estimate (see Sect.~\ref{sec:check}).

In some cases, after light curve matching, we noted that the residual magnitude difference between the two light curves of the pair changes over time. This suggests the presence of gravitational microlensing effects due to objects in the lensing galaxy(ies). 
As mentioned in the Introduction, the extrinsic variability due to microlensing acts in a different way on the images of the pair, and must be removed before matching them.
To simulate the effect of microlensing, we interpolated the data of each image with a low-degree polynomial.
We then subtracted these long-term trends from the light curves, both from the data and data interpolations.
Then we shifted in time one image with respect to the other and vice versa and found the best-match time delay, as in the case where correction for microlensing is not needed.
For each case that requires correction for microlensing, we tried polynomials of degree 1, 2, and 3, and chose as representative of the long-term trend due to microlensing the one that minimises the residuals, i.e.~which removes most of the difference in magnitude between the light curves of the two images after matching and thus leads to smaller uncertainty in the time delay estimate. 
We stress that this microlensing correction was applied only when the residual brightness difference between the light curves of the two images, after best-shifting in magnitude and time, was seen to vary in time in a significant way (of the order of tenths of magnitude).

We emphasise that this method involves shifting not only data interpolations, which are well behaved and as densely sampled as desired, but inevitably introduce some degree of artificial behaviour. This can be especially true for sources that exhibit sparser sampling. The method instead also takes into account the real data by matching data with data and data with interpolations. This mitigates the effect of possible spurious variability due to interpolation and allows us to estimate the uncertainty on the time delay in a more reliable way.

\subsection{Method 2: Gaussian Process Regression and cross-correlation}
\label{sec:method2}
The second method is based on the cross-correlation between the predictions of a Gaussian Process Regression (GPR) applied to the daily-binned light curves of the lensed quasar images. 
GPR provides a probabilistic model of the light curve that naturally accounts for heteroscedastic measurement errors, irregular sampling, and correlated stochastic variability. 
In addition, GPR yields physically interpretable parameters and a well-defined predictive uncertainty, which is not available with deterministic interpolation schemes.
GPR is based on a kernel that includes three components: 
\begin{enumerate}
\item A main Matern kernel that describes how much two points of the light curve are correlated as a function of the time distance. It is characterised by a length scale and a smoothness parameter $\nu$. 
\item A Constant kernel that multiplies the main kernel and controls the amplitude of the GPR.
\item A White kernel that takes into account extra noise in real data.
\end{enumerate}
The smoothness parameter of the Matern kernel was set to $\nu=1.5$.
The model provides a detailed description of the light curve behaviour, without reproducing the noise, and a reasonable level of heteroscedastic uncertainty, which increases when moving away from the real data.

Once the GPR predictions are obtained for the two images of a pair, we cross-correlate them by means of the Discrete Correlation Function \citep[DCF;][]{edelson1988,hufnagel1992} with local normalisation \citep{welsh1999,peterson2001}.
The correlation produces a positive peak in the DCF and the time lag $\tau$ of the maximum is the time delay that we are looking for.
Actually, to obtain a better time resolution than the DCF sampling interval, the time delay is estimated by calculating the centroid of the DCF peak over all points above a given DCF threshold, usually taken as 80\% of the maximum, $\tau_{\rm c}=\sum_i{{r_i \, \tau_i} \over {r_i}}$, with $r_i>0.8 \, r_{\rm max}$ \citep{peterson1998}.
However, depending on the characteristics of variability, the peak of the DCF can be rather asymmetric, so the value of the centroid can change significantly with the adopted threshold. Therefore, we considered thresholds ranging from 99\% to 80\% of the DCF maximum and took the mean as a first rough estimate of the time delay to compare with the results of Method 1. 

If the time delays of Method 1 and Method 2 were in strong disagreement, we discarded the lensed quasar image pair. 
If they were in reasonable agreement, we obtained a more accurate estimate of time delay from Method 2 by running Monte Carlo simulations according to the “flux randomisation/random subset selection” (FR/RSS) method \citep{peterson1998,raiteri2003}. Starting from the GPRs, we simulated 1000 light curves for each image by selecting $N$ data points randomly (random subset selection), where $N$ is the number of points in the data train, and discarding repetitions.
The GPRs have a one-day sampling, i.e.~1950 points, and the simulated light curves typically have 700 points less. 
Moreover, in the simulated light curves, the magnitude value of each point is normally redistributed within its uncertainty (randomisation). 

We then cross-correlated the simulated light curves of the first image with those of the second image, obtaining 1000 DCFs, and considered the distribution of the average centroids. 
The time delay was finally taken as the median value of the distribution, and its $1 \sigma$ lower and upper limits were set by considering the $\tau_{\rm c}$ values corresponding to 15.87\% and 84.14\% of the distribution, respectively.

We stress that for all the images we adopted the same smoothness $\nu=1.5$ for the GPR model, whose convergence is largely insensitive to the choice of initial conditions, so the results of this method are essentially parameter-independent.

\section{Results}
\label{sec:results}
The results of our analysis are reported in Table~\ref{table:results} for all pairs of known lensed quasars for which we could find a good agreement between the results of Method 1 and Method 2.
The columns contain:
1) name of the lensed quasar;
2) redshift of the quasar;
3) redshift of the lens (when known);
4) identification of the images of the pair;
5) angular separation between the two images of the pair in arcsec, calculated from the \gaia-DR4 coordinates\footnote{The angular separations reported in Table~\ref{table:results} were obtained using DR4 coordinates with 10 decimal digits.}; 
6) ``no/yes" to indicate whether a long-term trend modelled with a low-degree polynomial has been subtracted from the data and data interpolations to take the effect of microlensing into account;
7) the time delay estimated with Method 1;
8) the time delay estimated with Method 2;
9) the final result for the time delay as calculated from Methods 1 and 2 (see below).
The following two columns refer to the automated analysis that will be presented in Sect. \ref{sec:automated}, while Columns 12 and 13 report the results of the literature (if any) and the corresponding references.
Redshift of the quasar (Column 2) and lens (Column 3) were obtained from the Strong Lensing Database\footnote{\url{https://sled.amnh.org/}} (SLED).

The sign of the time delay corresponds to the temporal shift that must be given to the light curve of the first image of the pair to match the second one in Method 1 (Column 7), and it is thus positive if the brightness variations in the light curve of the first image lead those of the second image.
Consistently, in Method 2, the time lag inferred from the DCF between the light curves of the first and second images of the pair (Column 8) is positive if the variations in the second image follow those in the first image.

The final time delay in Column 9 is obtained by combining the results of the two methods.
Although the two methods are independent, they are applied to the same light curves, so the two estimates are expected to have some degree of correlation. Therefore, we follow a conservative approach, where the final time delay is the mean between the two results and an upper bound to the uncertainty is given by
\begin{equation}
\sigma= \sqrt{\left(\frac{\sigma_1+\sigma_2}{2} \right)^2+ \left( \frac{t_1-t_2}{2} \right)^2}
\label{eq:sigma}
\end{equation}
with $t_1$ and $t_2$ being the resulting time delays of Method 1 and Method 2, respectively, and $\sigma_1$ and $\sigma_2$ their uncertainties (the maximum between the lower and upper values in the case of $\sigma_2$). The first term of $\sigma$ takes into account the statistical errors, and the second represents a systematic error given by the difference between the two methods.
Further details on Eq.~\ref{eq:sigma} are given in Appendix~\ref{upbo}.
We note that we set the final time delay as the mean and not as the weighted mean to avoid a possible artificial bias favouring the method with a smaller uncertainty.

\begin{figure}
   \centering
   \includegraphics[width=\hsize]{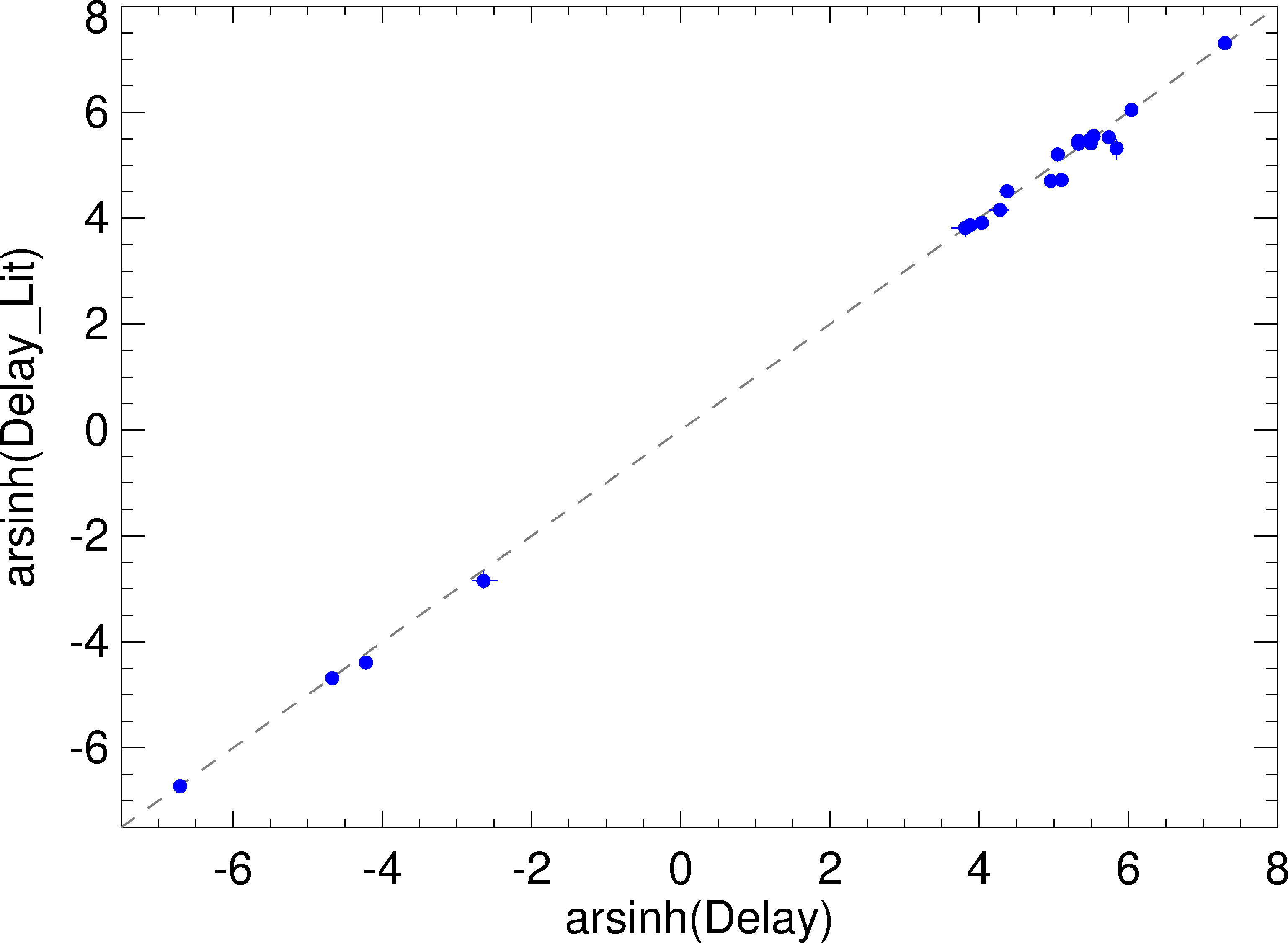}
   \caption{Global comparison between the time delays estimated in this paper and the most recent results in the literature plotted in an inverse hyperbolic sine representation.}
   \label{fig:literature}
\end{figure}

A global comparison of the time delays obtained in this paper and reported in Column 9 of Table~\ref{table:results} with the latest results in the literature in Column 12 is shown in Fig.~\ref{fig:literature}. 
Because of the wide time range covered, we chose an inverse hyperbolic sine representation.
The comparison shows a general good agreement.

\section{Notes on individual quasars}

In this section we discuss the results obtained for each source. Figures are shown for the 17 lensed image pairs with time delay uncertainty $\leq 5\%$; figures for the other lensed quasar images are displayed in Fig~\ref{figures}.

\medskip\noindent
{\it J0045$-$3937}
This quasar shows noticeable brightness changes with an overall $\sim 1$ magnitude variability amplitude in the period considered.
The application of Method 1 reveals a trend in the magnitude difference between the light curves after the best-fit matching. This trend, which is ascribed to microlensing, is removed by subtracting a polynomial of degree 3. 
The results of Method 1 and Method 2 with this microlensing correction are given in Table ~\ref{table:results} and shown in Fig.~\ref{figures}. The uncertainty in the final result is $\sim 17\%$.

\medskip\noindent
{\it J0116+4052}
There is no clear evidence of long-term microlensing effects in the images of this lensed quasar. 
As can be seen in Fig.~\ref{figures}, the three minor peaks in the light curve of image A fall in undersampled periods of the image B light curve after matching.
Nevertheless, the time delay can be estimated with only 7.1\% uncertainty.

\medskip\noindent
{\it PSJ0140+4107}
After intra-night binning, the light curve of image A is not very well sampled. However, it is possible to recognise a series of oscillations that lead to a fair cross-match between the two images.
The difference between the two matched light curves decreases once microlensing correction is applied through a parabolic detrending (see Fig.~\ref{figures}).
The final time delay for this quasar has an uncertainty of about 13\%.

\medskip\noindent
{\it QJ0158$-$4325}
As noted by \citet{millon2020a}, this source is significantly affected by microlensing, which produces a noticeable difference between the variability amplitudes of the two images, as shown in Table~\ref{table:lc}.
According to \citet{mosquera2011} the microlensing time scales are $t_E = 17.99 \, \rm yr$ and $t_S=0.86 \, \rm yr$.
We obtained the best microlensing correction by detrending the light curves with a cubic polynomial (see Fig.~\ref{figures}). Our final time delay is given with a $\sim 17\%$ uncertainty and it is in good agreement with that by \citet{millon2020a}.

\medskip\noindent
{\it J0209$-$3841}
The light curves of both images of this quasar are faint and noisy, but with clear common variability features (see Fig.~\ref{figures}).
In Method 1 we mitigated data noise by interpolating the data with a very smooth spline. The residuals show a trend; therefore we subtracted a parabolic long-term trend from the light curves. 
In Method 2, the cross-correlation of GPRs after detrending indicates a longer time delay than that obtained with Method 1.
The uncertainty on the final time delay is about 11\%.

\medskip\noindent
{\it GraLJ0246$-$1845}
In the considered period, no clear evidence of microlensing effects is observed on the images of this lensed quasar (see Fig.~\ref{figures}).
The final time delay estimate is given with an uncertainty of about 12\%. 

\begin{figure*}
   \centering
   \includegraphics[width=7.8cm]{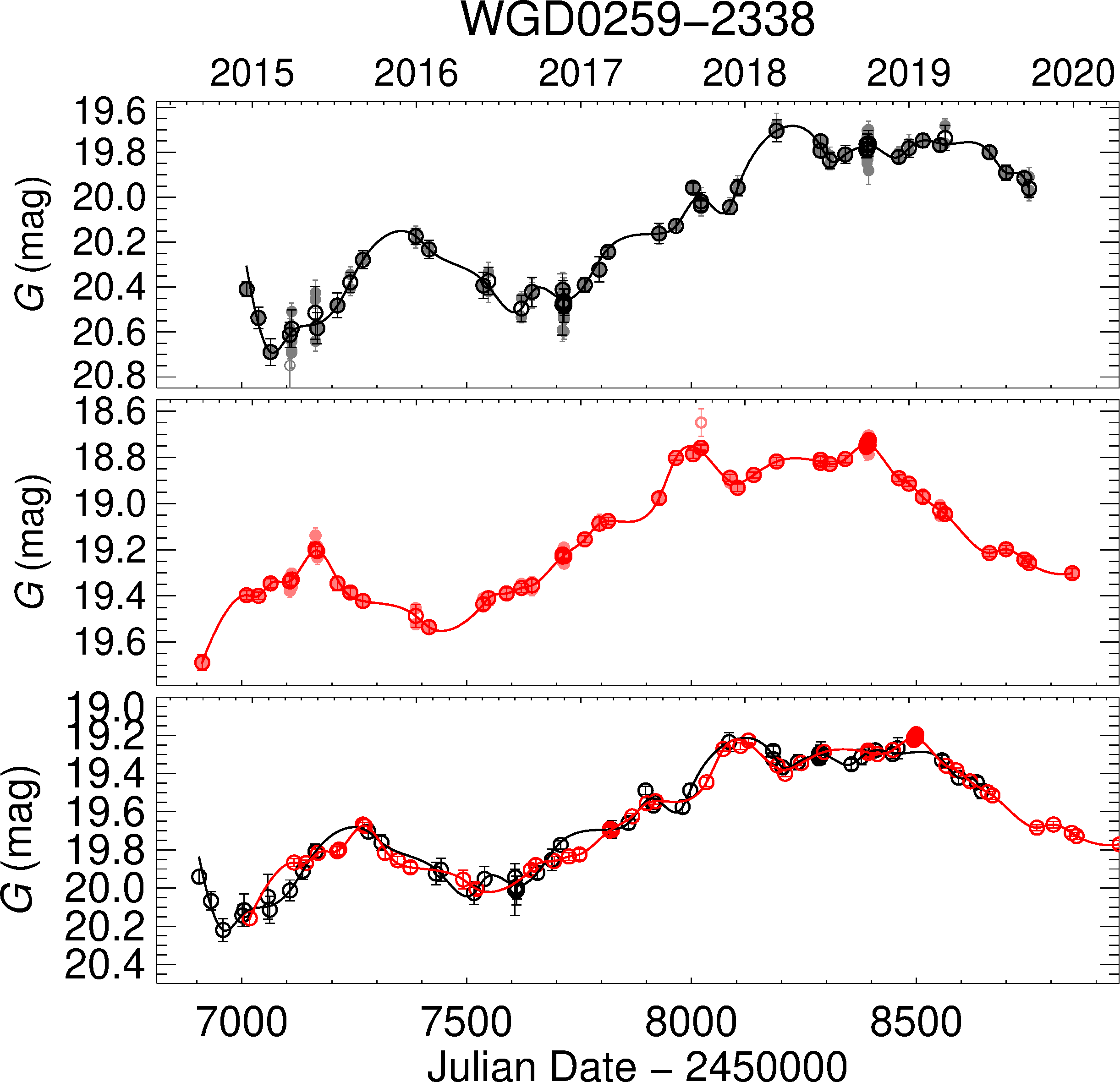}
   \includegraphics[width=7.5cm]{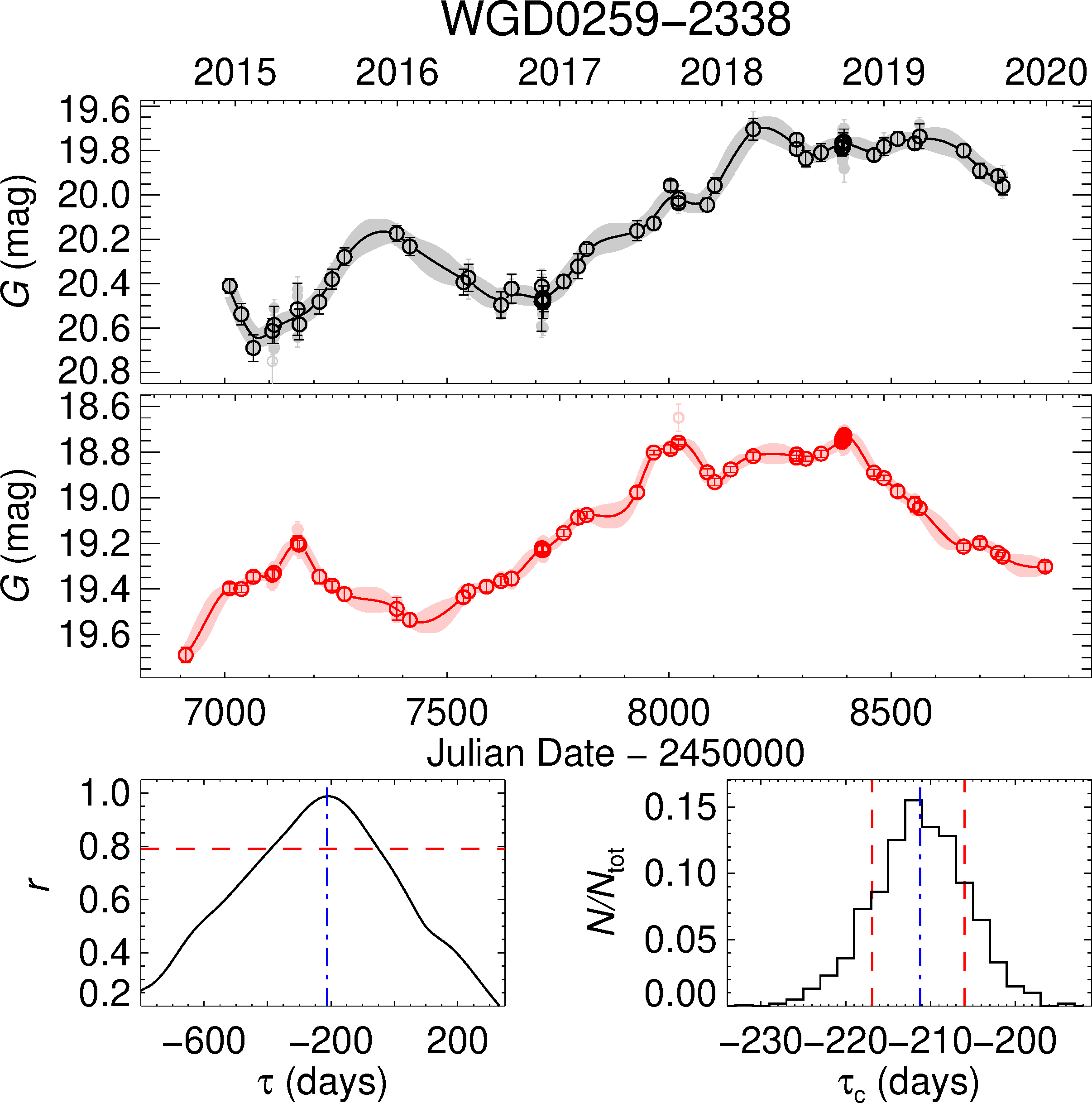}
   \caption{As in Fig.~\ref{figures} but for WGD0259$-$2338 and no microlensing correction.}
   \label{wgd0259}
\end{figure*}

\medskip\noindent
{\it WGD0259$-$2338}
The two images of this lensed quasar show noticeable variability, with amplitude of about one magnitude (see Table~\ref{table:lc}). 
The matched light curves in Fig.~\ref{wgd0259} do not suggest the presence of microlensing effects. 
The results of the two methods are in excellent agreement, indicating a long time delay of about seven months with an uncertainty of only about 2.3\%.

\begin{figure*}
   \centering
   \includegraphics[width=7.8cm]{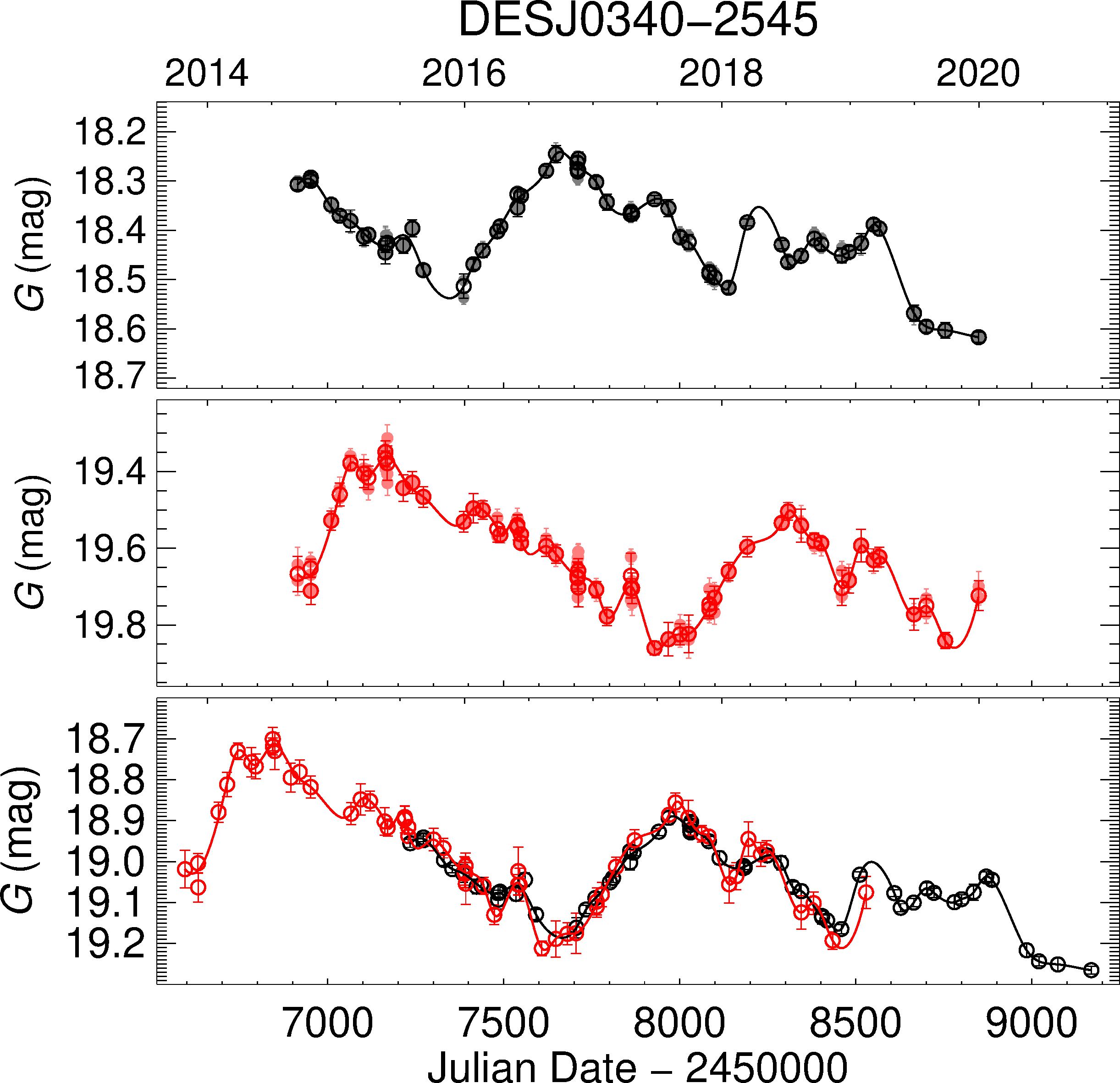}
   \includegraphics[width=7.5cm]{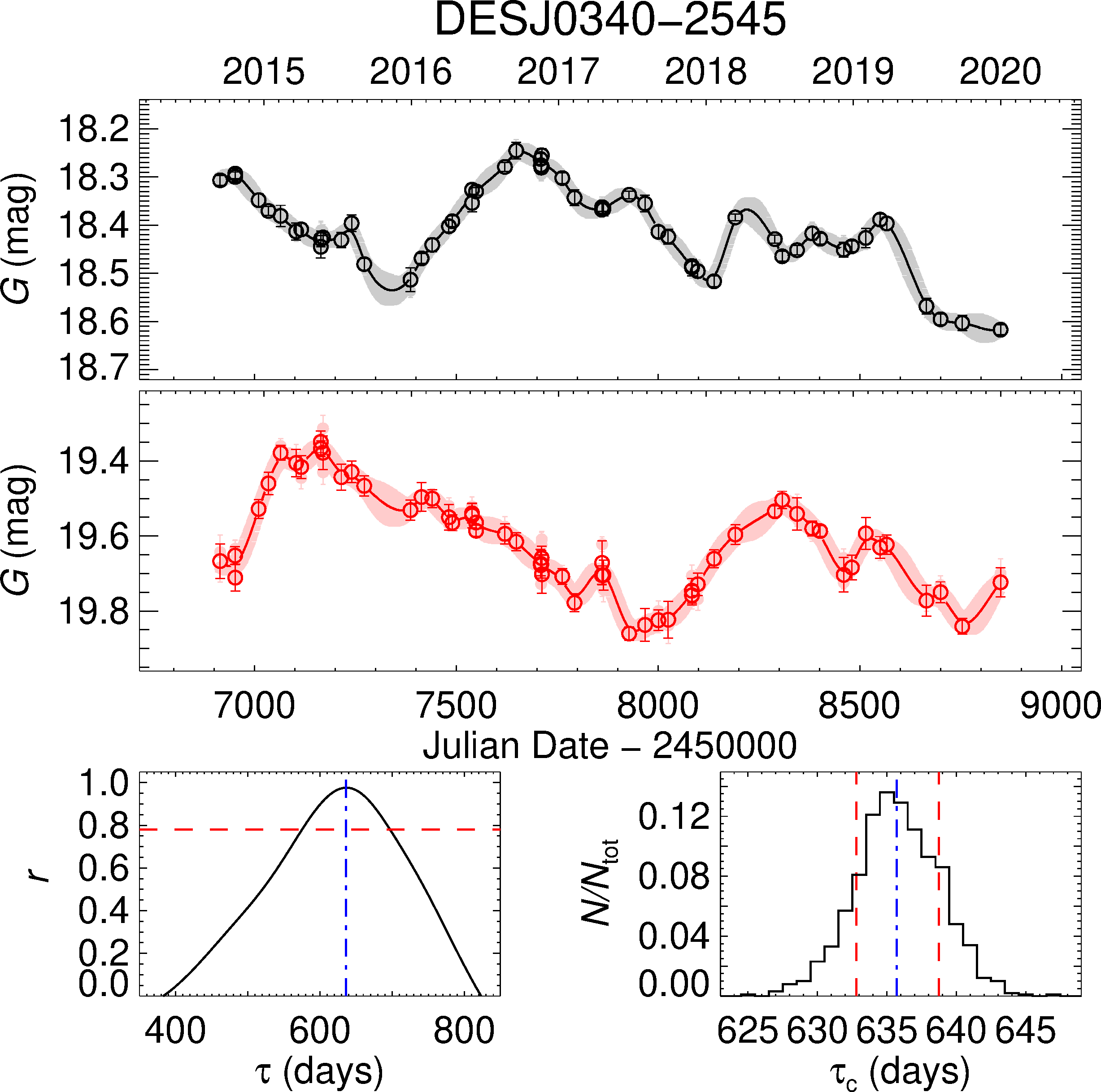}
   \caption{As in Fig.~\ref{figures} but for DESJ0340$-$2545 and no microlensing correction.}
   \label{desj0304}
\end{figure*}

\medskip\noindent
{\it DESJ0340$-$2545}
Our analysis reveals a very long time delay of more than 21 months (see Fig.~\ref{desj0304}), with excellent agreement between the results of the two methods and a final uncertainty of less than 1\%. This estimate was made possible by the temporal extension of \gaia-DR4 light curves.

\begin{figure*}
   \centering
   \includegraphics[width=7.8cm]{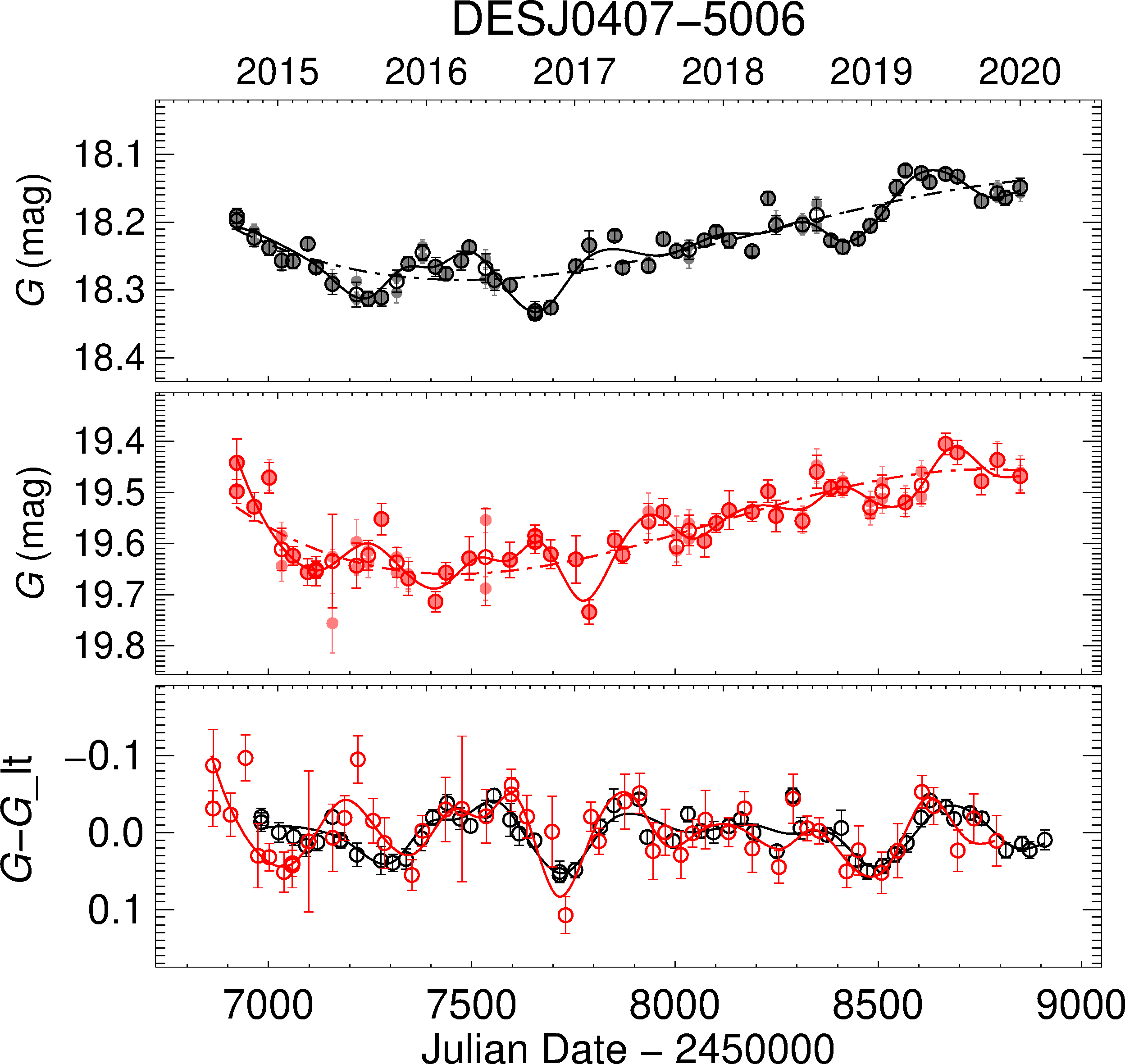}
   \includegraphics[width=7.5cm]{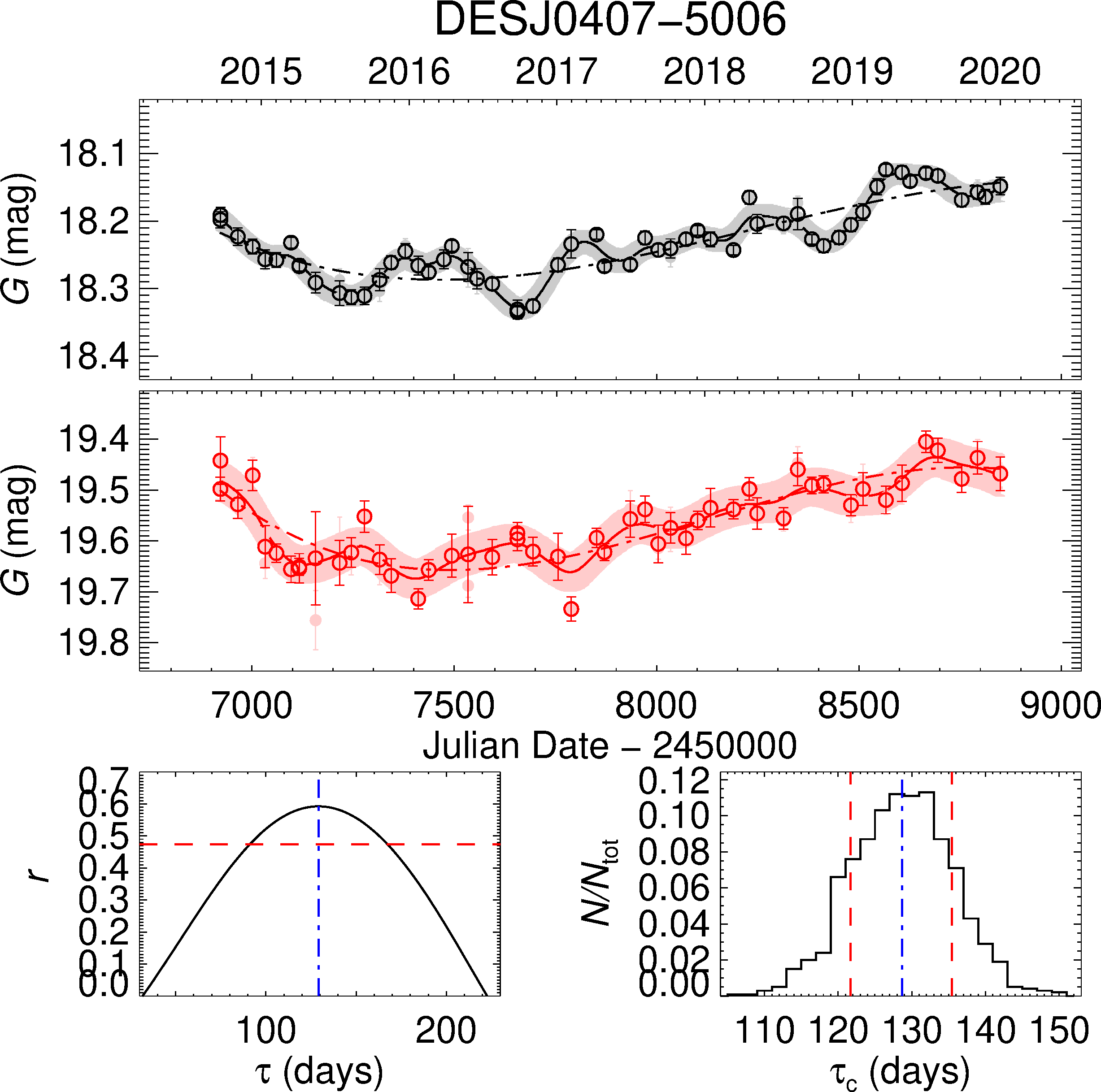}
   \caption{As in Fig.~\ref{figures} but for DESJ0407$-$5006 with microlensing correction.}
   \label{desj0407}
\end{figure*}

\medskip\noindent
{\it DESJ0407$-$5006}
This lensed quasar was not particularly variable in the period considered, and the light curve of image B is rather noisy (see Fig.~\ref{desj0407}). 
The difference between the two matched light curves shows a trend that we corrected with a polynomial of degree 3.
The final time delay has an uncertainty of $\sim 4.9\%$ and is in good agreement with the results of \citet{millon2020b}.

\medskip\noindent
{\it J0408$-$5354}
\gaia-DR4 provides the light curves of the three images A, B, and D. Image D has a small number of data points, so we did not consider it.
The other two are rather faint, but show noticeable variability with clear peaks and dips (see Fig.~\ref{figures}). 
One peak in image A in 2015 has no correspondence in image B after matching. It may be a fast microlensing variation, as sometimes observed \citep{paraficz2006}.
The time delay we derived has an uncertainty $\sim 5.2\%$ and is in slight tension with the somewhat shorter time delay of \citet{courbin2018}.
We analysed the data by \citet{courbin2018} with our Method 1 and found $114.4 \pm 0.9$, which is in fair agreement with both the result published by the authors and that obtained in this paper from the \gaia-DR4 light curves with Method 1.

We note that this lensed quasar was used by the STRIDES Collaboration to measure the Hubble constant with a 3.9\% uncertainty, obtaining $74.2^{+2.7}_{-3.0} \, \rm km \, s^{-1} Mpc^{-1}$ \citep{shajib2020}. The authors considered the couples A-B, A-D, and B-D and their time delay estimates by \citet{courbin2018}, which in the case of the A-B couple is about 8\% shorter than that found in this paper. We could not measure time delays for the other couples, but adopting our value for A-B would go in the direction of decreasing $H_0$.

\begin{figure*}
   \centering
   \includegraphics[width=8cm]{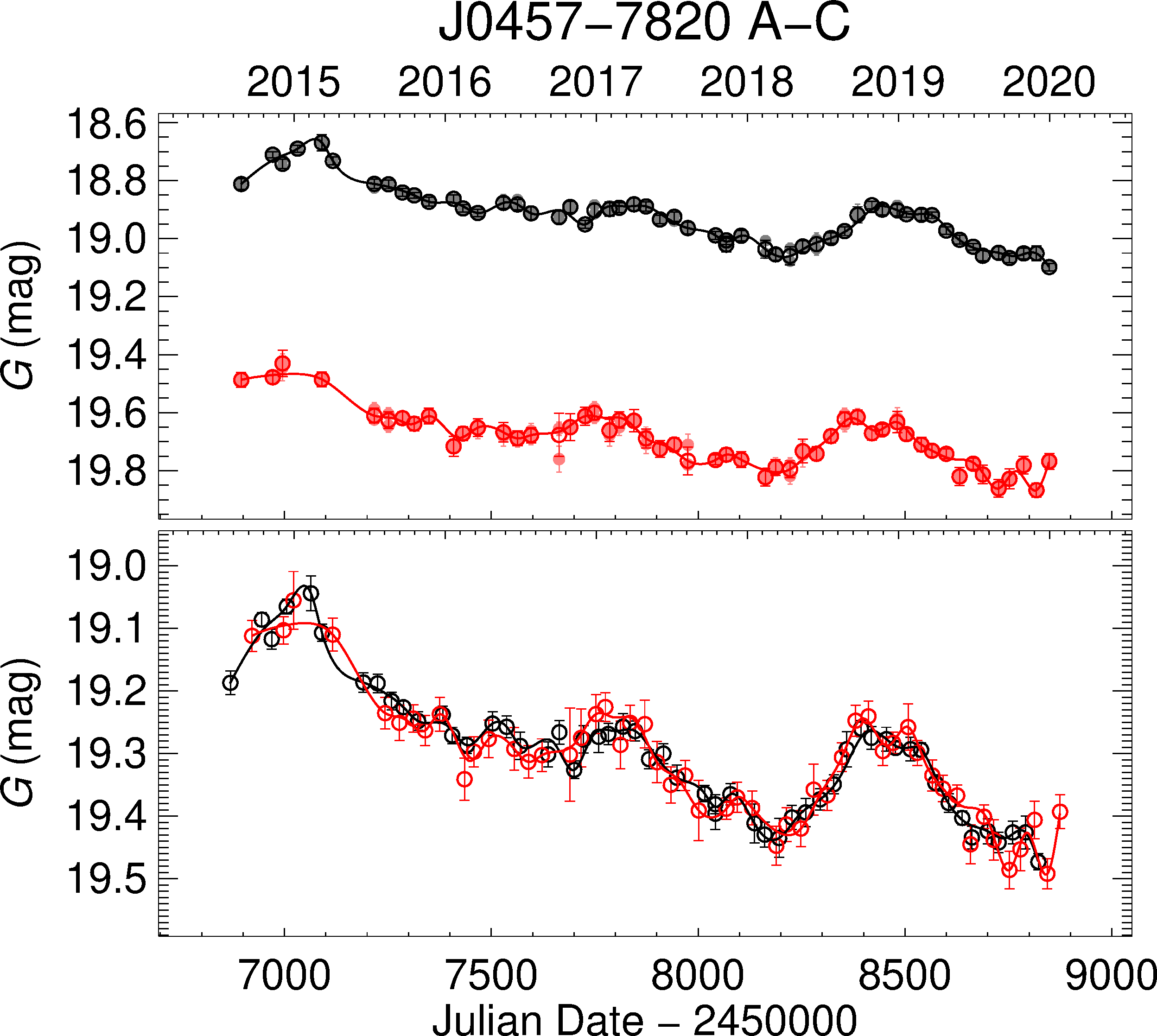}
   \includegraphics[width=7.7cm]{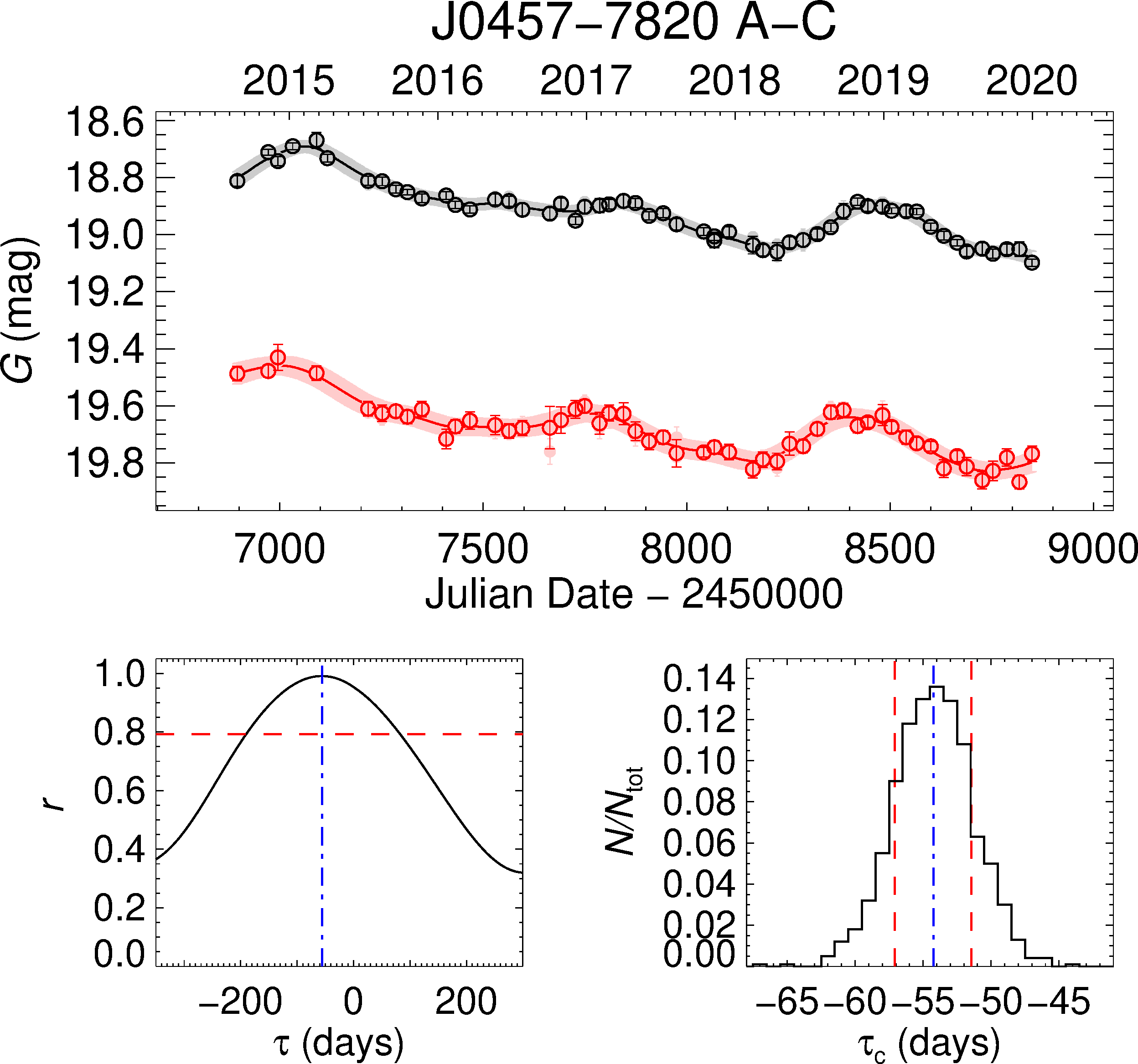}
   \caption{As in Fig.~\ref{figures} but for the A-C pair of J0457$-$7820 and no microlensing correction.}
   \label{j0457ac}
\end{figure*}

\medskip\noindent
{\it J0457$-$7820}
\gaia-DR4 provides well-sampled light curves of three images of this lensed quasar, which are shown in Fig.~\ref{j0457ac} and \ref{figures}. 
We analysed the pairs A-B, A-C and B-C, obtaining final time delays with uncertainties of 17\%, 4.3\%, and 7.2\%, respectively. They are internally consistent.
Brightness variations are observed first in the light curve of image C, then after about one month in that of image B, and roughly 20 days later in image A.
No correction for microlensing was applied.
The time delay estimated for the A-C pair is in excellent agreement with the very precise measurement obtained by \citet{sheu2026b}, while there is some tension in the case of the B-C pair.

\begin{figure*}
   \centering
   \includegraphics[width=7.8cm]{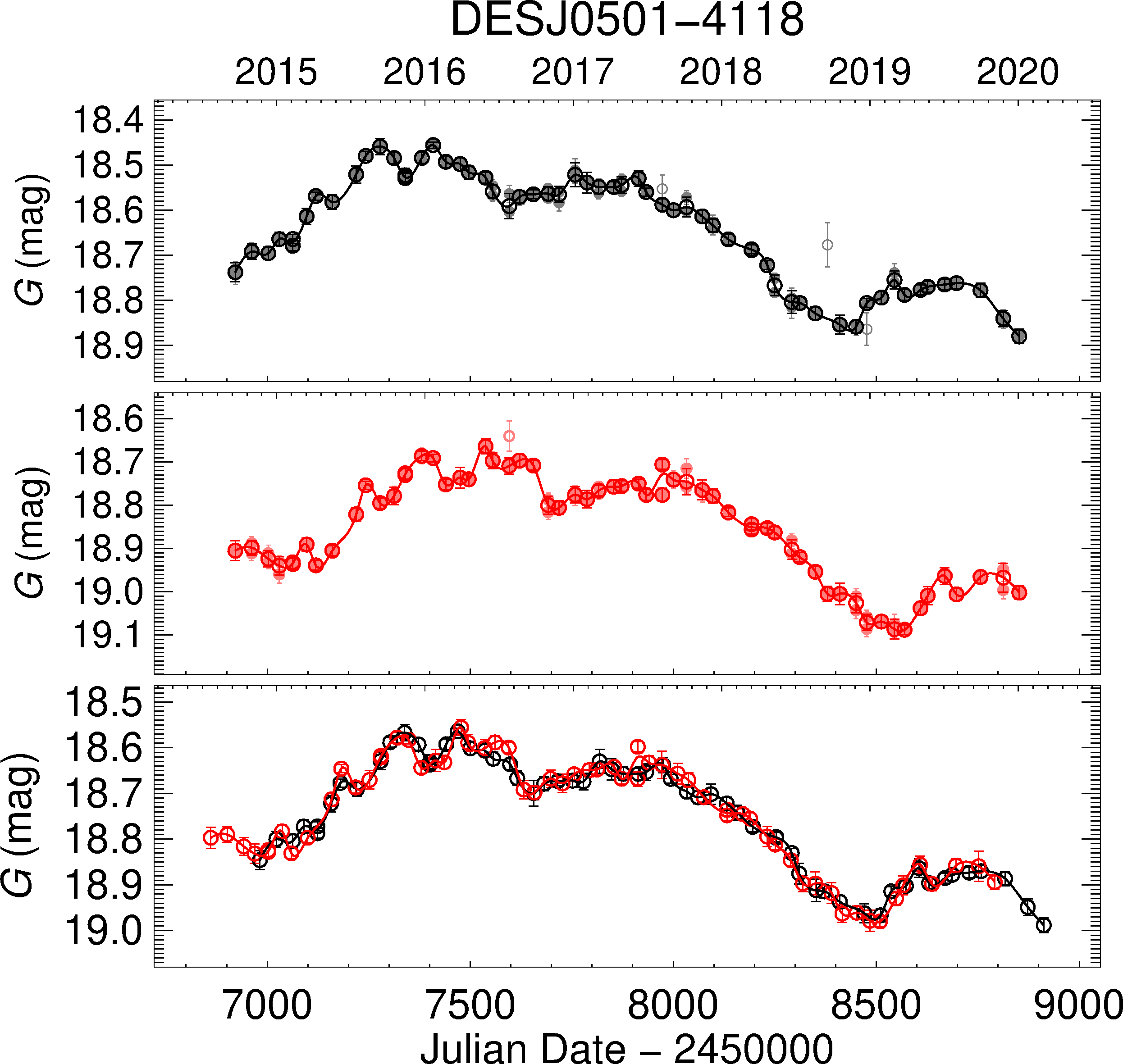}
  \includegraphics[width=7.5cm]{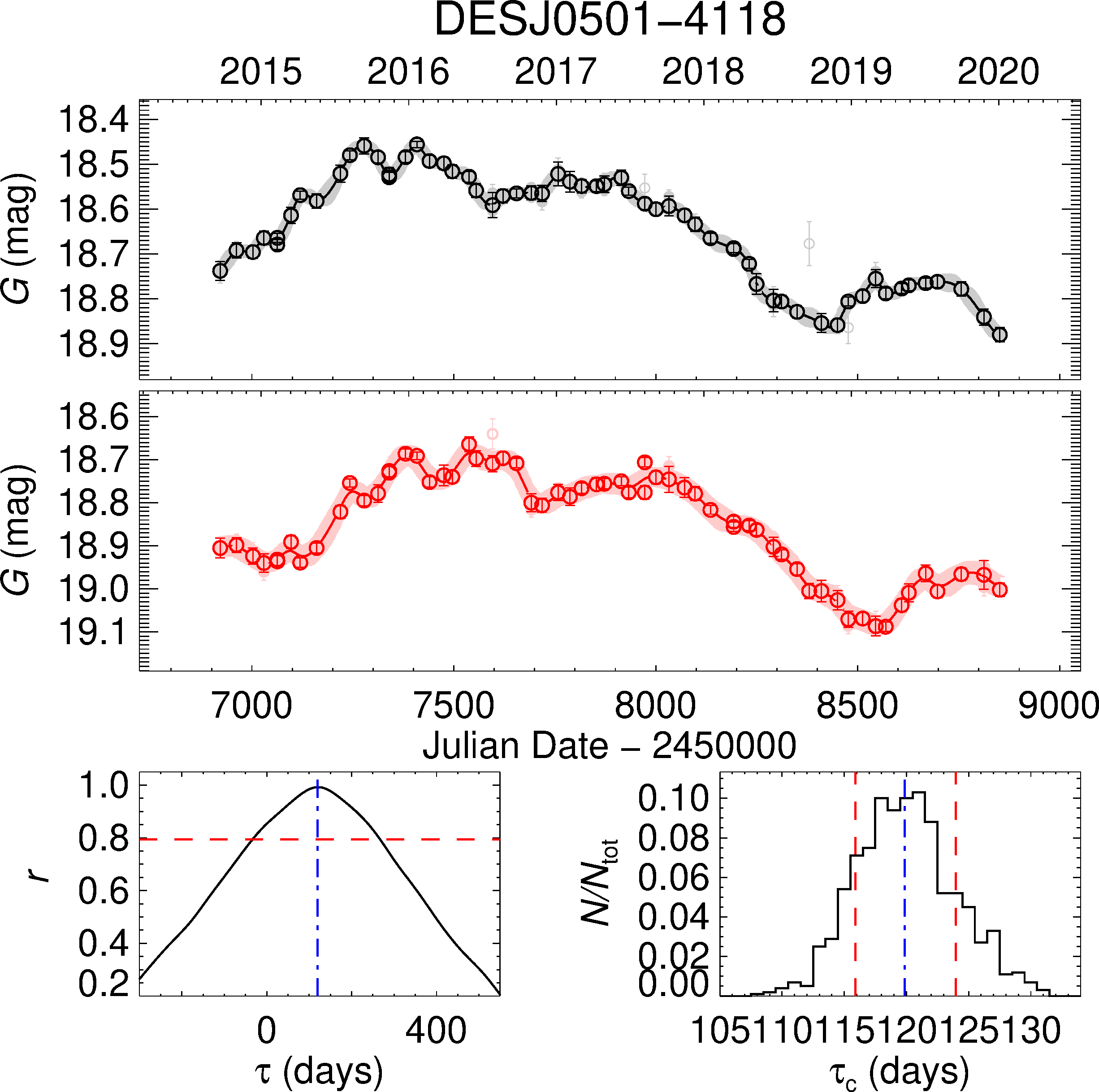}
  \caption{As in Fig.~\ref{figures} but for DESJ0501$-$4118 and no microlensing correction.}
   \label{desj0501}
\end{figure*}

\medskip\noindent
{\it DESJ0501$-$4118}
The time delay for this lensed quasar was first estimated using \gaia-DR3 light curves. The result, published in \citet{carnerero2023}, was 119--121 d. 
In addition to the pronounced variability features already present in the DR3 light curves, the DR4 data provide other interesting features: a well-defined brightness dip followed by a small peak (see Fig.~\ref{desj0501}).
Overall, the favourable source behaviour allows us to obtain a very robust time delay measurement with a 2.3\% uncertainty, which confirms the DR3 result while establishing a more conservative value for the uncertainty.

\medskip\noindent
{\it J050129.5$-$073309}
This relatively bright lensed quasar was discovered by eROSITA. 
A tentative time delay was estimated by \citet{tubin2023} using light curves built with data from \gaia-DR3 and the Zwicky Transient Facility \citep[ZTF,][]{bellm2019}. 
As shown by Fig.~\ref{figures}, both images follow a decreasing brightness trend, but starting from mid 2019, image B weakens faster than image A. 
This clearly indicates that microlensing correction is needed, which we performed with a polynomial of degree 3. 
The final time delay is shorter than the tentative value by \citet{tubin2023} and has 8.9\% uncertainty.

\medskip\noindent
{\it J0504$-$2446}
The two images of this lensed quasar show noticeable variability (see Fig.~\ref{figures}). No correction for microlensing seems to be required. The final result is given with 10\% uncertainty.

\medskip\noindent
{\it J0628$-$7448}
Image B of this lensed quasar is very weak and noisy (see Fig.~\ref{figures}). Nevertheless, a prominent bump is visible in both images, which allowed us to obtain a time delay with an uncertainty of 9.3\%.
No correction for microlensing was applied. 

\begin{figure*}
   \centering
   \includegraphics[width=7.8cm]{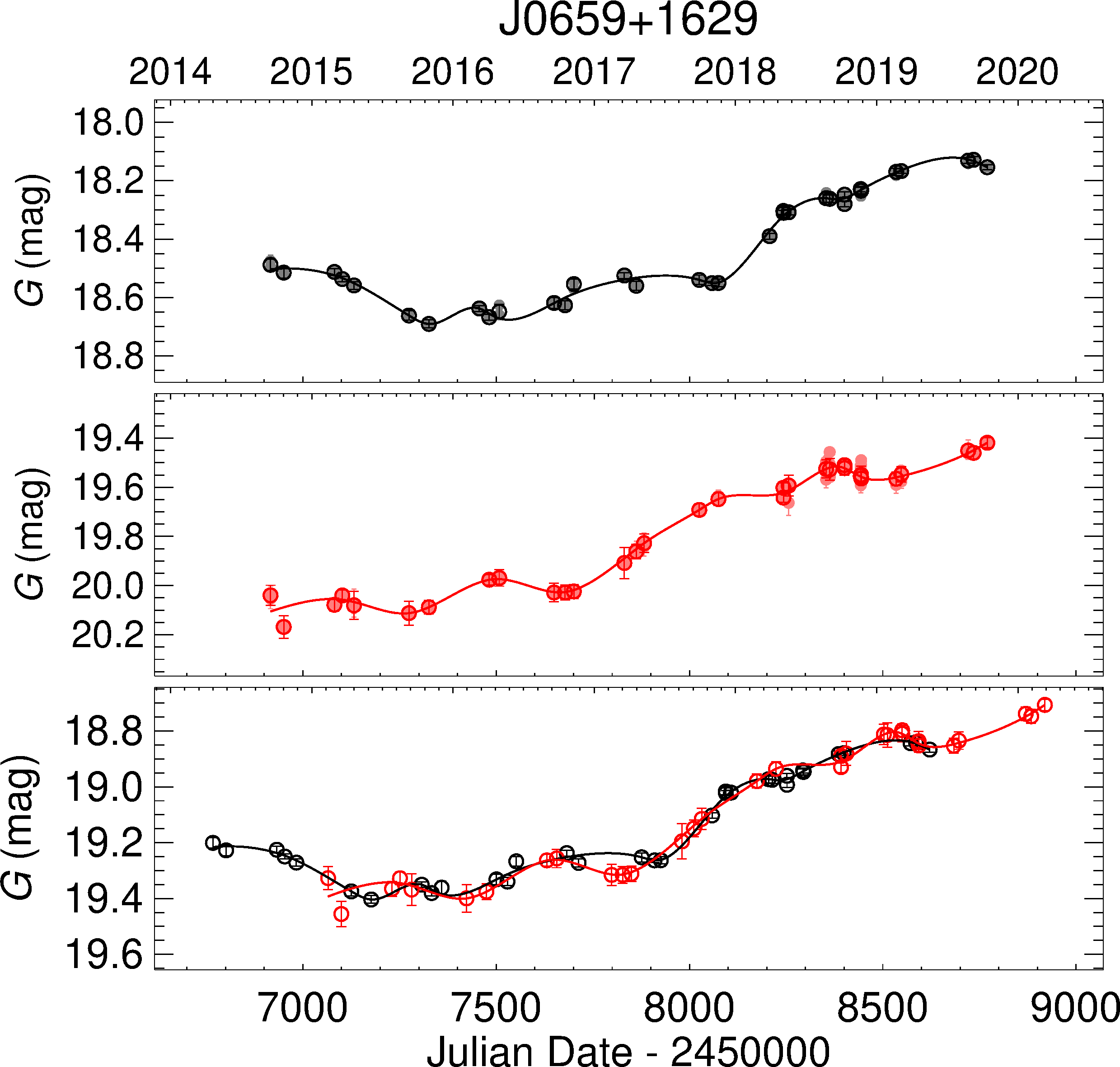}
   \includegraphics[width=7.5cm]{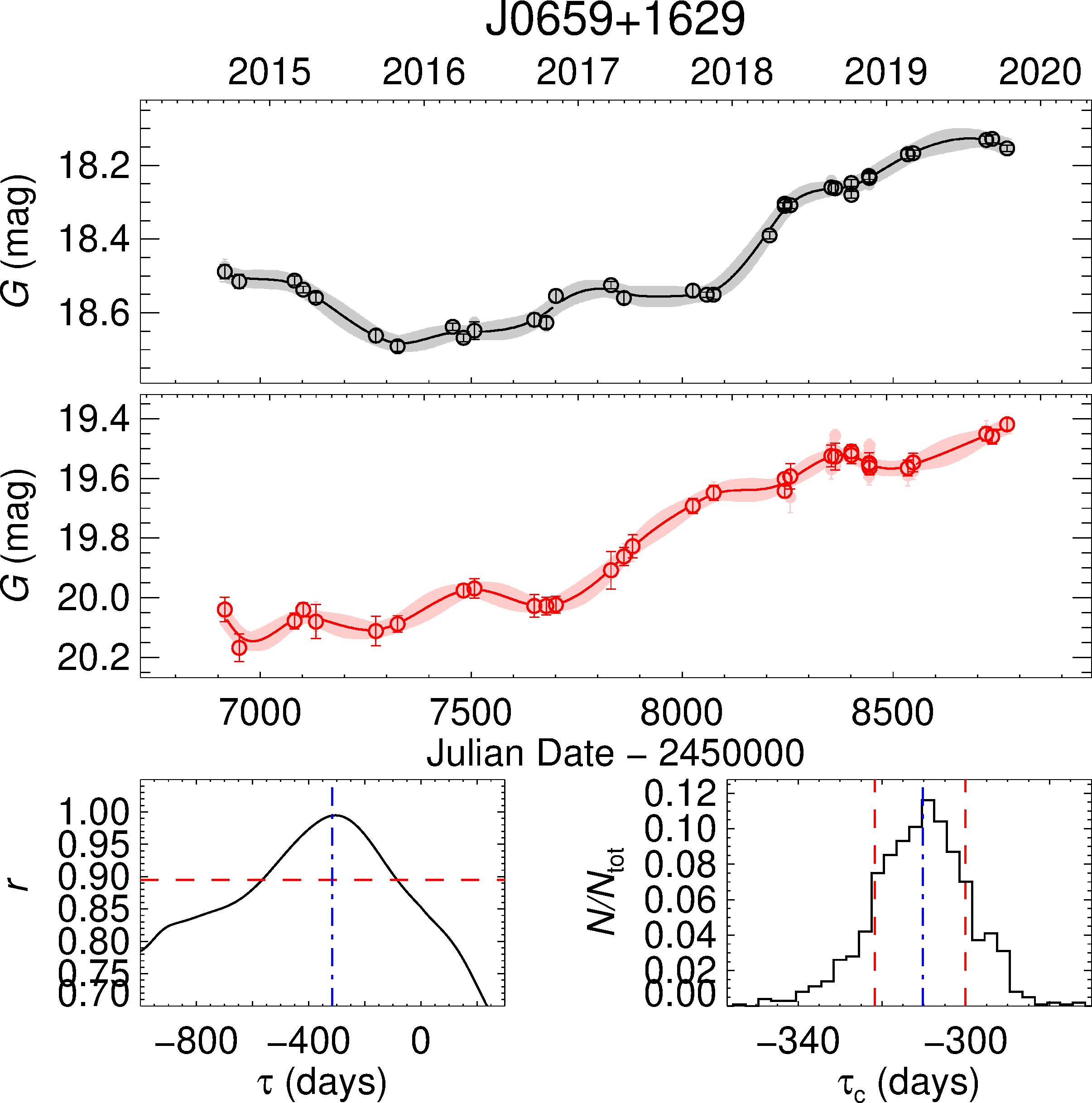}
   \caption{As in Fig.~\ref{figures} but for J0659+1629 and no microlensing correction.}
   \label{j0659}
\end{figure*}

\medskip\noindent
{\it J0659+1629}
Previous estimates of time delays in this quasar were attempted by \citet{dux2025}, who gave two possible solutions for each of the six image pairs. 
The \gaia-DR4 light curves of this quadruply-lensed quasar show a smooth behaviour (see Fig.~\ref{j0659}). 
This in particular affects the shape of the DCF between the GPR model predictions, which shows a large asymmetric bump. 
For this reason, we adopted a 90\% threshold for the calculation of the centroid instead of the usual 80\% value.
We could estimate a time delay of the A-C pair of about ten months with $\sim 5\%$ uncertainty. 
Our result (see Table~\ref{table:results}) is somewhat in between the values published by \citet{dux2025}.
As already noticed by these authors, Image B is affected by microlensing, so in order to analyse the B-C pair, we removed the long-term trend in the light curves with a polynomial of degree 3.
This resulted in a time delay of $(-323.4 \pm 10.0) \rm \, d$ for the B-C pair with Method 1, while the very low significance of the DCF peak (about 0.4) prevented us to derive an estimate with Method 2. The two values for the time lag obtained by \citet{dux2025} for this pair are $-277.0 \rm \, d$ and $-318.1 \rm \, d$.
Image D is undersampled in \gaia-DR4.

\begin{figure*}
   \centering
   \includegraphics[width=7.8cm]{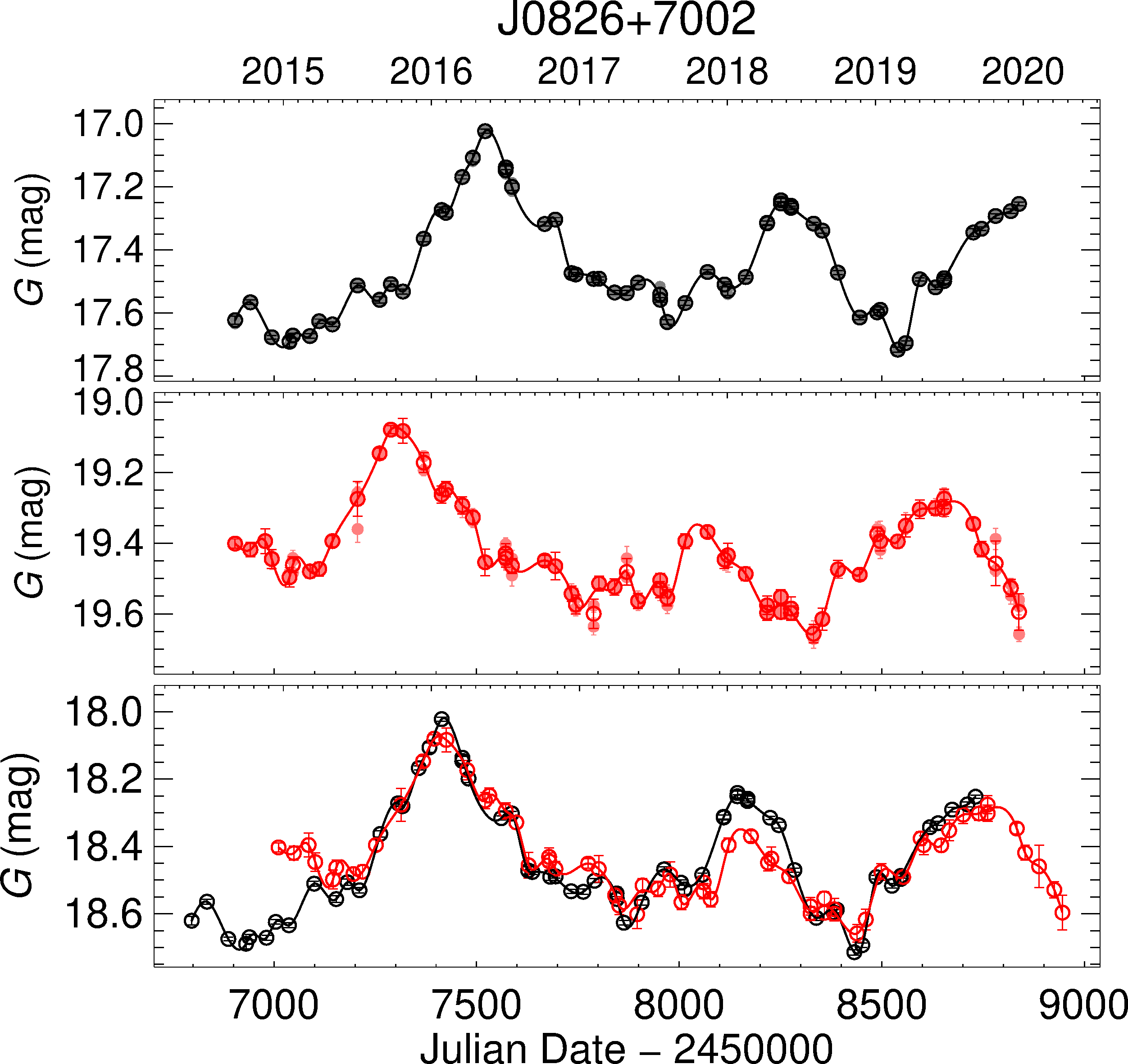}
   \includegraphics[width=7.5cm]{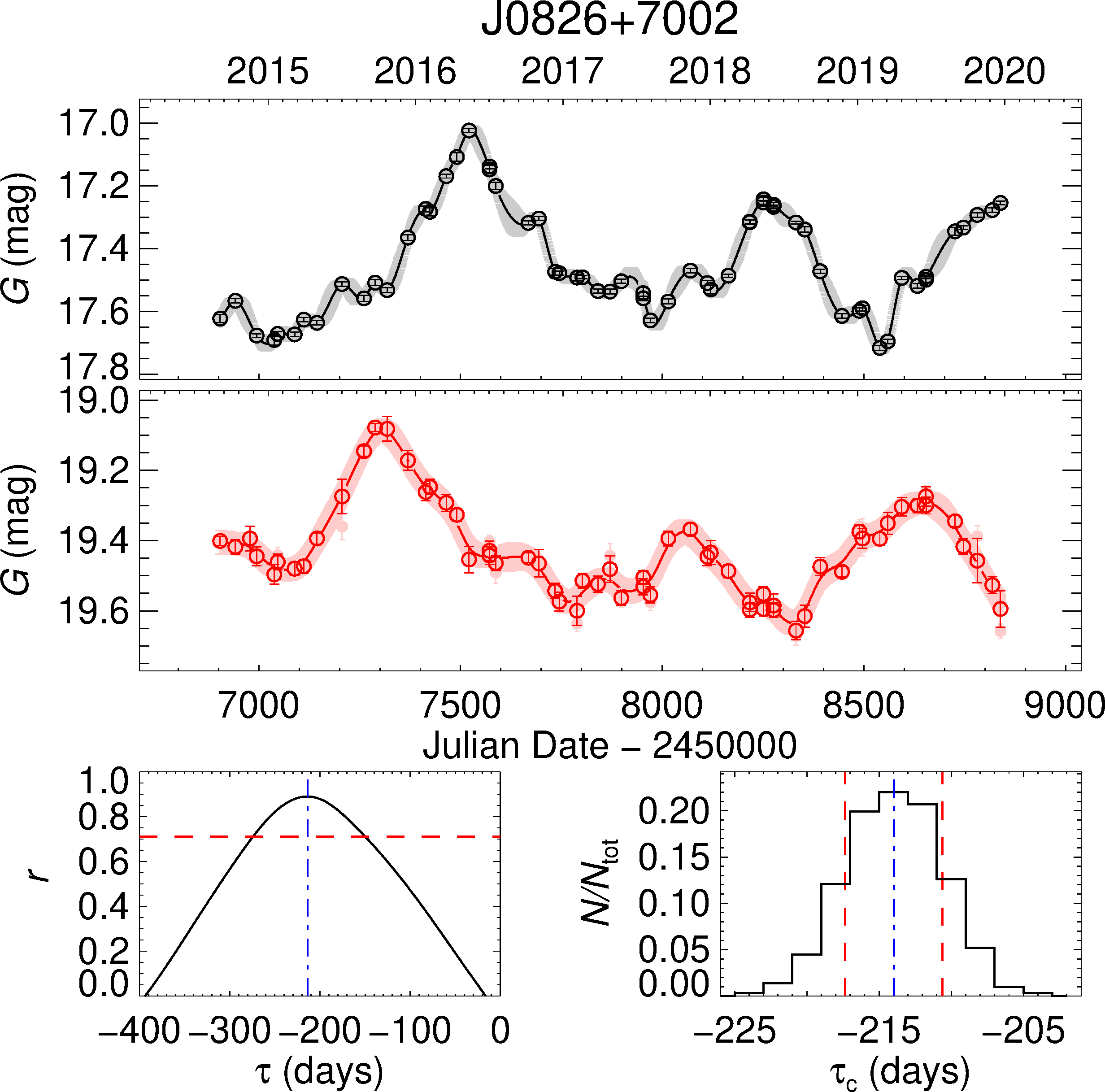}
   \caption{As in Fig.~\ref{figures} but for J0826+7002 and no microlensing correction.}
   \label{j0826}
\end{figure*}

\medskip\noindent
{\it J0826+7002}
The light curves of the two images of this lensed quasar show nice variability (see Fig.~\ref{j0826}). 
The results of Method 1 and 2 are in excellent agreement, and the final result has an uncertainty of only 1.8\%.

\medskip\noindent
{\it J0834$-$2933}
The magnitude difference between the two light curves of the images of this lensed quasar changes in time (see Fig.~\ref{figures}), so we applied a microlensing correction. The minimum dispersion of the time delay values in Method 1 was found when detrending the light curves with a parabolic fit. The application of the same choice in Method 2 leads to a time delay in excellent agreement with that obtained with Method 1. However, our conservative approach to estimate the error produces a $\sim 19\%$ uncertainty in the final value.

\begin{figure*}
   \centering
   \includegraphics[width=7.8cm]{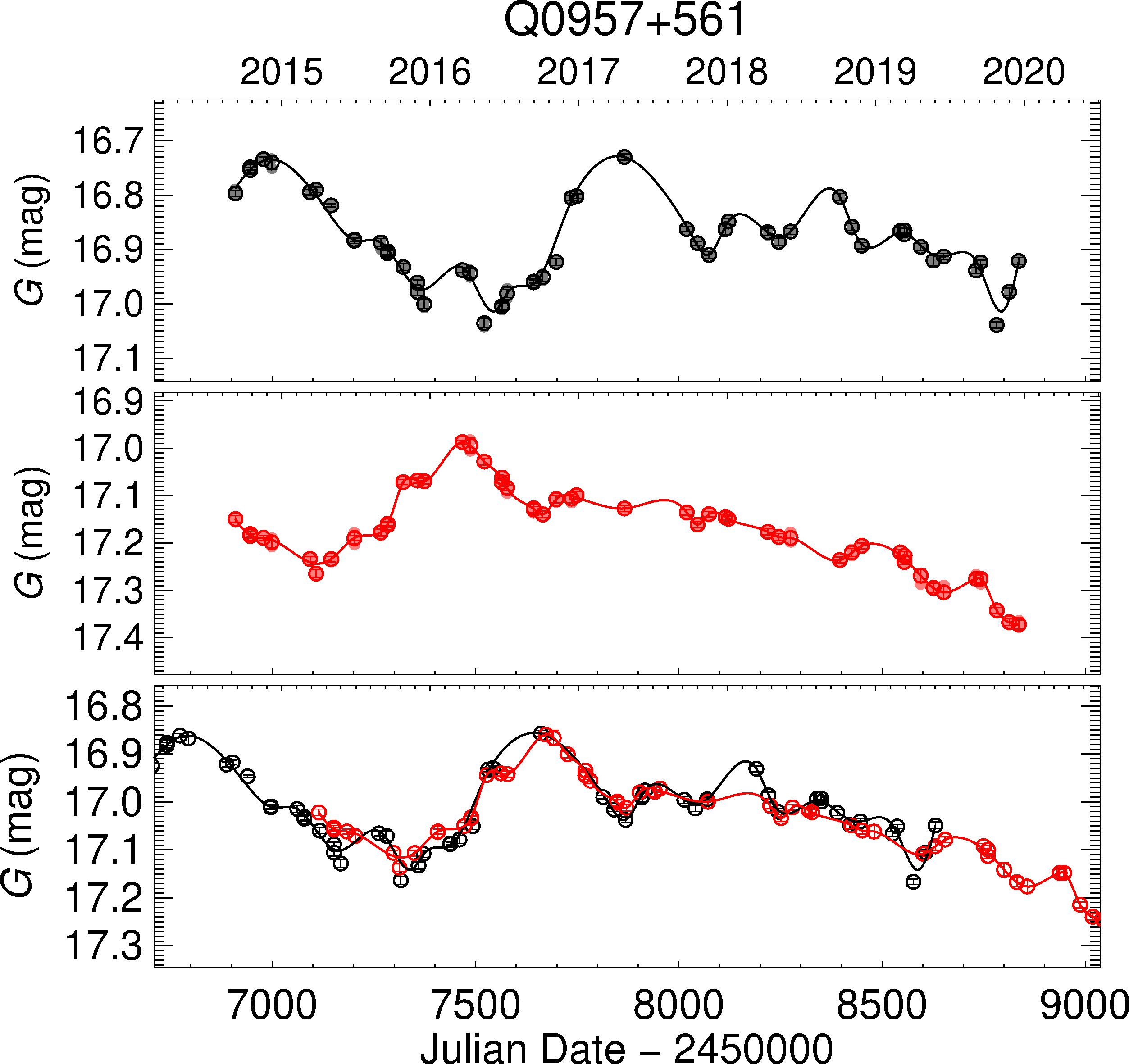}
   \includegraphics[width=7.5cm]{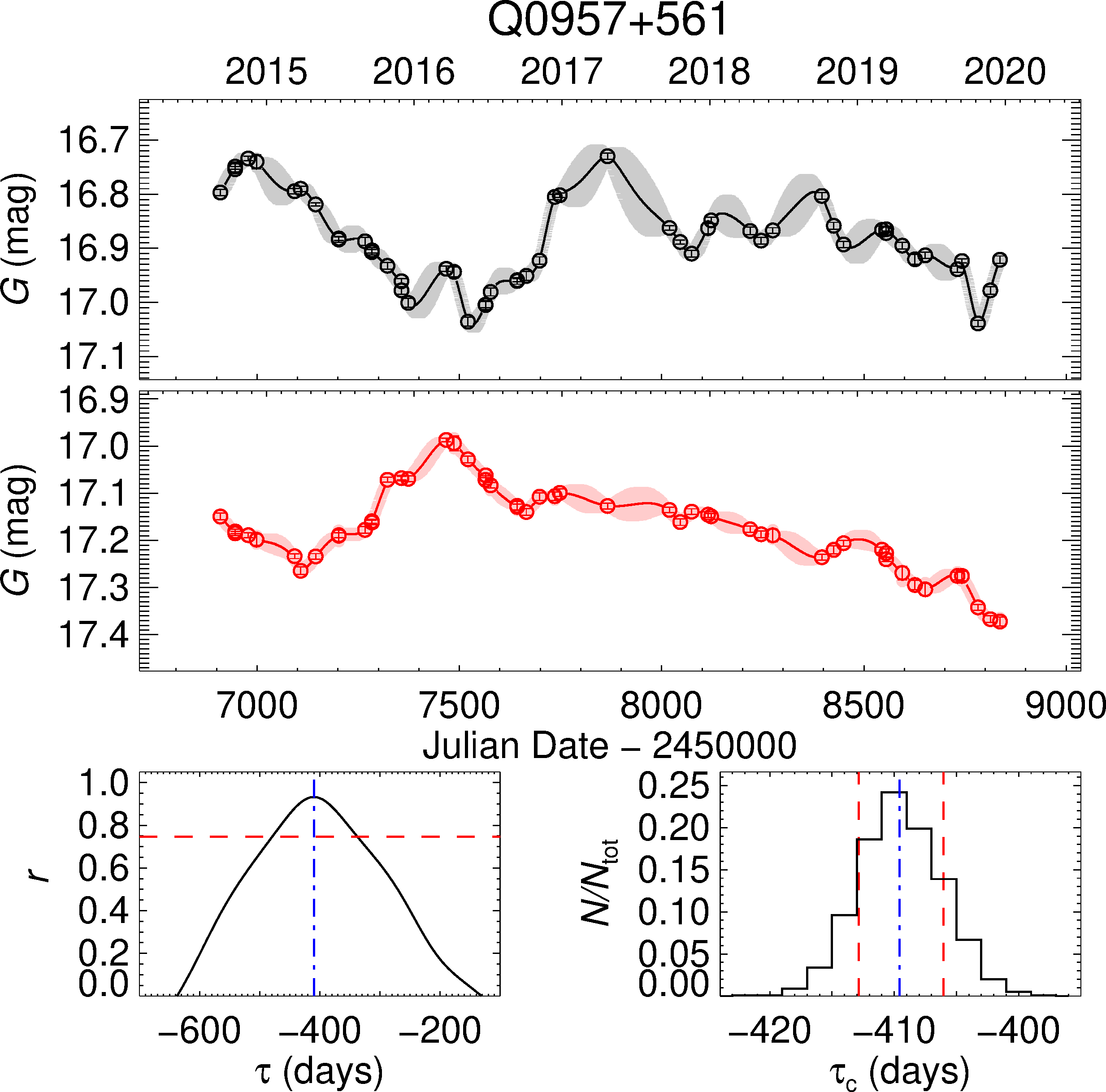}
   \caption{As in Fig.~\ref{figures} but for Q0957+561 and no microlensing correction.}
   \label{q0957}
\end{figure*}

\medskip\noindent
{\it Q0957+561}
The two images of this lensed quasar are relatively bright and show a long time delay (see Fig.~\ref{q0957}). There is no evidence of microlensing effects. The uncertainty in the final result is $\sim 1.1\%$. The value is in marginal agreement with that obtained by \citet{shalyapin2008}.

\begin{figure*}
   \centering
   \includegraphics[width=8cm]{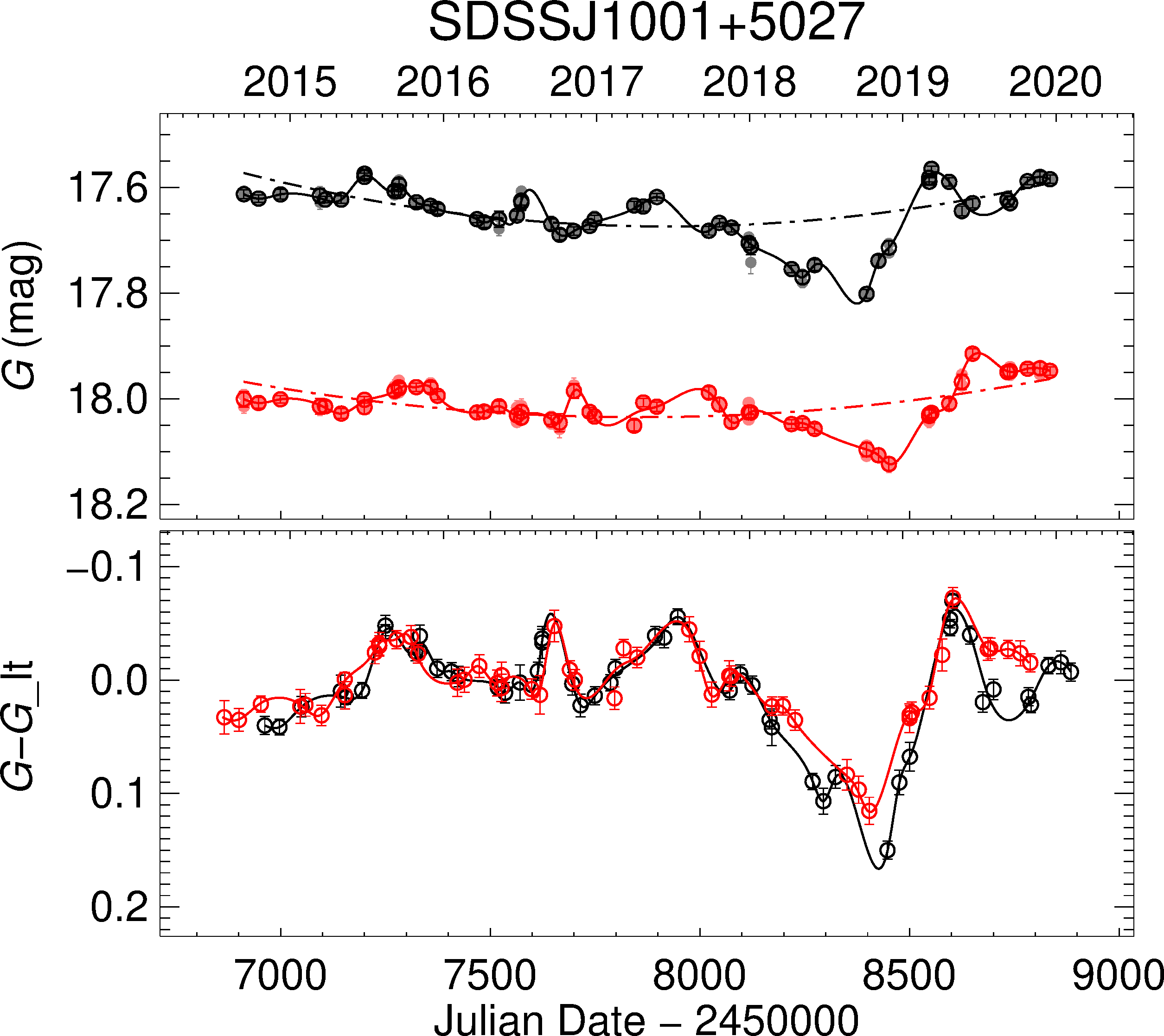}
   \includegraphics[width=7.7cm]{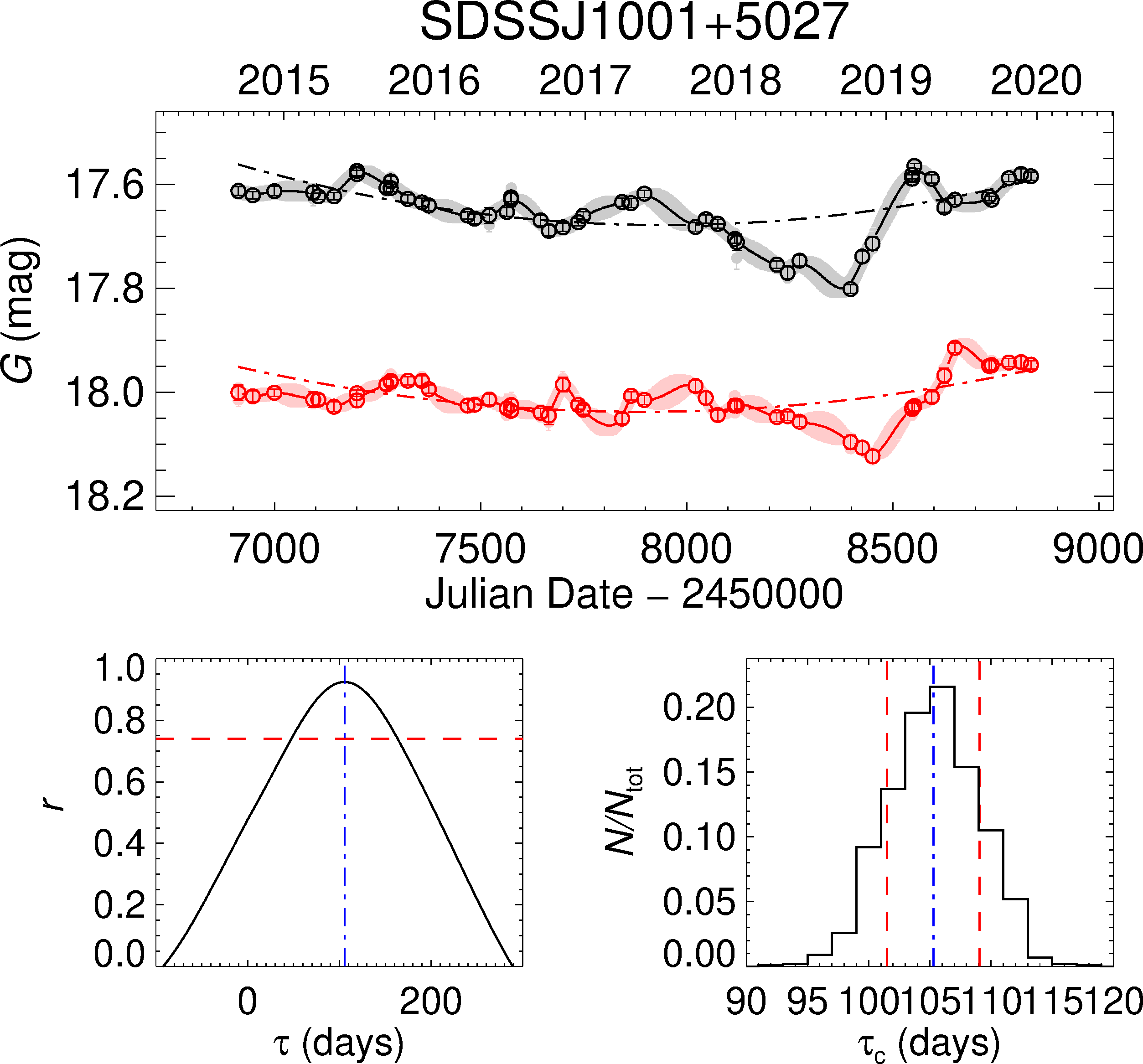}
   \caption{As in Fig.~\ref{figures} but for SDSSJ1001+5027 with microlensing correction.}
   \label{sdssj1001}
\end{figure*}

\medskip\noindent
{\it SDSSJ1001+5027}
The application of Method 1 to the images of this lensed quasar shows a clear trend in time of the difference between the matched light curves. 
Microlensing time scales for this source were estimated as $t_E = 17.88 \, \rm yr$ and $t_S=0.93 \, \rm yr$ by \citet{mosquera2011}.
We removed the long-term trend of each light curve using a polynomial of degree 2 (see Fig.~\ref{sdssj1001}).
   This leads to a time delay a few days longer than in the case the correction is not performed.
   Method 2 substantially confirms the result of Method 1: the cross-correlation between light curve interpolations gives a longer time delay when the microlensing correction is done. The final time delay has about 4.3\% uncertainty.
This lensed quasar has been extensively studied in the literature, where longer time delays are reported by \citet{aghamousa2017} and \citet{kumar2013}.
   As a check, we analysed the \citet{kumar2013} dataset with our Method 1, finding a time delay of $(122.6 \pm 3.0) \rm \, d$, in fair agreement with their results (see Table \ref{table:results}).
   Therefore, this is a case where the difference between our results and those obtained in the past may be due to the uncertainty in microlensing modelling. 

\begin{figure*}
   \centering
   \includegraphics[width=8cm]{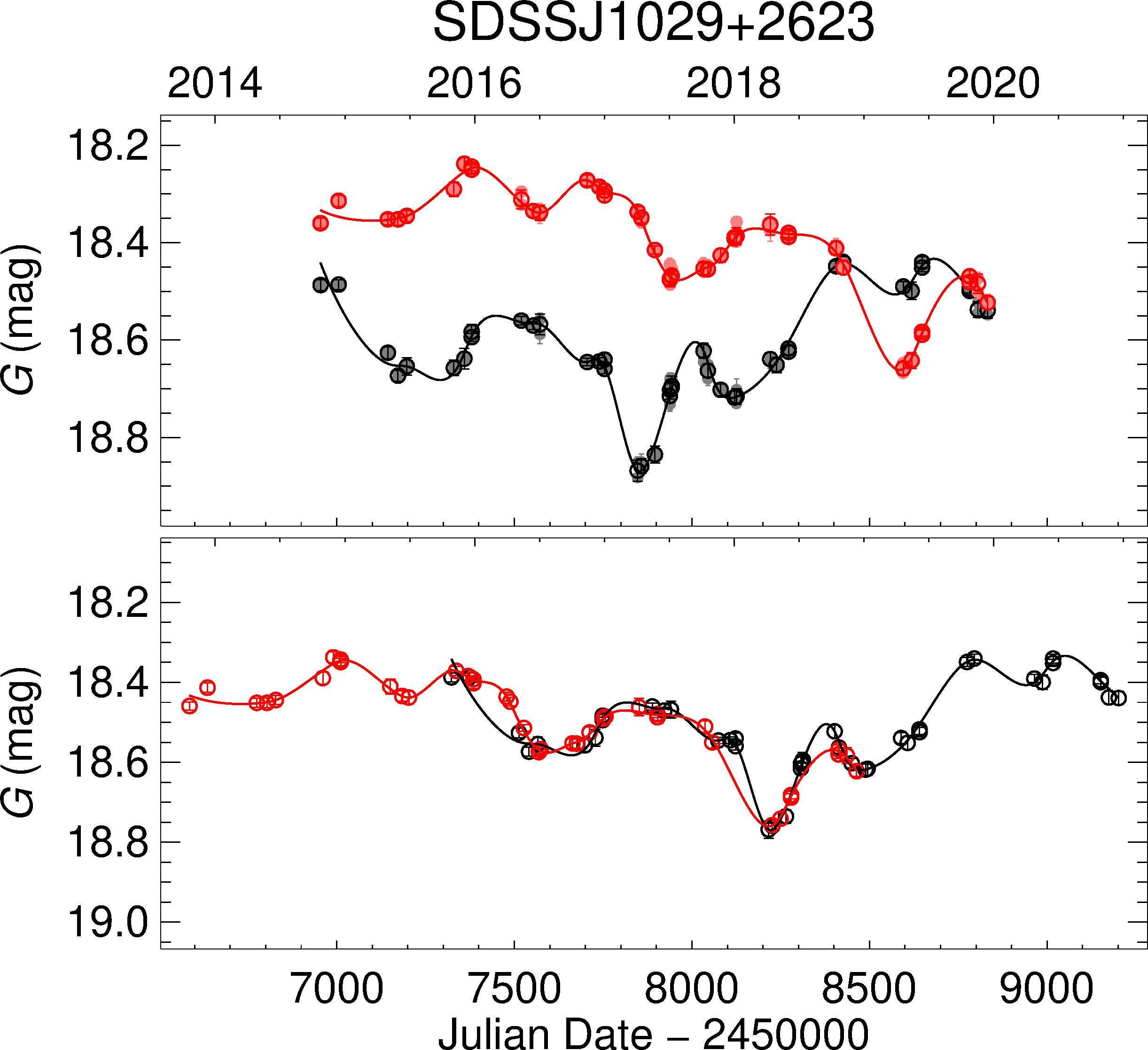}
   \includegraphics[width=7.7cm]{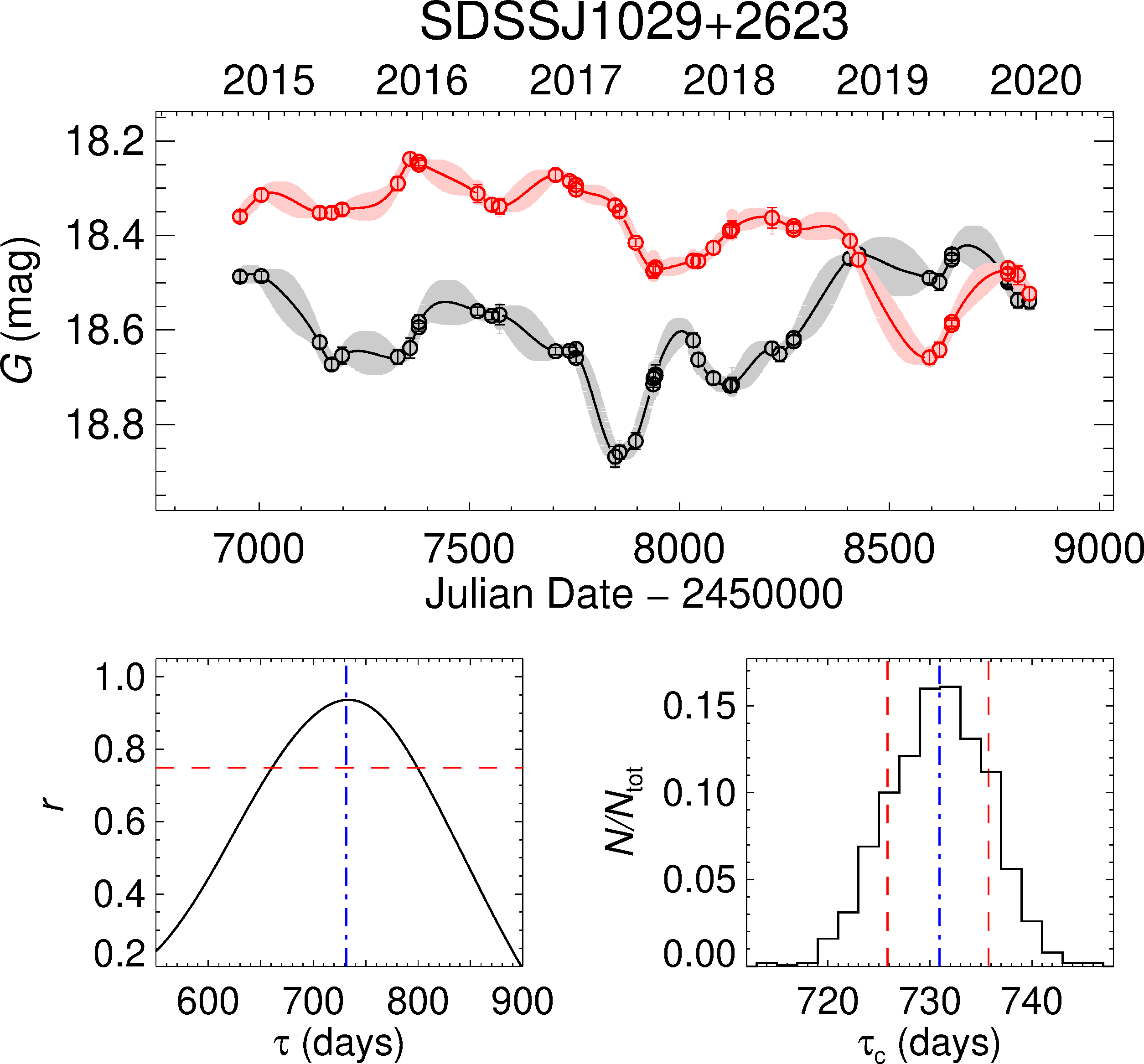}
   \caption{As in Fig.~\ref{figures} but for SDSSJ1029+2623 and no microlensing correction.}
   \label{sdssj1029}
\end{figure*}

\medskip\noindent
{\it SDSSJ1029+2623}
As shown in Fig.~\ref{sdssj1029}, the light curves of this lensed quasar show some noticeable variability features, in particular a $\sim 0.25$ mag dip, which allowed us to determine the very long time delay of about two years with less than 1\% uncertainty. Our result is in good agreement with that of \citet{fohlmeister2013}, based on observations in 2007-2012. 

\medskip\noindent
{\it SDSSJ1128+2402}
The light curve of image A of this lensed quasar includes only 27 daily-binned data points. However, the quasar shows some peculiar variability features (see Fig.~\ref{figures}) that led to a time delay estimate with about 17\% uncertainty.

\medskip\noindent
{\it 2M1134$-$2103}
This is a quadruply-lensed quasar with three bright images (A, B, C). Time delays for all pairs were estimated by \citet{millon2020b}. We could obtain consistent results between Method 1 and Method 2 for the B-C pair (A-C in \citealt{millon2020b}). Despite the short time delay of about one week, much shorter than the average sampling of the \gaia light curves, the very good photometry, together with the presence of several clear variability features (see Fig.~\ref{figures}), led to a time delay estimate with only $1.2 \rm \, d$ uncertainty ($\sim 17\%$) and good agreement with the literature results.

\begin{figure*}
   \centering
   \includegraphics[width=8cm]{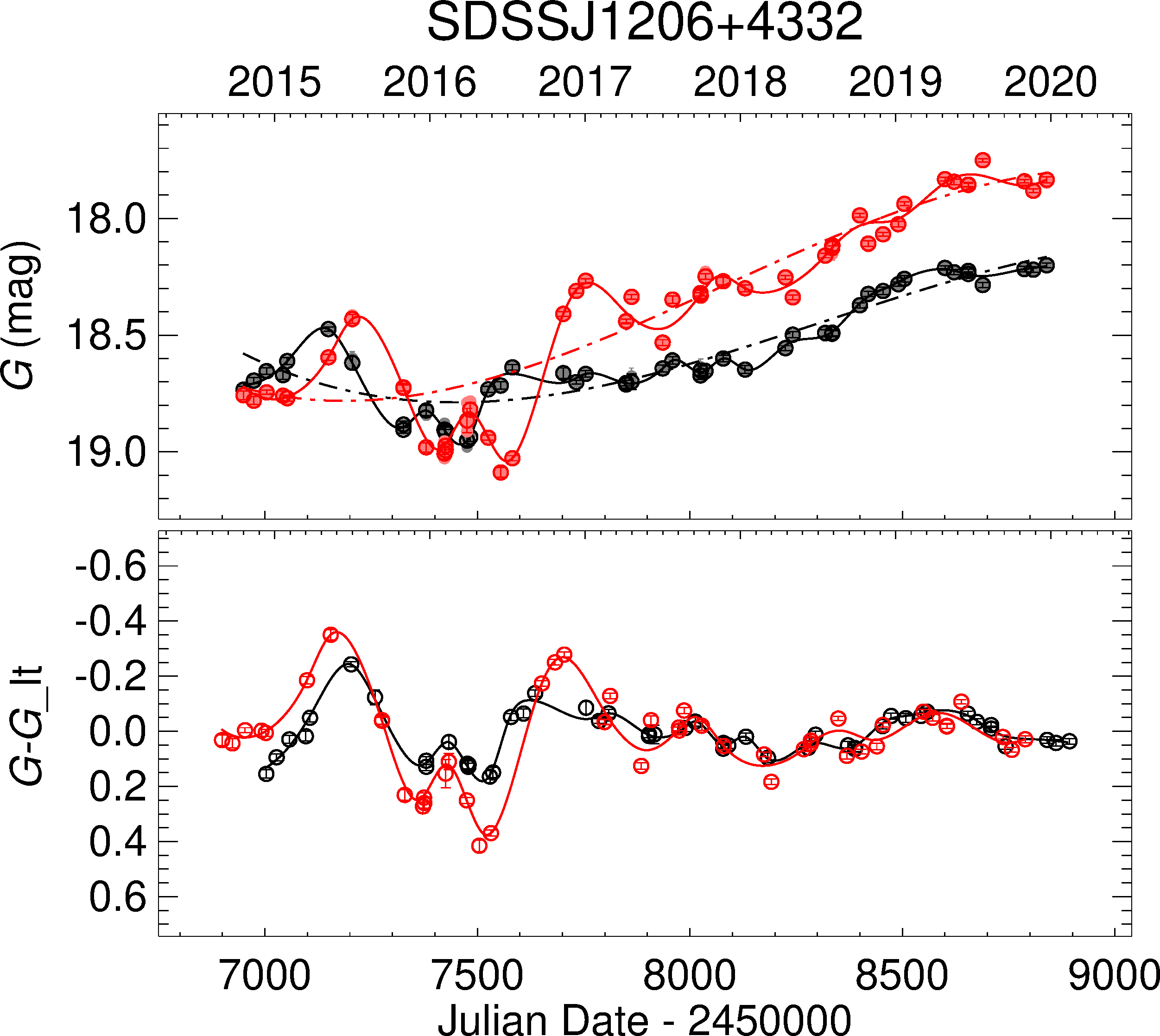}
   \includegraphics[width=7.7cm]{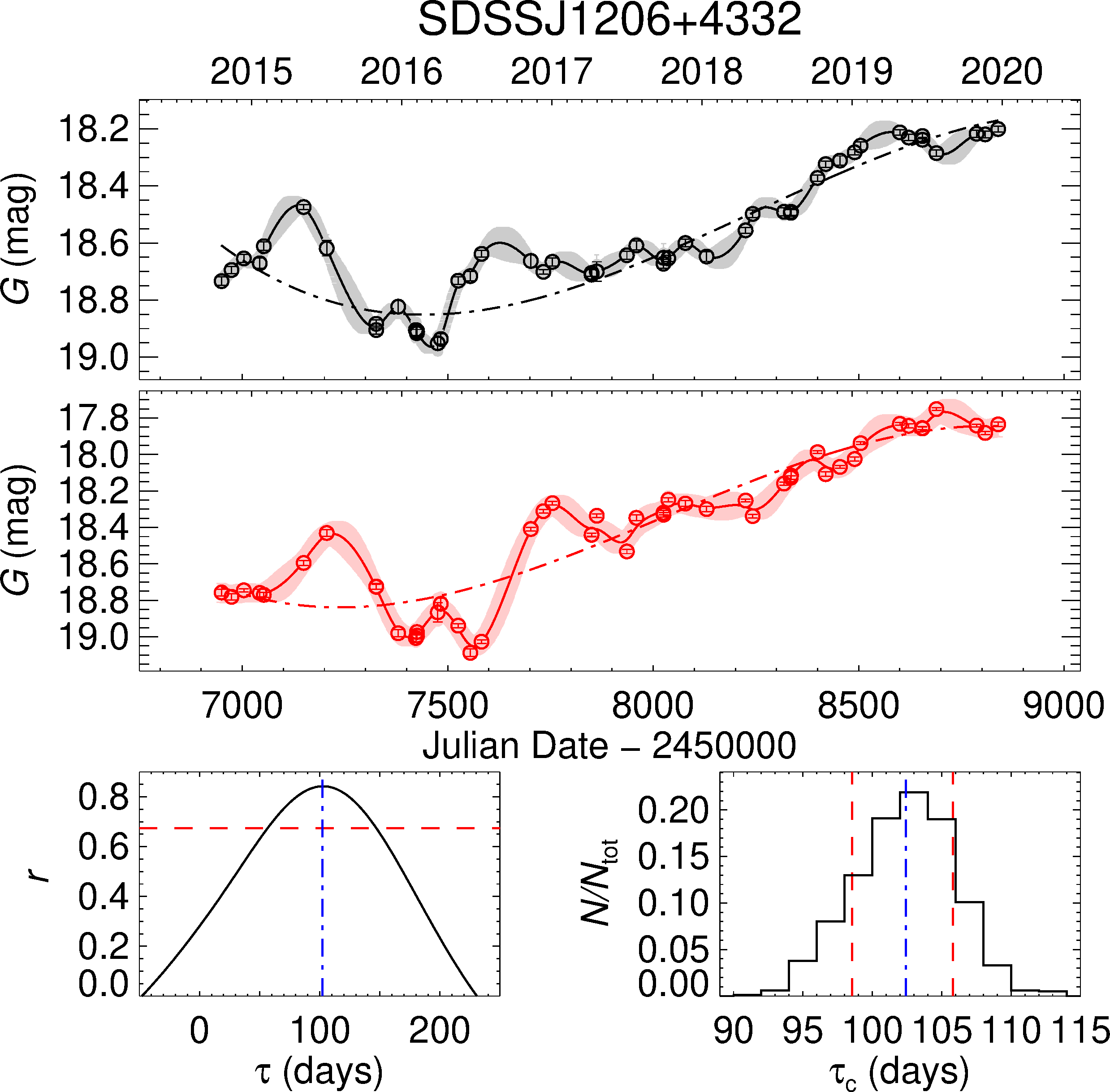}
   \caption{As in Fig.~\ref{figures} but for SDSSJ1206+4332 with microlensing correction.}
   \label{sdssj1206}
\end{figure*}

\medskip\noindent
{\it SDSSJ1206+4332}
Time delays between image A and B of this lensed quasar were estimated by \citet{paraficz2009} from 
observations performed in 2005--2007, and by \citet{eulaers2013} from data acquired at other telescopes
in 2005--2011. In the period covered by these past observations, image A was always brighter than image B. In contrast, in the period covered by \gaia and shown in Fig.~\ref{sdssj1206}, image A is very close to image B at the beginning and then becomes firmly fainter. Moreover, the variability amplitude of image B is 1.7 times larger than that of image A (see Table~\ref{table:lc}).
This behaviour suggests microlensing effects, whose time scales were estimated by \citet{mosquera2011} to be $t_E=17.83 \, \rm yr$ and $t_S=0.40 \, \rm yr$.
We removed the long-term trend from each light curve by means of a cubic polynomial.
Even if this microlensing correction cannot completely compensate for the different behaviour of image A and B, image B still showing wider magnitude oscillations (see Fig.~\ref{sdssj1206}), the results of Method 1 and Method 2 are very similar and our final time delay has a 3.4\% uncertainty and is in marginal agreement with that estimated by \citet{eulaers2013}.

\begin{figure*}
   \centering
   \includegraphics[width=7.8cm]{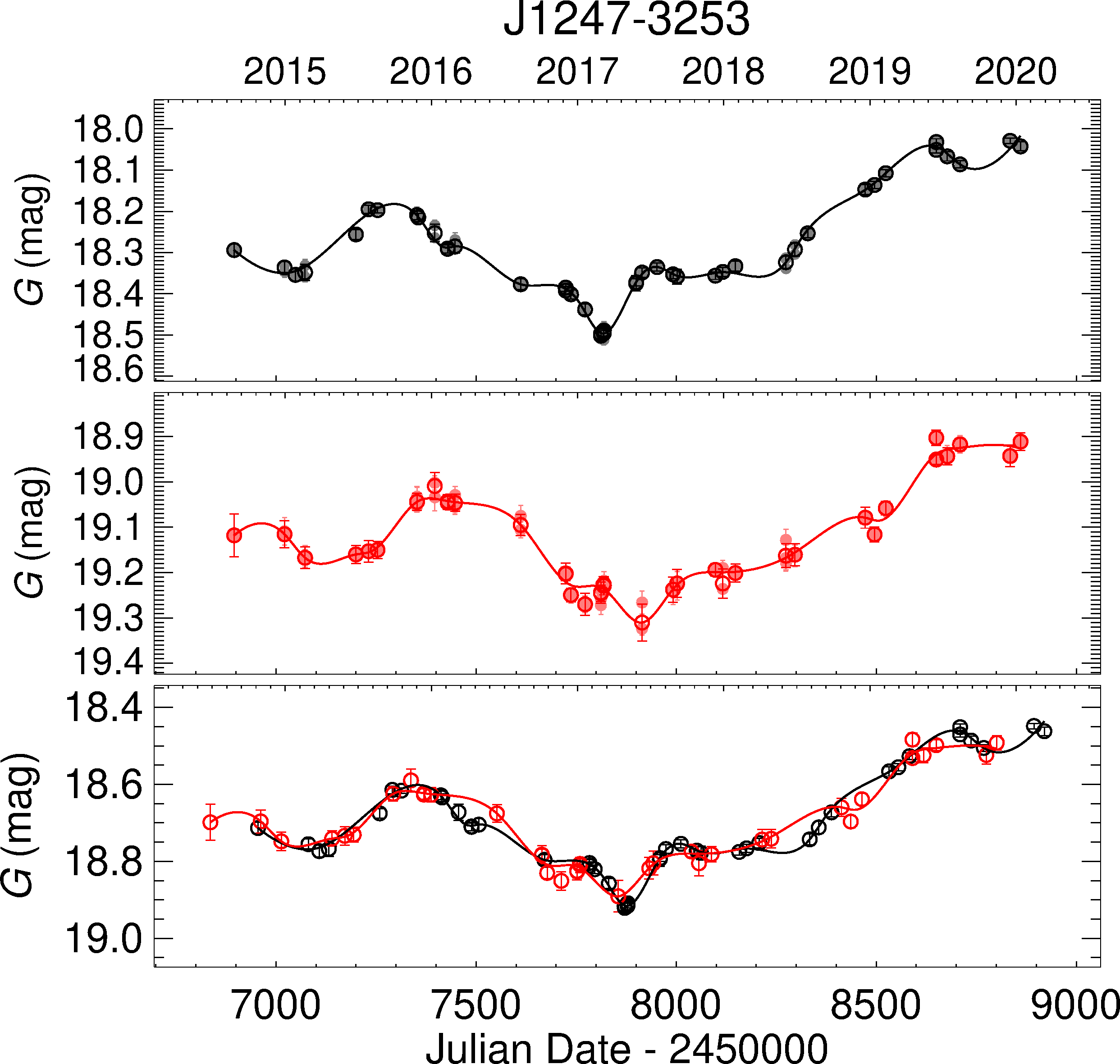}
   \includegraphics[width=7.5cm]{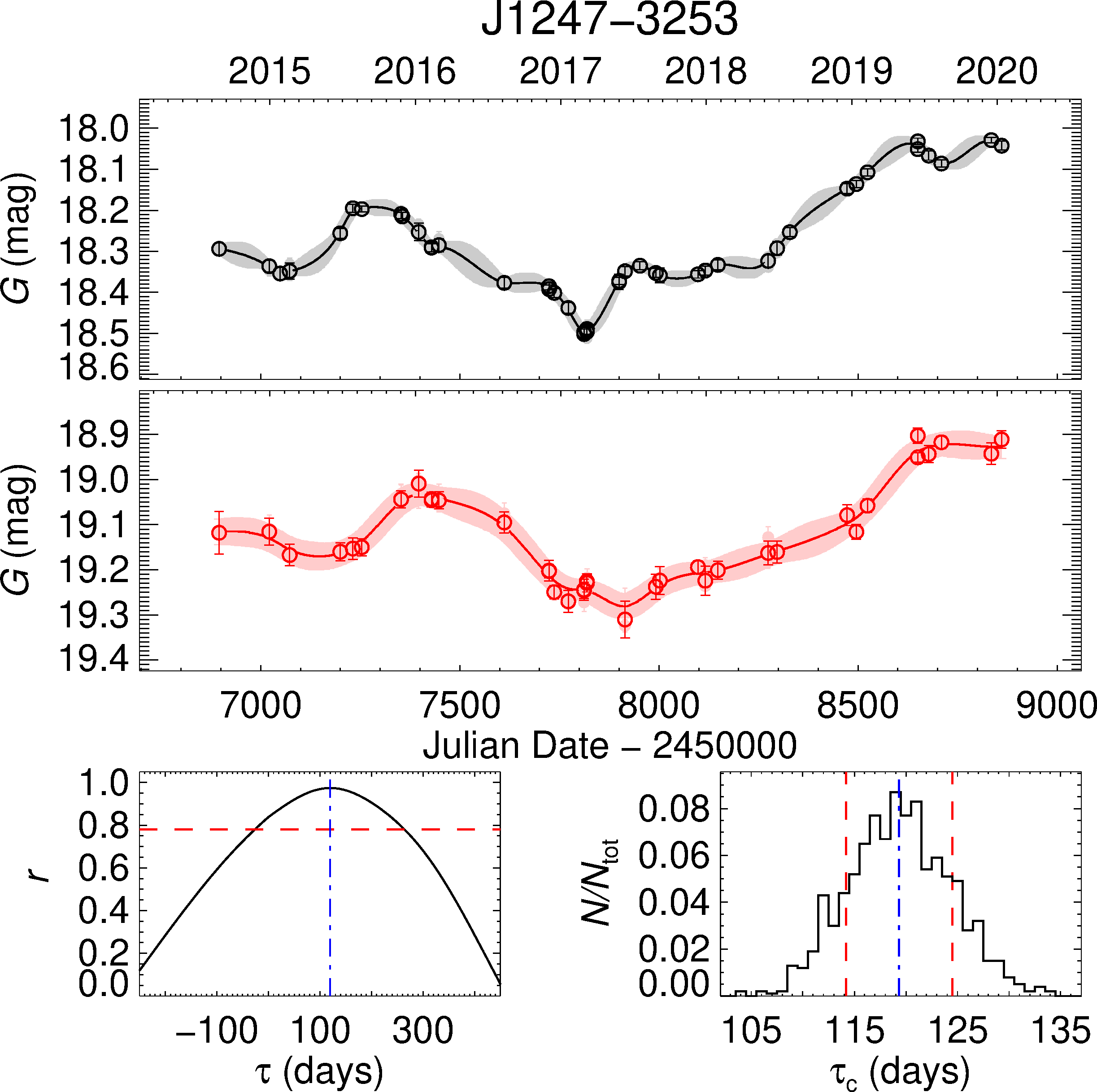}
   \caption{As in Fig.~\ref{figures} but for J1247$-$3253 and no microlensing correction.}
   \label{j1247}
\end{figure*}

\medskip\noindent
{\it J1247$-$3253}
The results of our analysis on the light curves of this lensed quasar are shown in Fig.~\ref{j1247}.
The values found with Method 1 and Method 2 are in excellent agreement and the final estimated time delay has an uncertainty of 3.8\%.

\medskip\noindent
{\it SDSSJ1330+3800}
The two images of this lensed quasar are very close in brightness, and the time delay is very short, much shorter than the average sampling interval of the \gaia light curves (see Fig.~\ref{figures}). 
Nevertheless, as in the case of 2M1134$-$2103, the strong variability of the source, together with the good observing coverage, allows us to estimate the time lag with only 1.2 d uncertainty (13\%).

\medskip\noindent
{\it SDSSJ1334+3315}
Fig.~\ref{figures} shows that the best match between the light curves of the two images of this lensed quasar displays some differences in magnitude that may be due to microlensing. However, light curve detrending with low-degree polynomials did not improve the results with respect to the case where no correction for microlensing was applied.  The final time delay estimate has  $\sim 13\%$ uncertainty.

\medskip\noindent
{\it SDSSJ1335+0118}
The two analysis methods applied to this lensed quasar (see Fig.~\ref{figures}) produce similar results. The final time delay estimate has $\sim 6.4\%$ uncertainty. Our value is in tension with the result of \citet{millon2020a}, who analysed optical data over 13 observing seasons. Their sampling is superior, but the image B data are rather noisy.

\begin{figure*}
   \centering
   \includegraphics[width=7.8cm]{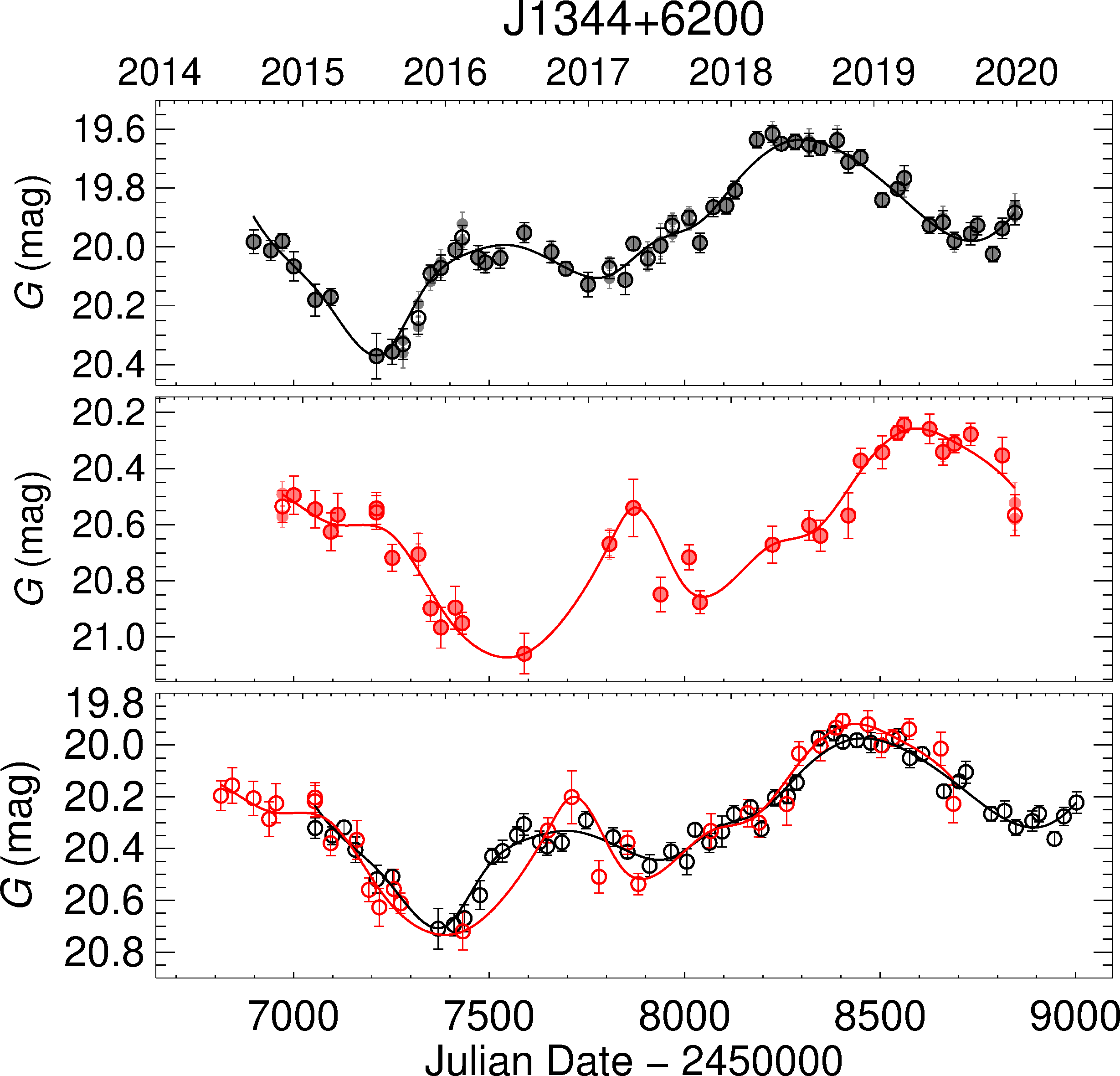}
   \includegraphics[width=7.5cm]{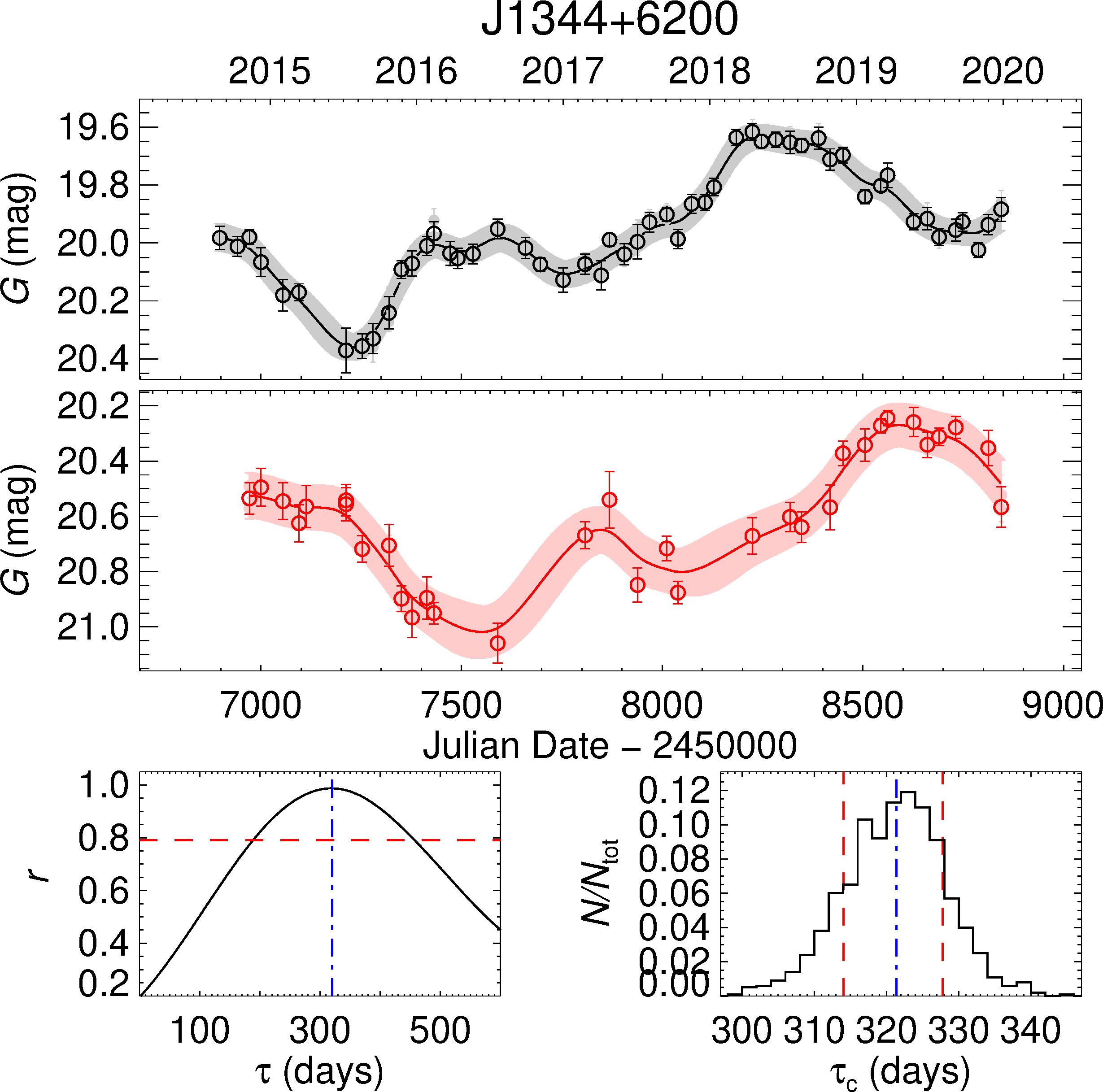}   
   \caption{As in Fig.~\ref{figures} but for J1344+6200 and no microlensing correction.}
   \label{sdssj1344}
\end{figure*}

\medskip\noindent
{\it J1344+6200}
The central part of the light curve of image B of this lensed quasar is undersampled with respect to image A, so both the smooth spline adopted in Method 1 and the GPR model in Method 2 result in a narrower bump than the corresponding feature in image A (see Fig.~\ref{sdssj1344}). However, the rest of the light curves produce a fair match and the results of Method 1 and Method 2 are in reasonable agreement. Because of the long time delay, the uncertainty in the final result is only about 2.4\%.

\begin{figure*}
   \centering
   \includegraphics[width=7.8cm]{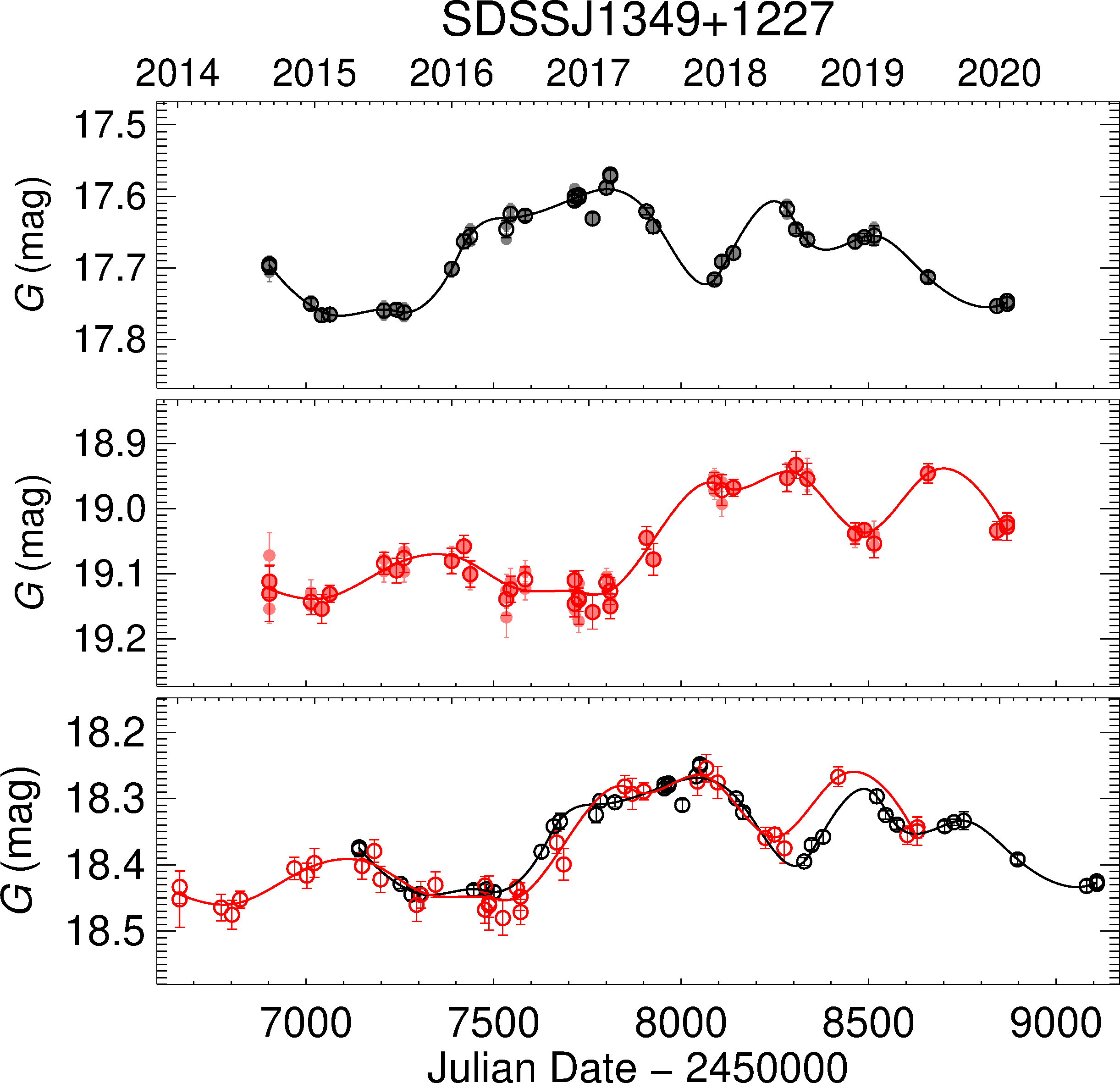}
   \includegraphics[width=7.5cm]{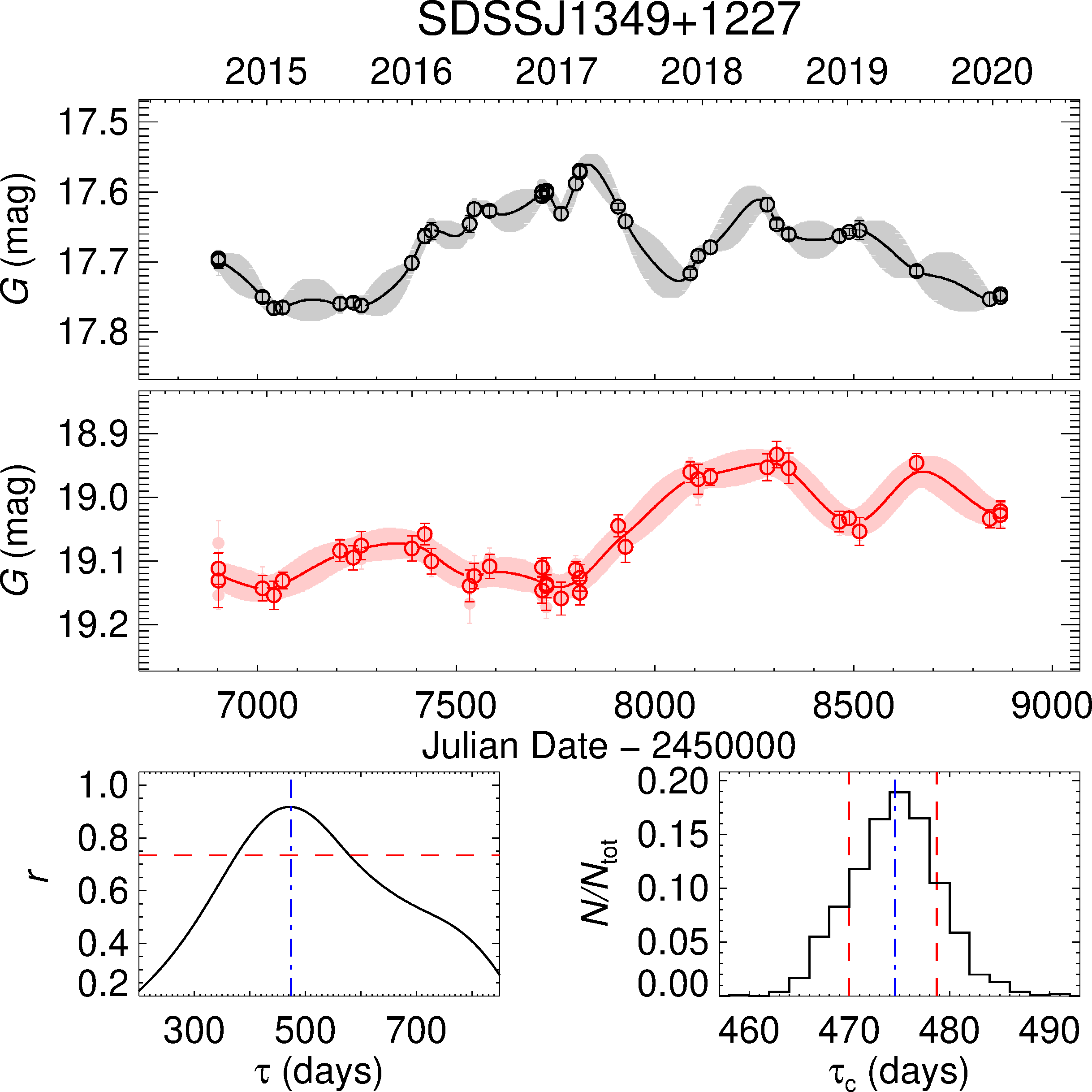}
   \caption{As in Fig.~\ref{figures} but for SDSSJ1349+1227 and no microlensing correction.}
   \label{sdssj1349}
\end{figure*}

\medskip\noindent
{\it SDSSJ1349+1227}
The \gaia light curves of the two images of this lensed quasar show peculiar variability features (see Fig.~\ref{sdssj1349}) that allowed us to estimate the long time delay with an uncertainty of 1.7\%. 

\medskip\noindent
{\it SDSSJ1433+6007}
This quadruply-lensed quasar was recently used by \citet{sheu2026a} to estimate the Hubble constant, finding $H_0=73.2^{+4.8}_{-4.7} \, \rm km \, s^{-1} \, Mpc^{-1}$.
They analysed the pairs A-B, A-C, and A-D, applying a small microlensing correction to images A, B, and C, and a strong correction to image D. 
We obtained time delay estimates for the first two pairs that are a bit longer, but in good agreement with their values without the need of light curve detrending (see Fig.~\ref{figures}). The uncertainty is $\sim 9.0\%$ for A-B and $\sim 13\%$ for A-C.
We note that adopting our time delays would imply a small reduction in the $H_0$ value.

\medskip\noindent
{\it SDSSJ1442+4055}
The lensed images of this quasar do not seem to be affected by microlensing (see Fig.~\ref{figures}). The results of Method 1 and 2 are in excellent agreement between them and the final result is given with 6.9\% uncertainty. 
Our value is in fair agreement with the time delay estimated by \citet{shalyapin2008}.

\medskip\noindent
{\it SDSSJ1455+1447}
The results of our analysis on the images of this lensed quasar are presented in Fig.~\ref{figures}. We obtained slightly better results
when applying a linear detrending to the light curves to correct for microlensing effects.
\citet{mosquera2011} estimated microlensing time scales of $t_E=20.16 \, \rm yr$ and $t_S=0.53 \, \rm yr $ for this source.
Our final time delay, which is given with 10\% uncertainty, is in agreement with those of \citet{meyer2023} and \citet{millon2020a}.

\begin{figure*}
   \centering
   \includegraphics[width=8cm]{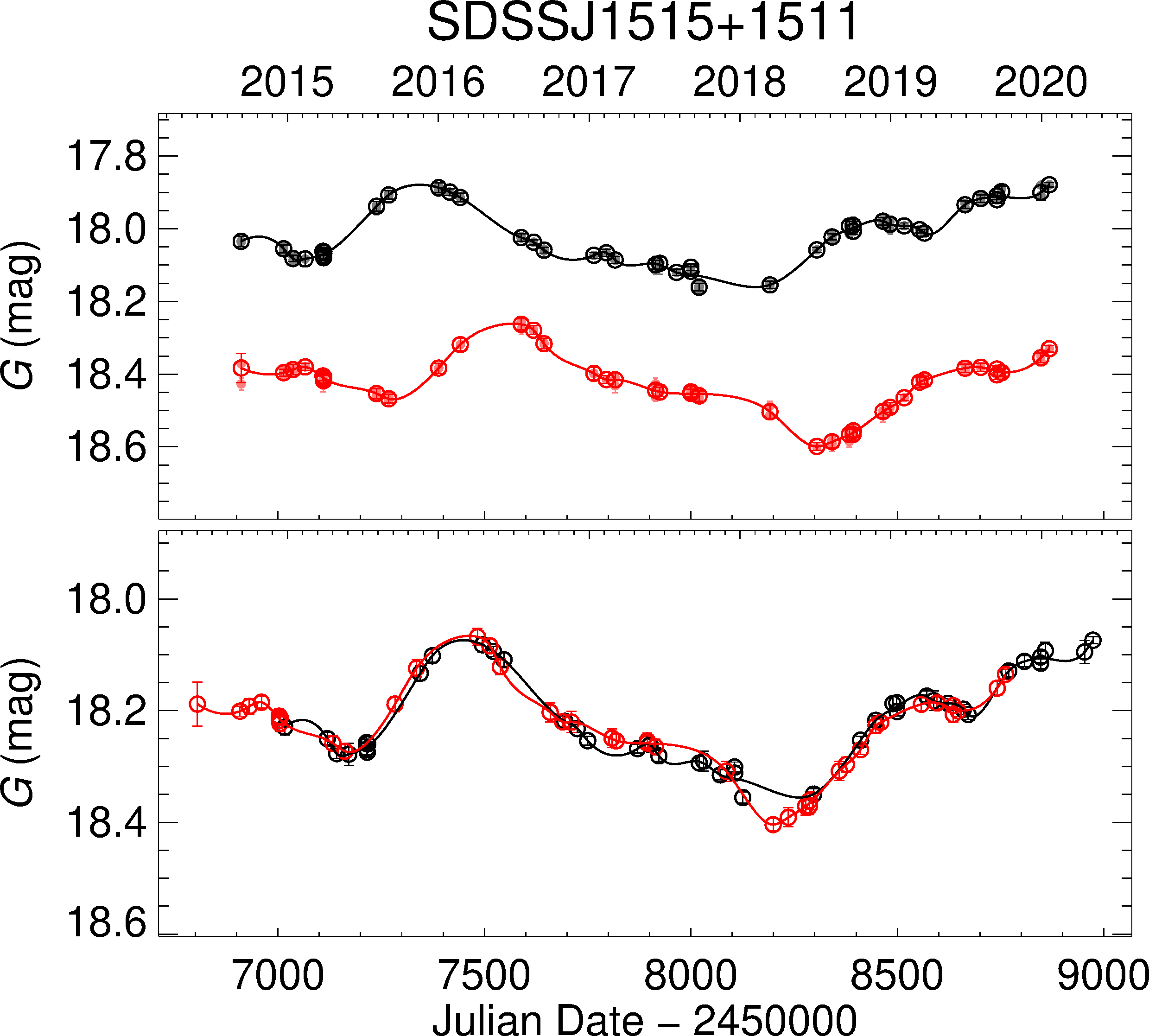}
   \includegraphics[width=7.7cm]{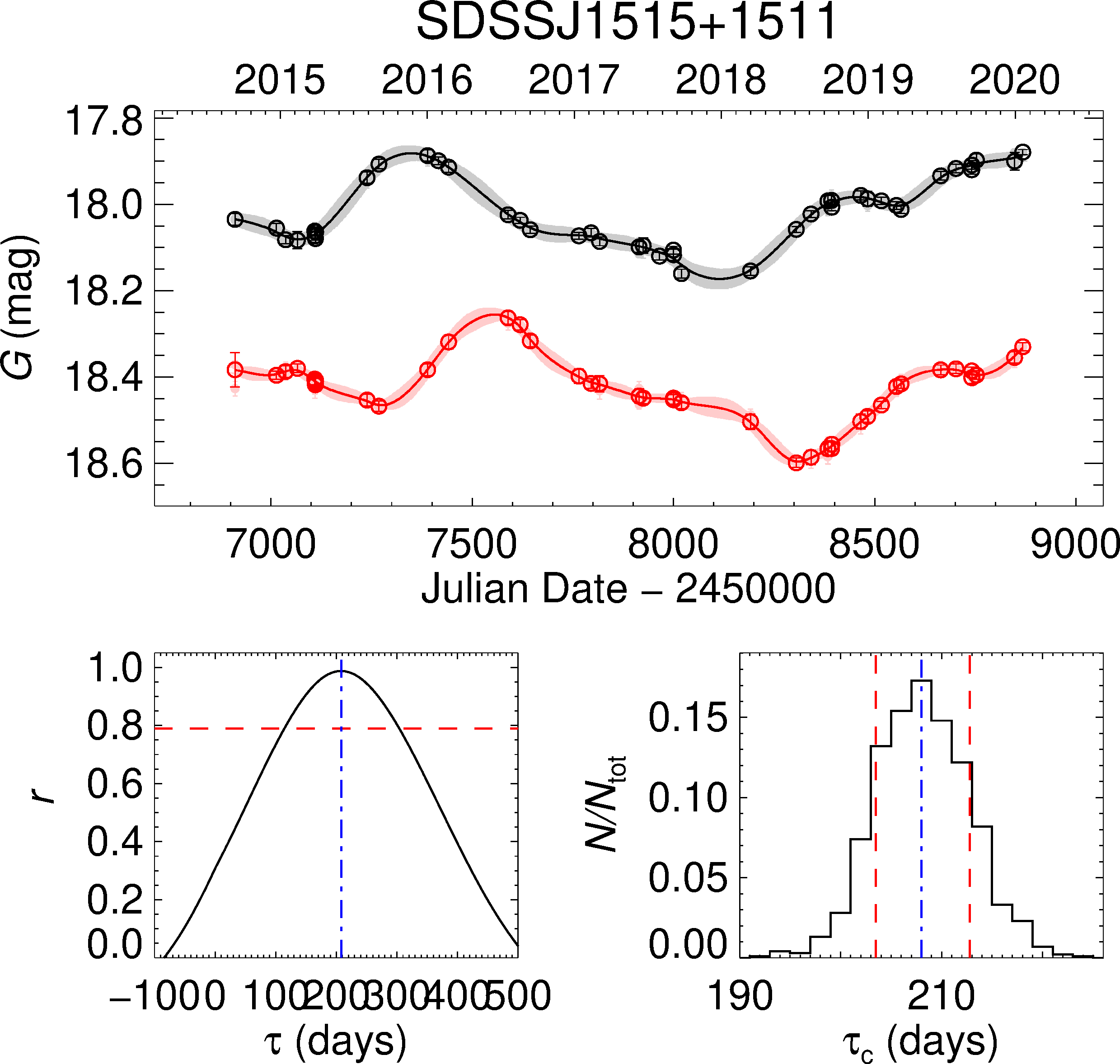}
   \caption{As in Fig.~\ref{figures} but for SDSSJ1515+1511 and no microlensing correction.}
   \label{sdssj1515}
\end{figure*}

\medskip\noindent
{\it SDSSJ1515+1511}
The two images of this lensed quasar have similar brightness and smooth variability behaviour (see Fig.~\ref{sdssj1515}).
No correction for microlensing was needed. 
The $\sim 7$ month time delay was obtained with 2.4\% uncertainty. 
Our result is in good agreement with those of \citet{millon2020a} and \citet{shalyapin2017}.

\begin{figure*}
   \centering
   \includegraphics[width=7.8cm]{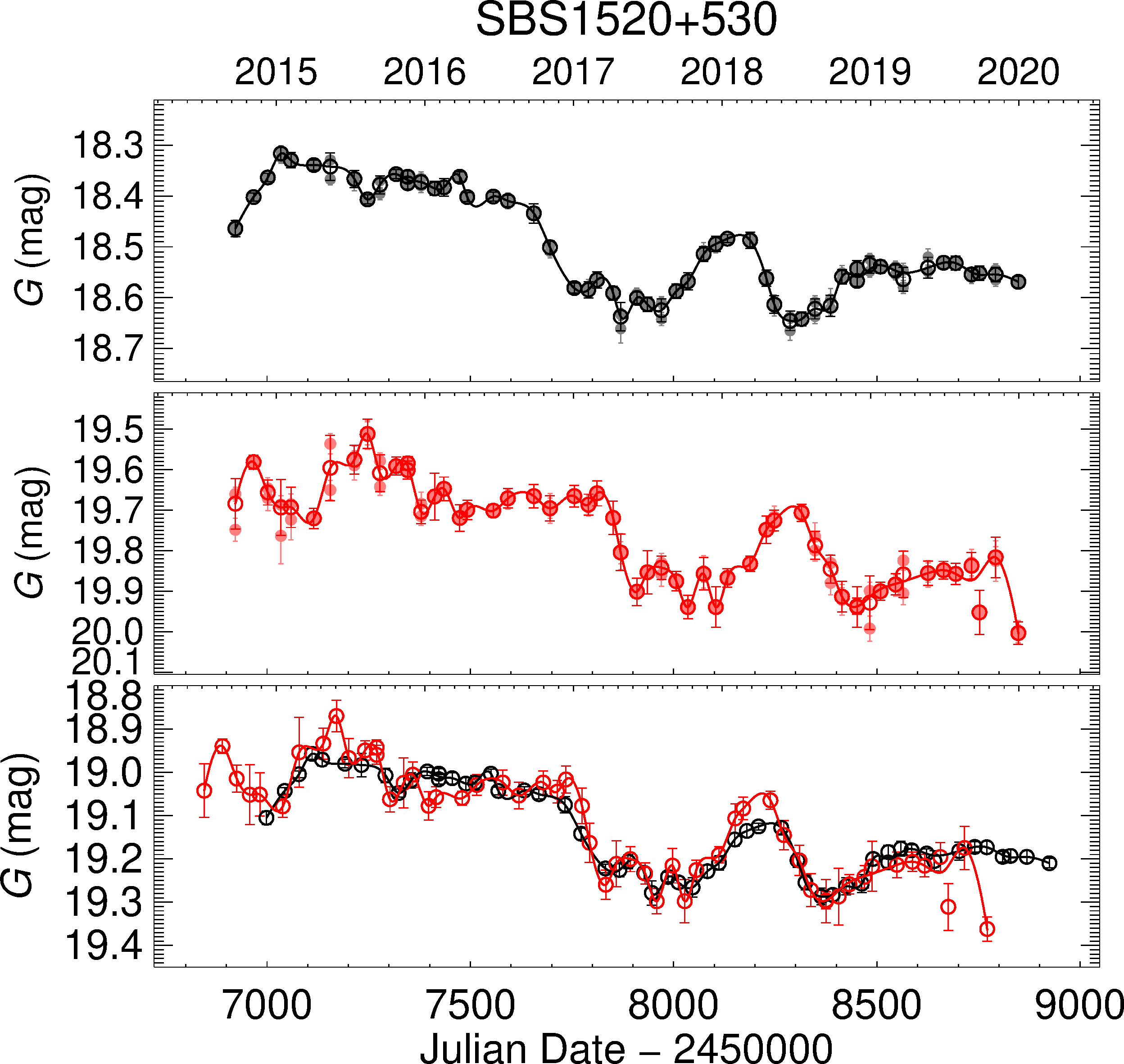}
   \includegraphics[width=7.5cm]{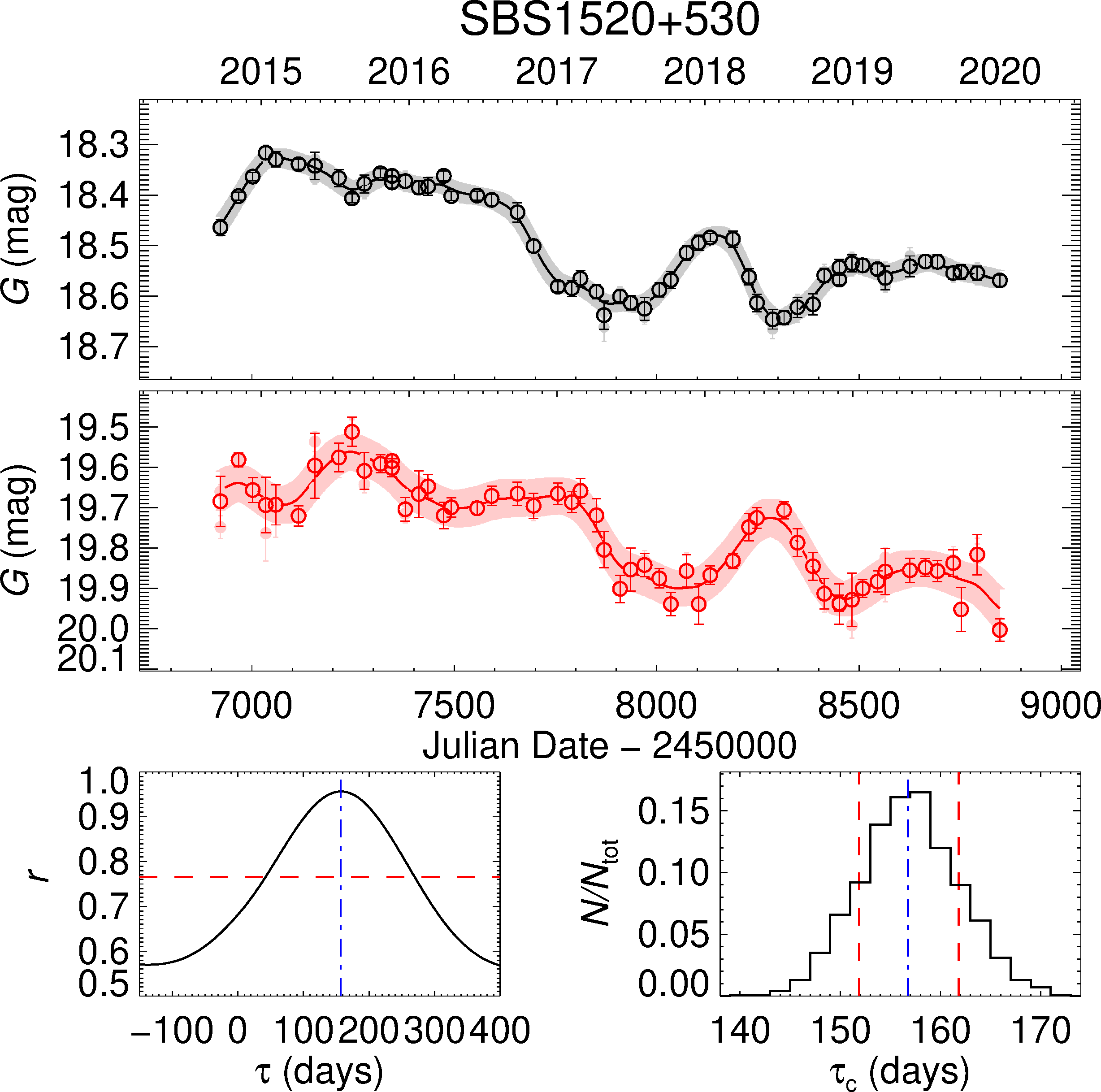}
   \caption{As in Fig.~\ref{figures} but for SBS1520+530 and no microlensing correction.}
   \label{sbs1520}
\end{figure*}

\medskip\noindent
{\it SBS1520+530}
The light curves of the two images of this lensed quasar are characterised by a smooth behaviour (see Fig.~\ref{sbs1520}).
Nevertheless, they show distinctive variability features: a plateau followed by a dip, a bump, and a second dip. Notwithstanding some noise in the image B data, we could estimate the time delay with 2.8\% uncertainty.
Our results indicate a longer time delay compared to previous works.
Two different datasets have been analysed in the literature, published by \citet{burud2002b} and \citet{gaynullina2005}.
\citet{burud2002b} analysed data in the $R$ band acquired in 1999-2001 and found a time delay of $(130 \pm 3) \, \rm d$. 
\citet{gaynullina2005} analysed data in the $R$ band in 2003--2004. These authors estimated a time lag compatible with that by \citet{burud2002b}. The results by \citet{eulaers2011} are based on the data by \citet{burud2002b}, but they found a shorter delay (see Table~\ref{table:results}).
We tested our Method 1 on the same datasets.
When considering the \citet{burud2002b} light curves, we found a time delay of $(125.1 \pm 4.0) \rm \, d$, in agreement with \cite{eulaers2011}.
In the case of the \citet{gaynullina2005} data, we found a much larger and uncertain time delay of $(140.3 \pm 7.0) \rm \, d$, but we note that when shifted in time by this lag, the two light curves have a small overlap because of the seasonal gap.
When we applied Method 1 to the ensemble of the \citet{burud2002b} and \citet{gaynullina2005} datasets, we found a time delay of $(127.1 \pm 2.6) \rm \, d$, which covers all the literature results within errors.
These checks rule out the possibility that the difference between our results on the \gaia data and those in literature are due to the difference in the applied methods. 
The disagreement is likely to be attributed to microlensing. Indeed, the mag difference between the two light curves has increased in time, from 0.69 in \citet{burud2002b}, to 0.83 in \citet{gaynullina2005}, to 1.26 in \gaia. The much larger value in the case of \gaia cannot be accounted for by the different observing bands. The most likely explanation is differential microlensing.
According to \citet{mosquera2011} the typical microlensing time scales for this source are $t_E=23.09 \, \rm yr$ and $t_S=1.77 \, \rm yr$.
However, we do not see the need to introduce a correction for microlensing in our analysis of \gaia data.

\medskip\noindent
{\it SDSSJ1650+4251}
The variability amplitude of image A of this lensed quasar is about 30\% larger than that of image B (see Fig.~\ref{figures} and Table~\ref{table:lc}). Since the time delay is short, this difference is likely due to microlensing effects. 
According to \citet{mosquera2011}, typical microlensing time scales for this source are $t_E=22.23 \, \rm yr $, and $t_S=1.60 \, \rm yr$.
Indeed, we found slightly better results when a linear detrending was applied to the image light curves, with a final time delay with only 7.5\% uncertainty. The microlensing correction  shortens the time delay estimate with respect to the case where no detrending is applied, but the final delay is still longer than that published by \citet{rivera2024} and previously by \citet{vuissoz2007}.

\medskip\noindent
{\it J1721+8842}
The light curves of the images of this lensed quasar show a flickering behaviour (see Fig.~\ref{figures}). 
No correction for microlensing seems to be required. The final time delay has an uncertainty of 18\%.

\medskip\noindent
{\it WGD2021$-$4115}
The images of this lensed quasar show a smooth behaviour, with the light curve of image B exhibiting a larger variability amplitude than image A (see Fig.~\ref{figures}). Therefore, we applied a microlensing correction by detrending the light curves. The final time delay has a 7.0\% uncertainty and is in reasonable agreement with the result published by \citet{dux2025}, which has a larger error.

\begin{figure*}
   \centering
   \includegraphics[width=8cm]{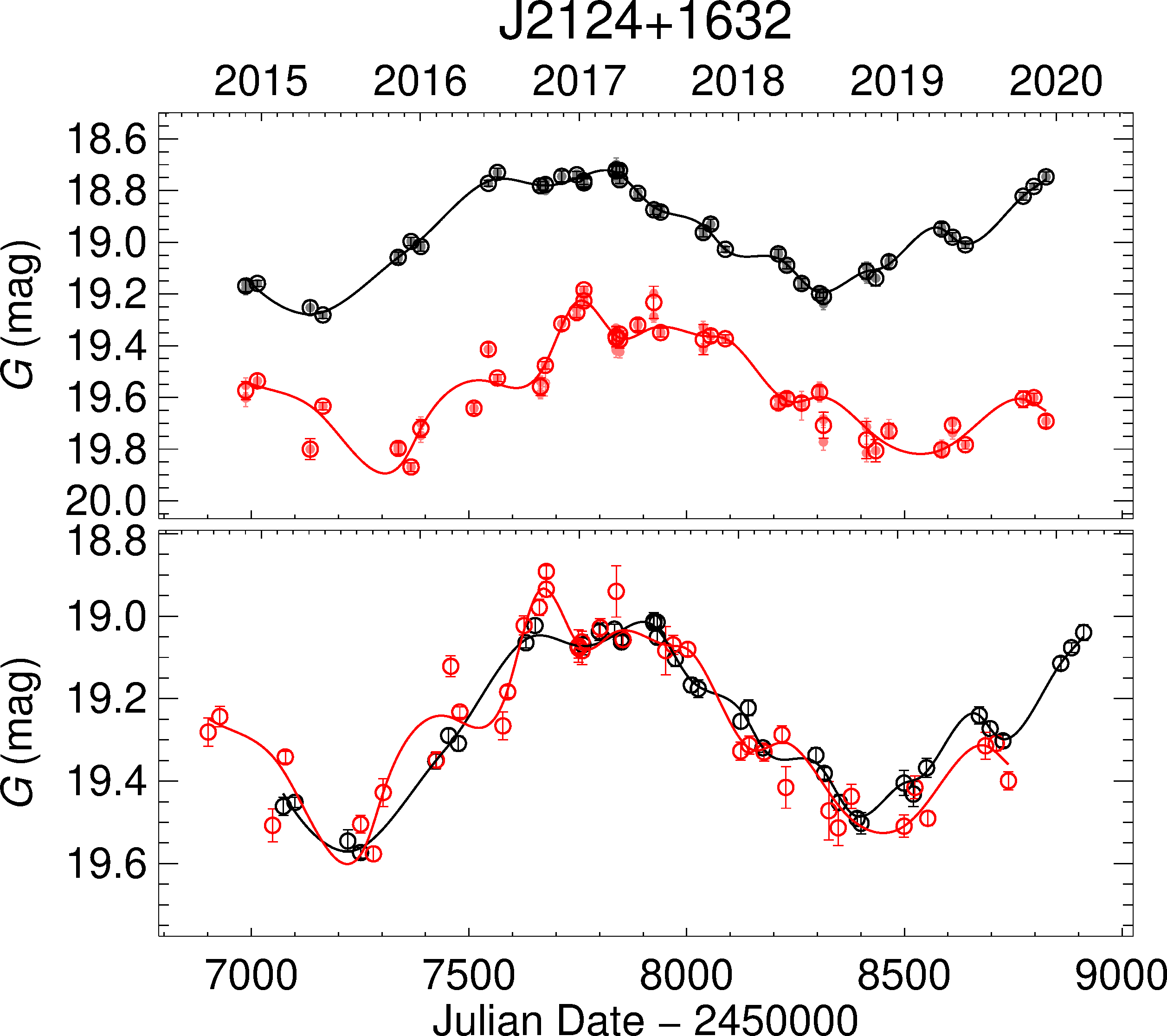}
   \includegraphics[width=7.7cm]{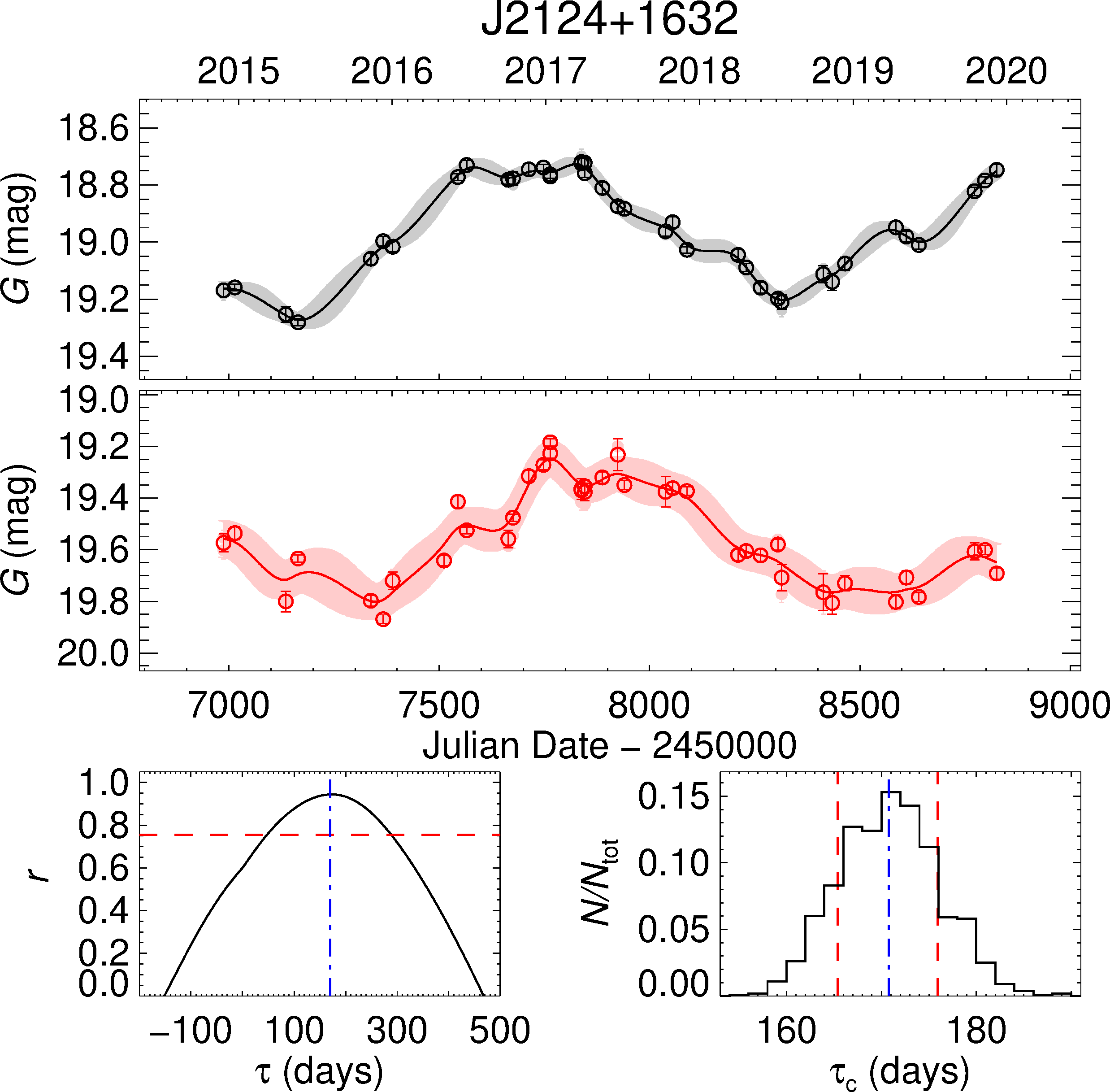}
   \caption{As in Fig.~\ref{figures} but for J2124+1632 and no microlensing correction.}
   \label{j2124}
\end{figure*}

\medskip\noindent
{\it J2124+1632}
An estimate of time delay for this lensed quasar was obtained by \citet{bekov2024} with $\sim 20\%$ uncertainty. 
Their value is based on a very noisy light curve of image B. 
The \gaia light curve of this image presents some noise too (see Fig.~\ref{j2124}), but the noticeable source variability allowed us to obtain a time delay with only 3.2\% uncertainty. This is $\sim 70\%$ longer than that published by \citet{bekov2024}.

\medskip\noindent
{\it J2145+6345}
This is a quadruply-lensed quasar. As image A is not very well sampled, we analysed the B-C and C-D pairs (see Fig.~\ref{figures}).
The light curve of image B contains some clear outliers that we manually removed.
The time delay for the B-C pair was obtained without microlensing corrections, as no clear long-term trend of the image difference was found.
However, the light curve of image C shows a peak at the beginning of 2017 that has no counterpart in image B and may be due to short-term microlensing that we did not correct for.
The final time delay for this pair has 19\% uncertainty.
In contrast, a parabolic detrending was applied to the light curves of the C-D pair, leading to a time delay with 12\% uncertainty.

\medskip\noindent
{\it J2305+3714}
This lensed quasar showed modest variability during \gaia observations (see Fig.~\ref{figures}). We found no evidence of significant microlensing effects. The final time delay has 6.9\% uncertainty.

\section{Validation with automated analysis}
\label{sec:automated}

The results of the previous sections were obtained with an approach
partly based on a fine-tuning of the method parameters. Alternatively, time delays are also computed automatically, following the method described in \citet{galluccio2026}, as part of a general search for gravitational lenses to detect similarities in the \textit{Gaia} time series of the 4.5 million
selected quasar candidates. In this work, the authors analyse all pairs of sources in which the same set of parameters
is applied to every light curve, without optimisation or adaptation
to the specific characteristics of individual sources. We present this automated analysis below and discuss its performance against the results of
Sects.~\ref{sec:methods}--\ref{sec:results} 
at the end of this section.

\subsection{Preprocessing and normalisation}

The analysis is performed on light curves in fluxes.
Data points beyond $4.25\,\sigma$ are eliminated as
outliers, where $\sigma$ is the standard deviation of the entire light curve. 
As in the previous analysis, intra-day points are binned using a weighted mean.

Each light curve is normalised to have a mean of zero and a unit variance,
$f'(t) = [f(t) - \bar{f}]/\sigma_f$,
where $\bar{f}$ and $\sigma_f$ are the mean and standard deviation of the daily-binned flux measurements computed over the whole light curve.
This normalisation gives equal weight to each light curve and enables
time shifting without the need to introduce an additional offset. Unlike the analysis of
Sects.~\ref{sec:methods}--\ref{sec:results}, no micro-lensing correction was attempted here.

We developed three methods similar
to those described in Sect.~\ref{sec:methods} and applied them to the normalised fluxes. For each pair of light curves, time delays $\tau$ from $-800$ to $+800$~day, in steps of 1 day, were tested. This range was chosen to be much larger than any time delay expected among our targets (Sect.~\ref{sec:results}).

\subsection{The nine time-delay diagnostics}

The first method is similar to Method~1 and looks for the
minimal difference between two light curves when they are shifted with
respect to each other. The light curves are interpolated using Hermite polynomials to have a daily sampling, and a $\chi^2$ statistic
characterises the difference between the two light curves at each trial
shift $\tau$,
\begin{equation}
    \chi^2(\tau) = \sum_{k}
    \frac{\left[f'_{1}(t_k) - f'_{2}(t_k-\tau)\right]^2}
    {\sigma_{1,k}^2 + \sigma_{2,k}^2},
\end{equation}
where the sum runs over all days in the overlapping period and where $\sigma_{i,k}$ is the propagated uncertainty of the $k$-th normalised flux in the $i$-th time series. To limit the impact of the interpolation of the found time delay, we considered three configurations where:
(1) both light curves are interpolated (interpolation--interpolation, or i--i);
(2) only the first time series is interpolated, and is compared to the individual data points from the second time series (interpolation--data, or i--d); and conversely
(3) the second time series is interpolated and is compared to the data points from the first time series (data--interpolation, or d--i). This yields three optimal values for the time delay.

The light curves are also cross-correlated and the Pearson correlation coefficient between the two normalised light curves is computed as
\begin{equation}
    r(\tau) = \frac{\sum_{k}
    \left[f'_{1}(t_k) - \overline{f'_{1}}\right]
    \left[f'_{2}(t_k-\tau) - \overline{f'_{2}}\right]}
    {\sqrt{\sum_{k}\left[f'_{1}(t_k) -
    \overline{f'_{1}}\right]^2}\,
    \sqrt{\sum_{k}\left[f'_{2}(t_k-\tau) -
    \overline{f'_{2}}\right]^2}},
\end{equation}
where $\overline{f'_{1}}$ and $\overline{f'_{2}}$ are the means of the two light curves computed over the overlap period. This method yields three additional time delay estimates, by considering the three (i--i, d--i and i--d) interpolation schemes described above.

A third set of three time delays is obtained by computing the maximum of $r(\tau)/\chi^2(\tau)$ for each time shift for the three interpolation schemes. We find that, for most sources, $r(\tau)$ has a shape similar to $1/\chi^2(\tau)$, but that
the peak of the correlation is often a bit broader -- i.e., the second
derivative of the correlation varies more slowly than that of the
$\chi^2$ -- and secondary maxima or minima can be present; this is why we
retain all three diagnostics rather than the $\chi^2$ alone.

Given that the sampling is irregular, with a typical data interval of $\sim 40$~days, for each of the three diagnostics ($\chi^2$,
correlation, and correlation/$\chi^2$), the optimal time delay varies
between the i--i, i--d and d--i configurations. Since the sampling of both time series is quite different in each configuration, the optimal time delay obtained can differ significantly depending on the sampling.

\subsection{Final estimate}

The procedures we just described yield nine time-delay measurements per pair of light
curves: three interpolation schemes (i--i, d--i, i--d) for each of the three
methods ($\chi^2$, correlation, correlation/$\chi^2$). These nine
measurements are not independent -- they are derived from the same
underlying pair of light curves, and the three methods are
themselves closely related -- but their dispersion characterises the
confidence we have in the obtained time delay, in particular with respect to the
\textit{Gaia} sampling of the source considered, but should by no means be considered as an uncertainty estimate.

The final time delay is estimated as the median of the nine measurements, and
their dispersion is expressed from the normalized median absolute deviation (MAD) of
the nine values, $\vec{\tau} = \lbrace \tau_1, \dots, \tau_9 \rbrace$, as
$\sigma_\tau = 1.4826 \times \operatorname{MAD}(\vec{\tau})$, where
$\operatorname{MAD}(\vec{\tau}) = \operatorname{median}\left| \, \vec{\tau} - \operatorname{median}(\vec{\tau}) \, \right|$.
The factor 1.4826 ensures that $\sigma_\tau$ is a consistent estimator of the
standard deviation for normally distributed values while being robust to the potential outliers contained in $\vec{\tau}$.

\subsection{Comparison with the source-by-source analysis}

The results of this automated analysis are reported in Column~11 of
Table~\ref{table:results}. Column~10 underlines that no microlensing
correction was applied. In general, the results of the automated
analysis are in agreement with those of Sect.~\ref{sec:results}.
However, there are sources for which the time delays differ by more than
30\%, although there is generally agreement within $1.5\,\sigma$. These
are J0045$-$3937, QJ0158$-$4325, J0209$-$3841, J0659+1629, J0834$-$2933,
2M1134$-$2103, the A--C pair of SDSSJ1433+6007, and both the B--C and the
C--D pairs of J2145+6345.

For J0045$-$3937, QJ0158$-$4325, and J0659+1629, the automated analysis
gives extremely large uncertainties. These are due to
a multimodal distribution of time delays, where the \textit{Gaia}
sampling affects the optimal value produced by matching data of image~1
with interpolation of image~2, data of image~2 with interpolation of
image~1, or interpolation with interpolation. There is generally good
agreement between the diagnostics used -- $\chi^2$, correlation, and
correlation/$\chi^2$ -- but sampling can have a strong influence on the
optimal time delay for some sources.

For 2M1134$-$2103, the disagreement is a consequence of the short time
delay. Indeed, the difference between the result of the automated
analysis and that of the analysis of Sects.~\ref{sec:methods}--\ref{sec:results} is only
3~days, for a \textit{Gaia} sampling interval of $\gtrsim 40$~days, with one
value slightly higher than the literature value and the other slightly
lower. The time delays obtained for the C--D pair of J2145+6345 are consistent
given the reported uncertainties.

\section{Conclusions}

With \gaia-DR4, light curves of millions of AGNs have been published, including those of hundreds of lensed quasar images.
The length of these data trains covers 66 months and the data sampling depends on the position of the source in the sky.

In this paper, we showed that both length and sampling of the \gaia-DR4 light curves, together with their photometric quality, are suitable to estimate time delays between the brightness variations in the light curves of the images of lensed quasars.
In some cases, these estimates are very precise, and can be interesting from the cosmological point of view to measure the Hubble constant, thus providing a complementary way to analyse the Hubble tension.

We analysed all the \gaia-DR4 light curves of the images of known lensed quasars with the best sampling, good photometry, and the presence of clear variability features. 
The analysis included two methods. One is based on light curve shifting and matching of both data and interpolations.
The other one involves cross-correlation of the GPR model predictions for the light curves.
The advantage of the first method is that it takes into account the data points besides their interpolations, which is particularly important when considering that the \gaia light curves are characterised by relatively sparse temporal sampling and thus interpolations can introduce spurious variability. 
Its drawback is that the uncertainty cannot be rigorously derived within a formal statistical framework; instead, we estimated it empirically using a procedure that provides a reasonable approximation.
The advantage of the second method is that it provides a more rigorous estimate of the uncertainties and is substantially parameter-free.
Its main drawback is that the GRP, though representing a useful approximation for the source behaviour, makes assumptions about the statistical properties of the variability that may not be fully satisfied. 
As both methods have advantages and disadvantages, we considered them as complementary approaches and combined their results to derive the final time delay estimates.

In the paper, we included the time delay estimates for those lensed image pairs where the uncertainty obtained by combining the results of the two methods led to values less than 20\%.
This goal was reached for 45 sources, 17 of which have uncertainties $\leq 5\%$.
For 22 pairs, there are no previous estimates in the literature.

We also tested the performance of an automated analysis, where the same parameters were adopted for all sources, without any attempt to fine-tune their values to the source behaviour. This approach led to a fair agreement with the results of the methods described above in most cases.
This is a promising result in view of its application
to the search for gravitational lenses in the time series of millions of quasar candidates available from \gaia \citep{galluccio2026}, or from the Legacy Survey of Space and Time run at the Vera C. Rubin Observatory. 

\gaia-DR4 light curves also
constitute a gold mine for the study of AGN variability and microlensing events. This underlines the importance of \gaia observations for extragalactic research.

As a final comment, we have to recognise that our results significantly depend on the \gaia-DR4 light curve sampling and length. This can explain the difference between some of our results and those in the literature, at least in the cases where the ground-based monitoring covers many observational seasons with dense temporal coverage.
More precise time delay estimates will become possible for a larger number of lensed quasars with \gaia Data Release 5, which is expected by the end of 2030, and which will cover the entire 10.5-yr extended lifespan of the spacecraft.

\begin{acknowledgements}
CMR ad MIC acknowledge financial support from the INAF Fundamental Research Funding Call 2023 (PI: Raiteri).
JB and CD would like to acknowledge the work done by two University of Bordeaux students: Youssef Saadane and Thomas Pichard.
This research has made use of the Astrophysics Data System, funded by NASA under Cooperative Agreement 80NSSC21M00561, and of the Strong Lensing Database, which is supported by the American Museum of Natural History.
This work presents results from the European Space Agency (ESA) space mission {\it Gaia}. {\it Gaia} data are being processed by the {\it Gaia} Data Processing and Analysis Consortium (DPAC). Funding for the DPAC is provided by national institutions, in particular the institutions participating in the {\it Gaia} Multilateral Agreement (MLA). The {\it Gaia} mission website is \url{https://www.cosmos.esa.int/gaia}. The {\it Gaia} archive website is \url{https://archives.esac.esa.int/gaia}. The detailed list of acknowledgements for the {\it Gaia} mission and data processing can be found in \citet{DR4-DPACP-297} and at \url{https://gea.esac.esa.int/archive/documentation/GDR4/Miscellaneous/sec_acknowl}. Instructions for how to acknowledge the use of {\it Gaia} data are given at \url{https://www.cosmos.esa.int/web/gaia-users/credits}.
\end{acknowledgements}

   \bibliographystyle{aa} 
   \bibliography{tide} 
   
{\onecolumn
\begin{appendix} 
\section{Properties of the \gaia DR4 light curves of lensed quasar images}

Table \ref{table:lc} lists the lensed images of the quasars for which time delay estimates are presented in the paper and gives some properties of their light curves.
The columns of the table report: 
1) name of the lensed quasar, 
2) lensed image, 
3) Right Ascension, 
4) Declination, 
5) \gaia DR4 identification code (ID), 
6) number of data points after light curve cleaning, i.e. removal of clear outliers and of the most uncertain data points, 
7) mean \gaia magnitude in $G$ band, 
8) its standard deviation,
9) variability amplitude ($\Delta G=G_{\rm max}-G_{\rm min}$)
10) mean uncertainty of the light curve, which gives information on the photometric precision, 
11) number of distinct Julian days where the source was observed, and
12) mean standard deviation of the data points in single days, which gives the average dispersion of data points around the mean in intraday observations.

\begin{table*}
\caption{Properties of the \gaia-DR4 $G$-band light curves of the images of the lensed quasars analysed in this paper.} 
\label{table:lc} 
\centering
\begin{tabular}{l c c c c r c c c c c c}
\hline\hline  
Name    &  & RA & DEC & \gaia ID  & $N$  & <$G$>  & $\sigma$ & $\Delta G$ & <$\delta$> & $N_{\rm JD}$ & <$\sigma_{\rm JD}$>\\  
\hline
J0045$-$3937 & A &  11.36670 & -39.62635 &  4999447421238072064 & 104 & 19.32 & 0.31 & 1.15 & 0.022 & 50 & 0.023\\
             & B &  11.36640 & -39.62612 &  4999447421235905408 &  56 & 20.18 & 0.41 & 1.26 & 0.038 & 33 & 0.036\\
             
J0116+4052 & A &  19.16376 &  40.88104 &   372057559265314688 &  77 & 19.03 & 0.19 & 0.80 & 0.018 & 41 & 0.016\\
        & B &  19.16333 &  40.88118 &   372057559266443392 &  54 & 19.83 & 0.17 & 0.80 & 0.031 & 29 & 0.020\\

PSJ0140+4107 & A &  25.20449 &  41.13362 &   347285940250887296 &  55 & 18.50 & 0.07 & 0.25 & 0.012 & 29 & 0.009\\ 
             & B &  25.20420 &  41.13332 &   347285940248976896 &  73 & 17.67 & 0.09 & 0.37 & 0.008 & 40 & 0.007 \\ 

QJ0158-4325 & A &  29.67264 & -43.41768 &  4956574748452174592 & 119 & 17.71 & 0.11 & 0.49 & 0.009 & 66 & 0.010\\
            & B &  29.67220 & -43.41779 &  4956574748451377408 & 100 & 19.36 & 0.19 & 0.73 & 0.025 & 56 & 0.028\\

J0209$-$3841    & A &  32.30470 & -38.69589 &  4964421000864875904 & 112 & 20.23 & 0.15 & 0.71 & 0.041 & 62 & 0.039\\
                & B &  32.30462 & -38.69623 &  4964421000865877248 &  71 & 20.52 & 0.11 & 0.44 & 0.049 & 40 & 0.038\\

GraLJ0246-1845 & A &  41.55102 & -18.75157 &  5129319295167434496 &  49 & 19.35 & 0.11 & 0.41 & 0.023 & 30 & 0.019\\
               & B &  41.55103 & -18.75129 &  5129319295169295360 &  64 & 18.55 & 0.10 & 0.37 & 0.015 & 39 & 0.022\\

WGD0259$-$2338  & A &  44.88961 & -23.63389 &  5077935264216200832 & 131 & 20.10 & 0.33 & 1.02 & 0.035 & 53 & 0.038\\
                & B &  44.89048 & -23.63376 &  5077935268510766080 & 155 & 19.07 & 0.26 & 0.98 & 0.018 & 57 & 0.013\\

DESJ0340$-$2545 & A &  55.03537 & -25.76180 &  5085135764004840704 & 122 & 18.39 & 0.09 & 0.38 & 0.012 & 58 & 0.008\\
                & B &  55.03632 & -25.76011 &  5085135764002995584 & 126 & 19.62 & 0.13 & 0.55 & 0.026 & 58 & 0.020\\

DESJ0407-5006 & A & 61.79262 & -50.10022 & 4830236636170244480 & 81  & 18.23 & 0.054 & 0.21 & 0.010 & 57  & 0.008\\ 
              & B & 61.79301 & -50.10063 & 4830236636172045568 & 70  & 19.56 & 0.081 & 0.35 & 0.026 & 50  & 0.025\\

J0408$-$5354    & A &  62.09142 & -53.90025 &  4779902849277205760 &  59 & 20.30 & 0.22 & 0.83 & 0.044 & 43 & 0.021\\
                & B &  62.08966 & -53.89974 &  4779903605192400000 &  64 & 19.72 & 0.19 & 0.80 & 0.028 & 50 & 0.022\\

J0457-7820 & A &  74.34783 & -78.34664 &  4624301922220808832 &  78 & 18.93 & 0.09 & 0.43 & 0.016 & 55 & 0.012\\
           & B &  74.34961 & -78.34627 &  4624301922219288576 &  74 & 19.17 & 0.09 & 0.41 & 0.019 & 52 & 0.018\\
           & C &  74.34621 & -78.34744 &  4624301922219288704 &  74 & 19.69 & 0.09 & 0.44 & 0.026 & 52 & 0.019\\

J050129.5$-$073309 & A &  75.37257 &  -7.55198 &  3187010529866092672 & 104 & 17.04 & 0.08 & 0.24 & 0.006 & 44 & 0.005\\
                   & B &  75.37318 &  -7.55153 &  3187010529864990464 & 103 & 17.55 & 0.23 & 0.79 & 0.007 & 44 & 0.006\\

DESJ0501$-$4118 & A &  75.44269 & -41.30021 &  4813484648808076544 &  84 & 18.64 & 0.12 & 0.42 & 0.015 & 60 & 0.010\\
                & B &  75.44133 & -41.30038 &  4813484717527554560 &  85 & 18.85 & 0.12 & 0.43 & 0.016 & 62 & 0.012\\

J0504$-$2446 & A &  76.16183 & -24.77507 &  2959785663027256832 & 139 & 19.22 & 0.26 & 1.23 & 0.020 & 72 & 0.020\\
             & B &  76.16134 & -24.77542 &  2959785663027256960 & 97 & 20.55 & 0.21 & 0.92 & 0.048 & 58 & 0.035\\

J0628-7448 & A &  97.22952 & -74.80110 &  5261791097486778624 &  91 & 17.96 & 0.10 & 0.39 & 0.009 & 59 & 0.005\\ 
           & B &  97.23192 & -74.80073 &  5261791101782848256 &  54 & 20.57 & 0.12 & 0.45 & 0.052 & 42 & 0.046\\

J0659+1629 & A & 104.76732 &  16.48613 &  3361094861567546112 &  66 & 18.36 & 0.18 & 0.57 & 0.011 & 34 & 0.010\\
           & C & 104.76594 &  16.48551 &  3361094861571960704 &  64 & 19.69 & 0.22 & 0.75 & 0.028 & 32 & 0.023\\

J0826+7002    & A & 126.53490 &  70.04488 &  1097468636388676608 & 110 & 17.44 & 0.17 & 0.69 & 0.007 & 61 & 0.007\\
              & B & 126.53334 &  70.04641 &  1097468632092418304 & 110 & 19.43 & 0.13 & 0.60 & 0.022 & 62 & 0.018\\

J0834$-$2933 & A & 128.64094 & -29.55043 &  5643847512428416384 & 149 & 19.82 & 0.21 & 0.83 & 0.030 & 67 & 0.024\\
             & B & 128.64122 & -29.55087 &  5643847512424397184 & 136 & 20.28 & 0.19 & 0.78 & 0.043 & 62 & 0.037\\

Q0957+561 & A & 150.33682 &  55.89709 &  1045166002126206720 &  96 & 16.89 & 0.078 & 0.32 & 0.005 & 52 & 0.004\\
          & B & 150.33622 &  55.89878 &  1045166002126206848 &  97 & 17.17 & 0.084 & 0.39 & 0.006 & 52 & 0.006\\

SDSSJ1001+5027 & A & 150.36921 &  50.46580 &  827031141513223936  & 104 & 17.65 & 0.05 & 0.24 & 0.008 & 50 & 0.005\\
            & B & 150.36812 &  50.46623 &  827031897427468160  & 104 & 18.01 & 0.04 & 0.21 & 0.009 & 50 & 0.006\\

SDSSJ1029+2623 & A & 157.30811 &  26.38832 &   727779669982340224 &  75 & 18.64 & 0.11 & 0.45 & 0.013 & 42 & 0.012\\
               & B & 157.30937 &  26.39448 &   727779665687072768 &  77 & 18.42 & 0.09 & 0.43 & 0.011 & 42 & 0.009\\

SDSSJ1128+2402 & A & 172.07718 &  24.03828 &  3992914344995211136 &  58 & 19.26 & 0.11 & 0.44 & 0.020 & 27 & 0.018\\
               & B & 172.07699 &  24.03815 &  3992914344995460096 &  73 & 18.50 & 0.11 & 0.39 & 0.012 & 37 & 0.011\\

2M1134-2103 & B & 173.66932 & -21.05595 &  3541826024526317568 &  75 & 17.23 & 0.07 & 0.30 & 0.006 & 40 & 0.005\\
            & C & 173.66852 & -21.05665 &  3541826024526317312 &  75 & 17.30 & 0.07 & 0.28 & 0.007 & 40 & 0.007\\

\hline                  
\end{tabular}
\end{table*}

\setcounter{table}{0}

\begin{table*}
\caption{(Continued).} 
\centering
\begin{tabular}{l c c c c r c c c c c c}
\hline\hline  
Name    &  & RA & DEC & \gaia ID  & $N$  & <$G$>  & $\sigma$ & $A$ & <$\delta$> & $N_{\rm JD}$ & <$\sigma_{\rm JD}$>\\  
\hline
SDSSJ1206+4332 & A & 181.62357 &  43.53822 &  1537658249711963904 &  97 & 18.62 & 0.23 & 0.78 & 0.013 & 49 & 0.009\\
               & B & 181.62358 &  43.53906 &  1537658352791579776 &  96 & 18.45 & 0.40 & 1.34 & 0.013 & 49 & 0.011\\

J1247$-$3253 & A & 191.98574 & -32.89182 &  6159550763996866944 &  79 & 18.30 & 0.13 & 0.48 & 0.011 & 43 & 0.007\\
             & B & 191.98520 & -32.89205 &  6159550763998010624 &  68 & 19.13 & 0.11 & 0.42 & 0.019 & 37 & 0.012\\ 

SDSSJ1330+3800 & A & 202.53062 &  38.01216 &  1475457506834977280 & 120 & 19.66 & 0.26 & 1.04 & 0.028 & 56 & 0.035\\
               & B & 202.53065 &  38.01177 &  1475457506833914496 &  81 & 19.80 & 0.25 & 1.13 & 0.030 & 45 & 0.018\\

SDSSJ1334+3315 & A & 203.50578 &  33.25948 &  1469230594530741760 &  95 & 19.62 & 0.12 & 0.51 & 0.026 & 48 & 0.027\\
               & B & 203.50594 &  33.25967 &  1469230594528519552 &  73 & 19.81 & 0.14 & 0.52 & 0.029 & 37 & 0.026\\

SDSSJ1335+0118 & A & 203.89495 &   1.30154 &  3711531005707407104 &  71 & 18.01 & 0.11 & 0.39 & 0.009 & 37 & 0.008\\
               & B & 203.89525 &   1.30120 &  3711531001413614464 &  57 & 19.25 & 0.14 & 0.44 & 0.021 & 30 & 0.023\\

J1344+6200 & A & 206.20298 &  62.01232 &  1664316526034711296 &  79 & 19.9 & 0.18 & 0.77 & 0.032 & 52 & 0.017\\
           & B & 206.20493 &  62.01149 &  1664316526033584768 &  38 & 20.6 & 0.22 & 0.81 & 0.055 & 33 & 0.022\\

SDSSJ1349+1227 & A & 207.37436 &  12.45193 &  3728132222538228864 &  61 & 17.65 & 0.06 & 0.20 & 0.007 & 37 & 0.006\\
               & B & 207.37503 &  12.45246 &  3728132218243655552 &  61 & 19.08 & 0.07 & 0.24 & 0.018 & 37 & 0.016\\

SDSSJ1433+6007 & A & 218.34500 &  60.12142 &  1618050554206457984 &  86 & 19.99 & 0.15 & 0.61 & 0.034 & 51 & 0.028\\ 
               & B & 218.34500 &  60.12038 &  1618050348048027648 &  89 & 19.88 & 0.14 & 0.60 & 0.034 & 54 & 0.034\\ 
               & C & 218.34457 &  60.12083 &  1618050558501139712 &  60 & 20.24 & 0.13 & 0.59 & 0.038 & 47 & 0.023\\

SDSSJ1442+4055 & A & 220.72826 &  40.92654 &  1489600073930470912 & 103 & 18.02 & 0.07 & 0.28 & 0.010 & 65 & 0.007\\
               & B & 220.72750 &  40.92638 &  1489599970852674176 & 101 & 18.87 & 0.09 & 0.36 & 0.015 & 65 & 0.013\\

SDSSJ1455+1447 & A & 223.75804 &  14.79299 &  1185445780111141248 &  82 & 18.64 & 0.13 & 0.47 & 0.014 & 39 & 0.010\\
               & B & 223.75758 &  14.79318 &  1185445780114331392 &  76 & 19.77 & 0.13 & 0.50 & 0.030 & 37 & 0.022\\

SDSSJ1515+1511 & A & 228.91078 &  15.19332 &  1183277886779443840 &  96 & 18.03 & 0.07 & 0.29 & 0.010 & 43 & 0.007\\
               & B & 228.91030 &  15.19301 &  1183277886778566272 &  83 & 18.43 & 0.07 & 0.34 & 0.012 & 41 & 0.010\\

SBS1520+530   & A & 230.43673 &  52.91349 &  1599341745383363328 &  87 & 18.50 & 0.10 & 0.35 & 0.012 & 56 & 0.011\\
              & B & 230.43739 &  52.91331 &  1599341749679519488 &  81 & 19.76 & 0.12 & 0.49 & 0.029 & 55 & 0.023\\

SDSSJ1650+4251 & A & 252.68102 &  42.86372 &  1356637374030072832 &  76 & 17.76 & 0.10 & 0.38 & 0.008 & 55 & 0.007\\
               & B & 252.68111 &  42.86339 &  1356637374029266176 &  55 & 19.69 & 0.12 & 0.50 & 0.028 & 39 & 0.018\\

J1721+8842 & A & 260.45419 &  88.70621 &  1729026466116588544 &  82 & 18.33 & 0.13 & 0.63 & 0.011 & 55 & 0.009\\
           & D & 260.41335 &  88.70590 &  1729026461820249728 &  71 & 20.12 & 0.13 & 0.59 & 0.038 & 50 & 0.025\\

WGD2021-4115 & A & 305.41355 & -41.26608 &  6680426255713853824 &  65 & 19.44 & 0.13 & 0.52 & 0.022 & 40 & 0.022\\
             & B & 305.41453 & -41.26587 &  6680426251420170112 &  64 & 19.77 & 0.21 & 0.82 & 0.029 & 41 & 0.021\\

J2124+1632 & A & 321.07030 &  16.53841 &  1783913498162557696 &  71 & 18.94 & 0.18 & 0.58 & 0.016 & 39 & 0.012\\
           & B & 321.07025 &  16.53758 &  1783913498165937664 &  70 & 19.53 & 0.19 & 0.68 & 0.022 & 40 & 0.028\\

J2145+6345 & B & 326.27170 &  63.76136 &  2216740923364878464 &  68 & 17.00 & 0.08 & 0.35 & 0.007 & 48 & 0.013\\ 
        & C & 326.27074 &  63.76126 &  2216740927658907776 &  68 & 18.40 & 0.10 & 0.40 & 0.012 & 46 & 0.012\\ 
           & D & 326.27104 &  63.76173 &  2216740927658907520 &  67 & 18.66 & 0.14 & 0.55 & 0.014 & 44 & 0.013\\ 

J2305+3714 & A & 346.48222 &  37.23886 &  1915945637565926912 & 110 & 17.65 & 0.06 & 0.25 & 0.008 & 50 & 0.005\\
           & B & 346.48273 &  37.23932 &  1915945641862093696 & 111 & 18.81 & 0.07 & 0.28 & 0.015 & 49 & 0.011\\

\hline                  
\end{tabular}
\end{table*}

\section{Check on the estimate of uncertainty in Method 1}
\label{sec:check}

A further confirmation of the plausibility of our uncertainty estimate was obtained by Monte Carlo simulations, taking as a reference the lensed quasar DES0501$-$4118, for which we obtained a result with a very small uncertainty. 
We produced a damped random walk simulated light curve and binned it daily. This was our simulated image 1.
We made a copy and shifted it in time by 120 d and magnitude by 0.22 mag to get simulated image 2.
We sampled both time series according to the daily sampling of the two real quasar images and interpolated them with cubic splines with the same smoothness.
Then we performed 1000 simulations adding Gaussian noise with standard deviation equal to the average uncertainty of the real light curves.
For each simulation, Method 1 was run on the eight cases described above, so that at the end we got a distribution of 1000 time delay values for each of the eight cases.
The result of each case is the median value of the distribution, while its $1 \, \sigma$ uncertainty is obtained by considering the 16th and 84th percentiles.
Although the uncertainty on the single cases can be as high as a few days, the standard deviation over the eight cases is only 0.6 d.
This is much smaller than the time delay uncertainty of Method 1 reported in Table~\ref{table:results}, i.e.~1.3 d, which can therefore be considered as quite reasonable.

\section{Derivation of Eq.~\ref{eq:sigma} as an upper bound on the formal uncertainty of the mean time delay}
\label{upbo}

From basic statistics, we know that the formal variance in the mean time delay, $\bar{t} = N^{-1} \sum_{i=1}^N t_i$, can be computed from \citep[e.g][]{press2007}
\begin{equation}
\sigma_{\bar{t}}^2 = \frac{1}{N^2} \sum_{i=1}^N \sum_{j=1}^N \sigma_{i,j}^2
\label{eq:mean_time_delay_uncertainty_deriv1}
\end{equation}
where $\sigma_{i,j}^2$ are the covariances between the noise in $t_i$ and the noise in $t_j$. This formulation of the variance only requires that all $\sigma_{i,j}^2$ be finite, but does not assume a specific distribution of the noise (but if the noise in $t_i$ are distributed according to a multivariate normal distribution, then the noise in $\bar{t}$ will also be normally distributed). However, the methods used to calculate the time delays usually return an estimate of their formal variance, $\sigma_i^2 = \sigma_{i,i}^2$, but their covariances $\sigma_{i,j}^2 = \sigma_i \sigma_j \rho_{i,j}$ for $i \neq j$ are often unknown. Their correlation coefficients, $\rho_{i,j} \leq 1$, are presumably close to one because the results are based on the same set of input data. 
Therefore, we assume that all $t_i$'s are perfectly correlated (i.e. $\rho_{i,j} = 1$) to obtain an upper bound on $\sigma_{\bar{t}}^2$ as
\begin{equation}
\sigma_{\bar{t}}^2 \leq \frac{1}{N^2} \sum_{i=1}^N \sum_{j=1}^N \sigma_i \sigma_j = \left( \frac{1}{N} \sum_{i=1}^N \sigma_i \right)^2
\label{eq:sigma2}
\end{equation}
Eq.~\ref{eq:sigma2} only depends on the formal uncertainties $\sigma_i$ and is the first term of Eq.~\ref{eq:sigma} for $N=2$.

Additionally, each method may have its own bias, which brings another source of variance that should be taken into account. To do so, we added the squared dispersion of the time delay predictions, $\sigma_t^2 = N^{-1} \sum_{i=1}^N \left( t_i - \bar{t} \right)^2$, to Eq.~\ref{eq:sigma2} to obtain the final version of Eq.~\ref{eq:sigma}, where $\sigma_t^2 = \left(\frac{t_1-t_2}{2}\right)^2$ if $N=2$. We are aware that $\sigma_t^2$ can be lower than the variance introduced by the biases in some rare cases (e.g. if, by chance, $t_1 \approx t_2$) whence this solution only constitutes a best-effort basis for the estimation of the variance that is attributed to biases.

\section{Table of results}

For a description of Table~\ref{table:results} see Sect.~\ref{sec:results}.

\begin{sidewaystable*}
{\small
\caption{Results of time delay estimates from this work compared to the literature. 
The "ML" column indicates whether correction for microlensing was performed. 
The "AA" column refers to the automated analysis.
Positive time lags mean that the first image of the pair is leading the second one.
The sign of the time delays from the literature has been adjusted to agree with our convention.
}       
\label{table:results} 
\centering                      
\begin{tabular}{lllrl|crrr|rr|ll}      
\hline\hline                 
Name           &$z_{\rm QSO}$ & $z_{\rm lens}$ & Pair & Sep. & ML & Method 1 & Method 2 & {\bf Delay} & ML & AA & Lit.  & Reference \\      
               &              &                &      & "    &    &  d       &   d      &     d       &    & d      & d    &            \\
 \hline                        
J0045$-$3937    & 1.85  & -- & A-B & 1.142 & yes & $26.7 \pm 5.7$ & $22.4^{+1.7}_{-1.6}$ & $24.5 \pm 4.3$ & no & $16.7 \pm 17.9$ & -- & -- \\ 
& & & & & & & & & &\\
J0116+4052      & 1.85 & -- & A-B & 1.284 & no & $70.6 \pm 4.4$ & $74.8^{+5.0}_{-4.6}$ & $72.7 \pm 5.1$ & no & $71.4 \pm 3.4$ & -- & -- \\
& & & & & & & & & &\\
PSJ0140+4107    & 2.5 & -- & A-B & 1.328 & yes & $-37.1 \pm 4.3$ & $-32.3^{+2.8}_{-3.1}$ & $-34.7 \pm 4.4$ & no & $-29.6 \pm 2.4$ &  -- & -- \\ 
& & & & & & & & & &\\
QJ0158$-$4325   & 1.29 & 0.317 & A-B & 1.222 & yes & $20.9 \pm 4.4$ & $24.3^{+2.2}_{-2.4}$ & $22.6 \pm 3.8$ & no & $-0.7 \pm 13.9$ & $22.7 \pm 3.6$ & 1 \\ 
& & & & & & & & & &\\
J0209$-$3841     & 2.87  & --  & A-B & 1.231 & yes & $53.9 \pm 5.3$ &  $63.5^{+3.9}_{-3.8}$ &  $58.7 \pm 6.6$ & no & $84.8 \pm 19.7$ & --  & -- \\
& & & & & & & & & &\\
GraLJ0246-1845   & 1.873 & -- & A-B & 1.00 & no & $-59.2 \pm 5.3$ & $-51.1^{+4.6}_{-4.5}$ & $-55.2 \pm 6.4$ & no & $-59.9 \pm 0.4$ & -- & -- \\ 
& & & & & & & & & &\\
WGD0259$-$2338   & 1.19  & --    & A-B & 2.918 & no & $-211.1 \pm  3.8$ & $-211.2^{+5.2}_{-5.7}$  & $-211.1 \pm 4.8$ & no & $-197.1 \pm 2.5$ & -- & --    \\ 
& & & & & & & & & &\\
DESJ0340$-$2545  & 1.68  &  0.2943 & A-B & 6.809  & no & $639.8 \pm 4.7$ & $635.7^{+3.0}_{-2.9}$ & $637.8 \pm 4.4$ & no & $610.8 \pm 33.8$ & -- & -- \\
& & & & & & & & & &\\
DESJ0407-5006   & 1.515 & -- & A-B & 1.721 & yes & $123.7 \pm 4.3$ & $128.7^{+6.7}_{-7.0}$ & $126.2 \pm 6.2$ & no & $121.2 \pm 0.1$ & $128.4^{+3.8}_{-3.5}$ & 2 \\ 
& & & & & & & & & &\\
J0408$-$5354     & 2.375 & 0.597 & A-B & 4.185 & no & $117.4 \pm 3.1$ &  $126.0^{+6.1}_{-5.0}$  & $121.7 \pm 6.3$ & no & $115.5 \pm 0.3$ & $112.1 \pm 2.1$ & 3 \\
& & & & & & & & & &\\
J0457$-$7820 & 3.145 & 0.62 & A-B & 1.852 & no & $-21.4 \pm 3.1$ & $-24.6 \pm 4.2$ & $-23.0 \pm 4.0$ & no & $-18.8 \pm 0.7$ & -- & --\\
             &       &     & A-C & 3.124 & no & $-52.6 \pm 1.4$ & $-54.2^{+2.8}_{-2.9}$ &  $-53.4 \pm 2.3$ & no & $-45.5 \pm 1.1$ & $-54.05 \pm 0.70$ & 4 \\ 
             &       &      & B-C & 4.891 & no & $-33.8 \pm 1.5$ & $-34.1^{+3.4}_{-2.9}$ &  $-34.0 \pm 2.5$ & no & $-36.5 \pm 0.2$ & $-40.38^{+0.52}_{-0.53}$ & 4\\
& & & & & & & & & &\\
DESJ0501$-$4118  & 2.1   & -- & A-B & 3.722 & no & $120.8 \pm 1.3$ & $119.9^{+4.1}_{-4.0}$ & $120.4 \pm 2.7$ & no & $117.3 \pm 1.1$ & $120 \pm 1$ & 5 \\
& & & & & & & & & &\\
J050129.5-073309 & 2.47 & -- & A-B & 2.698 & yes & $79.2 \pm 7.3$ & $70.4^{+2.6}_{-2.4}$ & $74.8 \pm 6.6$ & no & $78.2 \pm 25.6$ & $\sim 100$ & 6 \\ 
& & & & & & & & & &\\
J0504$-$2446 &  0.771 & -- & A-B & 2.050 & no & $-33.7 \pm 4.3$ & $-33.0 \pm 2.4$ & $-33.3 \pm 3.4$ & no & $-40.5 \pm 3$ & -- & -- \\
& & & & & & & & & &\\
J0628$-$7448 & 2.692 & -- & A-B & 2.614 & no & $72.9 \pm 7.3$ & $66.8^{+3.8}_{-4.1}$ & $69.9 \pm 6.5$ & no & $78.8 \pm 0.2$ & -- & -- \\
& & & & & & & & & &\\
J0659+1629 & 3.083 & 0.766 & A-C & 5.249 & no & $-294.1 \pm 14.3$ & $-310.3^{+10.1}_{-11.4}$ & $-302.2 \pm 15.2$ & no & $-166.4 \pm 163.4$ & $-262.2$ & 7 \\
           &       &       &     &       &    &                   &                          &          &   &     & $-309.6$ & 7 \\  
& & & & & & & & & &\\
J0826+7002     & 1.618 & --    & A-B & 5.830 & no & $-214.4\pm 4.3$ & $-214.0 \pm 3.4$ & $-214.2 \pm 3.9$ & no & $-211.2 \pm 2.8$ & -- & -- \\
& & & & & & & & & &\\
J0834$-$2933 & 1.922 & -- & A-B & 1.801 & yes & $-19.8 \pm 3.7$ & $-20.2^{+3.5}_{-3.8}$ & $-20.0 \pm 3.8$ & no & $-241.7 \pm 3$ & -- & --\\
& & & & & & & & & &\\
Q0957+561      & 1.413 & 0.3562 & A-B & 6.175 & no & $-410.4 \pm 5.4$ & $-409.6^{+3.5}_{-3.3} $ & $-410.0 \pm 4.5$ & no & $-411.4 \pm 3$ & $-417 \pm 2$ & 8 \\ 
& & & & & & & & & &\\
SDSSJ1001+5027 & 1.839 & 0.415 & A-B & 2.927 & yes & $100.7 \pm 3.7$ & $105.3 \pm 3.8$ & $103.0 \pm 4.4$ & no & $96.3 \pm 9$ & $117.1^{+3.7,8.8}_{-7.1,7.2}$ & 9 \\ 
               &       &       &     &      &     &                 &          & &     &        & $119.3 \pm 3.3$ & 10 \\
& & & & & & & & & &\\
SDSSJ1029+2623 & 2.199 & 0.584 & A-B & 22.535 & no & $737.8 \pm 7.0$ & $731.0^{+4.8}_{-5.1}$ & $734.4 \pm 6.9$ & no & $738 \pm 4.1$ & $744 \pm 10$ & 11 \\
& & & & & & & & & &\\
SDSSJ1128+2402 & 1.608 & & A-B & 0.779 & no & $-36.1 \pm 7.4$ & $-31.8\pm 3.2$ & $-33.9 \pm 5.7$ & no & $-24.4 \pm 2.6$ & -- & -- \\
\hline                                    
\end{tabular}
}
\end{sidewaystable*}

\setcounter{table}{0}

\begin{sidewaystable*}
{\small
\caption{continued}       
\centering                      
\begin{tabular}{lllrl|crrr|rr|ll}      
\hline\hline                 
Name           &$z_{\rm QSO}$ & $z_{\rm lens}$ & Pair & Sep. & ML & Method 1 & Method 2 & {\bf Delay} & ML & AA & Lit.   & Reference \\ 
               &              &                &      & "    &    &  d       &   d      &     d       &    & d      & d    &            \\
 \hline                        
2M1134$-$2103 & 2.77 & -- & B-C & 3.682 & no & $-7.2 \pm 1.1$ & $-6.8^{+1.2}_{-1.3}$ & $-7.0 \pm 1.2$ & no & $-10.2 \pm 2.6$ & $-8.6^{+1.5}_{-1.4}$ & 2 \\
& & & & & & & & & &\\
SDSSJ1206+4332 & 1.789 & 0.745 & A-B & 3.029 & yes &  $103.7 \pm 3.0$ & $102.4^{+3.4}_{-3.9}$ & $103.1 \pm 3.5$ & no & $91.5 \pm 7.8$ & $111.3 \pm 3.0$ & 12 \\
              &       &       &     &      &      &                  &                   &   &    & & $116^{+4}_{-5}$  & 13 \\
& & & & & & & & & &\\
J1247$-$3253 & 1.66 & -- & A-B & 1.852 & no & $118.9 \pm 3.8$ & $119.3^{+5.2}_{-5.1}$ & $119.1 \pm 4.5$ & no & $110.8 \pm 7.2$ & -- & --\\
& & & & & & & & & &\\
SDSSJ1330+3800 & 2.254 & -- & A-B & 1.438 & no & $-8.9 \pm 0.7$ & $-8.6^{+1.4}_{-1.5}$ & $-8.8 \pm 1.1$ & no & $-6.7 \pm 1$ & -- & --\\
& & & & & & & & & &\\
SDSSJ1334+3315 & 2.426 & 0.557 & A-B & 0.838 & no & $-43.4 \pm 7.8$ & $-48.5^{+3.2}_{-3.0}$ & $-46.0 \pm 6.1$ & no & $-48.6 \pm 6.0$ & -- & --\\ 
& & & & & & & & & &\\
SDSSJ1335+0118 & 1.57 & 0.44 & A-B & 1.624 & no & $81.1 \pm 5.4$ & $83.0^{+5.0}_{-4.5}$ & $82.1 \pm 5.3$ & no & $67.2 \pm 5.4$ & $56.0^{+6.1}_{-5.7}$ & 1 \\
& & & & & & & & & &\\
J1344+6200     & 2.21 & --  & A-B  & 4.440 & no & $312.2 \pm 4.9$ & $321.4^{+6.4}_{-7.3}$ & $316.8 \pm 7.6$ & no & $313.6 \pm 11.3$ & -- & -- \\
& & & & & & & & & &\\
SDSSJ1349+1227 & 1.722& 0.645 & A-B & 3.011 & no & $478.4 \pm 11.0$ & $474.5^{+4.2}_{-4.6}$ & $476.4 \pm 8.0$ & no & $463.1 \pm 14.8$ & -- & --\\
& & & & & & & & & &\\
SDSSJ1433+6007 & 2.74 & 0.407 & A-B & 3.754 & no & $23.9 \pm 2.7$ & $24.4^{+1.6}_{-1.5}$ & $24.1 \pm 2.2$ & no & $18.3 \pm 6$ & $23.9 \pm 1.7$ & 14 \\ 
               &      &       & A-C & 1.794 & no & $33.7 \pm 5.3$  & $38.2^{+3.1}_{-3.0}$ & $36.0 \pm 4.8$ & no & $15.9 \pm 1.4$ & $31.9 \pm 1.9$  & 14 \\
& & & & & & & & & &\\
SDSSJ1442+4055 & 2.575 & 0.284$^a$ & A-B & 2.132 & no & $28.3 \pm 1.4$ & $28.2^{+2.5}_{2.3} $ & $28.2\pm 2.0$ & no & $25.6 \pm 12.2$ & $25.0 \pm 1.5$ & 15 \\
& & & & & & & & & &\\
SDSSJ1455+1447 & 1.424 & 0.4 & A-B & 1.752 & yes & $39.9 \pm 5.6$ & $ 39.5^{+2.4}_{-2.5}$ & $39.7 \pm 4.1$ & no & $45.0 \pm 4.1$ & $45.36 \pm 1.93$ & 16 \\
               &       &     &     &       &     &                &                       &                &                &  &$47.2^{+7.8}_{-7.5}$  & 1 \\
& & & & & & & & & &\\
SDSSJ1515+1511 & 2.054 & 0.742 & A-B & 2.009 & no & $211.6 \pm 4.6$ & $208.0^{+4.8}_{-4.5}$ & $209.8 \pm 5.0$ & no & $201.4 \pm 3.4$ & $210.5^{+5.7}_{-5.5}$ & 1 \\
               &       &       &     &       &    &                 &                       &                 &     &            & $211 \pm 5 $ & 17 \\
& & & & & & & & & &\\
SBS1520+530    & 1.855 & 0.761 & A-B & 1.569 & no & $153.1 \pm 3.0$ & $156.8^{+5.0}_{-4.9}$ & $155.0 \pm 4.4$ & no & $155.4 \pm 0.01$ & $125.8 \pm 2.1$ & 18 \\
              &      &        &     &      &    &       & &          &      &           & $130.5 \pm 2.9$ & 19 \\
               &      &        &     &      &    &     & &            &      &          & $130 \pm 3$     & 20 \\
& & & & & & & & & &\\
SDSSJ1650+4251 & 1.547 & 0.577 & A-B & 1.181 & yes & $74.7 \pm 4.6$ & $67.9^{+3.5}_{-3.7}$ & $71.3 \pm 5.4$ & no & $82.5 \pm 1.5$ & $55.1^{+3.7}_{-4.0}$ & 21 \\ 
               &       &       &     &       &     &                &                      &                &    &                & $49.5 \pm 1.9$       & 22 \\
J1721+8842 & 2.37 & -- & A-D & 3.511 & no & $16.8 \pm 2.2$ & $19.5 \pm 3.7$ & $18.1 \pm 3.2$ & no & $16.7 \pm 0.5$ & -- & -- \\
& & & & & & & & & &\\
WGD2021$-$4115   & 1.39 & 0.335 & A-B & 2.750 & yes & $79.2 \pm 5.5$ & $76.9^{+5.0}_{-5.1}$ & $78.1 \pm 5.4$ & no & $68.6 \pm 3.1$ & $90.8 \pm 10.0$ & 7 \\
& & & & & & & & & &\\
J2124+1632 & 1.28 & -- & A-B & 3.008 & no & $172.7 \pm 5.5$ & $170.8^{+5.1}_{-5.4}$ & $171.8 \pm 5.5$ & no & $186.3 \pm 2.3$  & $102 \pm 20.0$ & 23  \\
& & & & & & & & & &\\
J2145+6345 & 1.56 & -- & B-C & 1.566 & no & $-18.7 \pm 4.8$ & $-18.5^{+2.3}_{-2.4}$ & $-18.6 \pm 3.6$ & no & $-10.5 \pm 0.9$ & -- & -- \\ 
           &      &    & C-D & 1.736 & yes & $22.9 \pm 3.0$ & $24.9^{+2.2}_{-2.1}$ & $23.9 \pm 2.8$ & no & $32.2 \pm 6.4$ & -- & -- \\ 
& & & & & & & & & &\\
J2305+3714    & 1.78  & --    & A-B & 2.200 & no & $49.6 \pm 3.7$ & $48.0^{+2.8}_{-2.5}$ & $48.8 \pm 3.3$ & no & $52.3 \pm 5.3$  & -- & -- \\ 
\hline                                    
\end{tabular}
\tablefoot{$^a$ From \citet{shalyapin2019}}
\tablebib{(1)~\citet{millon2020a};
(2) \citet{millon2020b}; (3) \citet{courbin2018}; (4) \citet{sheu2026b};
(5) \citet{carnerero2023}; (6) \citet{tubin2023}; (7) \citet{dux2025};
(8) \citet{shalyapin2008}; (9) \citet{aghamousa2017}; (10) \citet{kumar2013};
(11) \citet{fohlmeister2013}; (12)\citet{eulaers2013}; (13) \citet{paraficz2009};
(14) \citet{sheu2026a}; (15) \citet{shalyapin2019}; (16) \citet{meyer2023};
(17) \citet{shalyapin2017}; (18) \citet{eulaers2011}; (19) \citet{gaynullina2005};
(20) \citet{burud2002b}; (21) \citet{rivera2024}; (22) \citet{vuissoz2007}; (23) \citet{bekov2024}.
}

}
\end{sidewaystable*}

\section{Additional figures} 
This section contains figures showing the results of Method 1 and Method 2 for the lensed image pairs with time delay uncertainty $> 5\%$.

\begin{figure*}
   \centering
   \includegraphics[width=4.4cm]{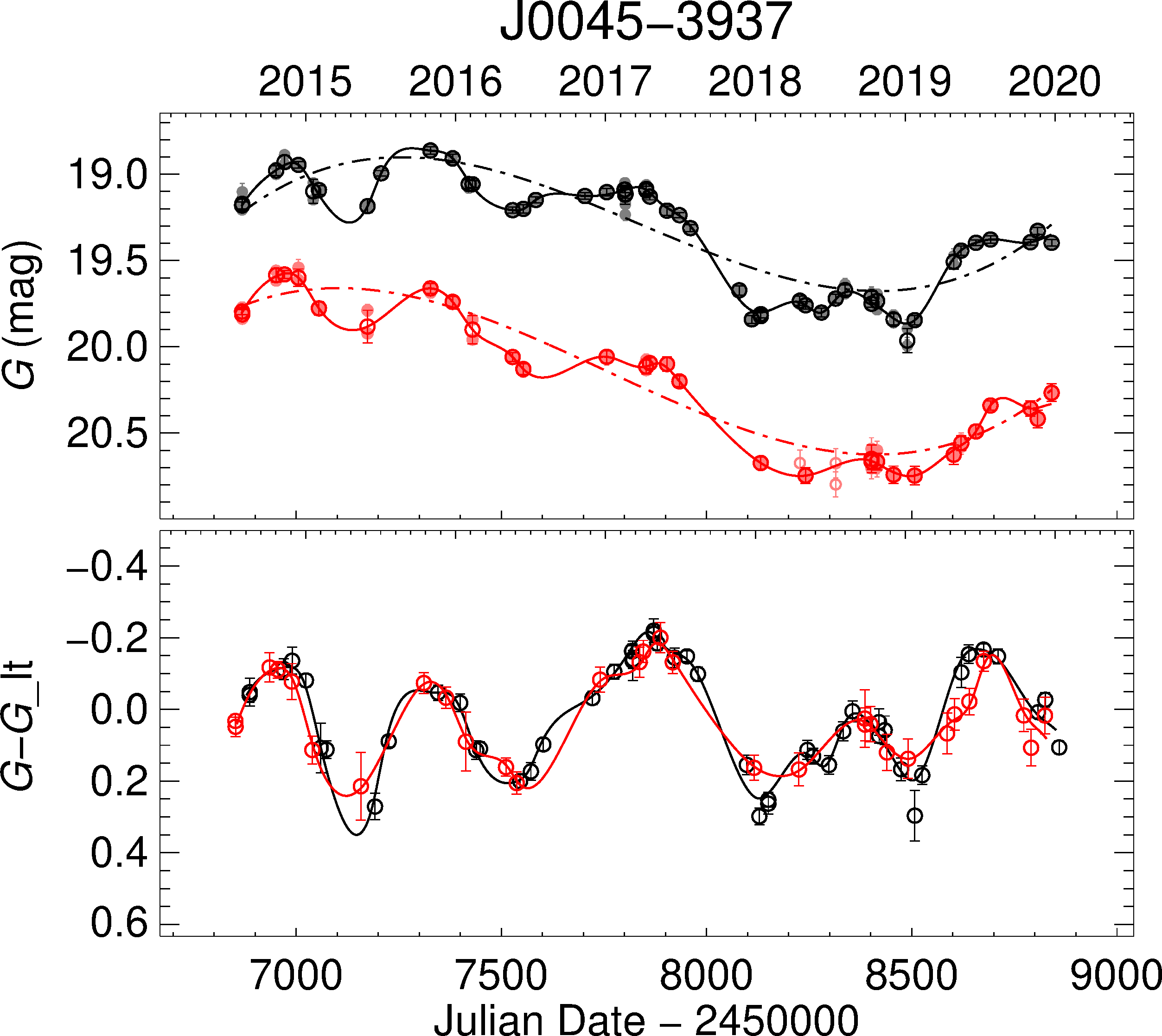}
   \includegraphics[width=4.2cm]{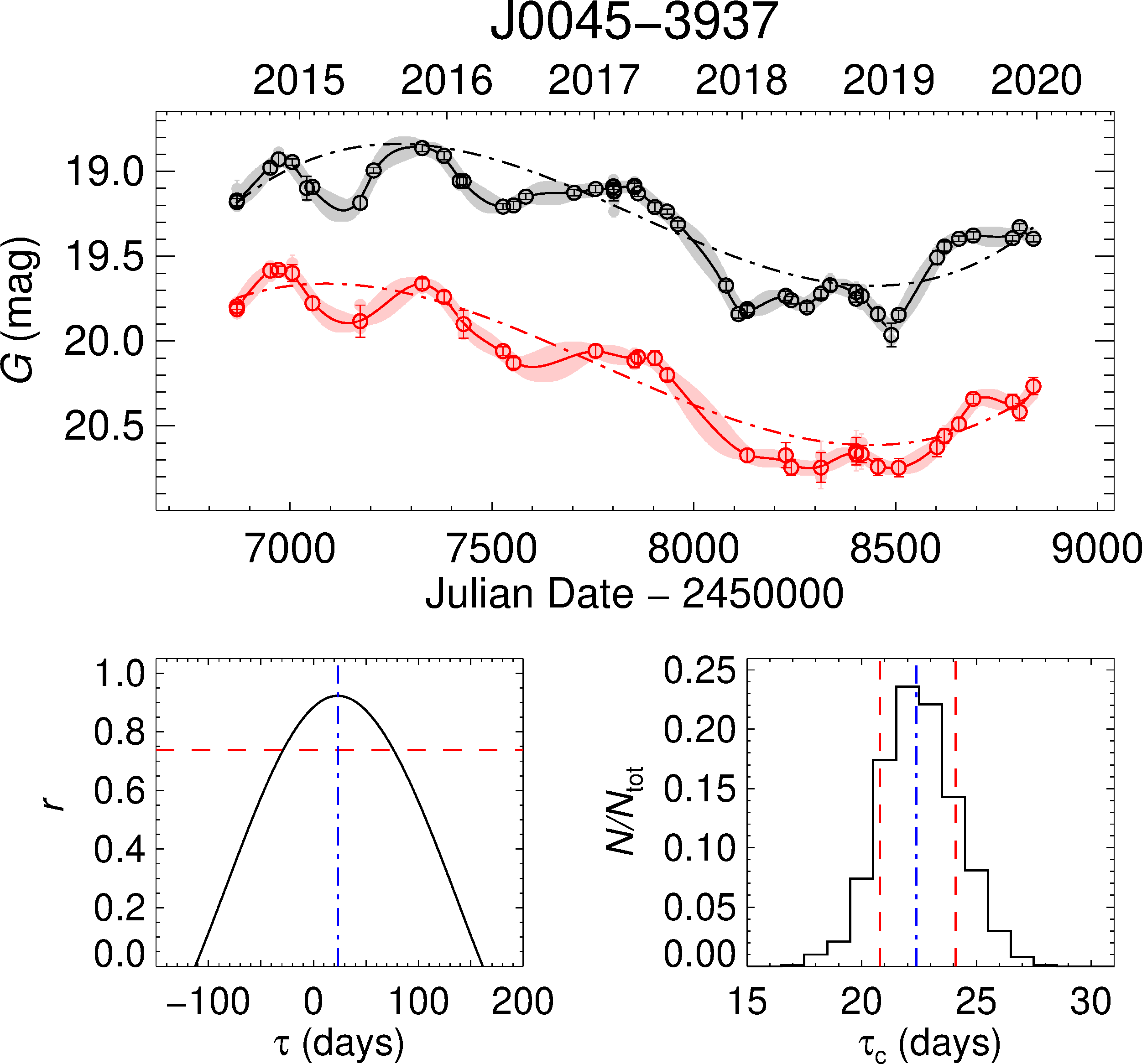}
   \hspace{0.5cm}
   \includegraphics[width=4.4cm]{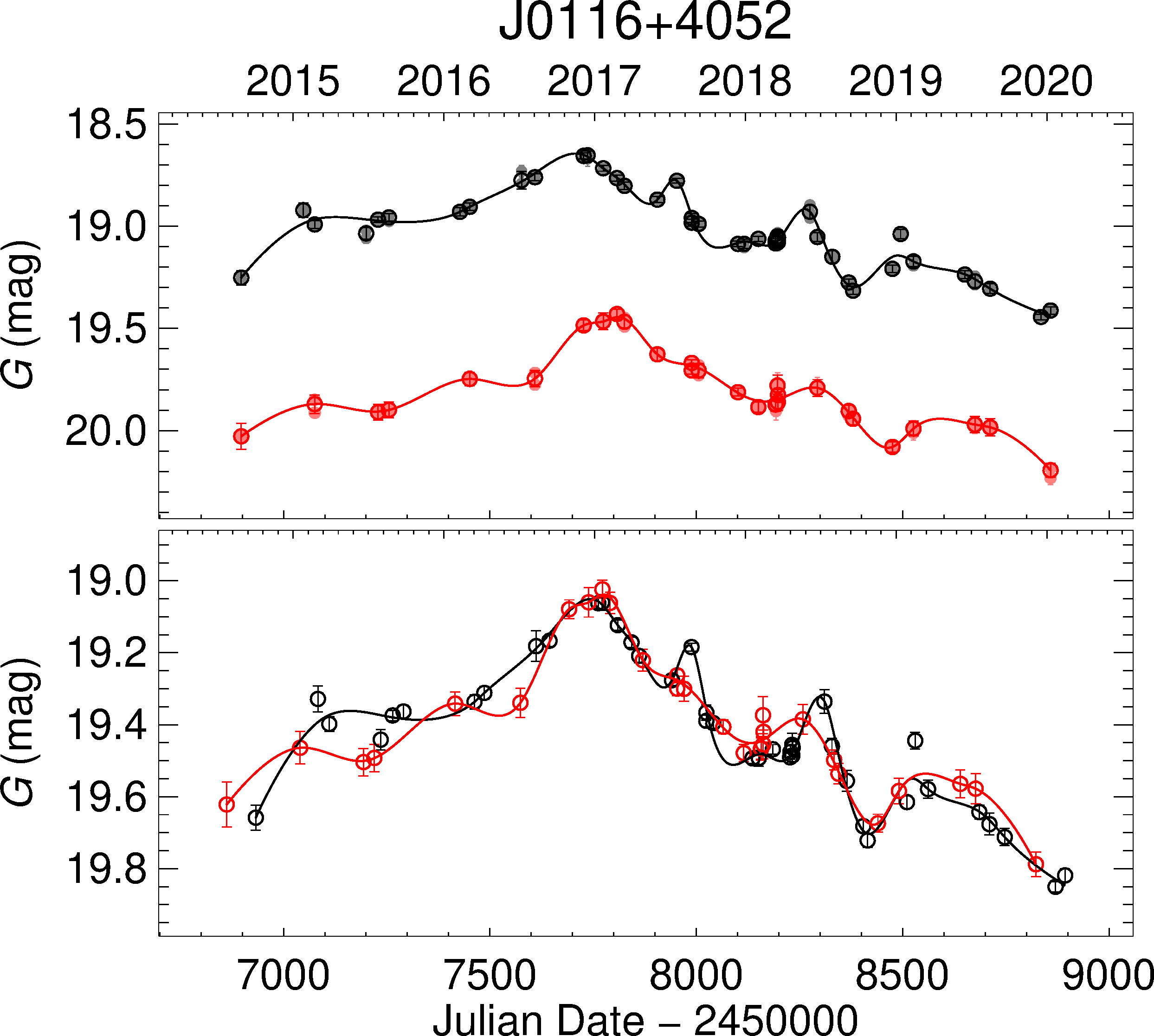}
   \includegraphics[width=4.2cm]{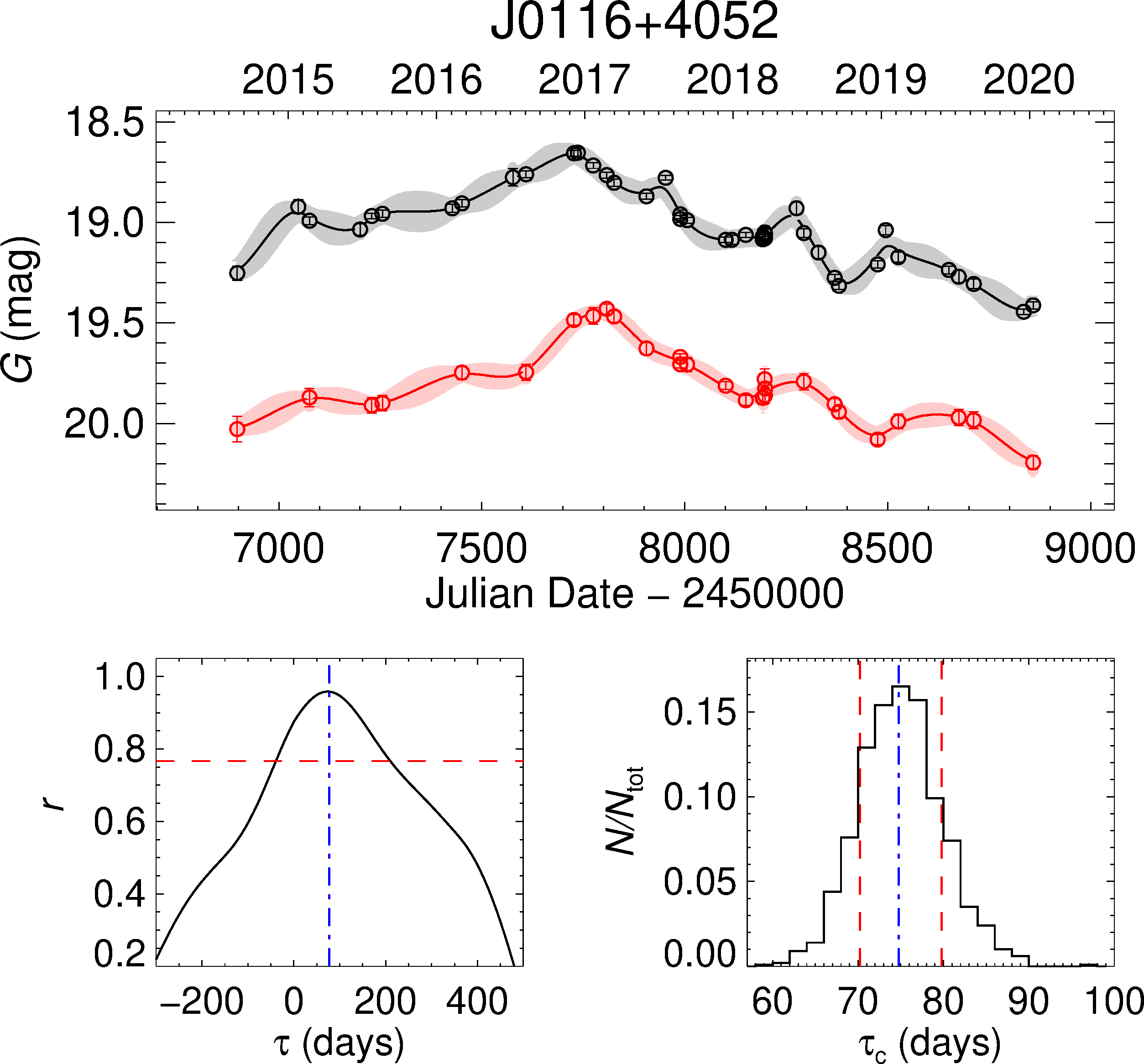}
   
   \vspace{0.5cm}
   \includegraphics[width=4.4cm]{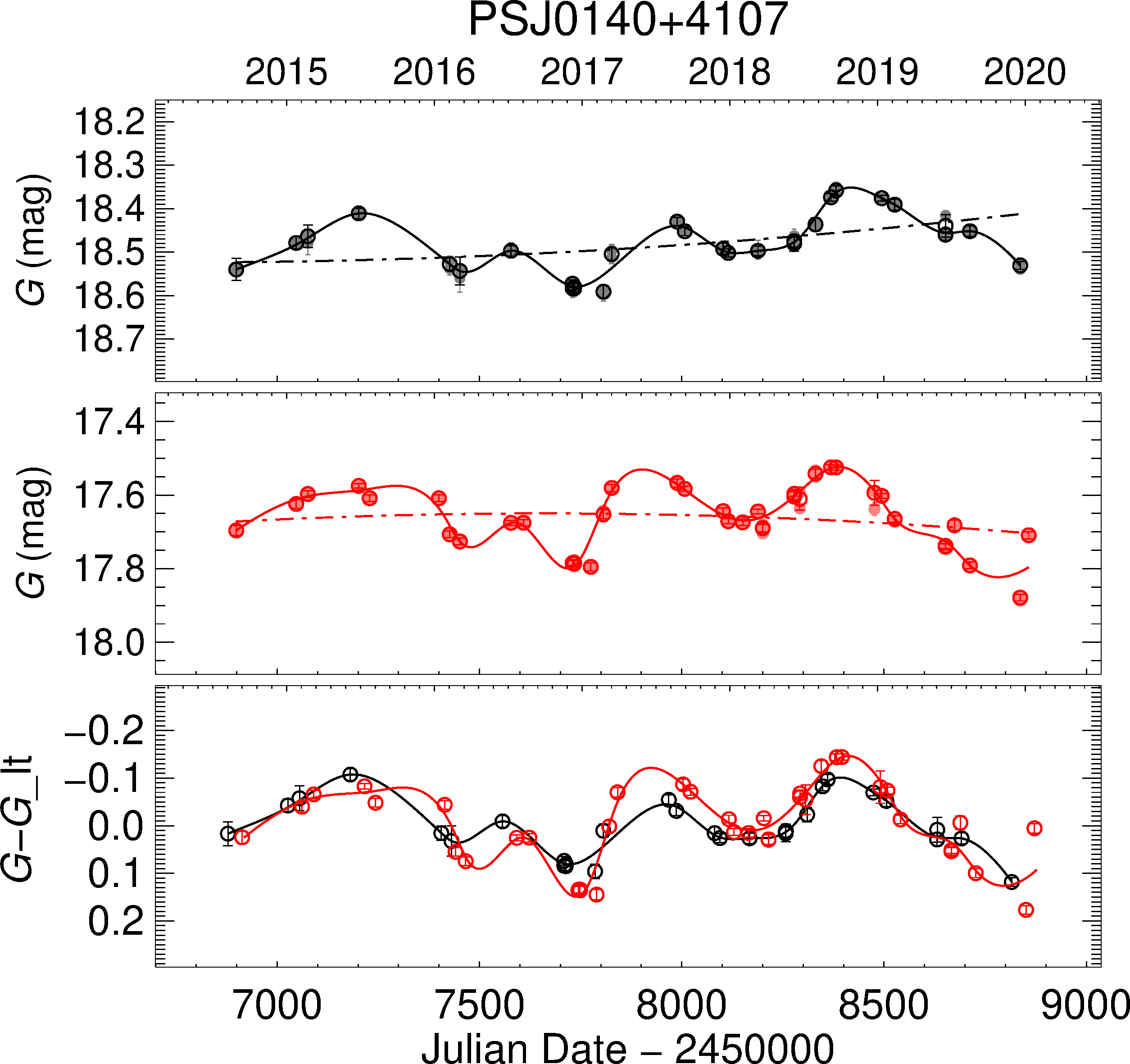}
   \includegraphics[width=4.2cm]{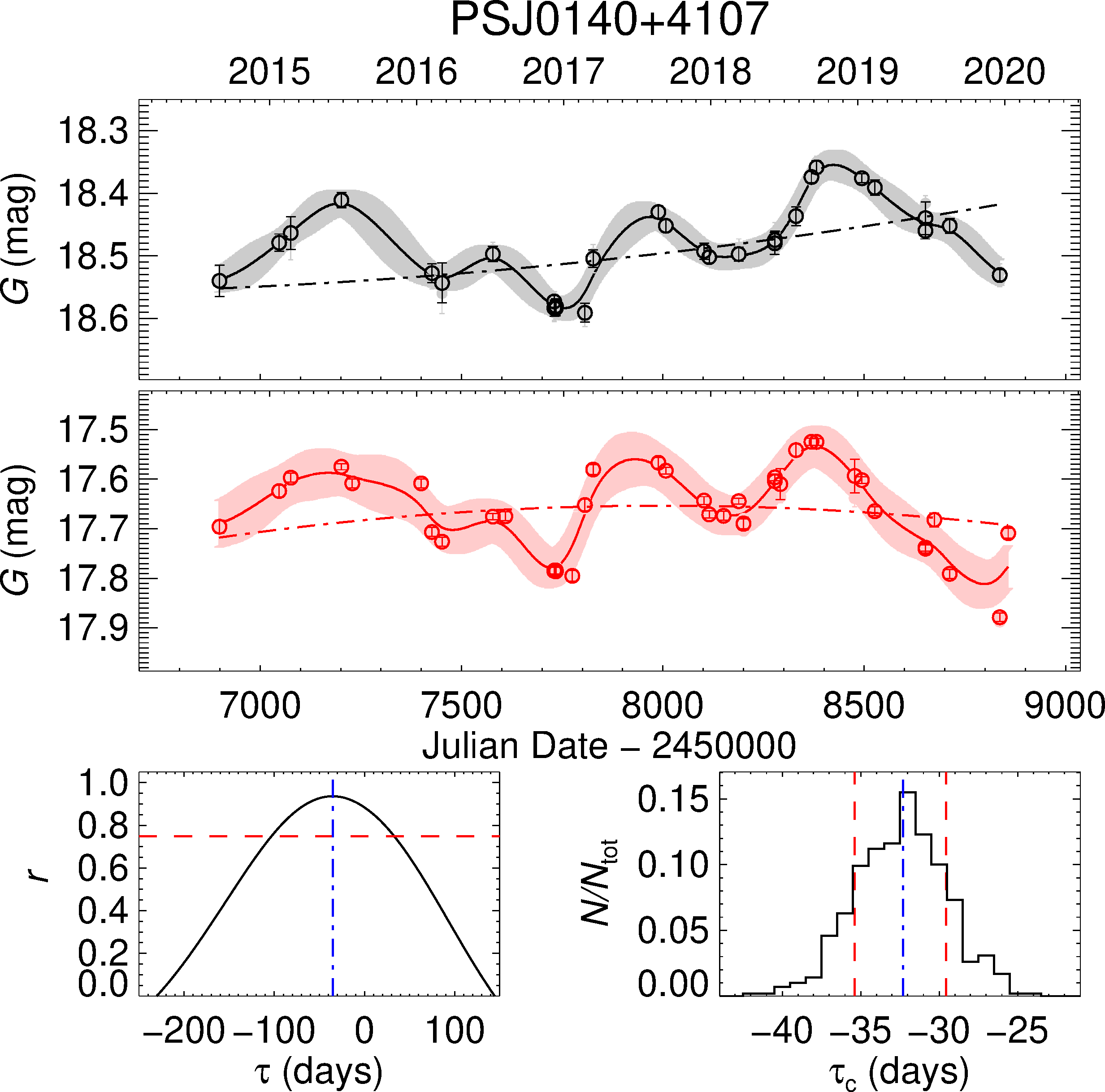}
   \hspace{0.5cm}
   \includegraphics[width=4.4cm]{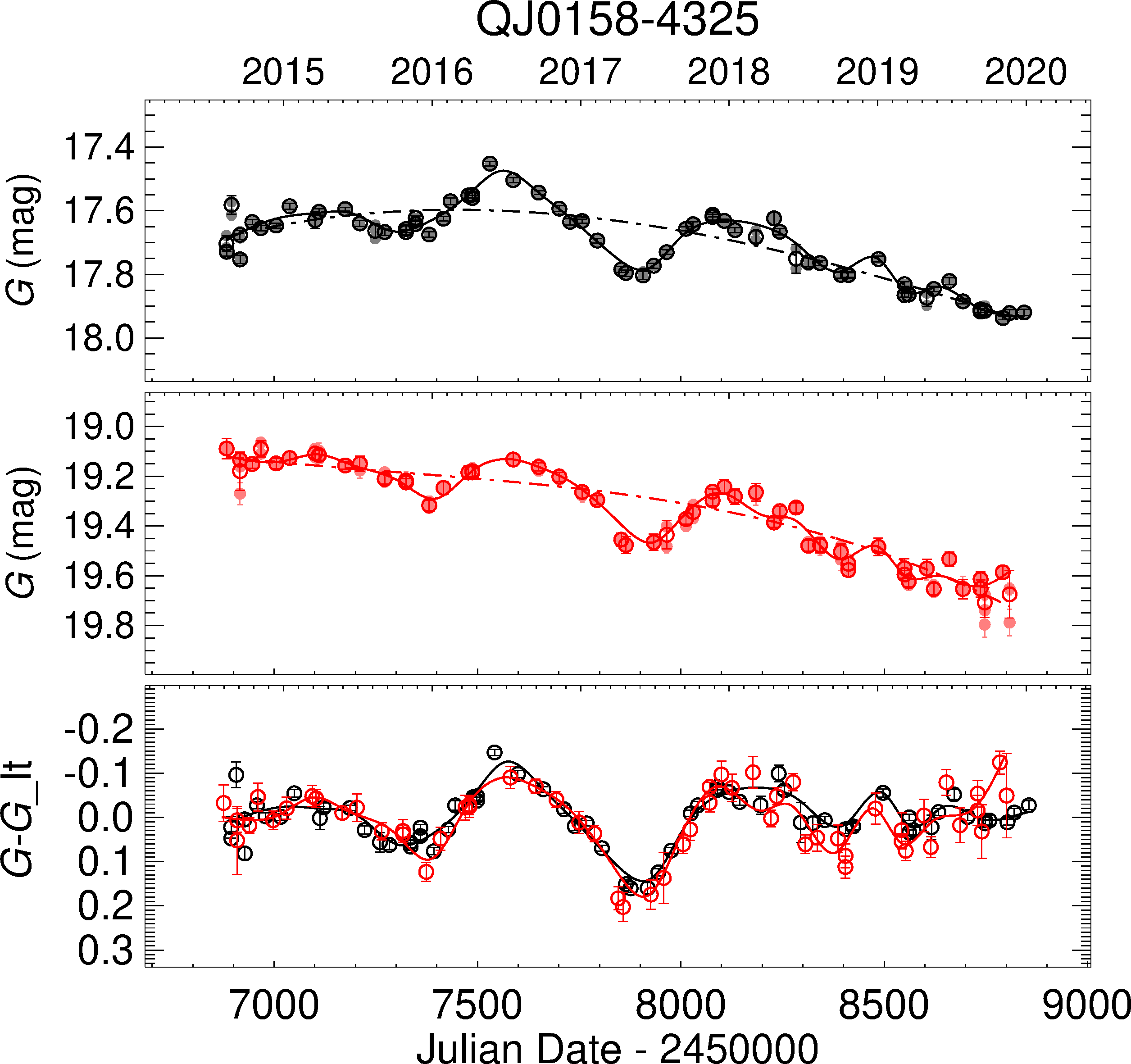}
   \includegraphics[width=4.2cm]{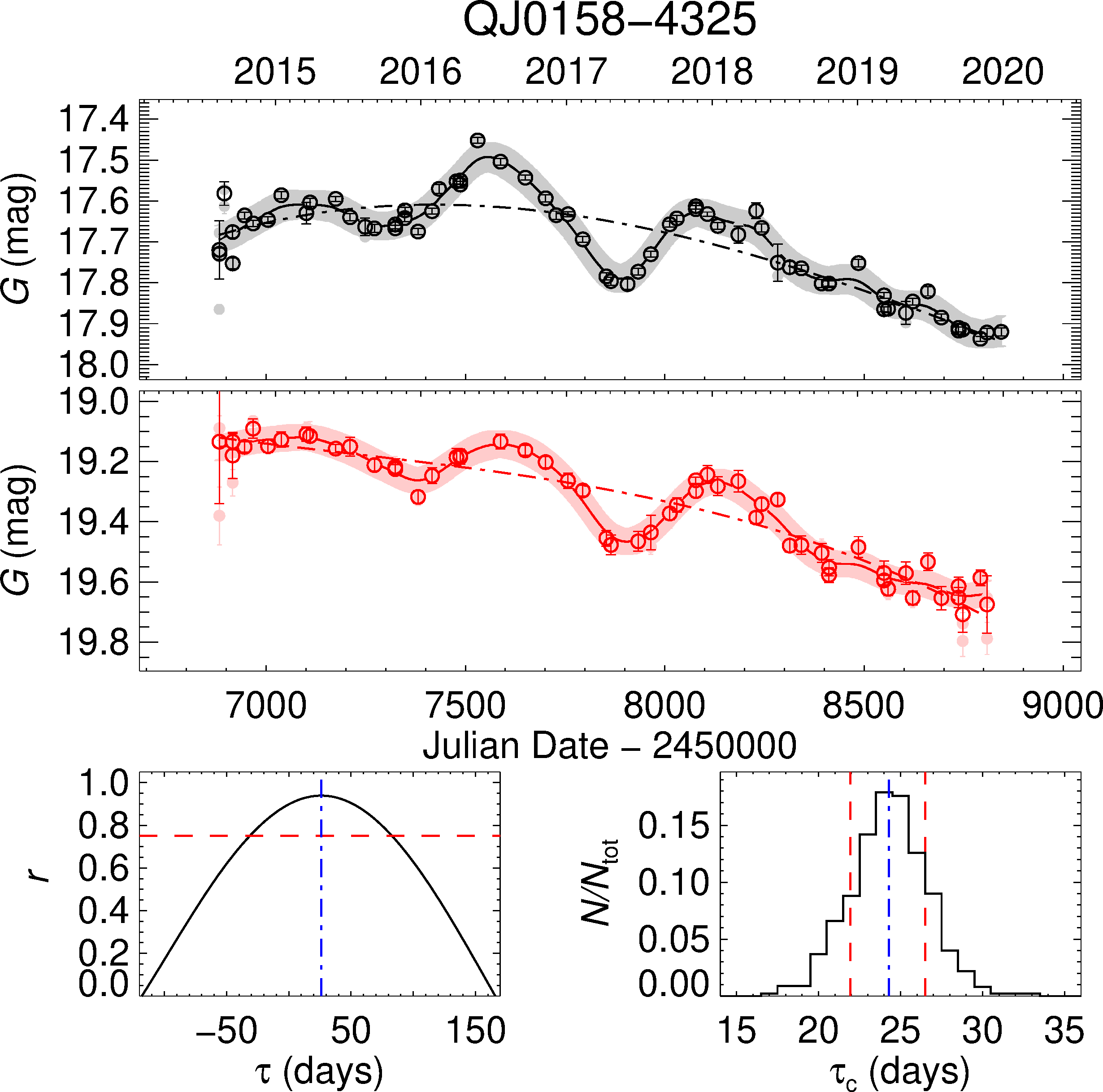}

   \vspace{0.5cm}
   \includegraphics[width=4.4cm]{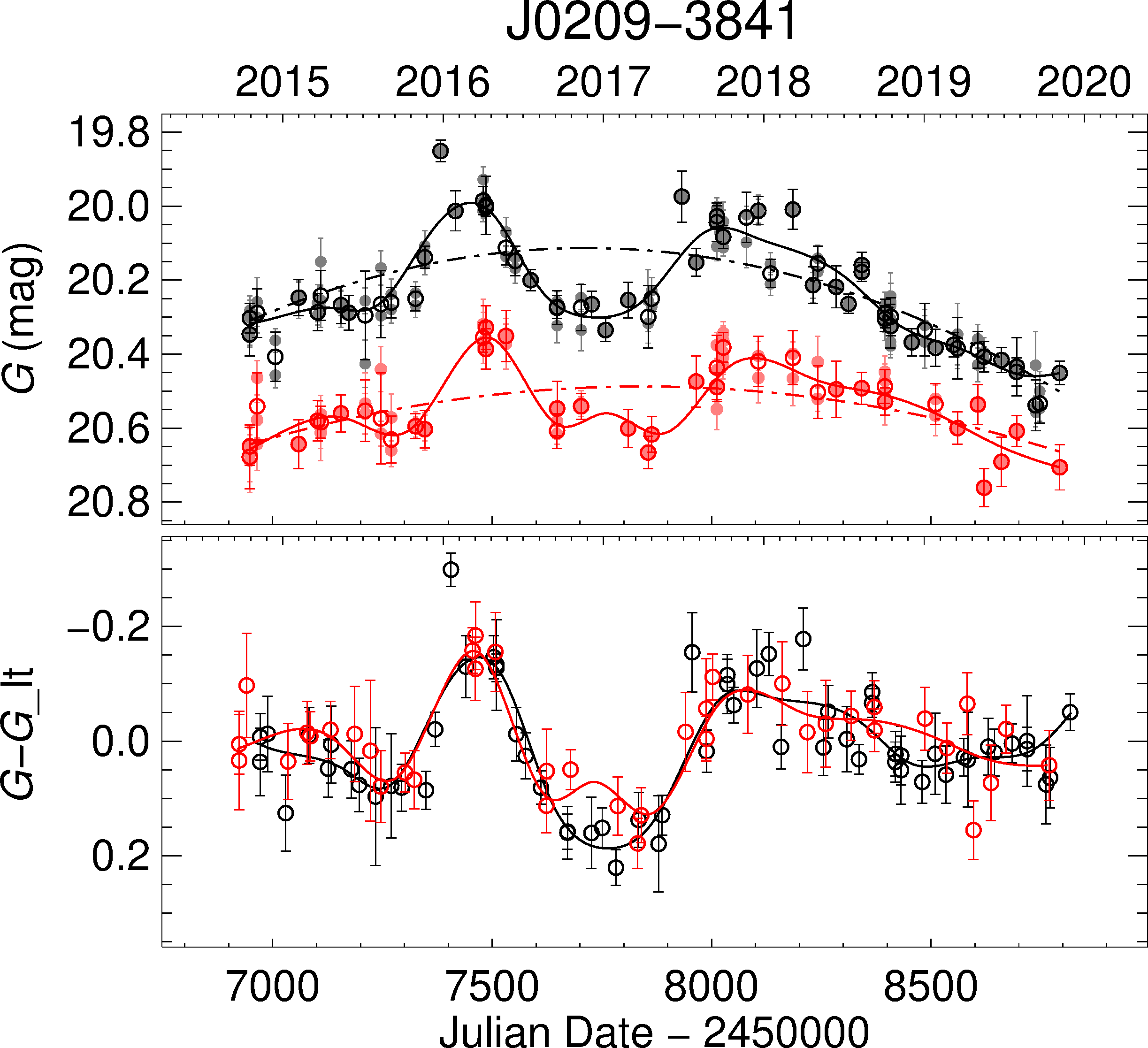}
   \includegraphics[width=4.2cm]{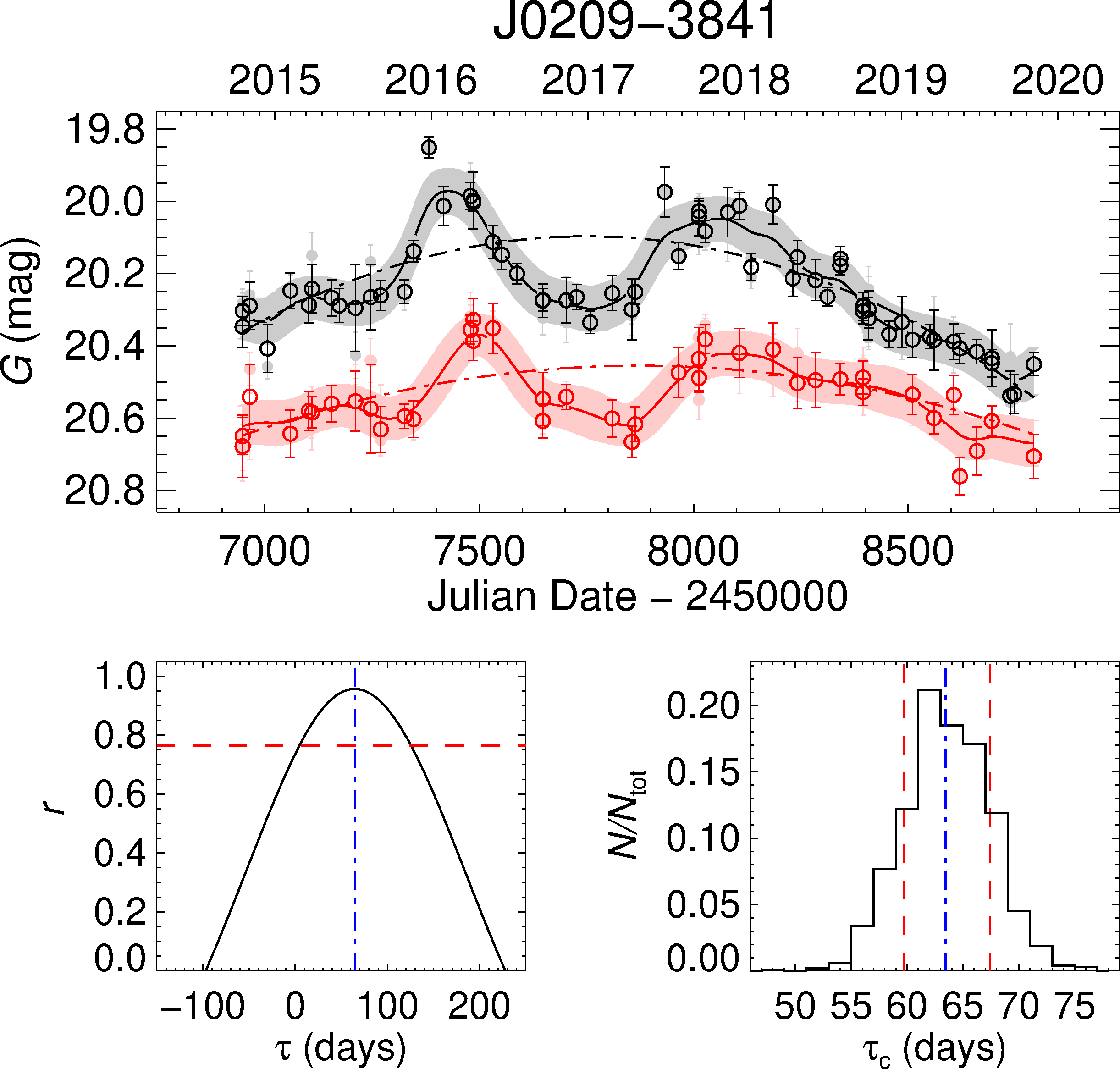}
   \hspace{0.5cm}
   \includegraphics[width=4.4cm]{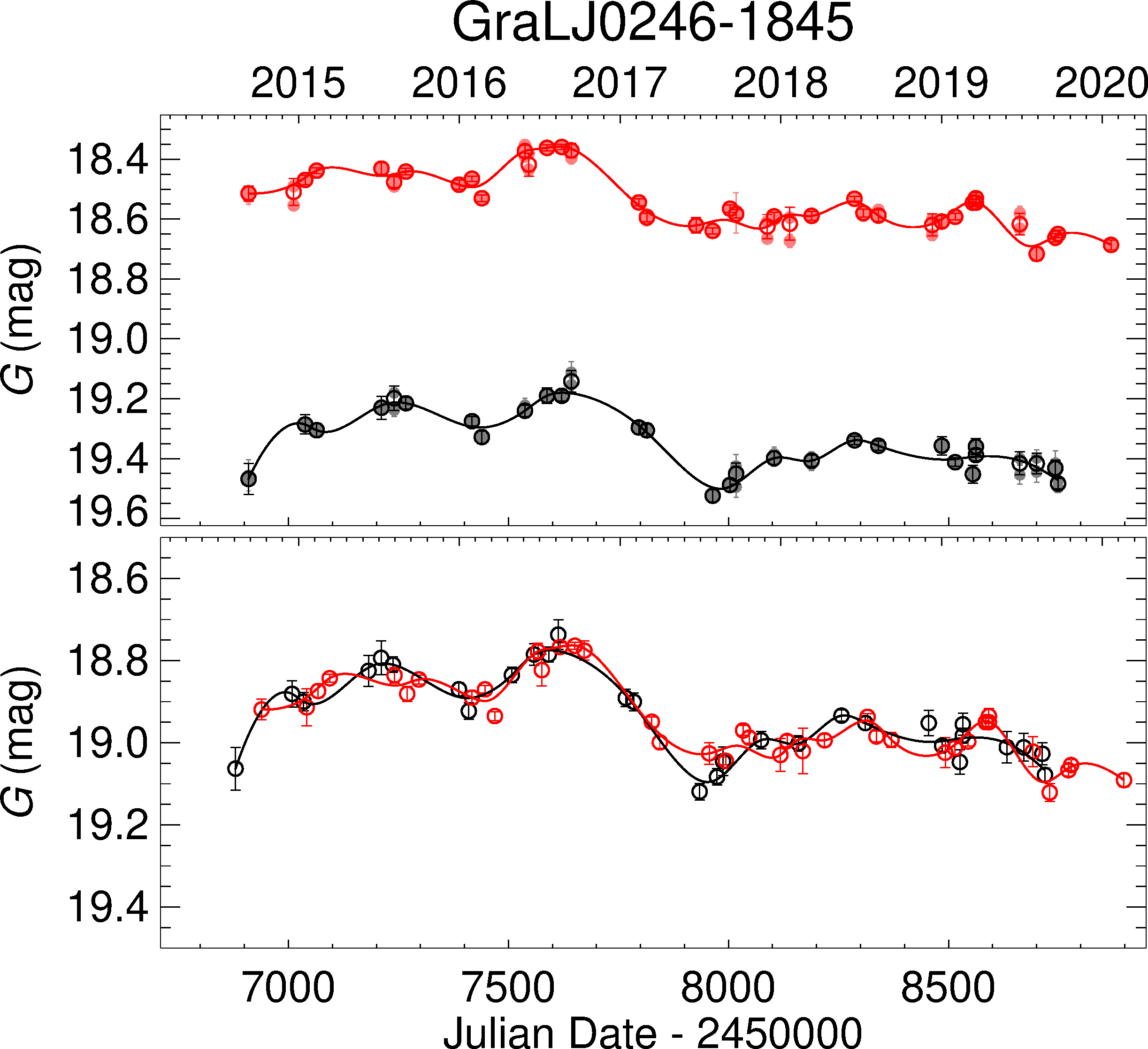}
   \includegraphics[width=4.2cm]{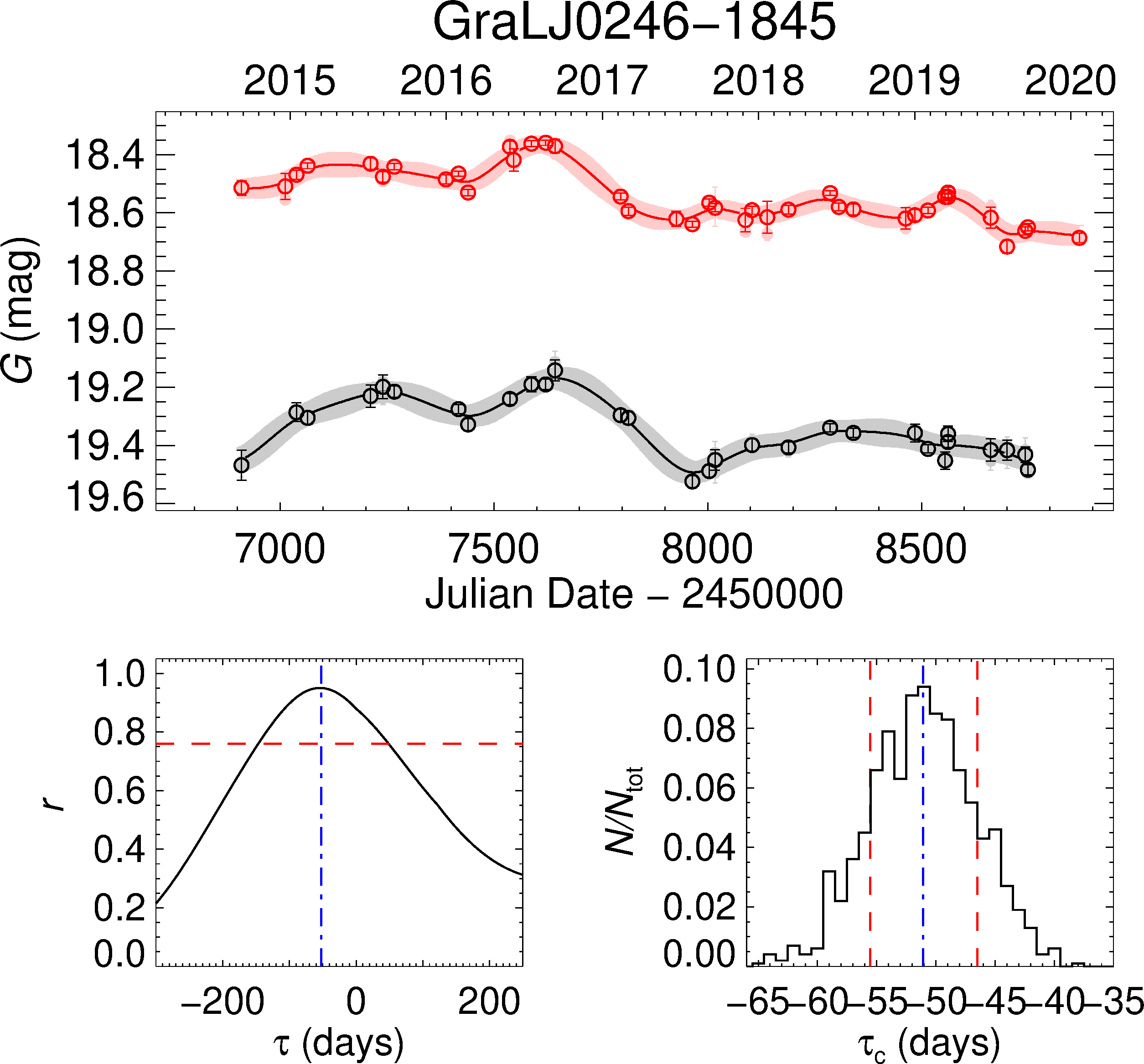}

    \vspace{0.5cm}
    \includegraphics[width=4.4cm]{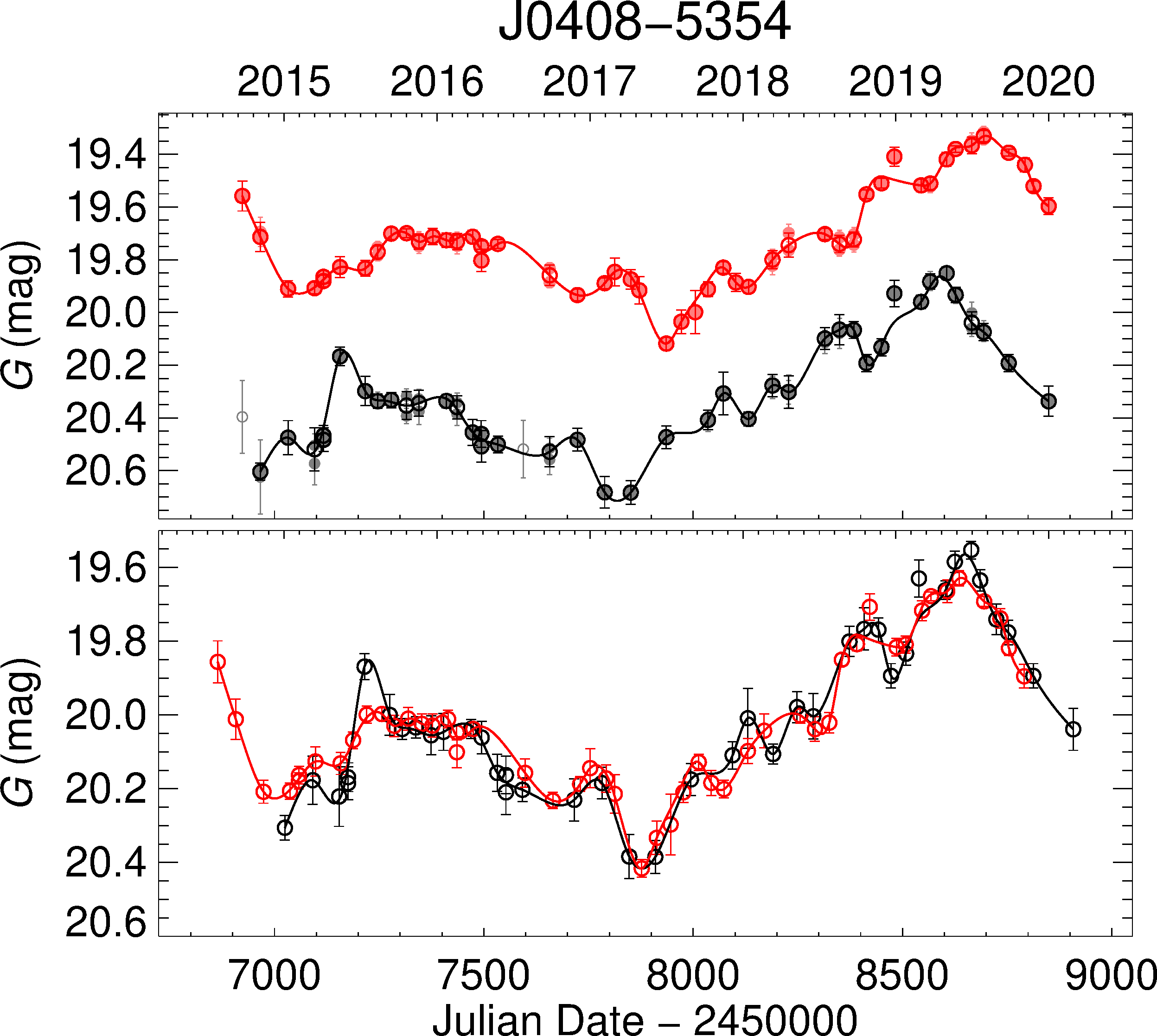}
   \includegraphics[width=4.2cm]{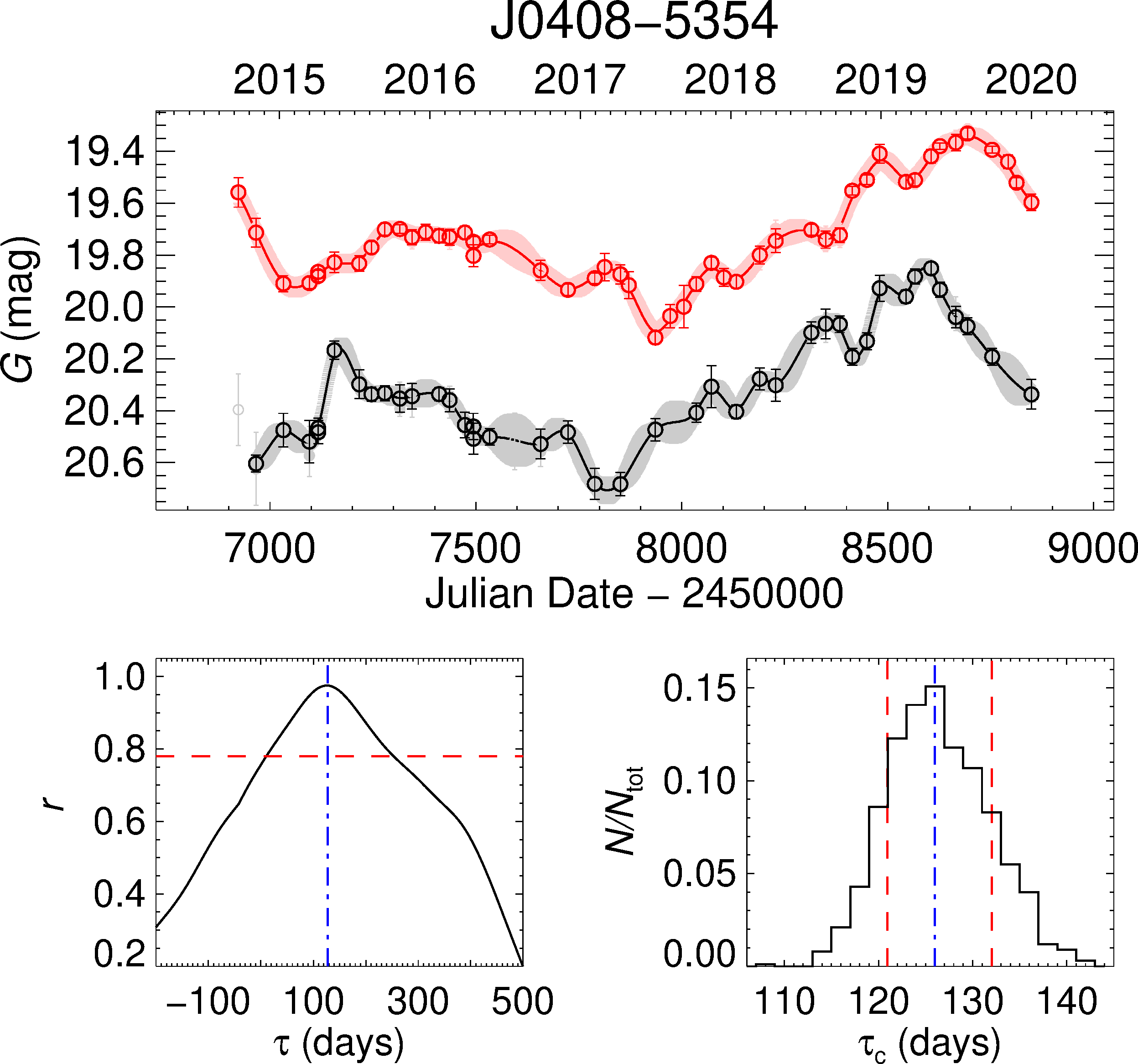}
   \hspace{0.5cm}
   \includegraphics[width=4.4cm]{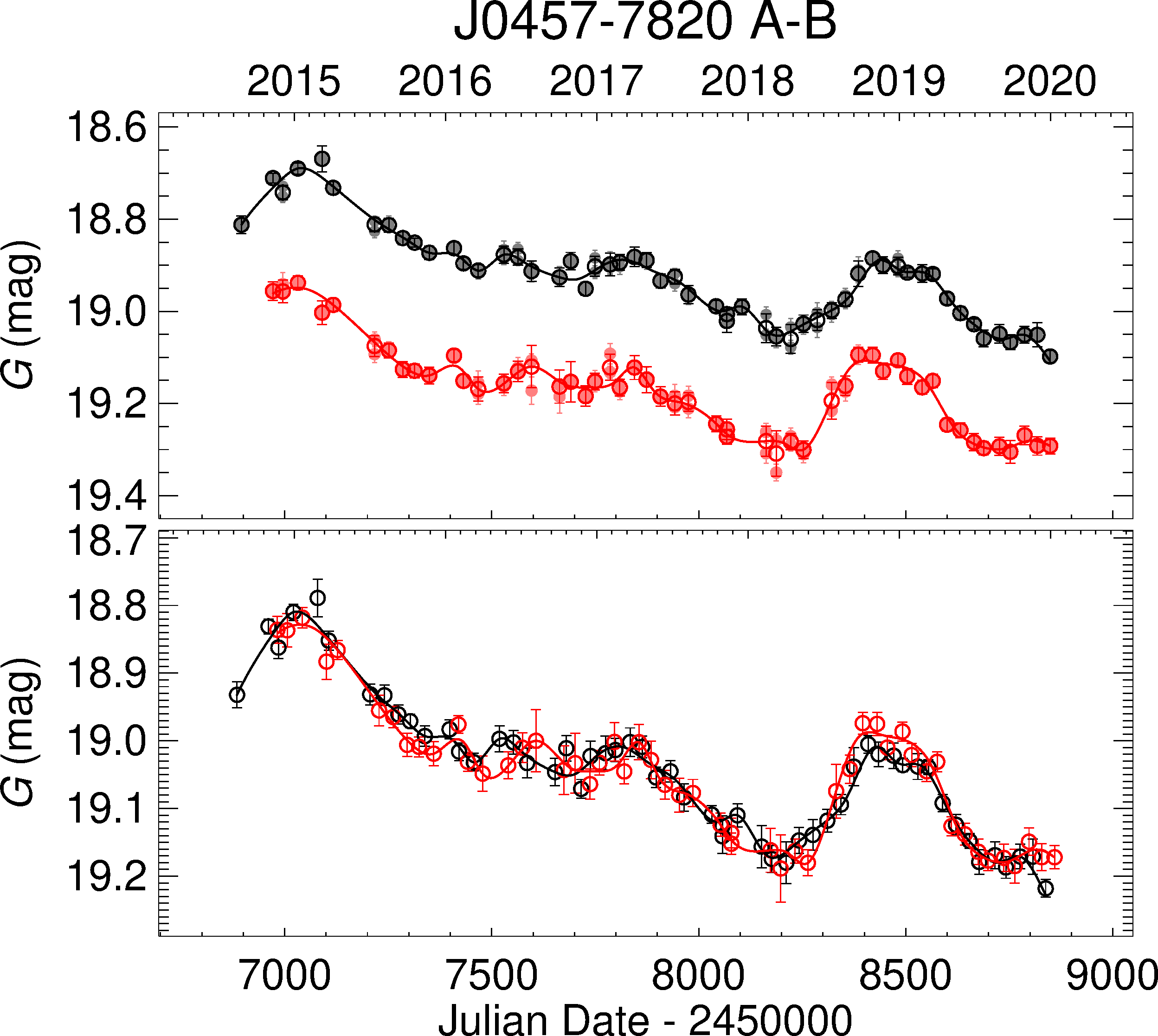}
   \includegraphics[width=4.2cm]{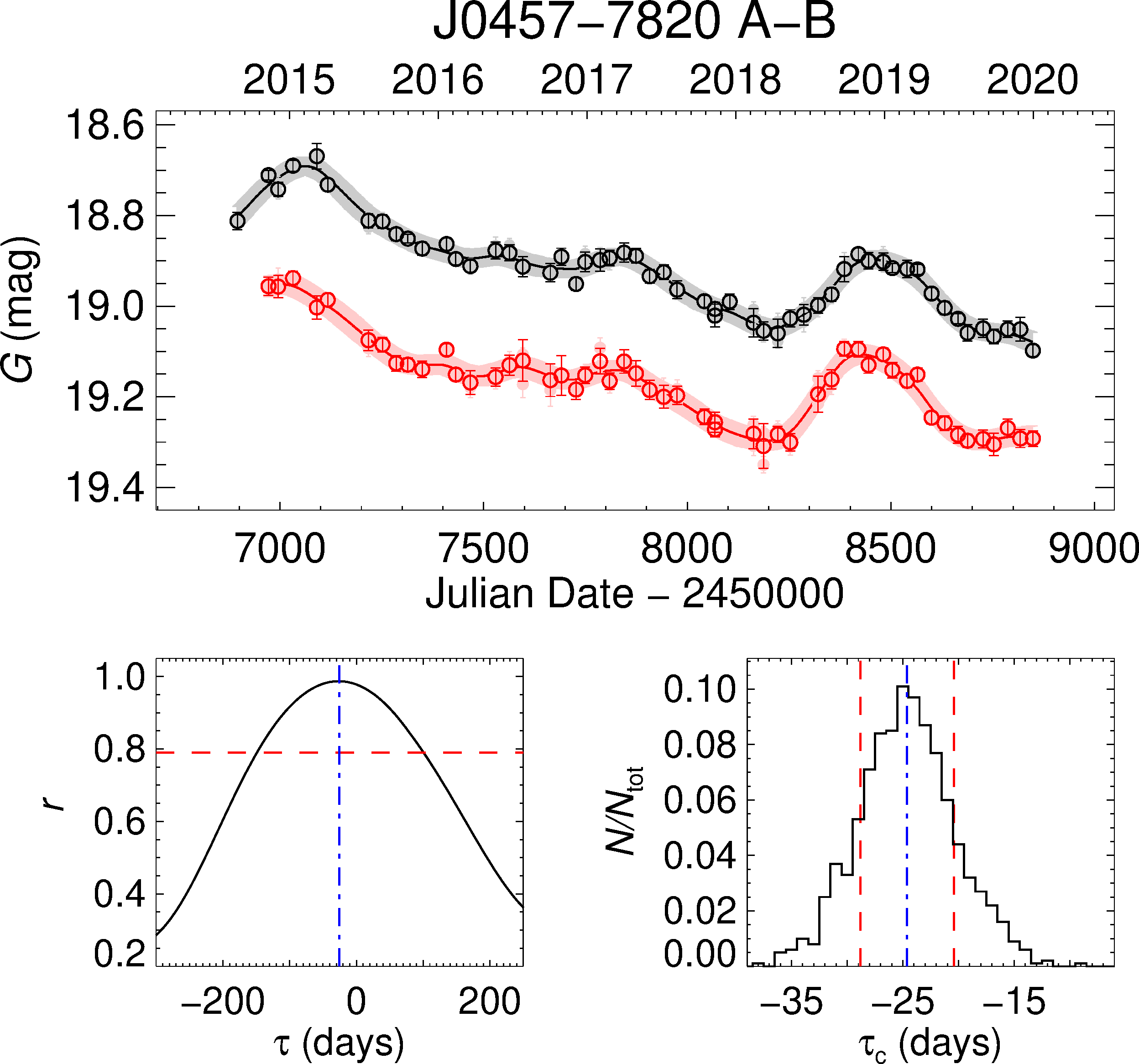}

   \caption{Results of our time delay estimates with uncertainty $>5$.
   For each quasar pair, the left panel shows the results of Method 1, while the right panel those of Method 2. 
   Top left: light curves of the lensed quasar images; small grey (light red) filled circles represent the data points of image 1 (image 2) after removal of the most uncertain data points (small empty circles); bigger black (red) empty circles mark the daily-binned light curve of image 1 (image 2); the thick solid lines of the same colour represent cubic spline interpolations; dashed-dotted lines correspond to the low-degree polynomials used to model the long-term variability due to microlensing when applied.
   Bottom left: Best-fit data-data (empty circles) and spline-spline matches (solid lines) after subtraction of the long-term polynomial trends if applicable. As in the top panel, image 1 is represented in black and image 2 in red. Both light curves are shifted by half time delay in opposite directions.
   Top right: light curves of the two images as in the left panel, with solid lines and light stripes showing the predictions of the GPR model and its uncertainty, respectively.
   Bottom right-left: DCF between the GPRs of the two images; the vertical dotted-dashed blue line indicates the value of the average centroid considering a threshold of 80\% of the maximum value (red dashed line).
   Bottom right-right: the distribution of the average centroids obtained by running the DCF on 1000+1000 Monte Carlo simulations of image 1 and image 2 with the FR/RSS technique. The dotted-dashed blue line marks the median value and the red dashed lines its $1 \sigma$ uncertainty.}
   \label{figures}
\end{figure*}

\setcounter{figure}{0}

\begin{figure*}
   \centering

    \includegraphics[width=4.4cm]{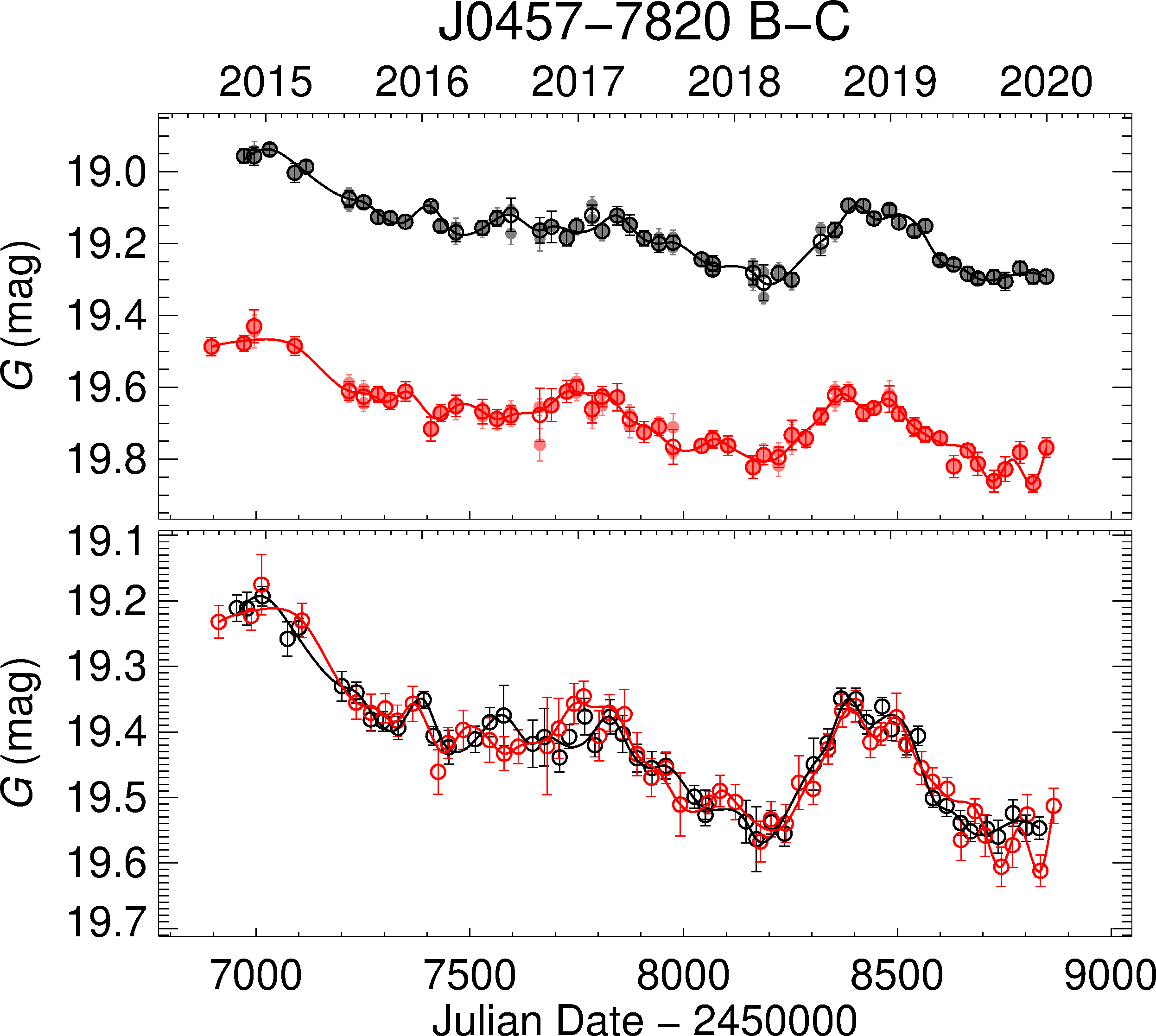}
   \includegraphics[width=4.2cm]{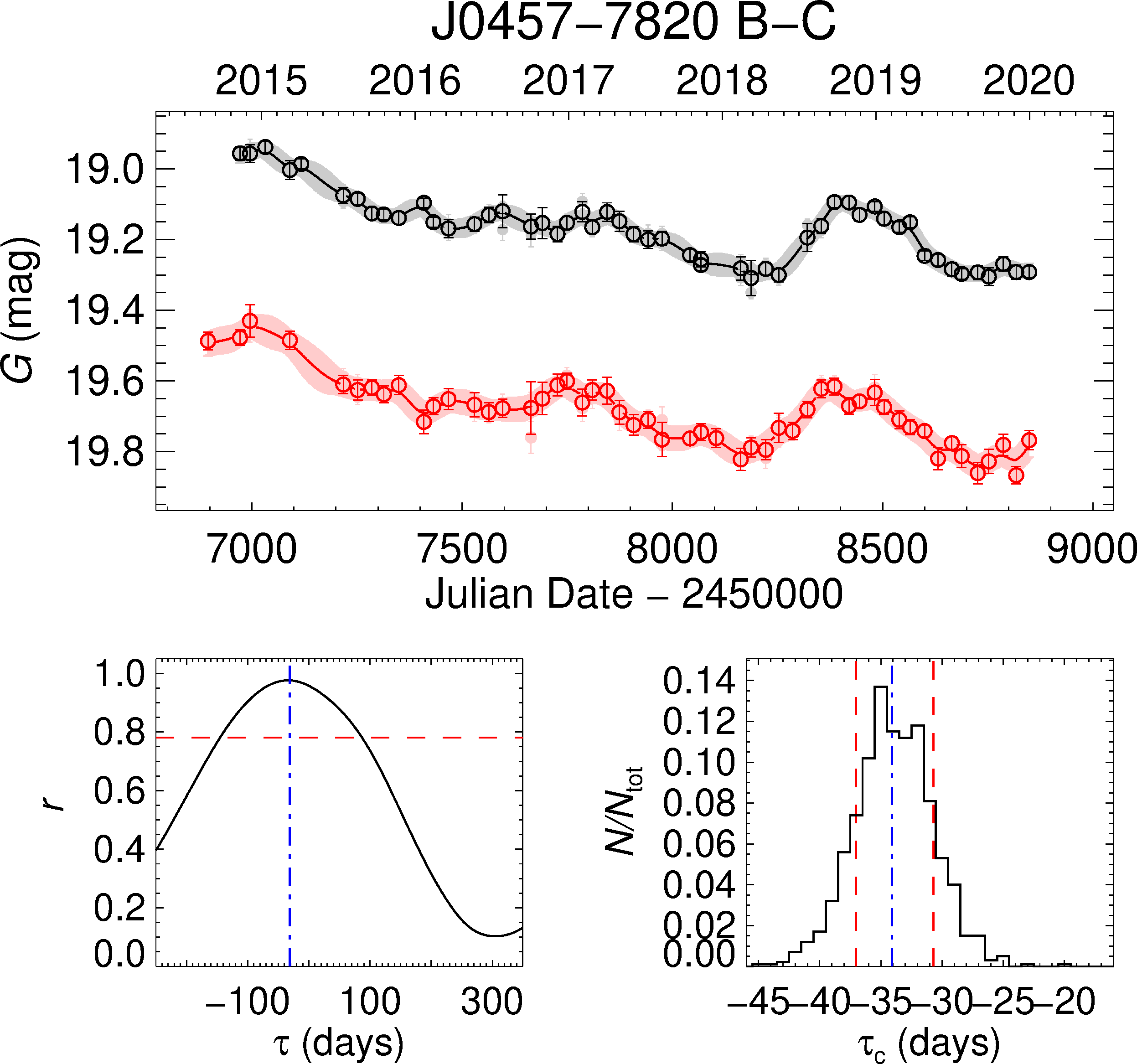}
   \hspace{0.5cm}
   \includegraphics[width=4.4cm]{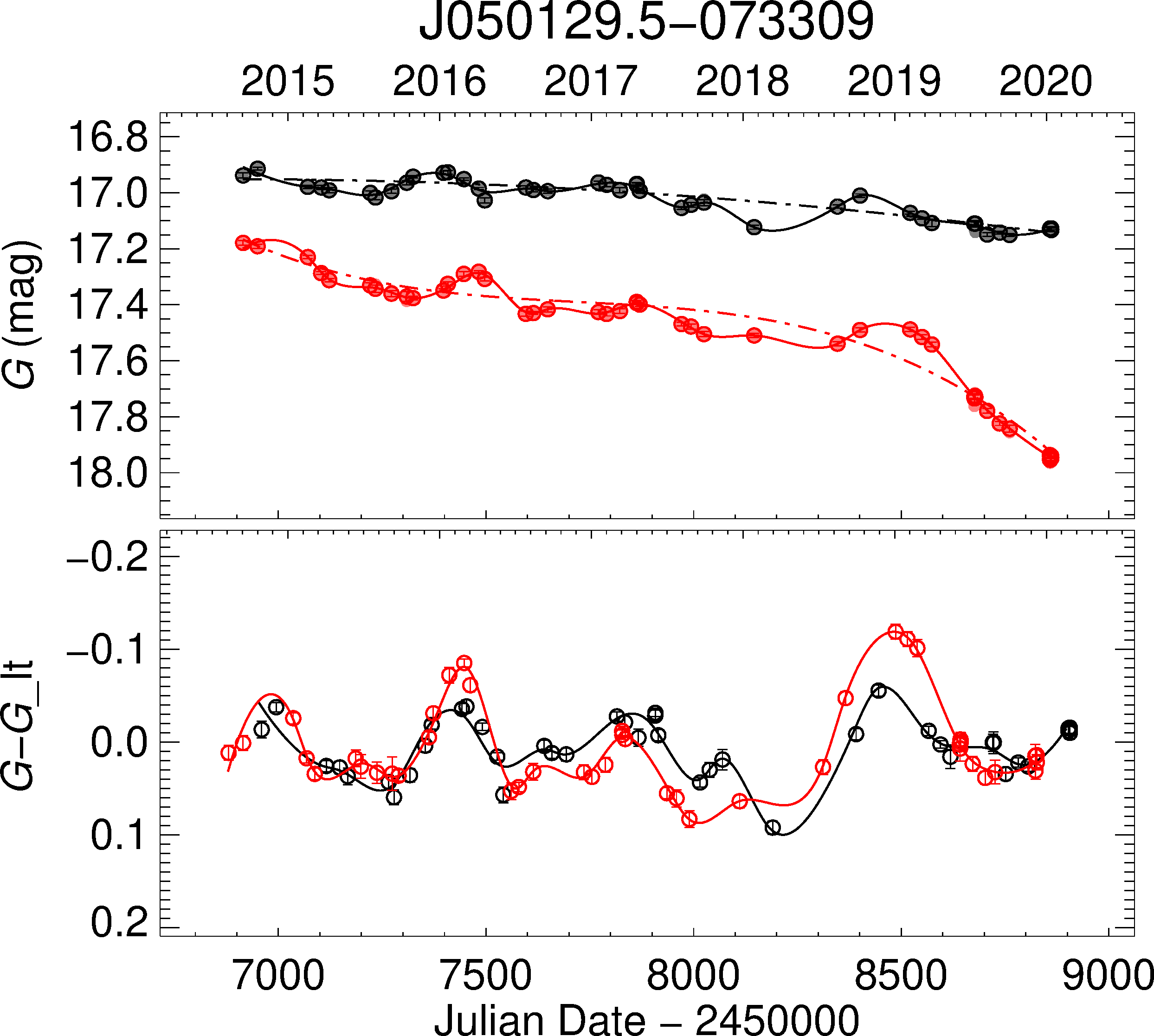}
   \includegraphics[width=4.2cm]{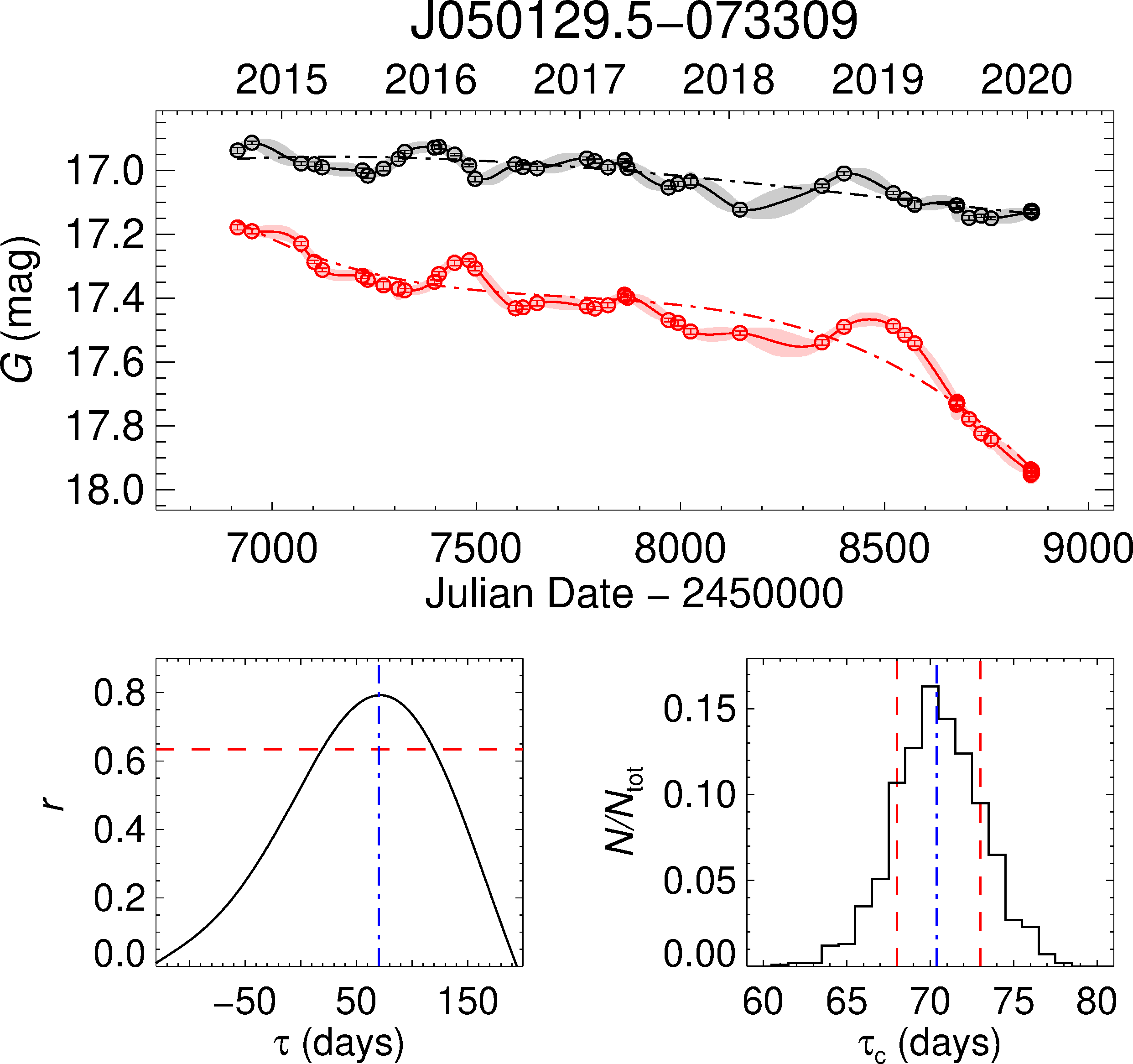}

    \vspace{0.5cm}
   \includegraphics[width=4.4cm]{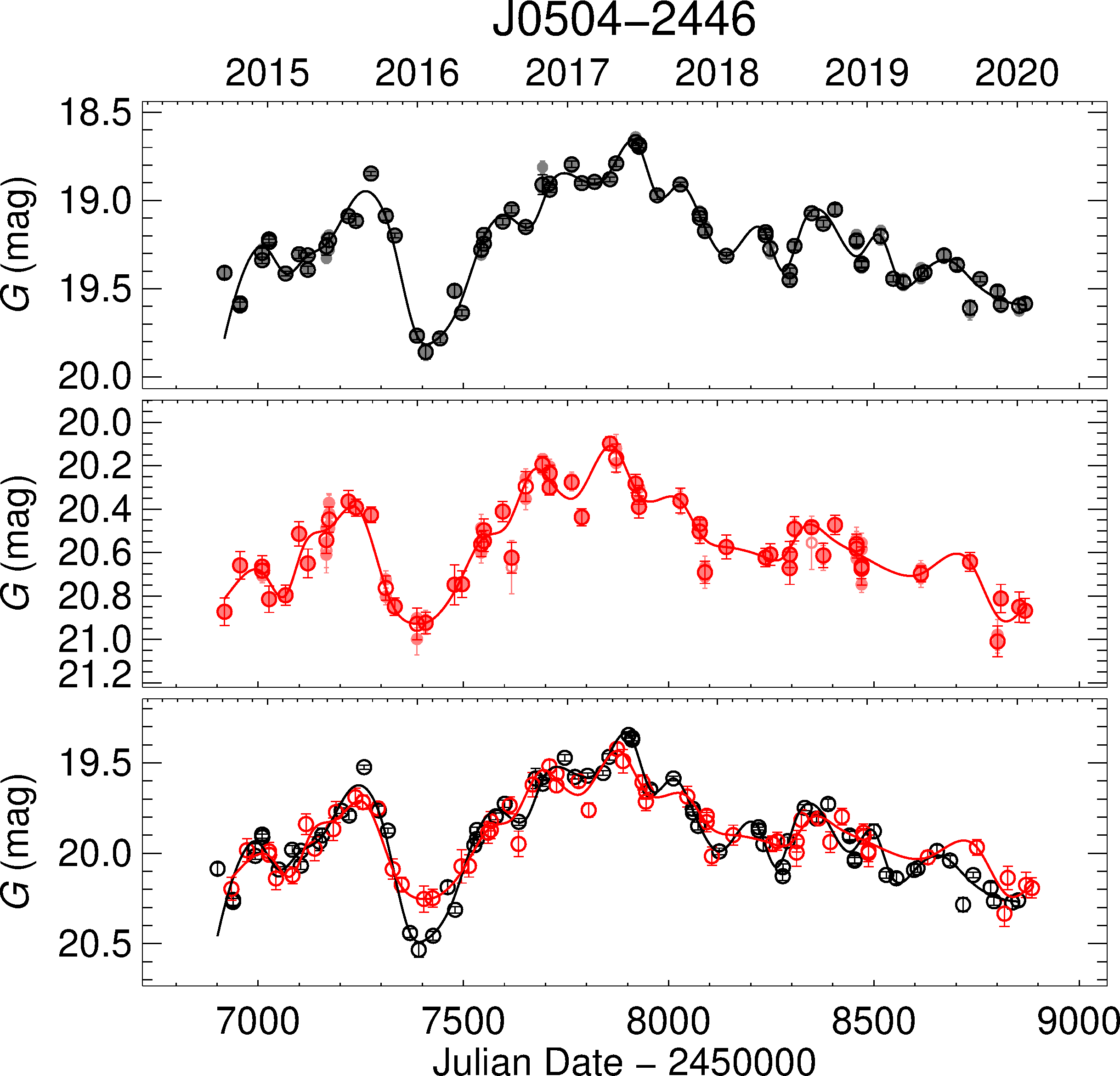}
   \includegraphics[width=4.2cm]{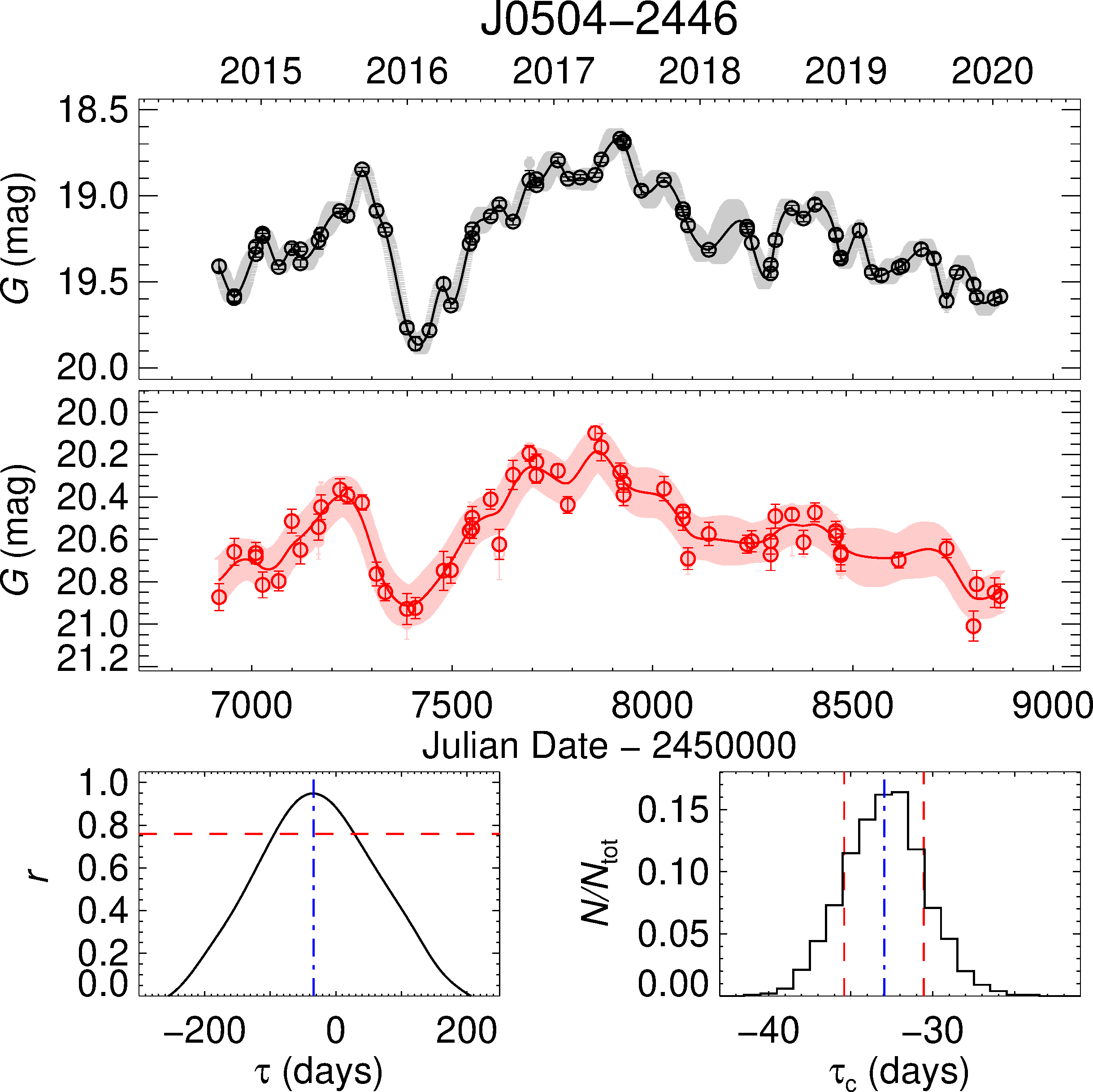}
   \hspace{0.5cm}
   \includegraphics[width=4.4cm]{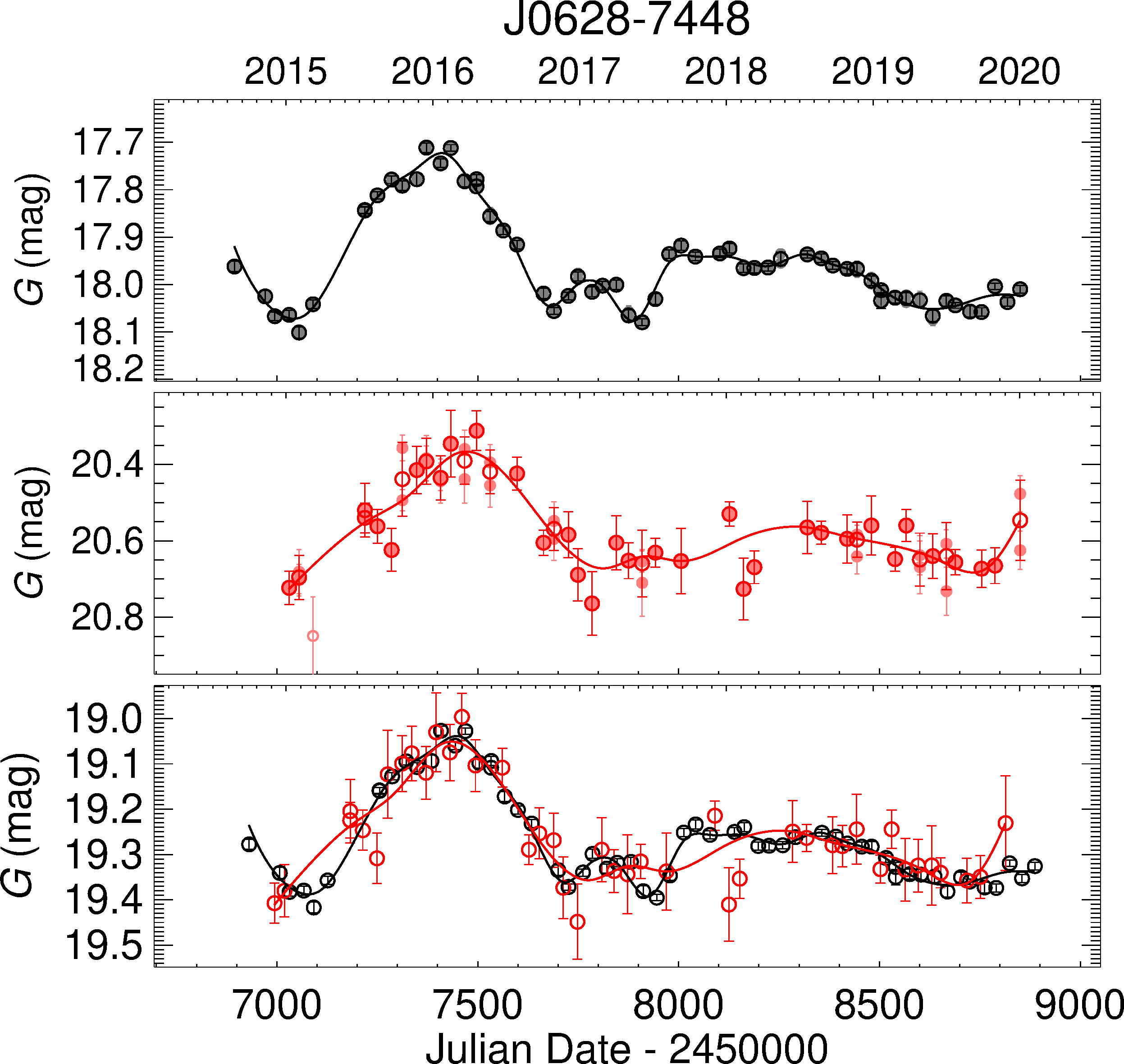}
   \includegraphics[width=4.2cm]{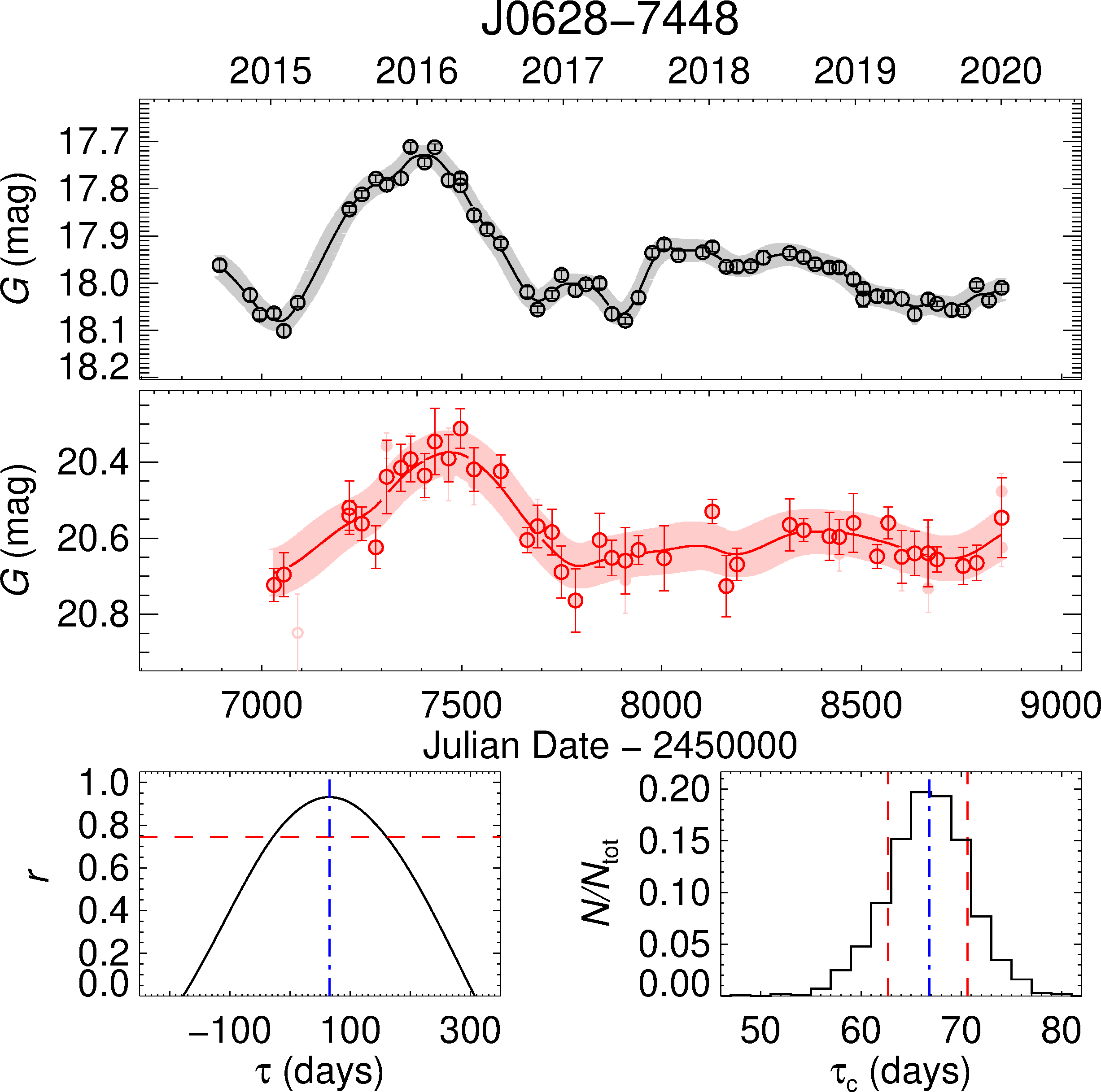}

   \vspace{0.5cm}
    \includegraphics[width=4.4cm]{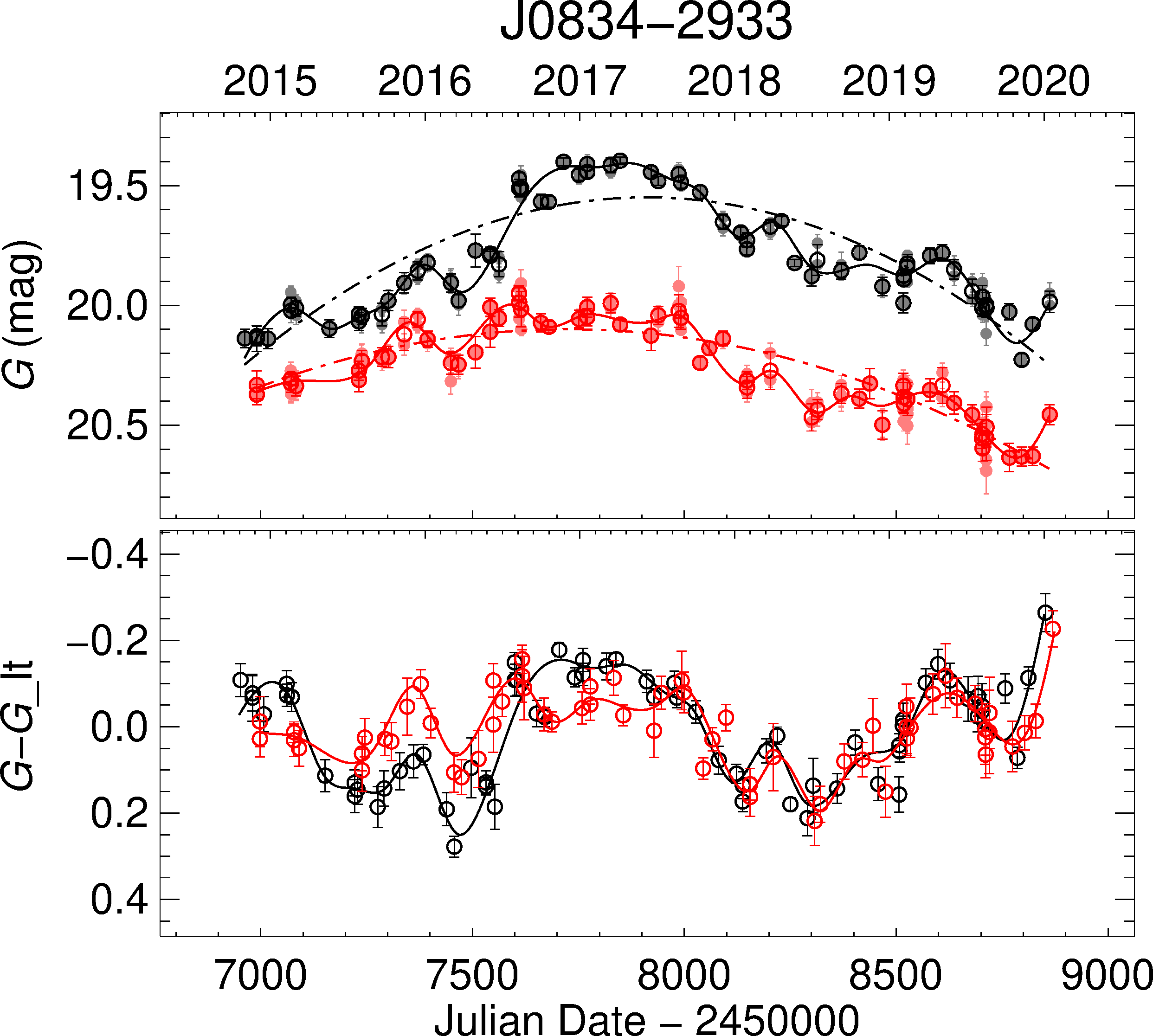}
   \includegraphics[width=4.2cm]{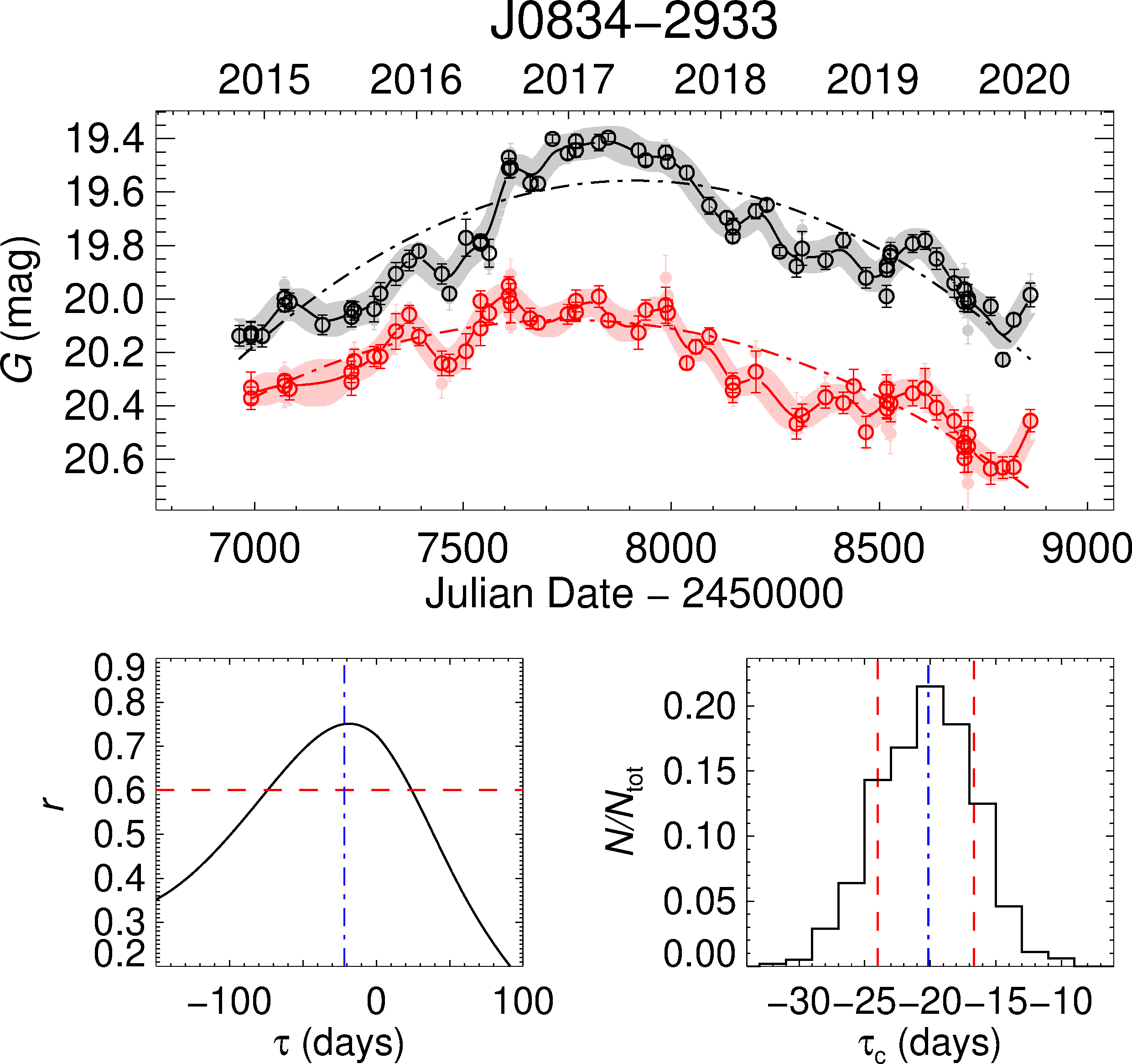}
   \hspace{0.5cm}
   \includegraphics[width=4.4cm]{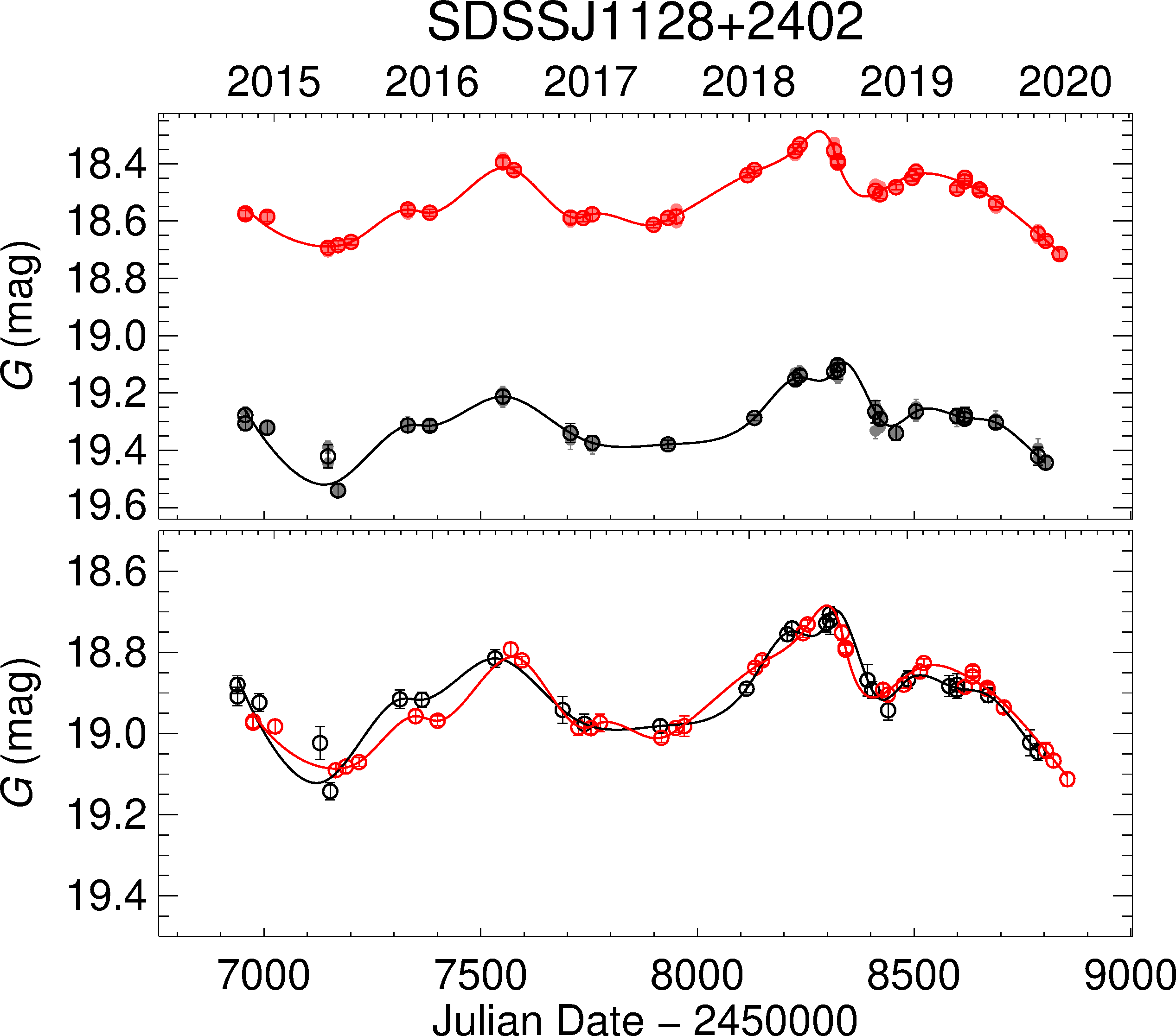}
   \includegraphics[width=4.2cm]{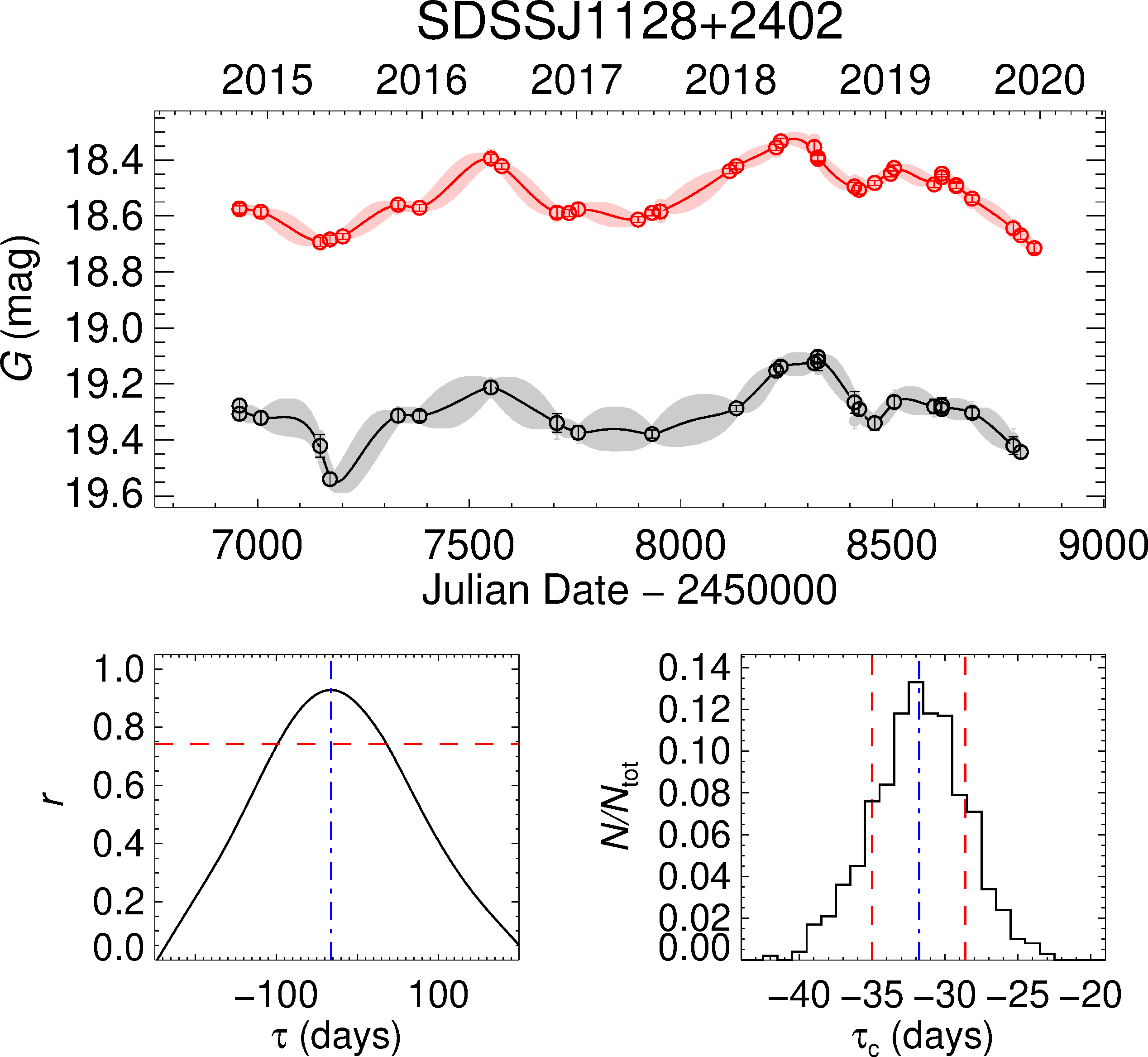}

      \vspace{0.5cm}
   \includegraphics[width=4.4cm]{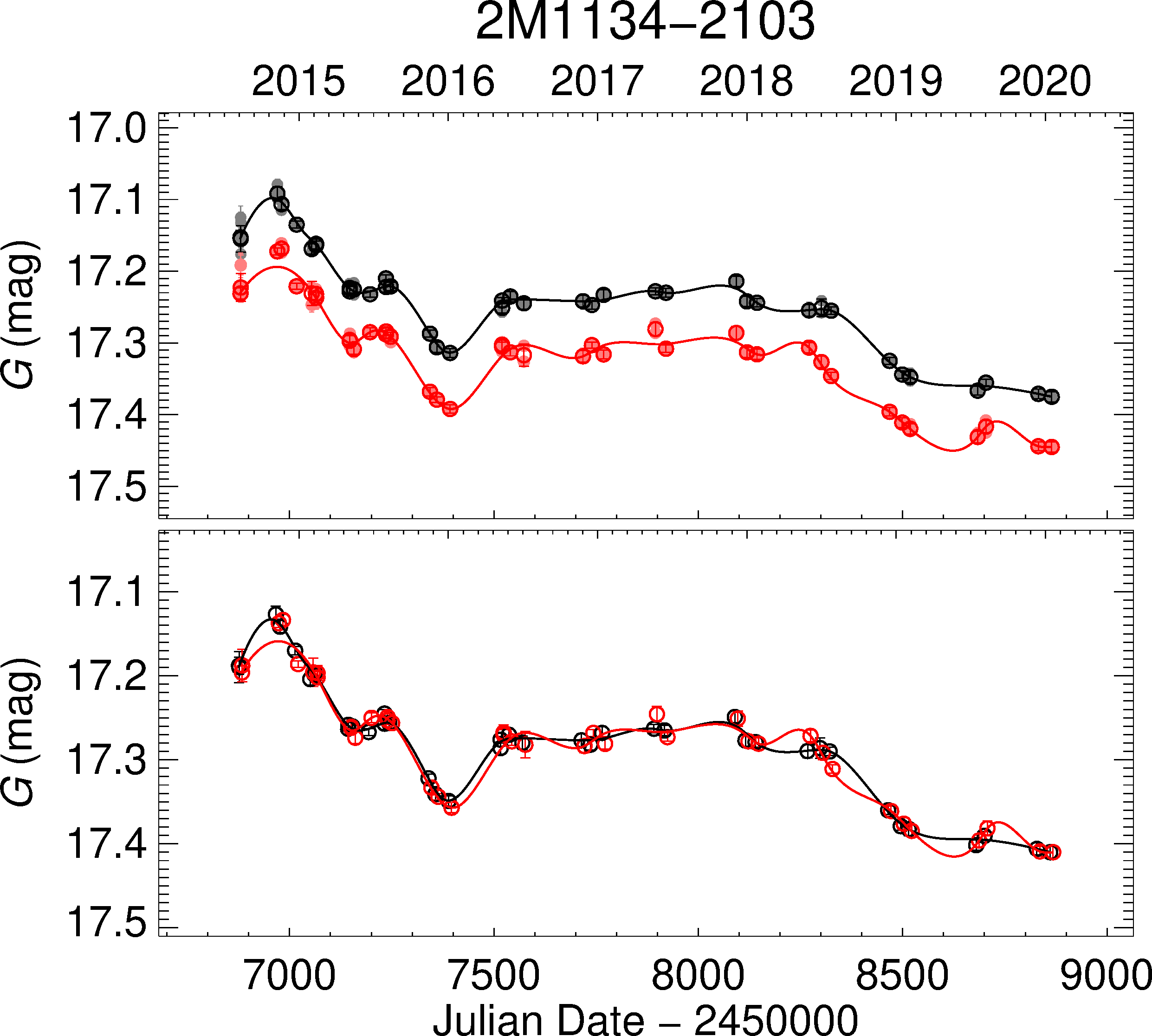}
   \includegraphics[width=4.2cm]{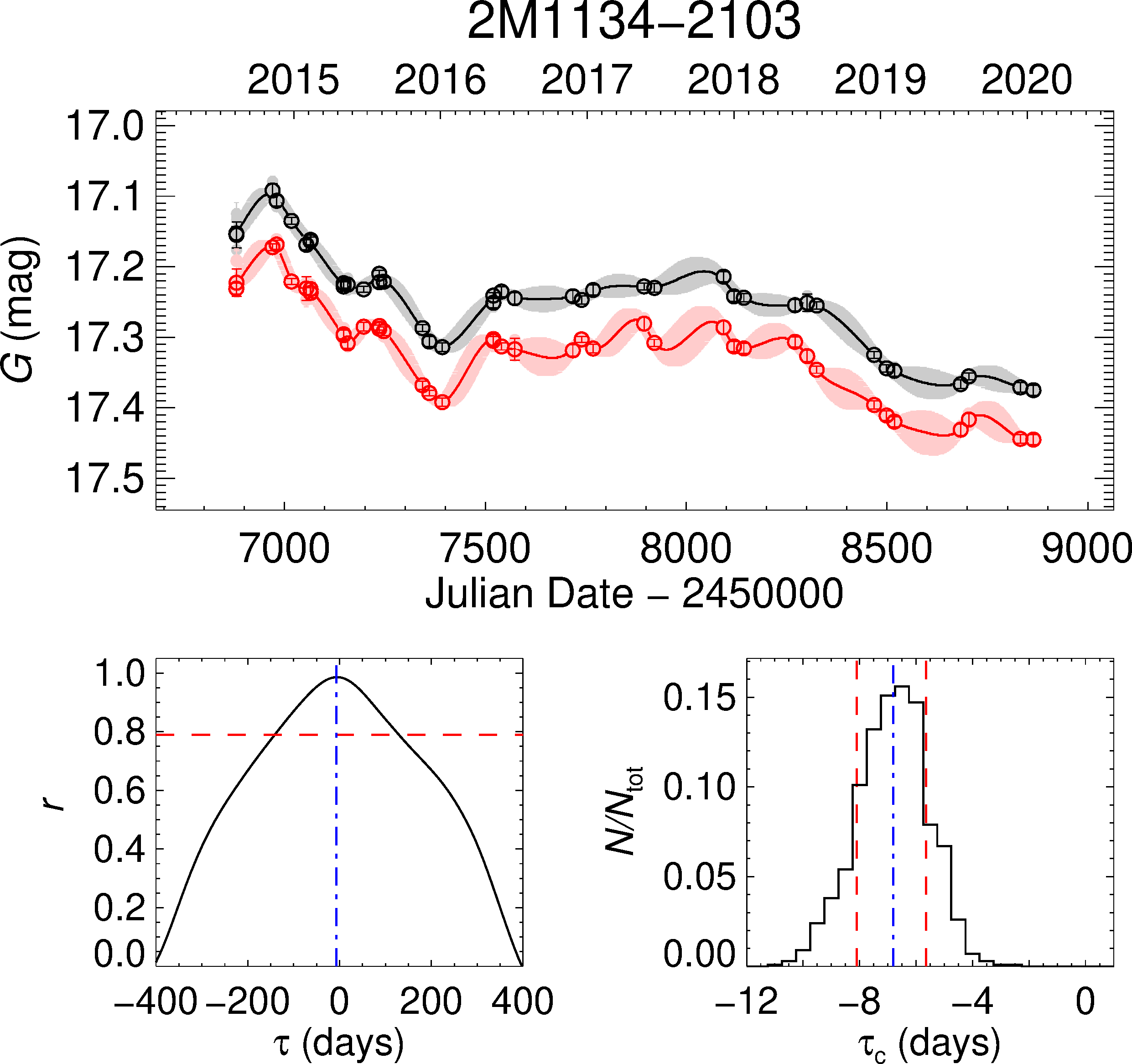}
   \hspace{0.5cm}
   \includegraphics[width=4.4cm]{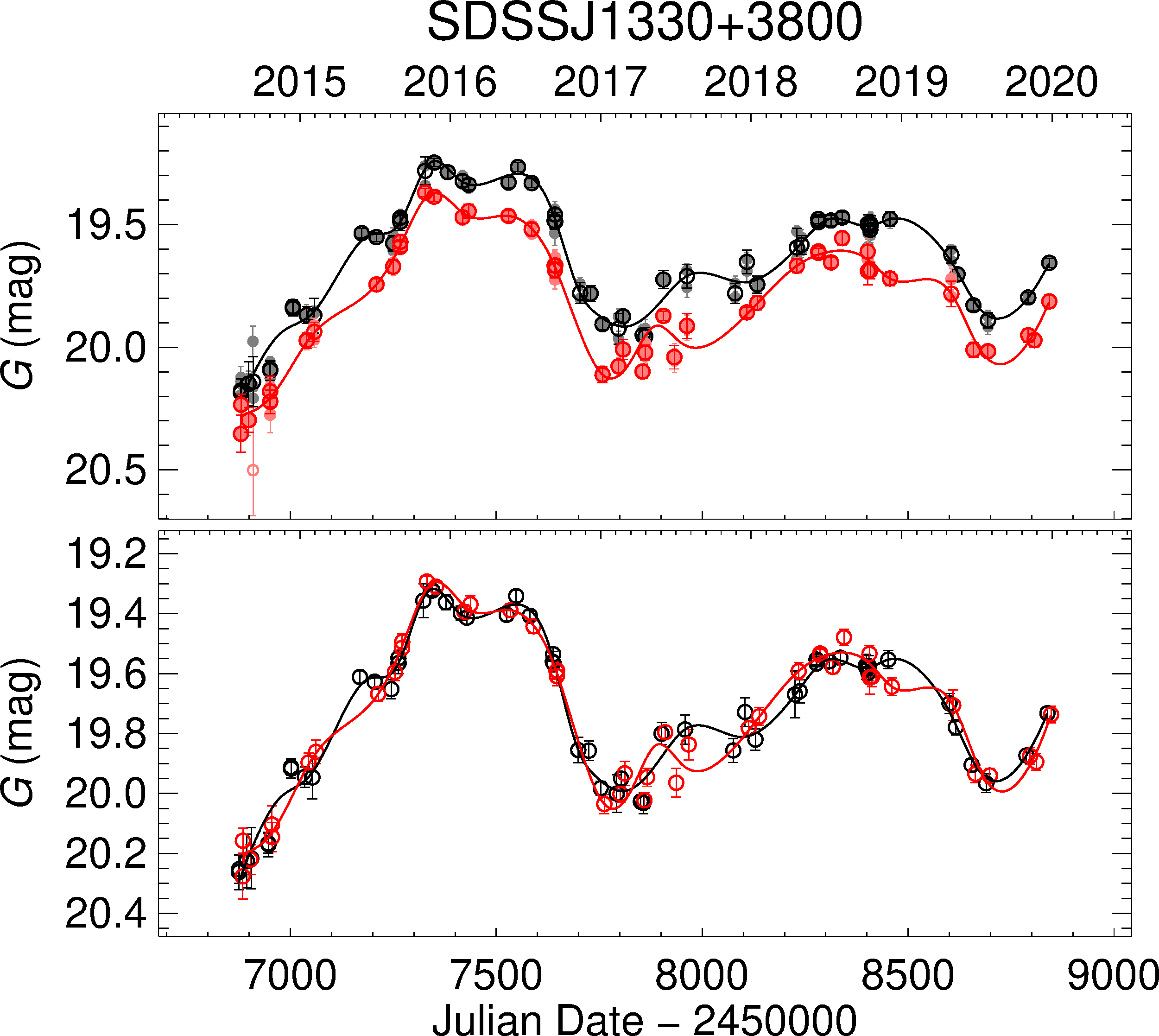}
   \includegraphics[width=4.2cm]{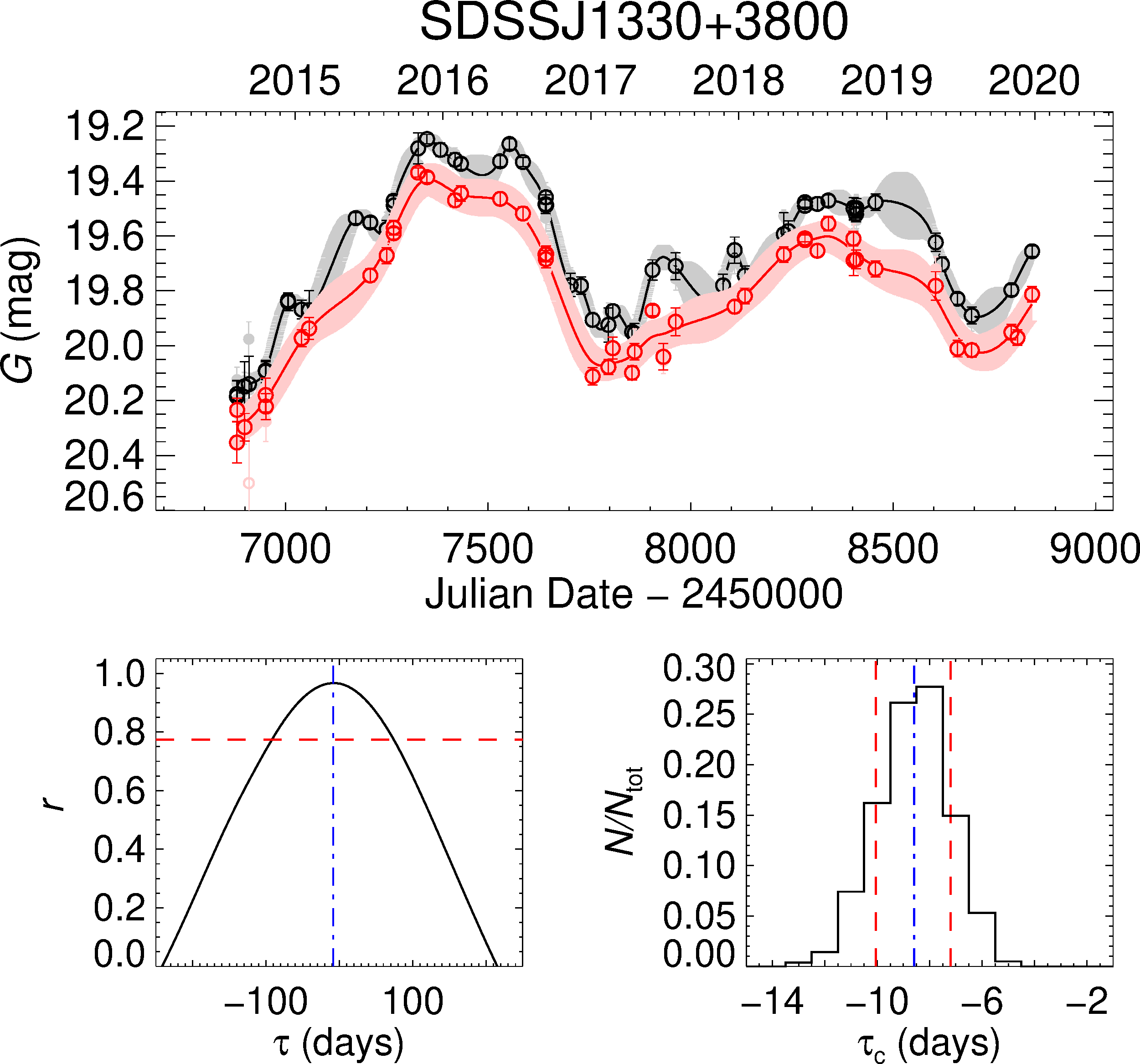}

      \vspace{0.5cm}
   \includegraphics[width=4.4cm]{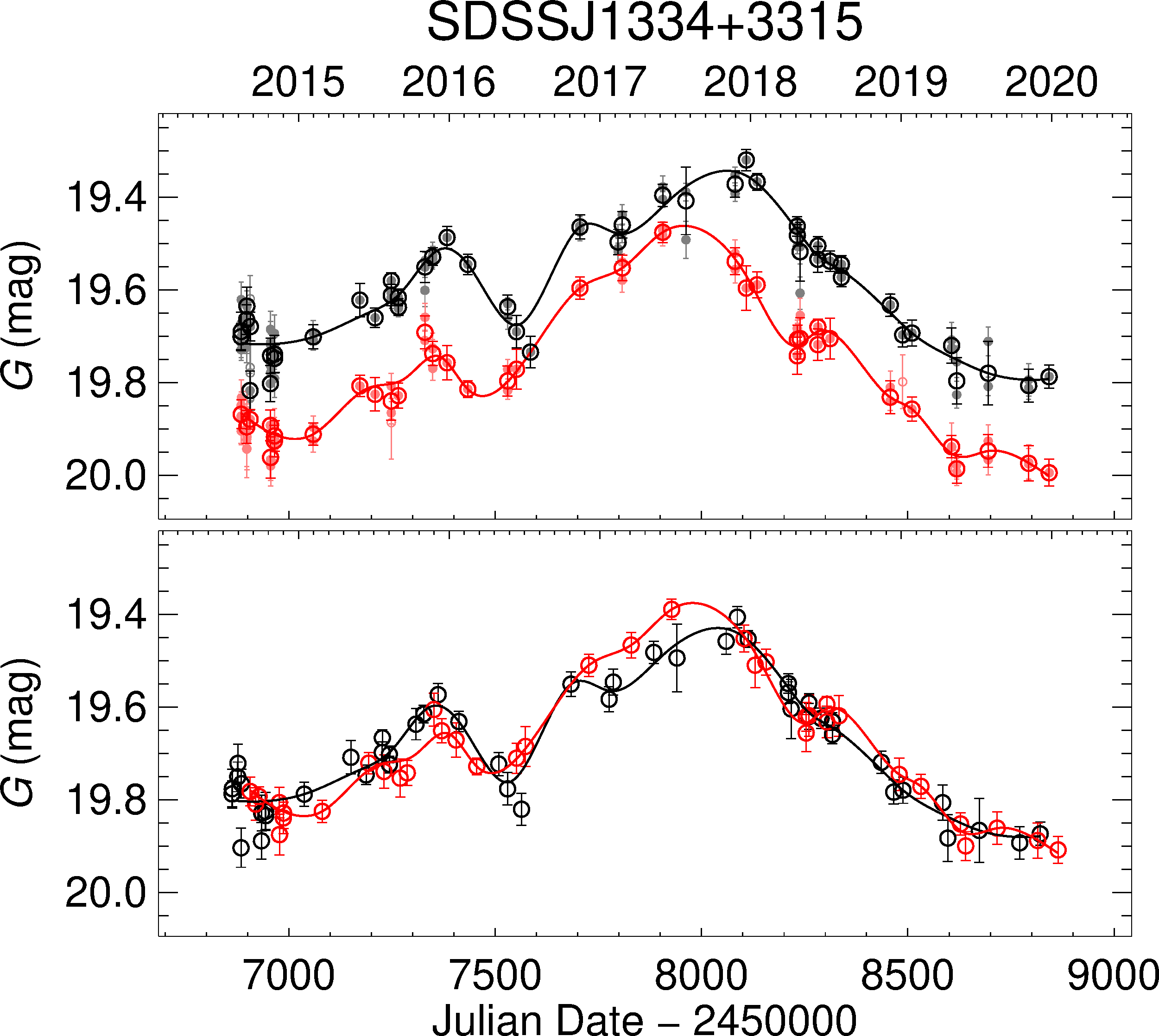}
   \includegraphics[width=4.2cm]{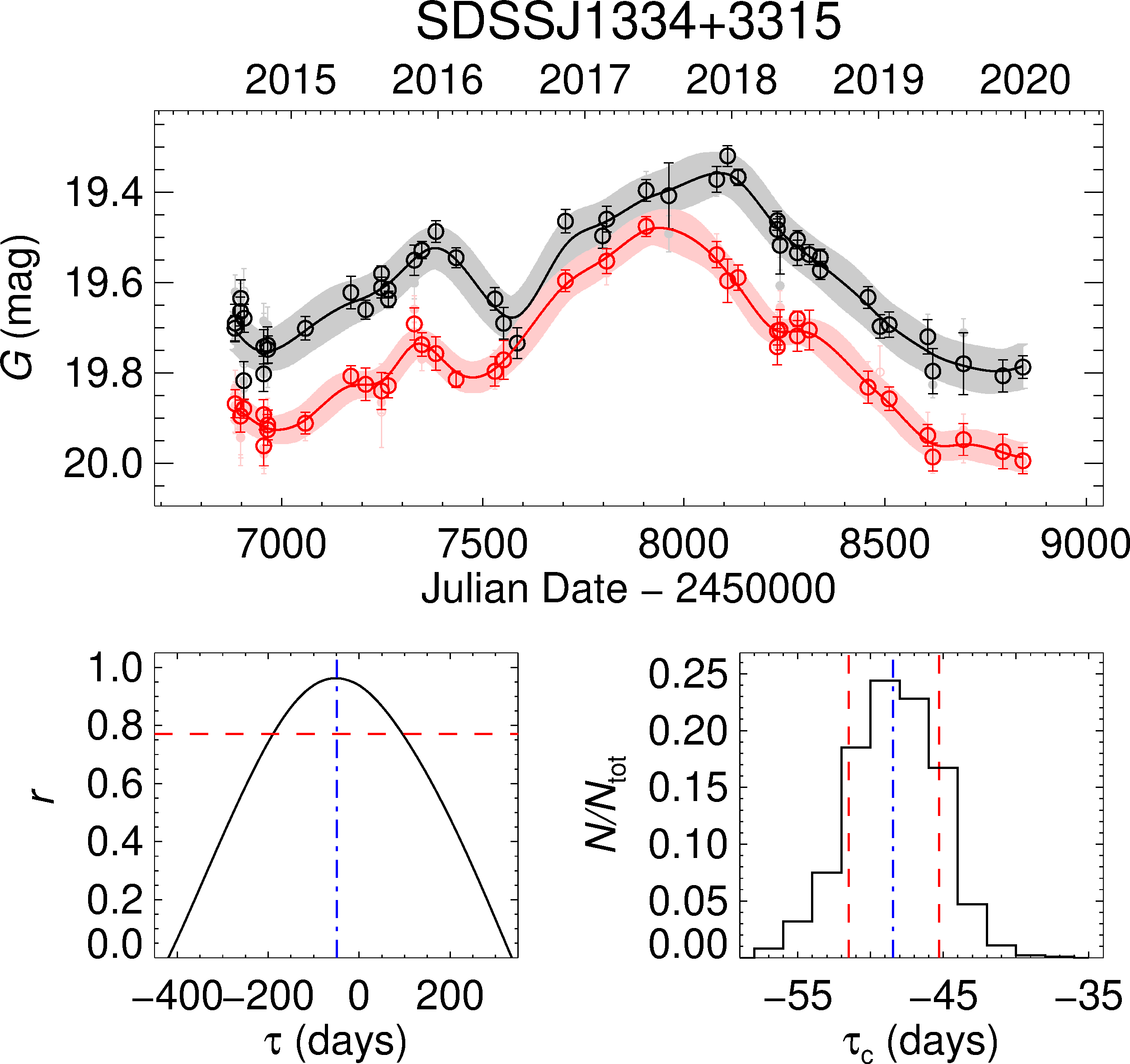}
   \hspace{0.5cm}
   \includegraphics[width=4.4cm]{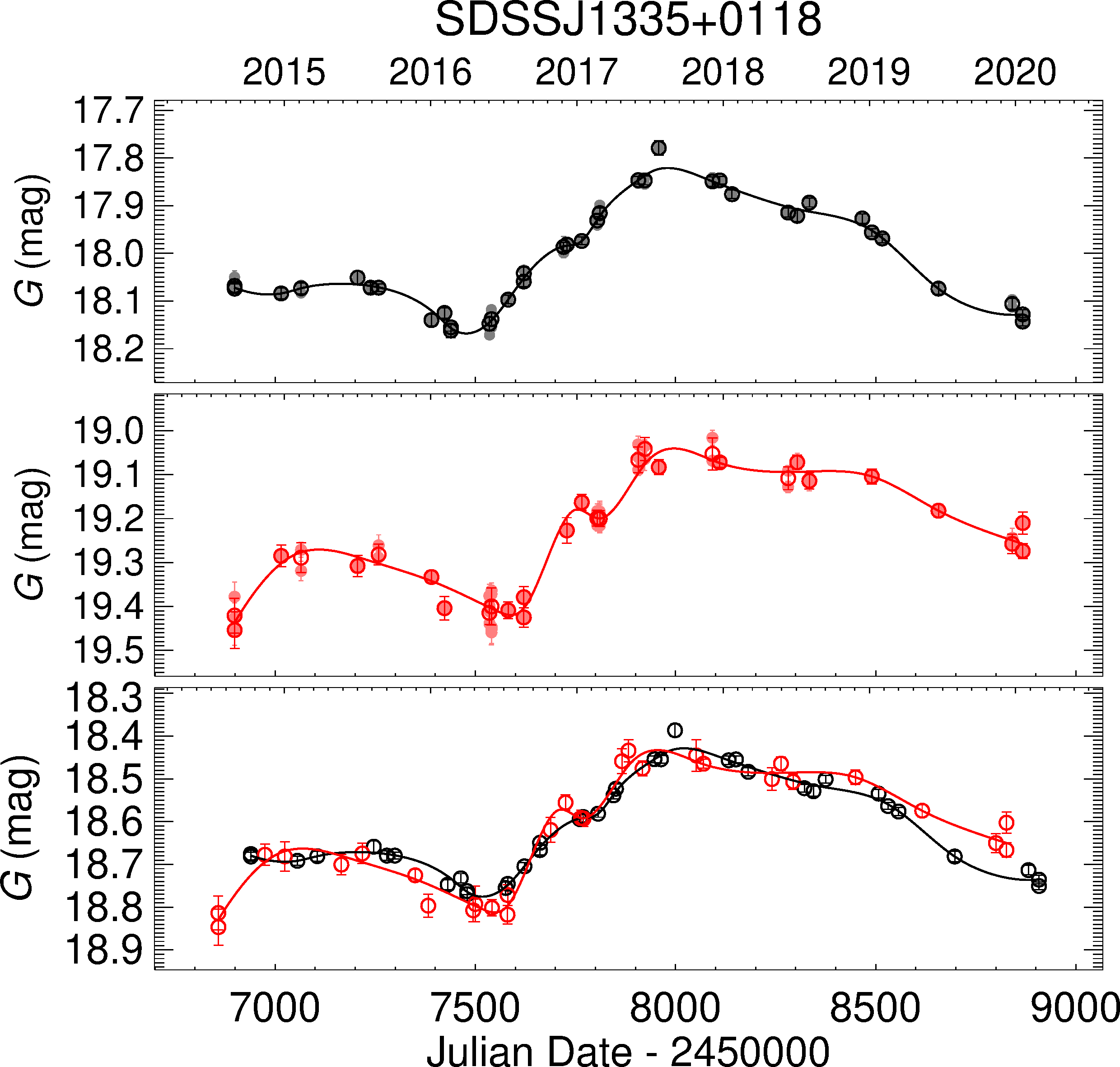}
   \includegraphics[width=4.2cm]{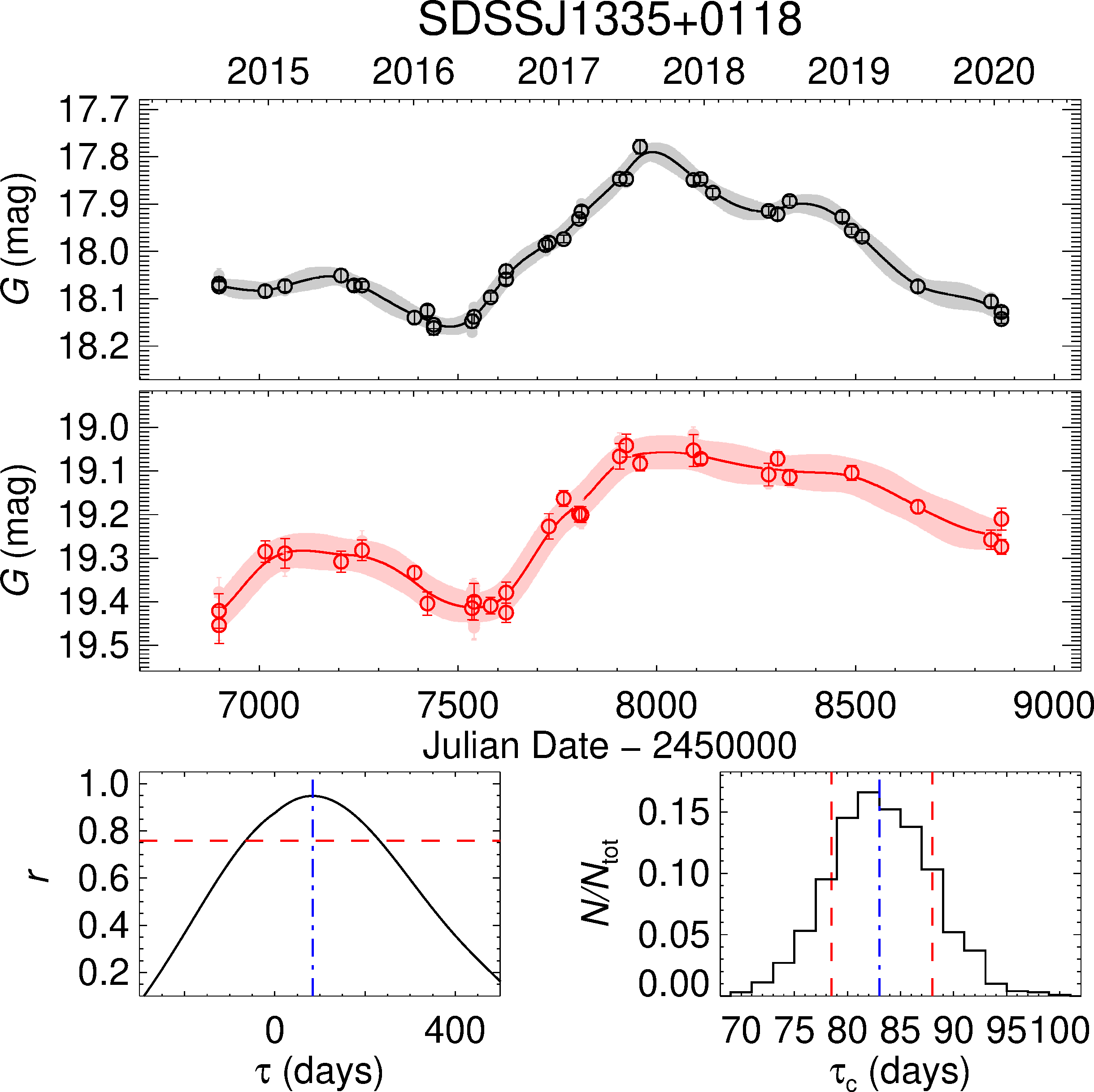}

\end{figure*}

\setcounter{figure}{0}

\begin{figure*}
   \centering
   
    \includegraphics[width=4.4cm]{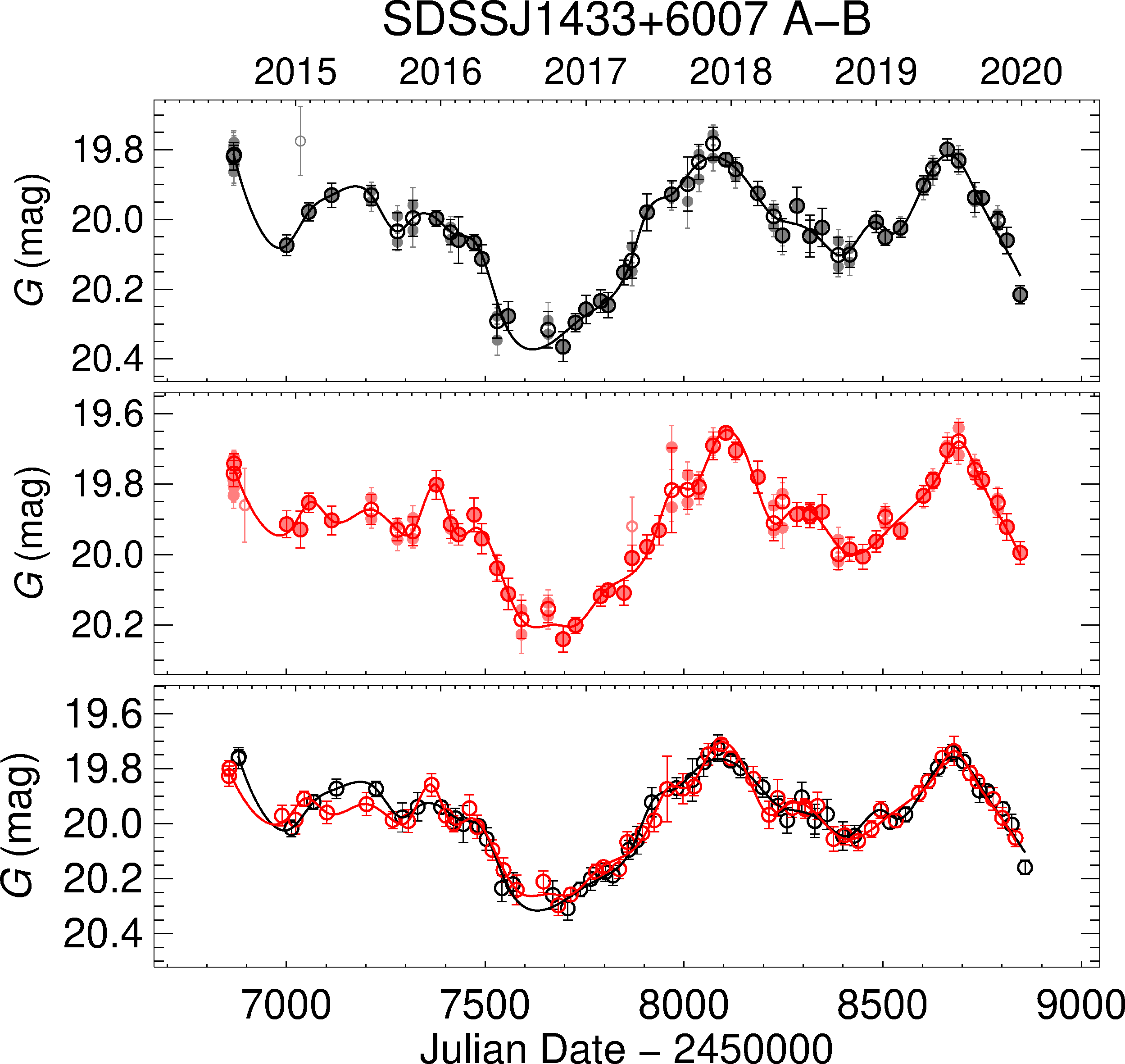}
   \includegraphics[width=4.2cm]{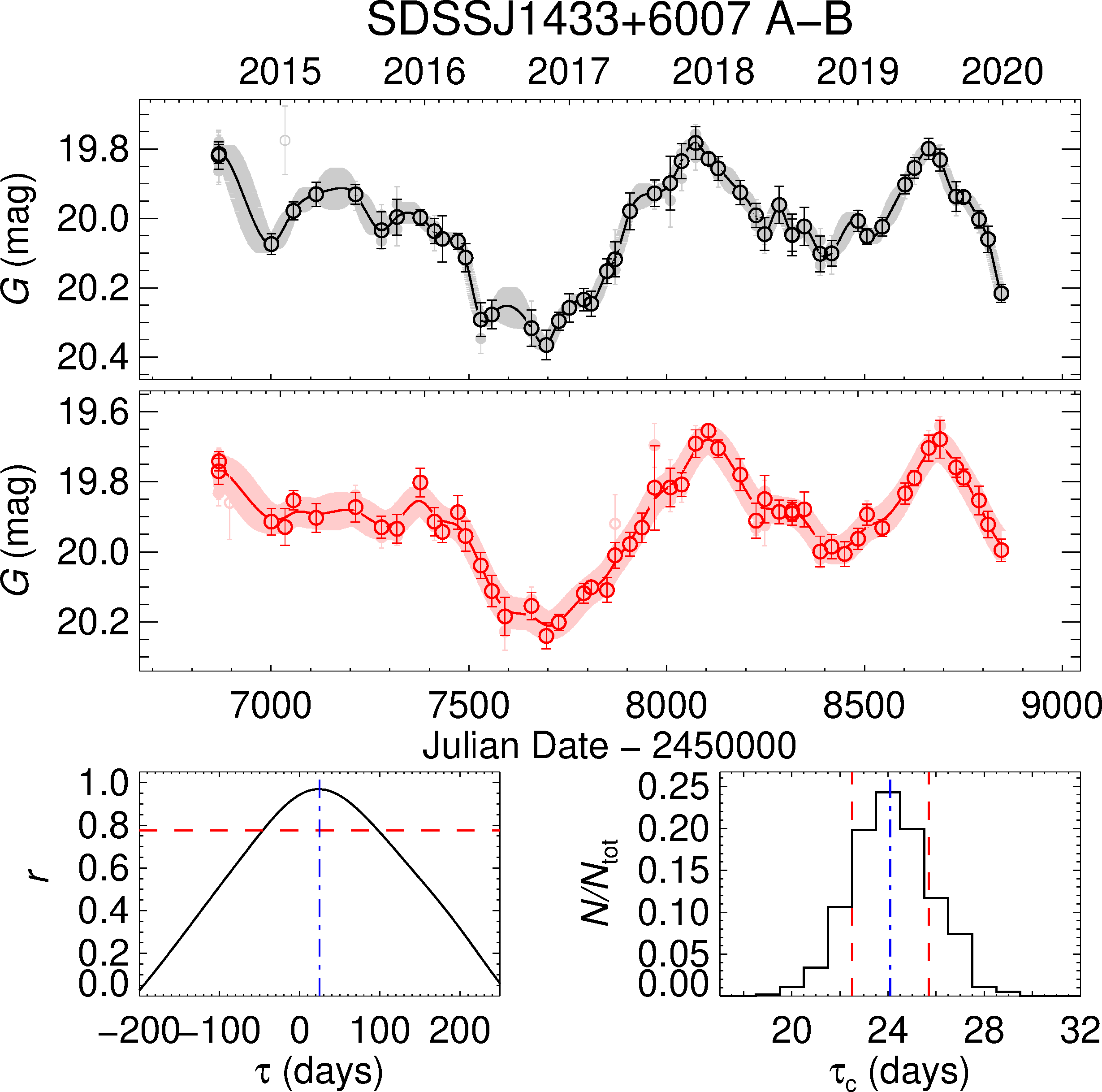}
   \hspace{0.5cm}
    \includegraphics[width=4.4cm]{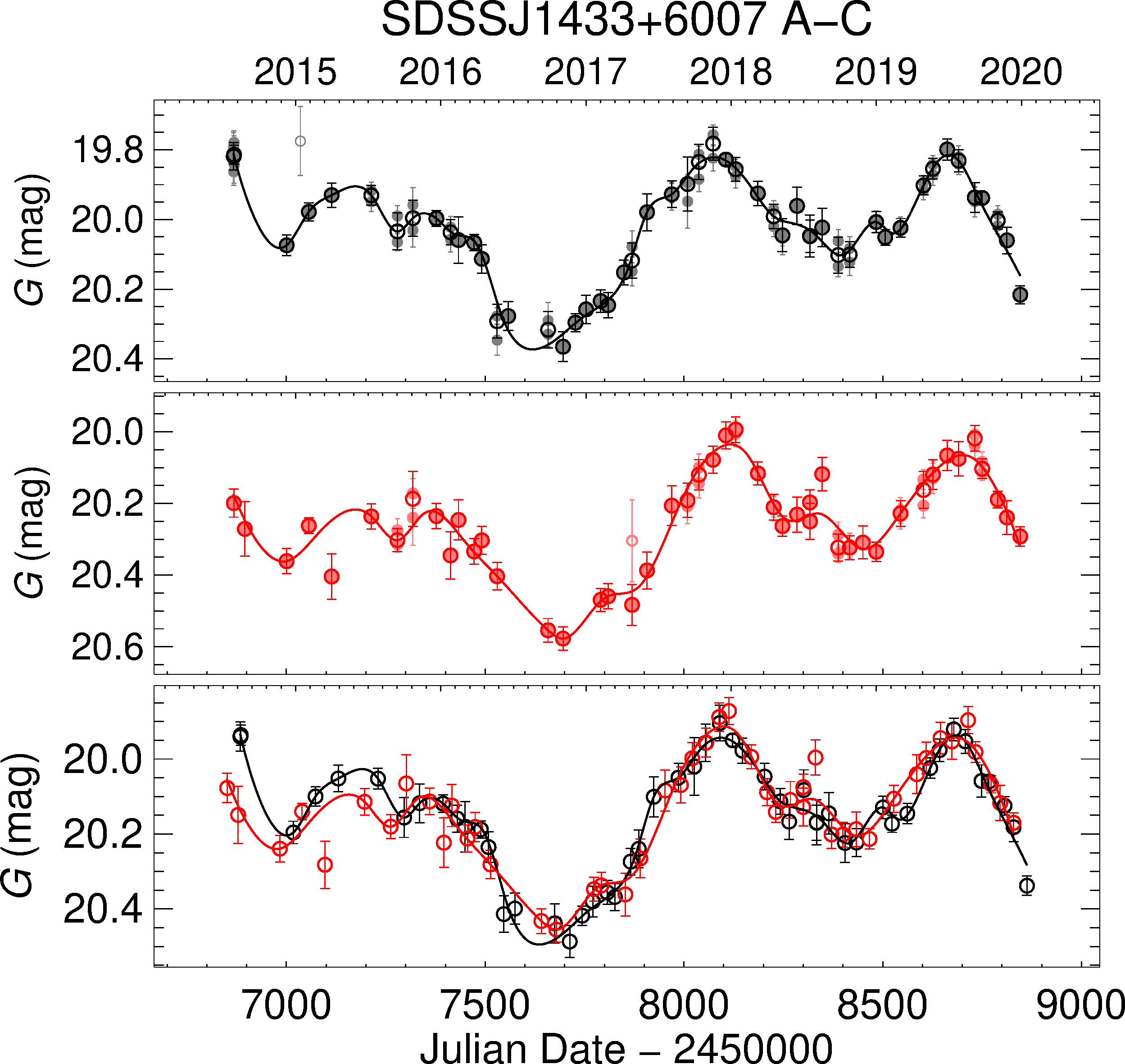}
   \includegraphics[width=4.2cm]{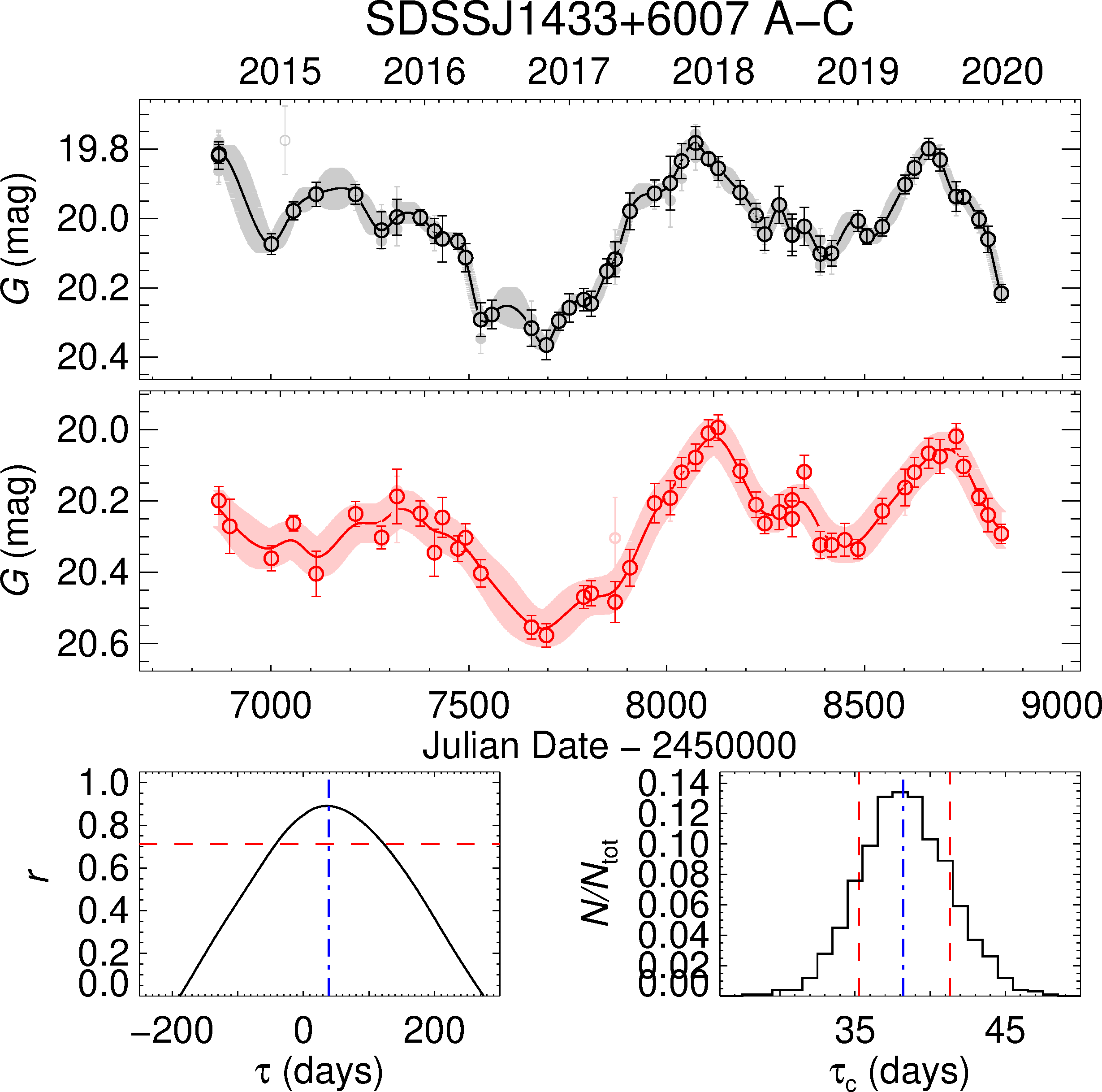}

      \vspace{0.5cm}
   \includegraphics[width=4.4cm]{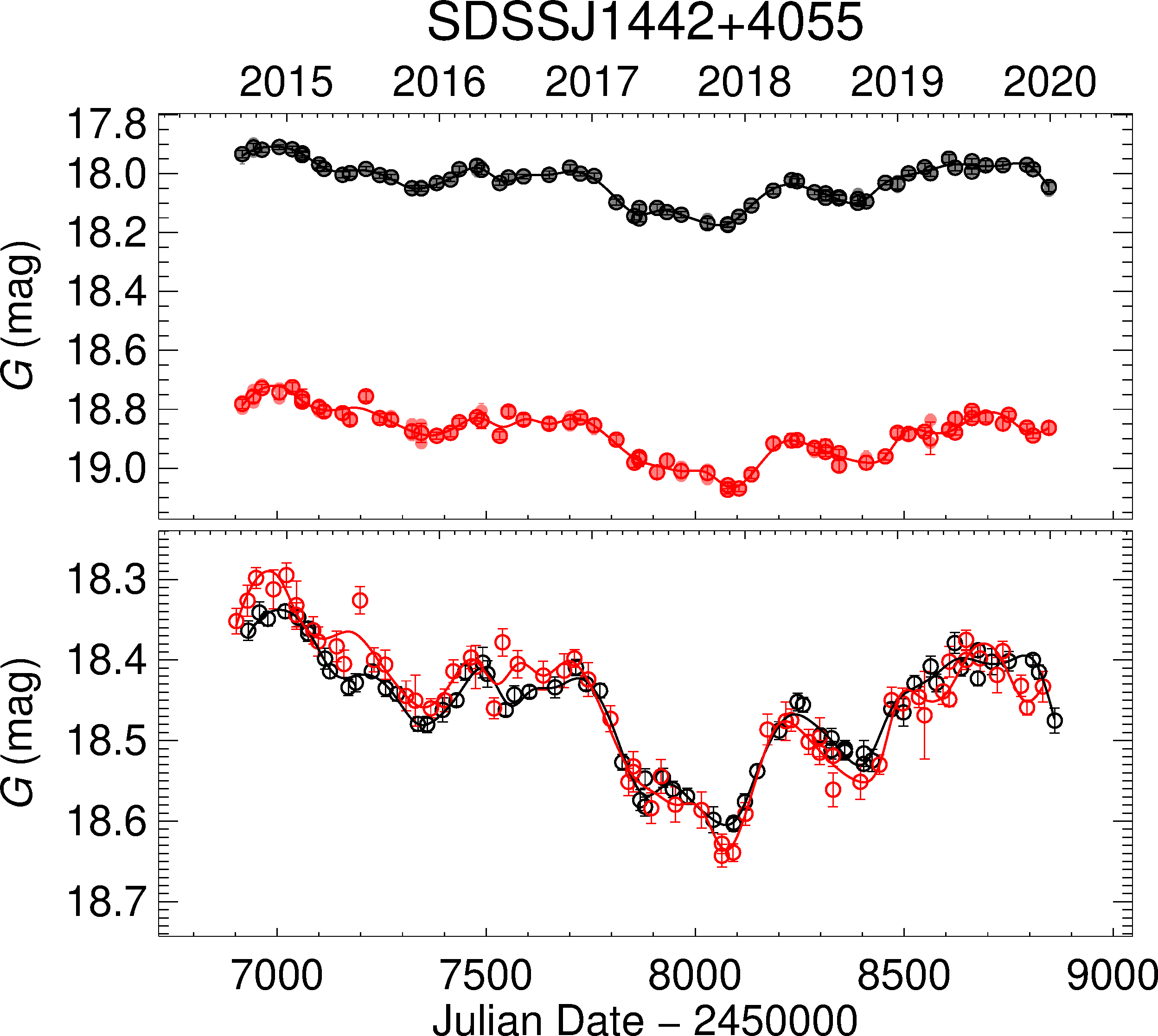}   
   \includegraphics[width=4.2cm]{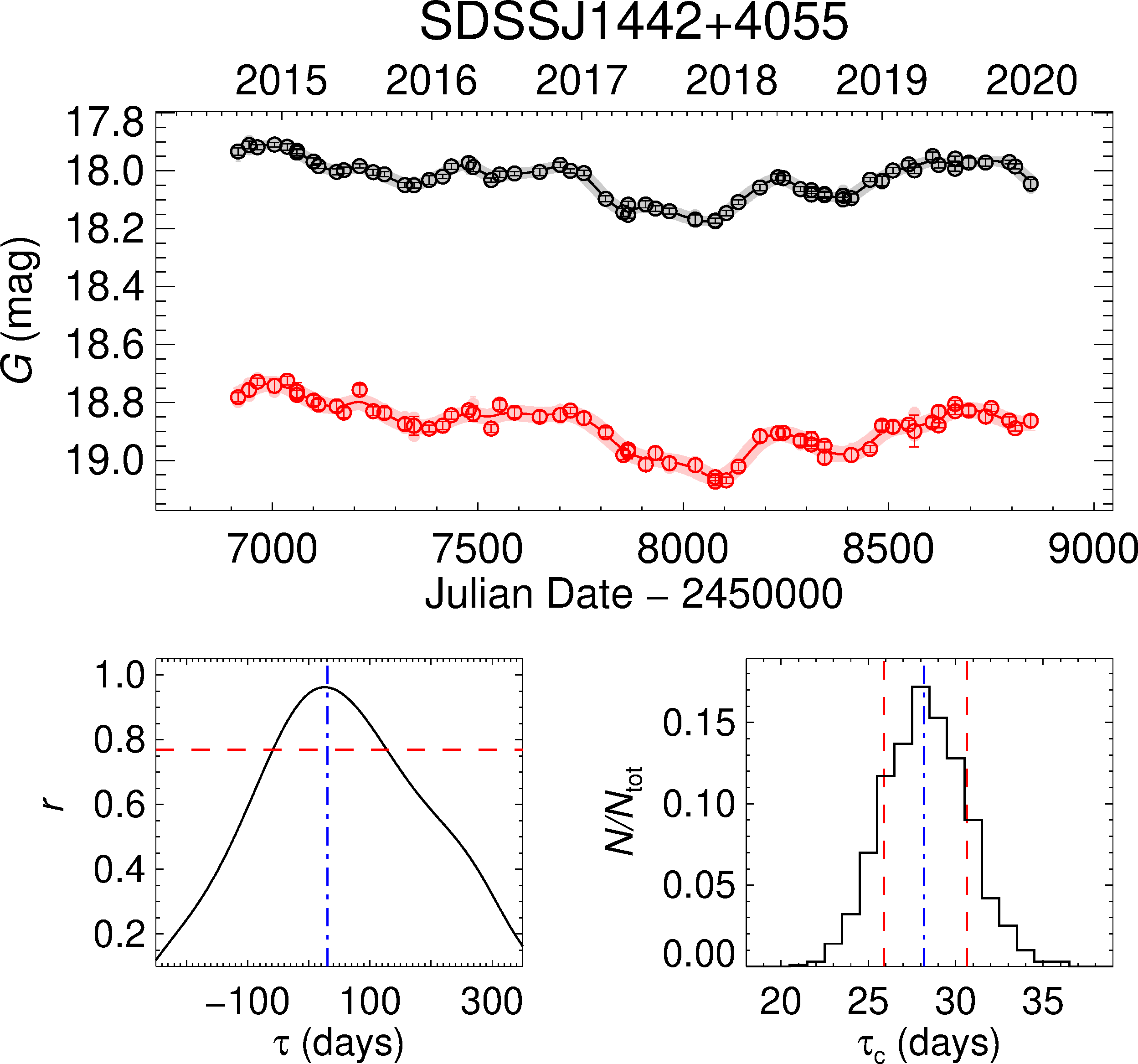}
   \hspace{0.5cm}
   \includegraphics[width=4.4cm]{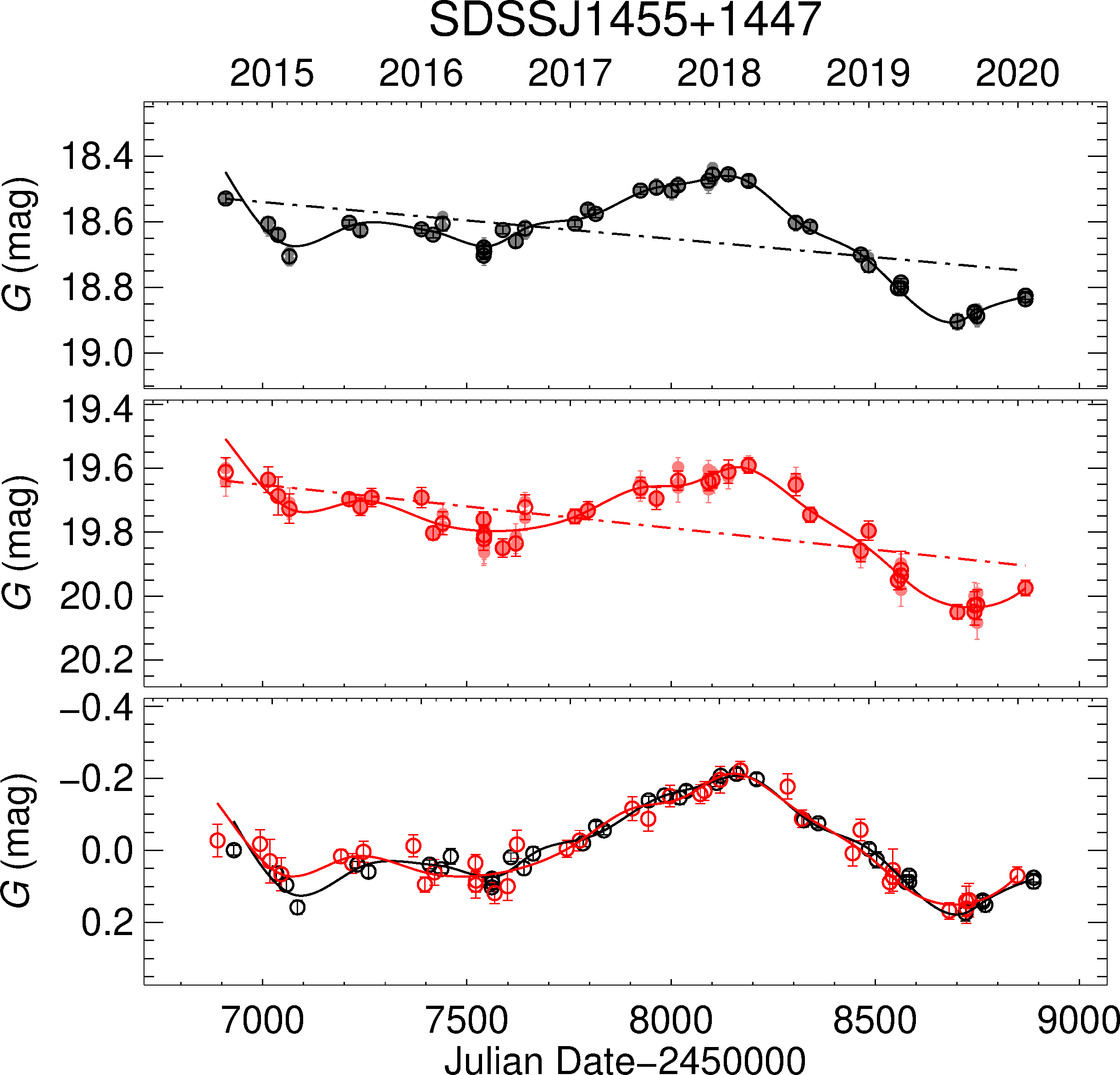}
   \includegraphics[width=4.2cm]{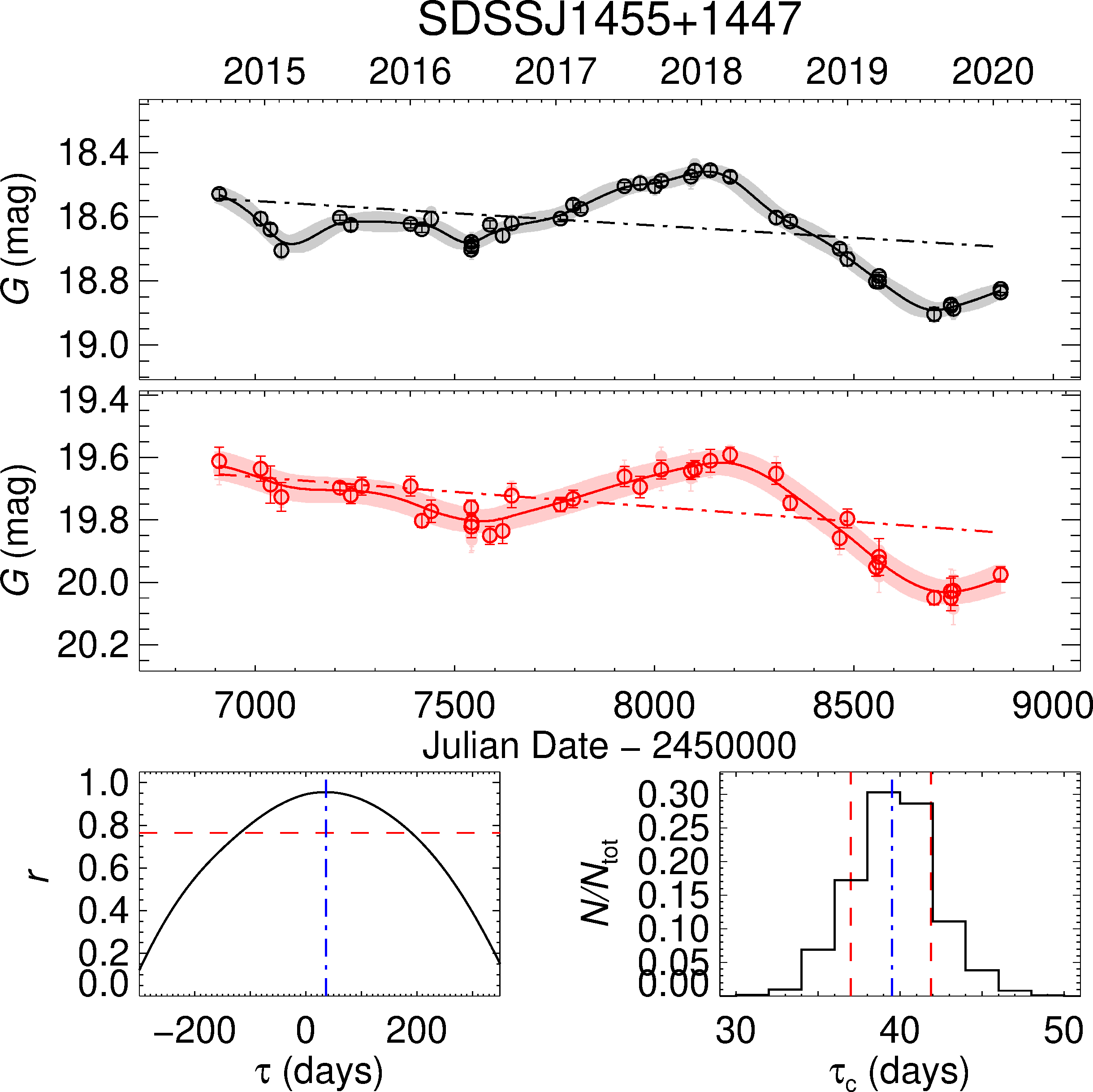}
   
      \vspace{0.5cm}
   \includegraphics[width=4.4cm]{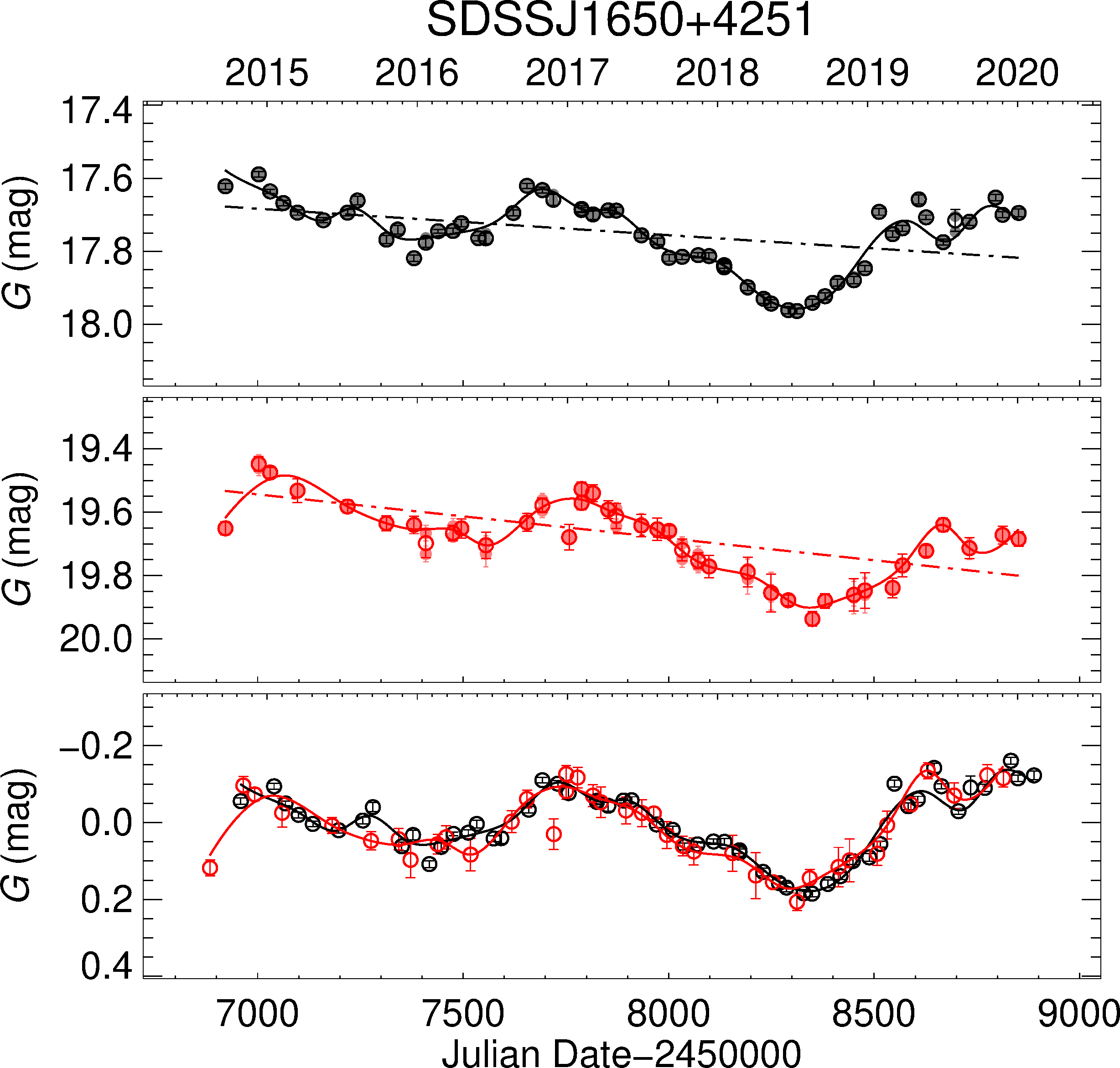}
   \includegraphics[width=4.2cm]{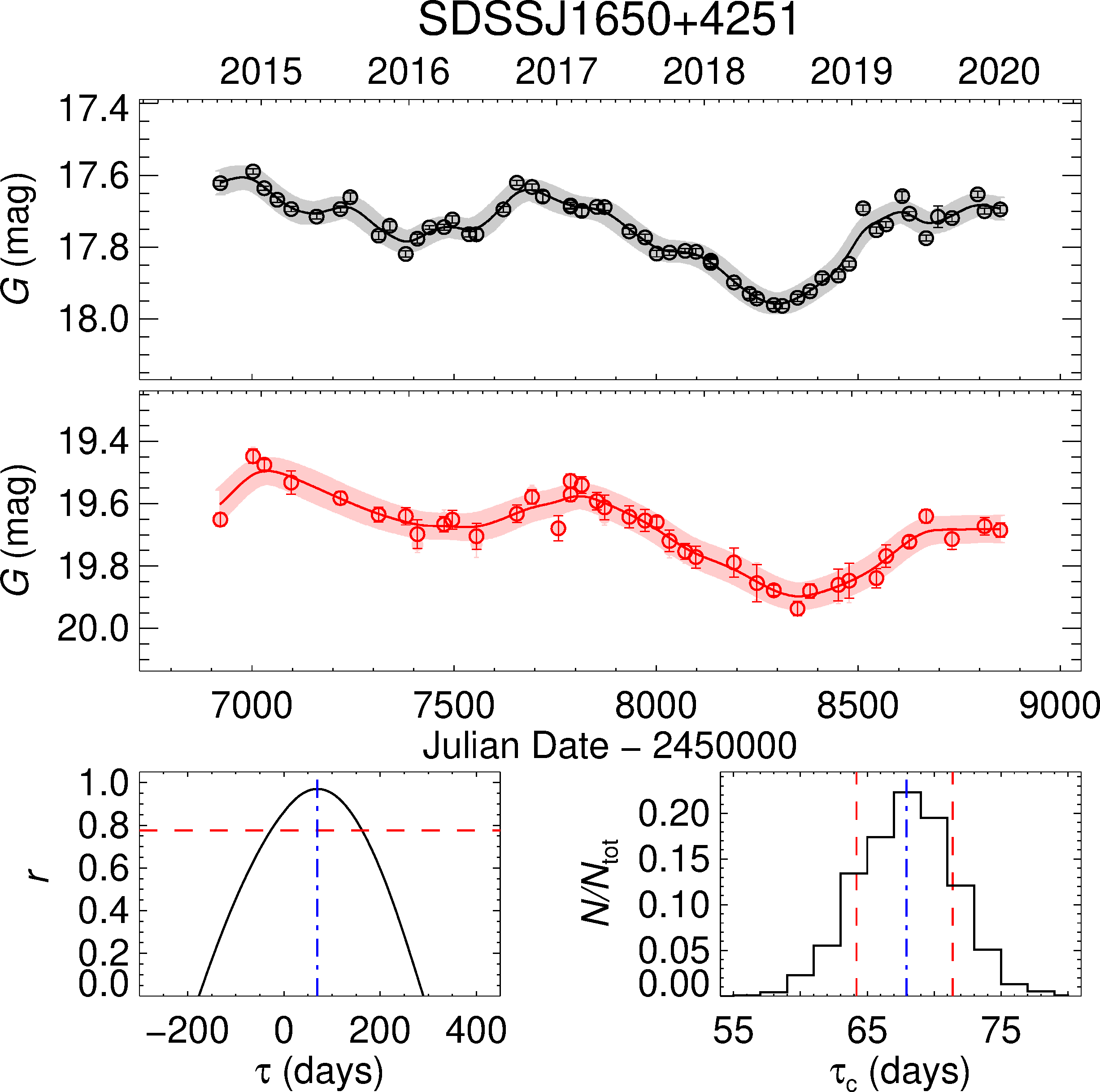}
   \hspace{0.5cm}
   \includegraphics[width=4.4cm]{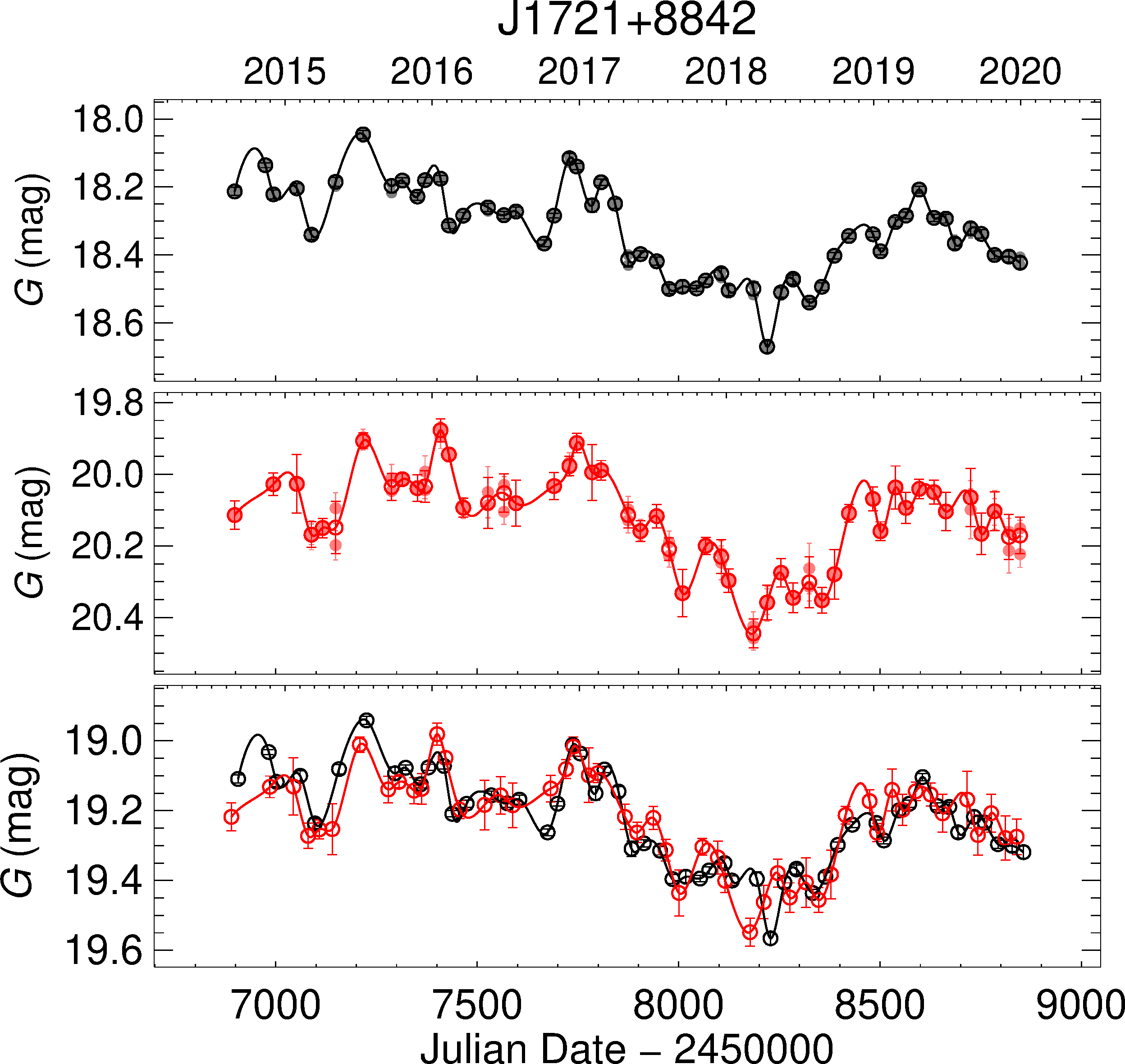}
   \includegraphics[width=4.2cm]{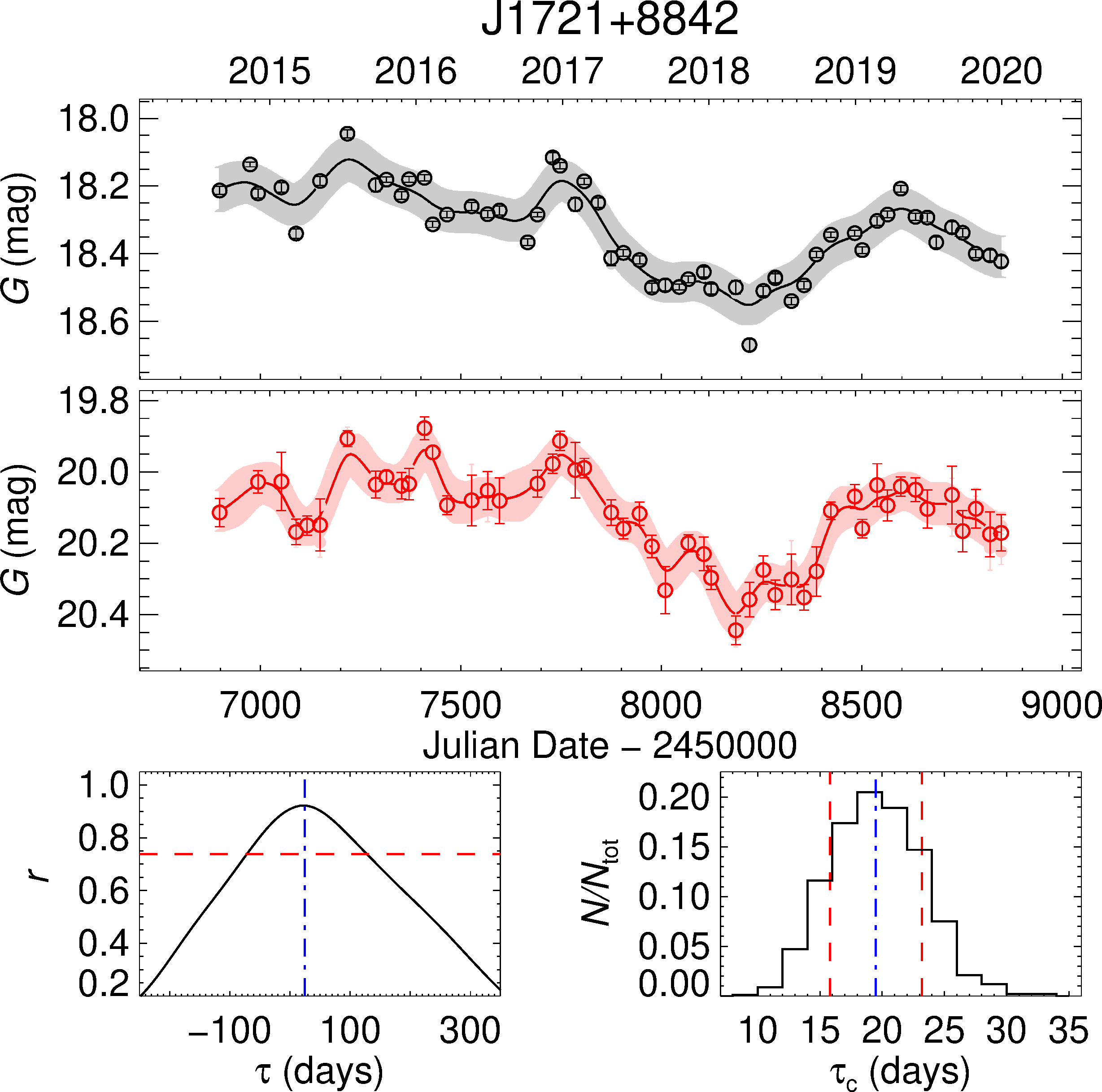}
 
      \vspace{0.5cm}
   \includegraphics[width=4.4cm]{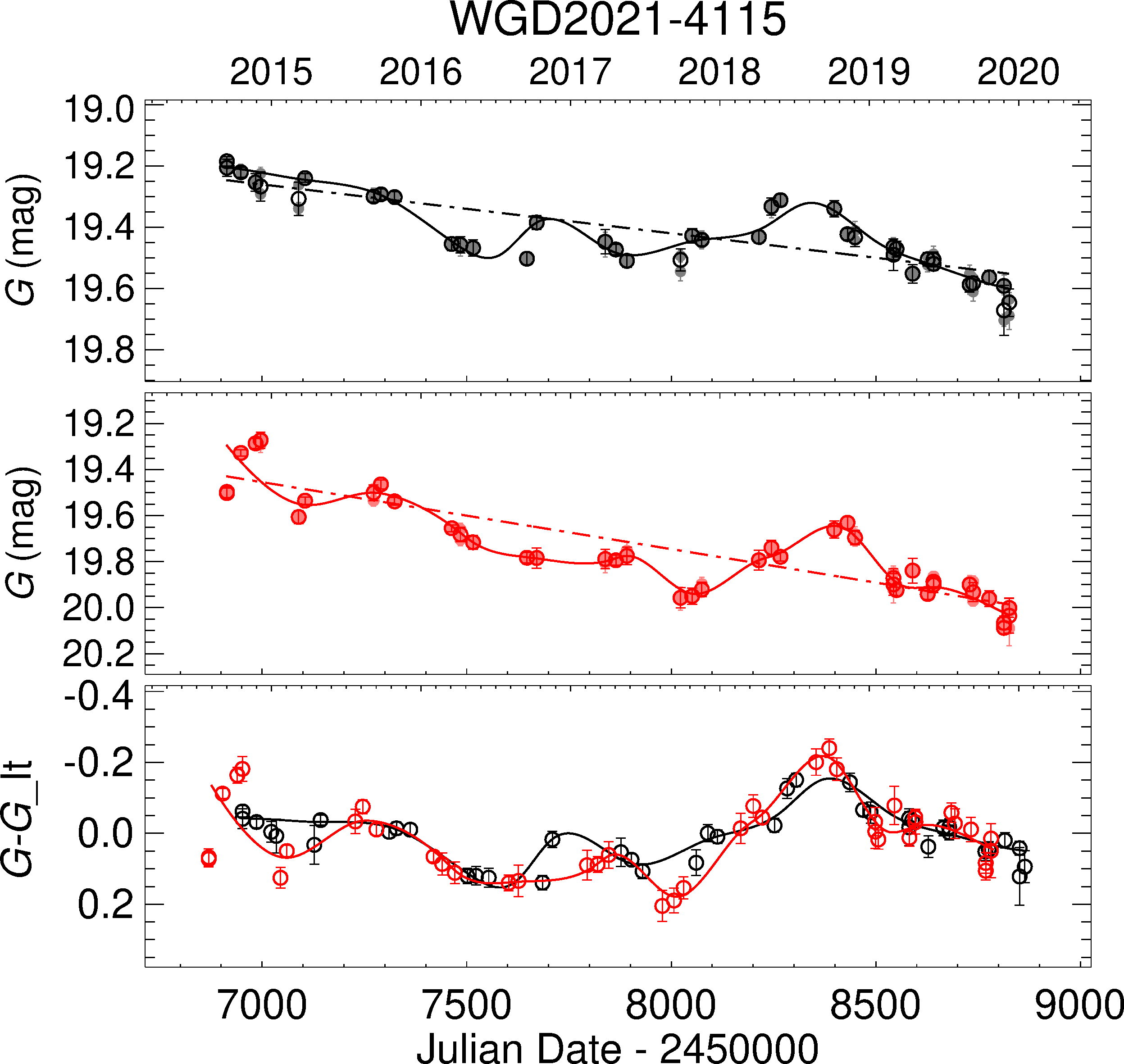}
   \includegraphics[width=4.2cm]{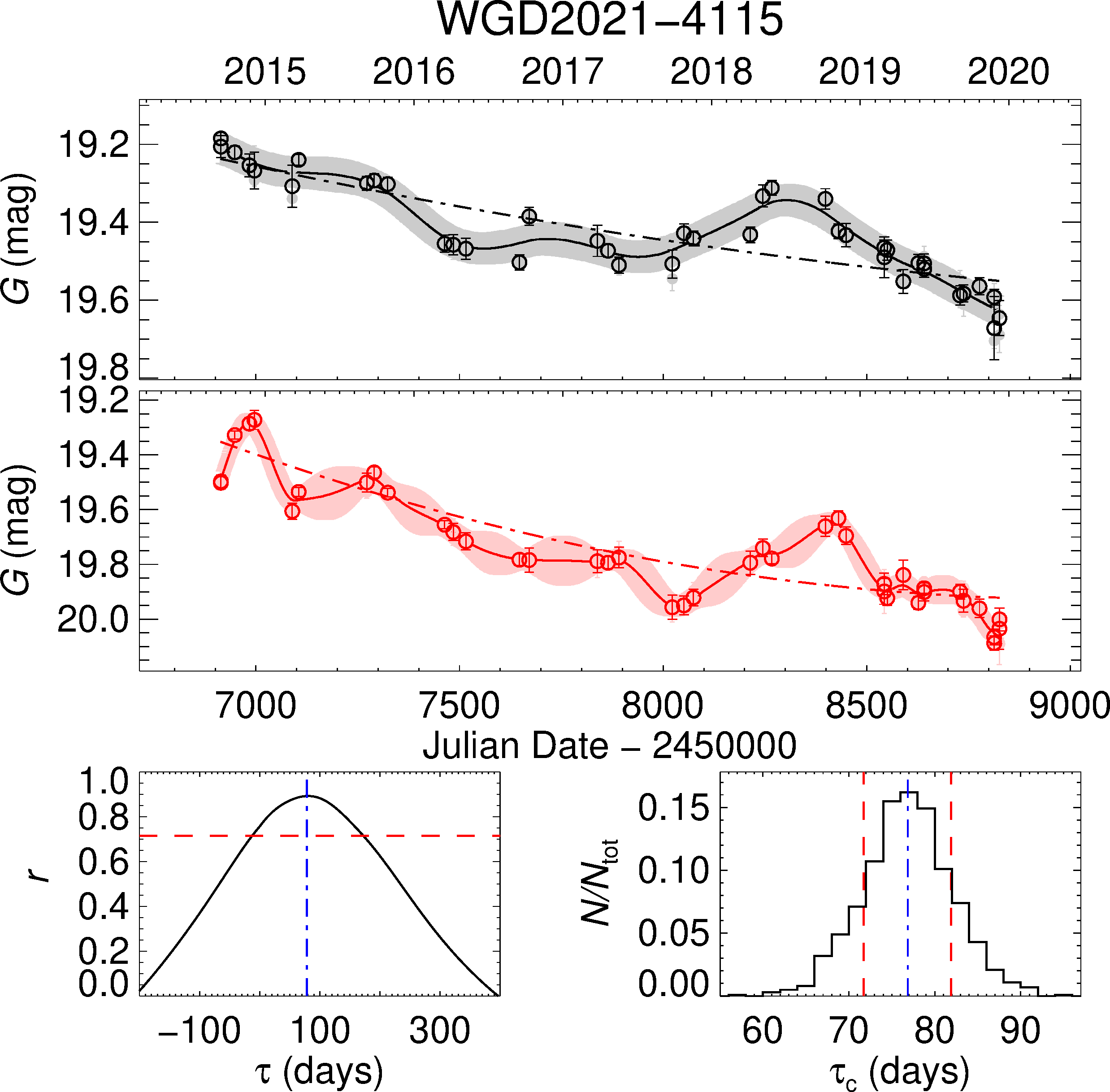}
   \hspace{0.5cm}
   \includegraphics[width=4.4cm]{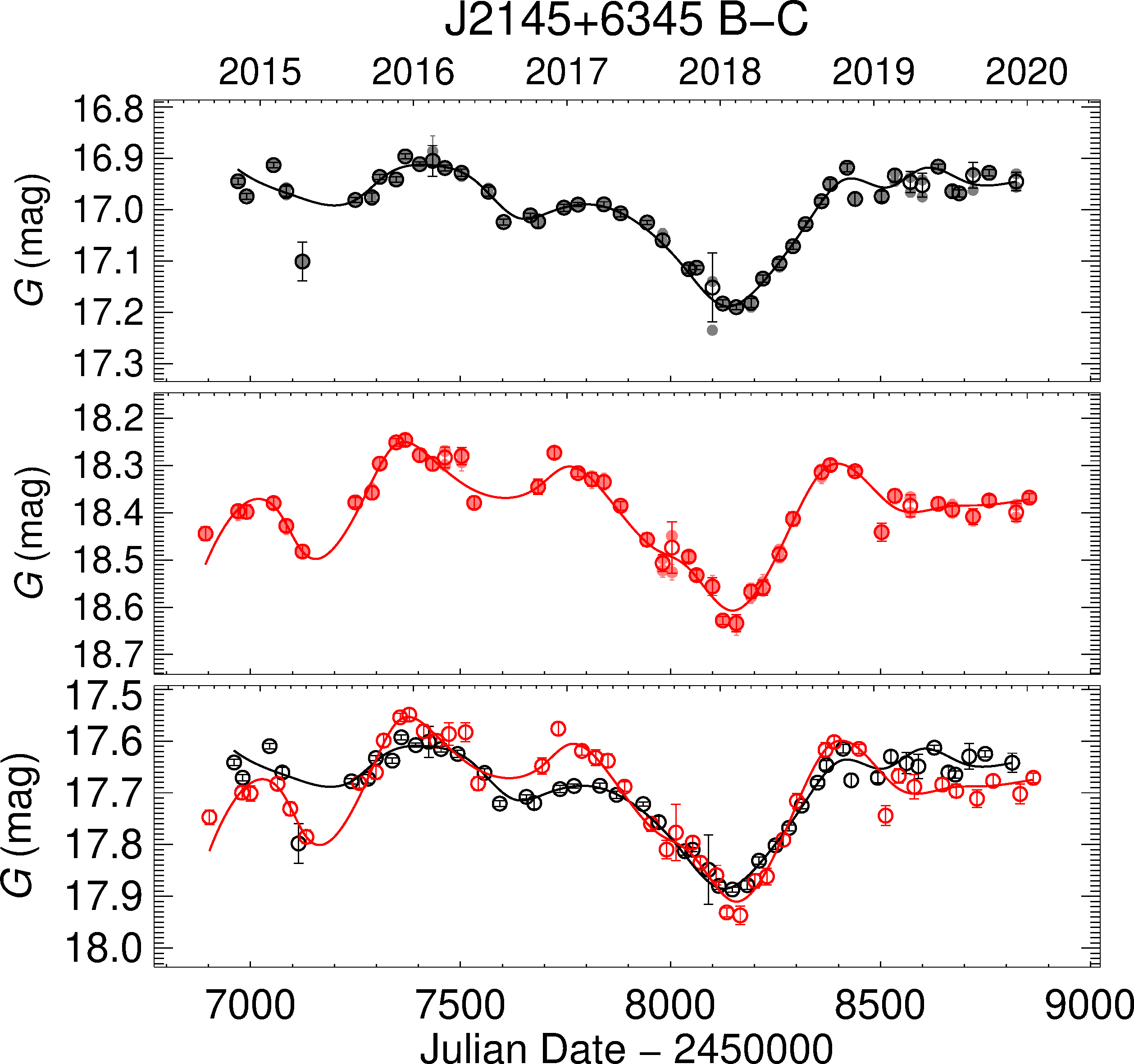}
   \includegraphics[width=4.2cm]{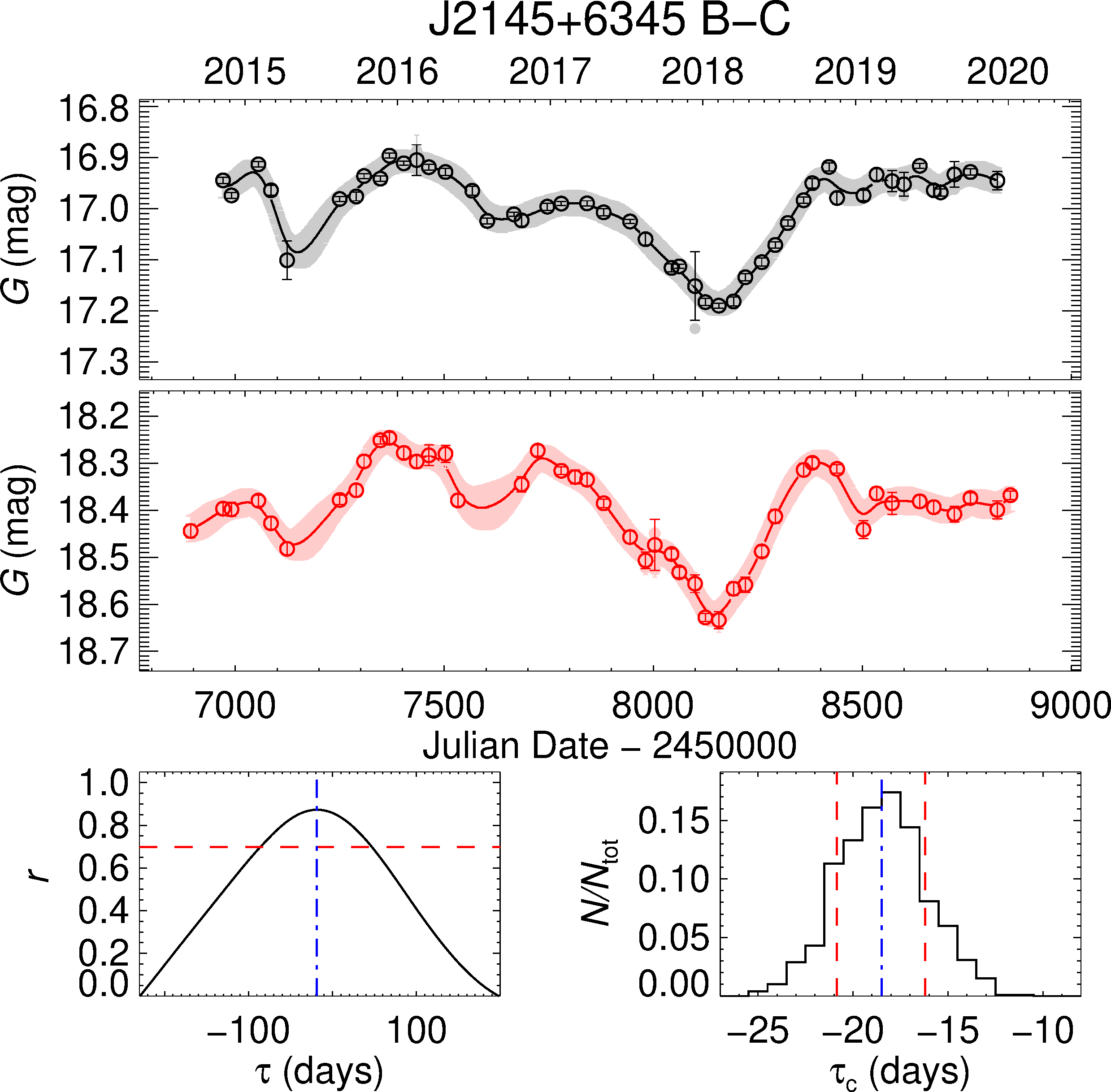}

       \vspace{0.5cm}
     \includegraphics[width=4.4cm]{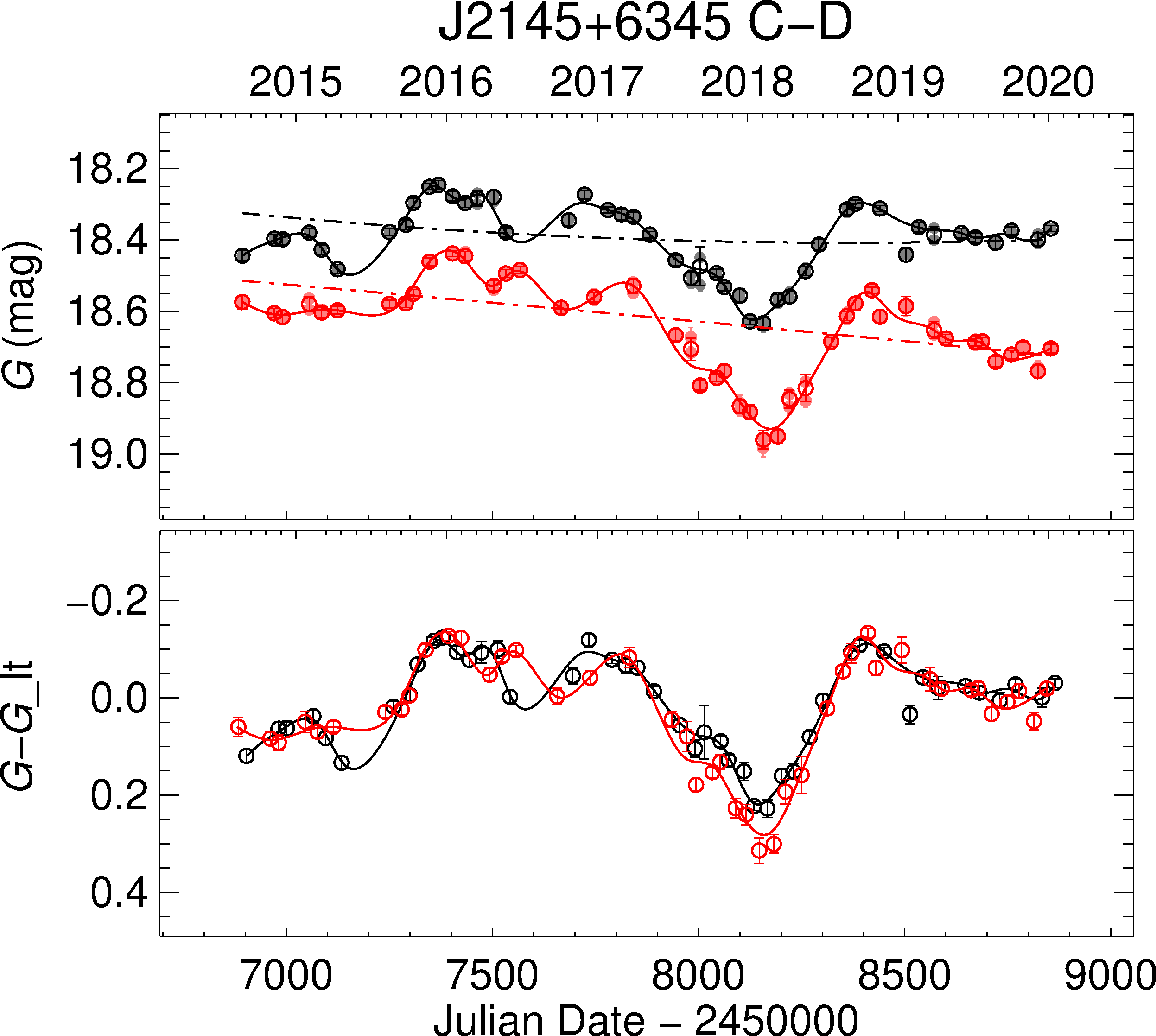}
   \includegraphics[width=4.2cm]{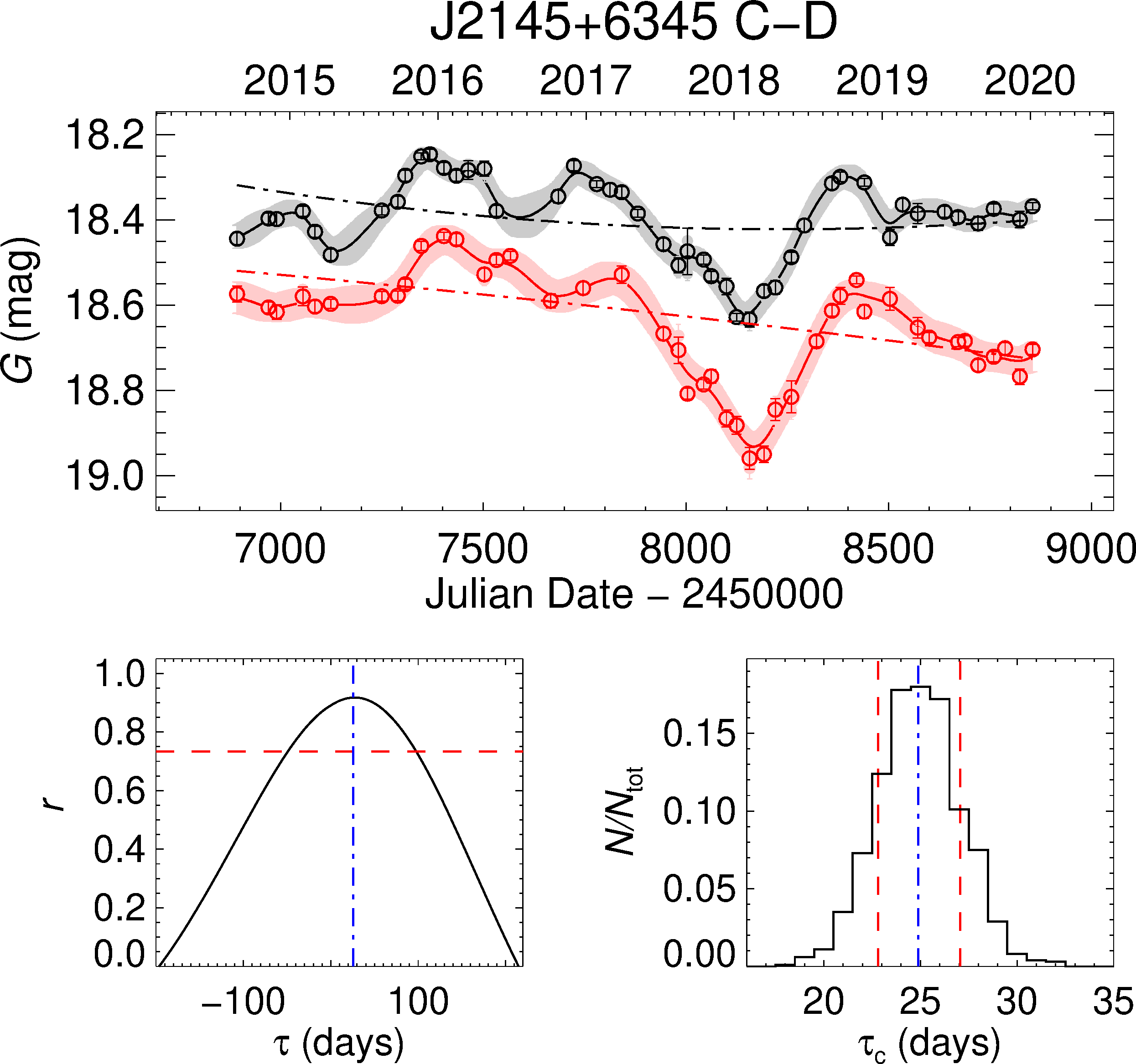}
    \hspace{0.5cm}
   \includegraphics[width=4.4cm]{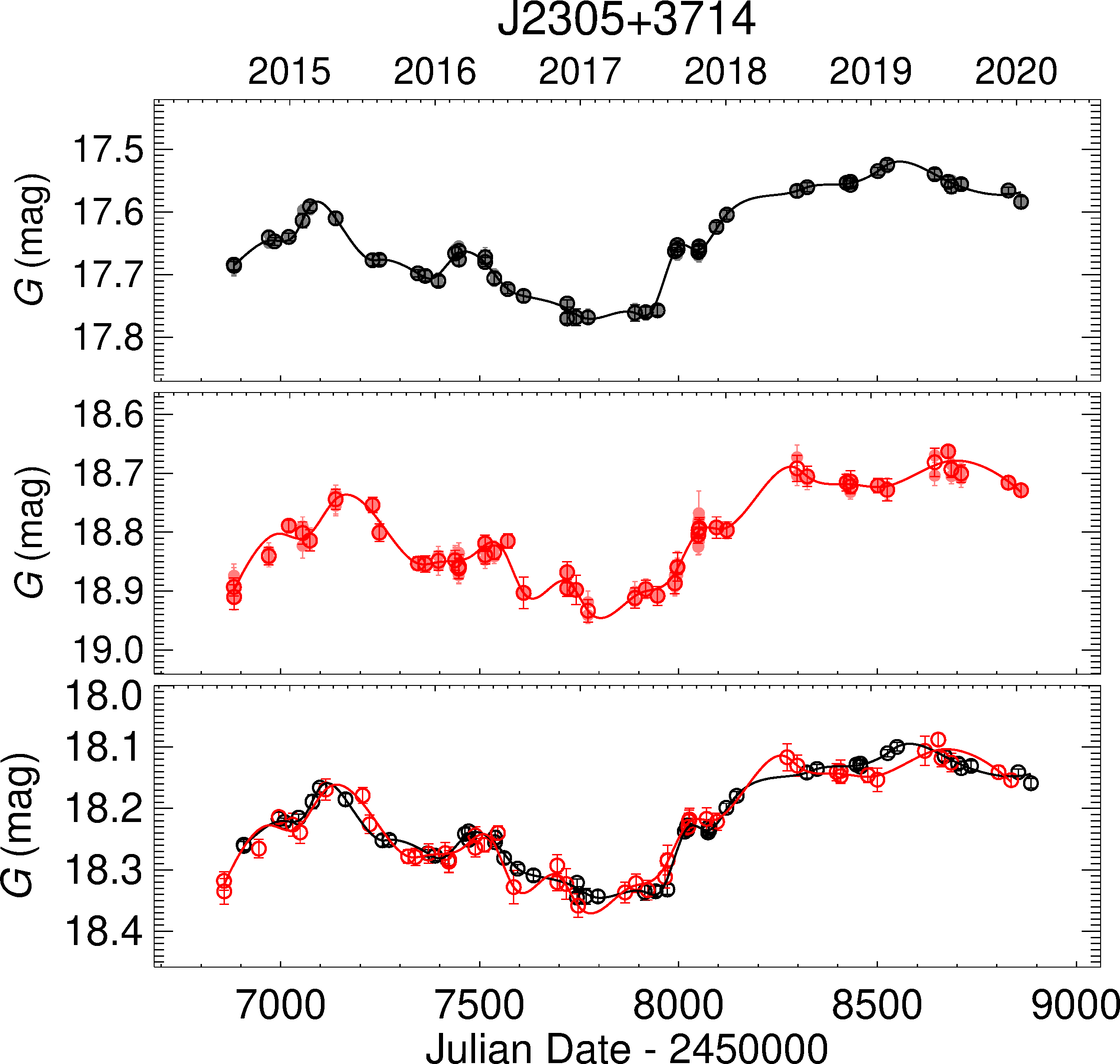}
   \includegraphics[width=4.2cm]{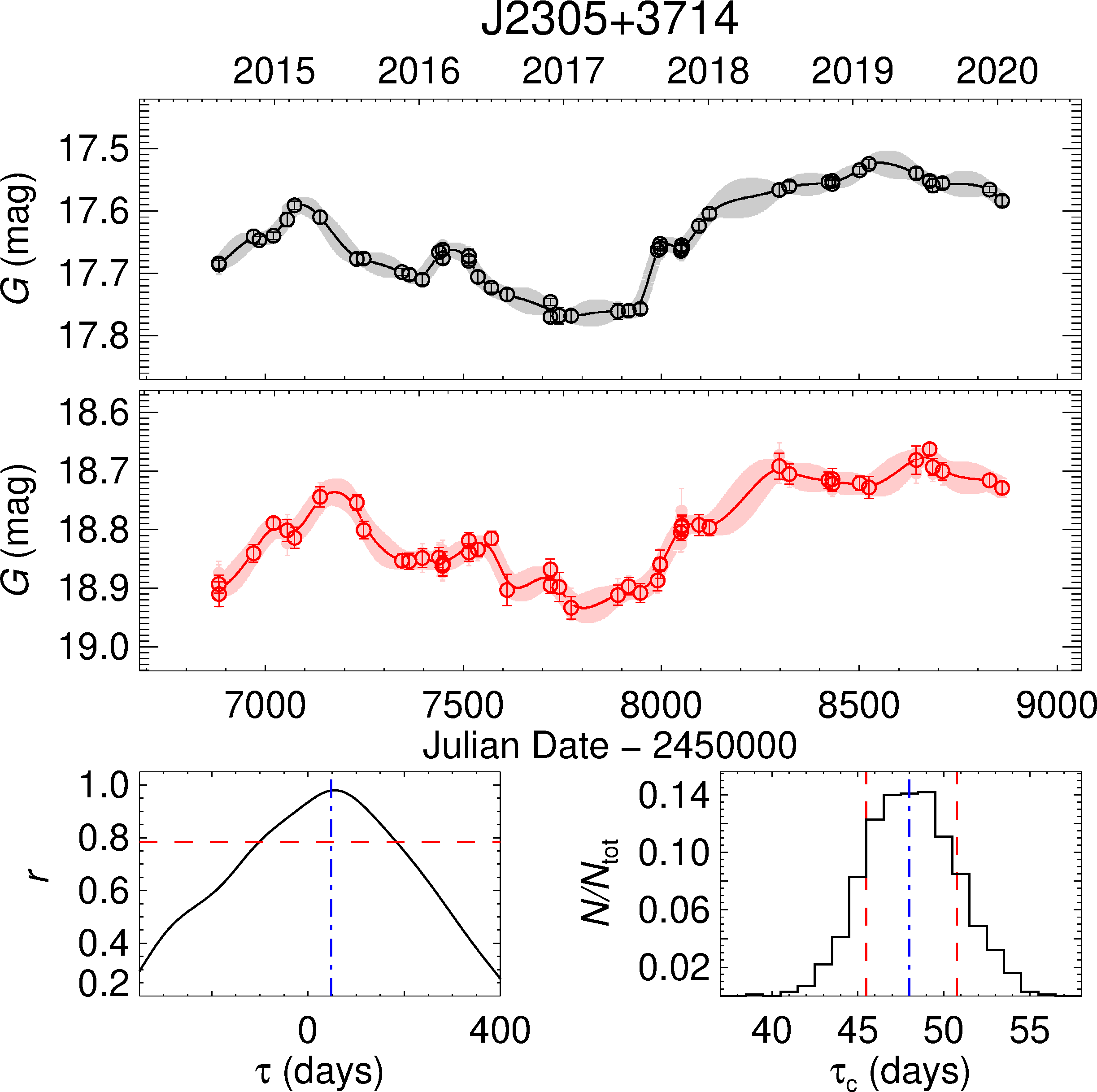}

  \end{figure*}

 \end{appendix}
 }

\end{document}